%% file: main.tex
\input{preamble}

\title{Uniform Subexponential $\mathsf{TC}^0$-Frege Refutations of CNFs}
\author{Yuya Uezato\\
  CyberAgent, Inc.\\
  National Institute of Informatics (NII)\\
  {\small\href{mailto:uezato_yuya@cyberagent.co.jp}{\texttt{uezato\_yuya@cyberagent.co.jp}}}
  \and
  Sho Sonoda\\
  RIKEN\\
  CyberAgent, Inc.\\
  {\small\href{mailto:sho.sonoda@riken.jp}{\texttt{sho.sonoda@riken.jp}}}}
\date{}
\hypersetup{pdftitle={Uniform Subexponential TC⁰-Frege Refutations of CNFs},
  pdfauthor={Yuya Uezato and Sho Sonoda}}
\begin{document}
\maketitle
\begin{abstract}
We give a deterministic algorithm that writes a bounded-depth threshold
Frege ($\mathsf{TC}^0$-Frege) refutation of every unsatisfiable CNF in
subexponential time.\footnote{
  We use the bounded-depth fragment of the sequent calculus $\mathsf{PTK}$ and
  keep the name used in the Lean formalization (\texttt{PTK.Refutation}).
  Buss and Clote \cite[\S10]{bussclote96} introduced the name for their
  \emph{propositional threshold Kalk\"ul}. Our rules follow the presentation of
  Cook and Nguyen \cite[\S X.4.1]{cooknguyen}, with the conventions in
  Remark~\ref{sec02:standard}.}
Up to polynomial factors in the input length, both the running time and
the proof size are $2^{o(n)}$ for fixed-width CNFs on $n$ variables and
$2^{O(m/\log\log m)}$ for arbitrary CNFs with $m$ literal occurrences.
The refutations use only the input variables. We use a determinant to
express the satisfaction test as a signed sum. We sum the squared values
of the current expression over one block of bits at a time and prove
each identity in constant depth. A sum of integer squares is zero only
if every term is zero. Working backward from the final zero, we prove
that the satisfaction test vanishes on every assignment. We formalize
the algorithm and prove these bounds in Lean 4 with Mathlib.

We also obtain three applications. (1) Every unsatisfiable $3$-CNF on
$n$ variables has an ordinary Frege refutation of size $2^{o(n)}$. On
inputs of length polynomial in $n$, we can write it in $2^{o(n)}$ time.
The size bound also holds for Extended Frege, answering a question of
Szeider unconditionally. (2) $\mathsf{TC}^0$-Frege simulates Hitting
in polynomial time. Filmus et al. proved this for Extended Frege and
asked how weak a proof system would suffice. (3) Fix $0<\varepsilon<1/8$
and take a random $3$-CNF at a suitable constant density. With high
probability, we can write in $2^{o(n)}$ time a $\mathsf{TC}^0$-Frege
proof that every assignment satisfies at most a $7/8+\varepsilon$
fraction of its clauses. On the same instances, Atserias and Hakoniemi
showed that any sum-of-squares proof of an upper bound below $1$
requires $2^{\Omega(n)}$ monomials.
\end{abstract}

\begin{quote}
\small\textbf{AI disclosure.}
We wrote an earlier version of this paper without using a large language model.
We used Claude Fable 5.2 (Extra High Mode) to adapt arguments
for formalization and generate the Lean proofs. We also used AI assistance to
edit the exposition and check references. We take responsibility for the paper
and the formalization.
\end{quote}

{\hypersetup{linkcolor=black}\tableofcontents}
\clearpage
\part{Results, proof ideas, and applications}
\input{sec01-intro}
\input{sec-applications}
\input{sec-organization}
\clearpage
\part{Full proofs and formalization}
\input{sec02-ptk}

\input{sec03-tools}

\input{sec04-arith}

\input{sec05-cert}

\input{sec06-kernel}

\input{sec07-atlas}

\input{sec08-global}

\input{sec09-blockproduct}

\input{sec10-lift}

\input{sec11-network}

\input{sec12-transfer}

\input{sec12b-uniform}
\input{sec13-formal}

\input{sec14-open}

\appendix
\input{appA-laws}
\input{appB-names}
\section*{Acknowledgements}
\addcontentsline{toc}{section}{Acknowledgements}
Yuya Uezato was supported by JST CREST, Japan, Grant Number JPMJCR21M3.
Sho Sonoda was partially supported by JST BOOST (JPMJBY24E2), JST CREST
(JPMJCR25I5), JST ARiSE (JPMJAR2633), and JST ERATO (JPMJER2601), Japan.
\phantomsection
\addcontentsline{toc}{section}{References}
\bibliographystyle{plain-with-doi}
\begingroup
\hypersetup{urlcolor=CitationTeal}
\bibliography{references}
\endgroup
\end{document}

%% file: preamble.tex
\documentclass[11pt]{article}
\ifdefined\pdfglyphtounicode
  \pdfglyphtounicode{summationtext}{2211}
  \pdfglyphtounicode{summationdisplay}{2211}
  \pdfglyphtounicode{producttext}{220F}
  \pdfglyphtounicode{productdisplay}{220F}
  \pdfglyphtounicode{logicalortext}{22C1}
  \pdfglyphtounicode{logicalordisplay}{22C1}
  \pdfglyphtounicode{logicalandtext}{22C0}
  \pdfglyphtounicode{logicalanddisplay}{22C0}
  \pdfglyphtounicode{uniontext}{22C3}
  \pdfglyphtounicode{uniondisplay}{22C3}
  \pdfglyphtounicode{intersectiontext}{22C2}
  \pdfglyphtounicode{intersectiondisplay}{22C2}
\fi
\usepackage[margin=1in]{geometry}
\usepackage{amsmath,amssymb,amsthm,mathtools,booktabs,array,longtable,microtype,enumitem}
\usepackage[T1]{fontenc}
\usepackage{lmodern}
\usepackage{xcolor}
\usepackage{tikz}
\usetikzlibrary{calc,arrows.meta}
\usepackage{needspace}
\usepackage{etoolbox}
\makeatletter
\patchcmd{\l@section}{\addvspace{1.0em \@plus\p@}}{\addvspace{.27em \@plus\p@}}{}{}
\makeatother
\definecolor{CitationTeal}{HTML}{285B69}
\definecolor{ReferenceBlue}{HTML}{365A83}
\usepackage[colorlinks=true,allcolors=black,linkcolor=ReferenceBlue,citecolor=CitationTeal,
  bookmarksdepth=3,bookmarksnumbered]{hyperref}
\newcommand{\bibdoi}[1]{%
  \mbox{\href{https://doi.org/#1}{\textcolor{CitationTeal}{DOI: \begingroup\urlstyle{same}\nolinkurl{#1}\endgroup}}}}
\newtheorem{theorem}{Theorem}[section]
\newtheorem{lemma}[theorem]{Lemma}
\newtheorem{proposition}[theorem]{Proposition}
\newtheorem{corollary}[theorem]{Corollary}
\theoremstyle{definition}
\newtheorem{definition}[theorem]{Definition}
\newtheorem{example}[theorem]{Example}
\newtheorem{problem}[theorem]{Problem}
\newtheorem{remark}[theorem]{Remark}
\theoremstyle{plain}
\newtheorem{maintheorem}{Theorem}

\input{macros}
\input{macros-sec13}

%% file: macros.tex
\newcommand{\Z}{\mathbb Z}
\newcommand{\Q}{\mathbb Q}
\newcommand{\N}{\mathbb N}
\newcommand{\R}{\mathbb R}
\newcommand{\TC}{\mathsf{TC}^{0}}

\newcommand{\PTK}{\mathsf{PTK}}
\newcommand{\Thr}{\mathsf{Th}}

\newcommand{\diag}{\operatorname{diag}}
\newcommand{\poly}{\operatorname{poly}}

\newcommand{\sgn}{\operatorname{sgn}}
\newcommand{\calA}{\mathcal A}

\newcommand{\calW}{\mathcal W}
\newcommand{\calG}{\mathcal G}
\newcommand{\bits}{\{0,1\}}

\newcommand{\lits}{\operatorname{lit}}      %
\newcommand{\size}[1]{\lvert #1\rvert}      %
\newcommand{\depth}{\operatorname{depth}}
\newcommand{\width}{\operatorname{width}}
\newcommand{\occ}{\operatorname{occ}}
\newcommand{\loglog}{\log_2\log_2}
\newcommand{\Dabs}{4546}
\newcommand{\leantag}[1]{\textnormal{\footnotesize[\textsf{Lean:} #1]}}
\newcommand{\lean}[1]{\leantag{\leanname{#1}}}
\newcommand{\leansource}[2]{\href{https://github.com/shosonoda/lean-cs/blob/40e8c4becdf3f33f369b4ac155746a8272be2759/tc0-subexp/#1}{\textcolor{ReferenceBlue}{#2}}}
\newcommand{\bud}{\operatorname{bud}}       %
\newcommand{\one}{\mathbf 1}
\newcommand{\Stay}{\mathrm{Stay}}
\newcommand{\Cross}{\mathrm{Cross}}
\newcommand{\Mix}{\mathrm{Mix}}
\newcommand{\dest}{\operatorname{dest}}
\newcommand{\Alloc}{\operatorname{Alloc}}
\newcommand{\Rec}{\operatorname{Rec}}
\newcommand{\wt}{\operatorname{wt}}
\newcommand{\adj}{\operatorname{adj}}
\newcommand{\src}{\operatorname{src}}
\newcommand{\tgt}{\operatorname{tgt}}
\newcommand{\leans}[1]{\par\noindent{\raggedright #1\par}}
\newcommand{\Hyp}{\mathcal H}               %
\newcommand{\Add}{\mathsf{Add}}
\newcommand{\Mul}{\mathsf{Mul}}
\newcommand{\Sum}{\mathsf{Sum}}
\newcommand{\Prod}{\mathsf{Prod}}
\newcommand{\Neg}{\mathsf{Neg}}
\newcommand{\Can}{\mathrm{Can}}
\newcommand{\Cert}{\mathsf{Cert}}
\newcommand{\Eq}{\mathrm{Eq}}
\newcommand{\Tab}{\mathrm{Tab}}
\newcommand{\deq}{\doteq}
\newcommand{\enc}[1]{[\![#1]\!]}
\newcommand{\eval}{\operatorname{eval}}
\newcommand{\od}{\operatorname{od}}
\newcommand{\pad}{\operatorname{pad}}
\newcommand{\val}{\operatorname{val}}
\newcommand{\leanname}[1]{\texttt{\detokenize{#1}}}
\newcommand{\leanin}[2]{\texttt{\detokenize{#2}}}
\newcommand{\Lit}{\mathrm{Lit}}             %
\newcommand{\blen}{\operatorname{len}}      %
\newcommand{\Con}{\operatorname{Con}}
\newcommand{\Dsp}{D_{\mathrm{s}}}           %
\newcommand{\rep}{\mathcal R}               %
\newcommand{\Flat}{\mathrm{Flat}}
\newcommand{\SB}{\mathrm{SB}}
\newcommand{\SqSum}{\operatorname{SqSum}}
\newcommand{\cl}[1]{\lvert #1\rvert_{\mathrm{cl}}}
\newcommand{\cp}{\mathrm{cp}}
\newcommand{\cstar}{c_\ast}
\newcommand{\ex}[1]{\langle#1\rangle}
\newcommand{\fix}[2]{[#1{\mapsto}#2]}
\newcommand{\orb}{\lvert\Omega\rvert}
\newcommand{\spe}{\varsigma}
\newcommand{\spl}{\mathrm{sp}}
\newcommand{\mach}{\mathfrak M}             %

%% file: macros-sec13.tex
\newcommand{\tok}[1]{\texttt{#1}}                 %
\newcommand{\word}[1]{\ulcorner#1\urcorner}        %
\newcommand{\padw}[1]{\mathrm{pad}_{#1}}           %
\newcommand{\accept}{\operatorname{accept}}
\newcommand{\gen}[1]{\mathsf{#1}}                  %

%% file: sec01-intro.tex
\section{Introduction}\label{sec:intro}
A truth-table refutation of an unsatisfiable \(3\)-CNF on \(n\) variables gives
a clause that fails on each of the \(2^n\) assignments and combines the cases.
Recent subexponential SAT algorithms count many assignments in a single
calculation. To turn a zero count into a bounded-depth threshold Frege
(\(\TC\)-Frege) refutation, we justify the calculation line by line in the
sequent calculus \(\PTK\).

We give a deterministic algorithm that writes a constant-depth threshold Frege
refutation of every unsatisfiable \(3\)-CNF in \(2^{o(n)}\poly(|F|)\) time. The same
algorithm works for every fixed clause width. It also gives a bound for CNFs with
arbitrarily long clauses, in terms of the total number \(m\) of literal occurrences.
Both guarantees include the cost of finding and printing the proof. Remark~\ref{sec12b:rem-total} explains
how to obtain a procedure that halts on every input. Every formula in the proof is a tree over the input variables. A derived
line can be used more than once.

A signed counting formula can return zero even when individual contributions
are nonzero. A refutation must derive a contradiction from the clauses at the
assignment represented by its variables. We keep the signed decomposition,
take successive sums of integer squares, and certify a separate shallow
expression for each level. The identity test that makes this possible also
yields a polynomial simulation of Hitting proofs (Theorem~\ref{thm:app-hitting}).
Thus bounded-depth threshold Frege suffices for the simulation sought by Filmus
et al.~\cite{hitting}. Translating our output to ordinary Frege also gives
unconditional subexponential Frege and Extended Frege refutations
(Corollary~\ref{cor:standard-systems}).

\subsection{Main results}
\label{partone:results}
The connectives of \(\PTK\) (\S\ref{sec:ptk}) are negation and
unbounded fan-in unweighted thresholds. The formula
\(\Thr_j(A_1,\ldots,A_t)\) says that at least \(j\) of its arguments are true.
For a clause with literals \(a_1,\ldots,a_t\), the corresponding initial hypothesis
is the sequent \(\Rightarrow a_1,\ldots,a_t\). A refutation ends with the empty
sequent. Depth counts every connective, including negation, in every line. Size
counts symbols throughout the proof, including a charge for each line. In particular,
writing a large subformula twice in one line pays for it twice.

Write \(n\) for the number of declared variables, \(|F|\) for the encoding measure
of Definition~\ref{sec02:cnf}, and \(m=\lits(F)\) for the total number of literal occurrences,
including repetitions. All logarithms are binary. Put
\(\spe(m)=m/\log_2\log_2(m+4)\). The explicit width exponent \(g_k\) in
\eqref{eq:gk} satisfies \(g_k(n)=o(n)\) for every fixed \(k\).

\noindent\textbf{Machine-checked proofs.}
We proved Theorems~\ref{thm:A} and~\ref{thm:B} in Lean~4 with Mathlib,
including their time, size, and depth bounds. A tag \leantag{\textit{name}}
identifies a definition or theorem in the \leanname{TC0SubExp} namespace of
\leansource{README.md}{\texttt{shosonoda/lean-cs}} on GitHub. The Lean names
under these two theorems link to their proofs in
\leansource{TC0SubExp/Uniform/Top/TheoremAB.lean}{\texttt{TheoremAB.lean}}.

\begin{maintheorem}[Arbitrary CNFs]\label{thm:A}
There are a deterministic Turing machine $\mach$ and an absolute constant $C$ with the
following property. For every unsatisfiable CNF $F=C_1\wedge\dots\wedge C_q$, with
$\lits(F)=\sum_{i=1}^q\size{C_i}$ literal occurrences, the machine $\mach$ on input $F$ writes
a $\PTK$ refutation $\pi$ of $F$ of depth at most $\Dabs$ and halts, and the number of its
steps and the size of $\pi$ are both at most
\[
 2^{\,C\,\lits(F)/\loglog(\lits(F)+4)}\,(\size F+2)^{C}.
\]
No bound on the width of the clauses or on the number of occurrences of a variable is assumed.
\leans{\mbox{\leantag{%
  \leansource{TC0SubExp/Uniform/Top/TheoremAB.lean\#L108-L120}{\leanname{Uniform.uniformTheorem_arbitrary}}}}}
\end{maintheorem}

\Needspace{10\baselineskip}
\begin{maintheorem}[Fixed width]\label{thm:B}
For the same machine $\mach$ and for every $k\ge0$ there are a constant $C_k$ and a function
$f_k\colon\N\to\R$ with $f_k(n)=o(n)$ as $n\to\infty$ with the following property. For every
unsatisfiable CNF $F$ of width at most $k$ on $n$ declared variables, the machine $\mach$ on
input $F$ writes a $\PTK$ refutation $\pi$ of $F$ of depth at most $\Dabs$ and halts, and the
number of its steps and the size of $\pi$ are both at most
\[
 2^{\,f_k(n)}\,(\size F+2)^{C_k}.
\]
One may take $f_k=C_k\,g_k$ with the explicit function $g_k$ of~\eqref{eq:gk}. The machine and
the depth do not depend on $k$, and no bound on the number of clauses or on the number of
occurrences of a variable is assumed.
\leans{\mbox{\leantag{%
  \leansource{TC0SubExp/Uniform/Top/TheoremAB.lean\#L140-L152}{\leanname{Uniform.uniformTheorem_fixedWidth}},
  \leansource{TC0SubExp/Main/GLittleO.lean\#L145-L153}{\leanname{g_isLittleO}}}}}
\end{maintheorem}

On an input with \(m=O(n)\), Theorem~\ref{thm:A} gives exponent \(O(n/\log\log(n+4))\),
even if a clause contains a linear number of literals or one variable occurs in
almost every clause. A dense \(3\)-CNF illustrates the role of Theorem~\ref{thm:B}. There
can be \(\Theta(n^3)\) different clauses of width three, yet the exponent for
fixed width is still sublinear in \(n\). For \(k=3\) its order is at most
\(n(\log\log\log n)^{2/3}/(\log\log n)^{1/3}\). Either bound can be the more
informative one on a particular input. Theorem~\ref{thm:uniform} gives both guarantees for
one run of the machine, for every \(k\ge\width(F)\).

The integer \(\Dabs{}\) measures a separate resource. It is an upper bound on the
depth of every formula, independent of the size and width of the input. It can be
read off from the nesting of arithmetic operations in a certificate and the depth
needed to prove the integer laws in \(\PTK\). Substituting disjunctions for the
variables that split long clauses contributes the final two levels. The constants in the size and time bounds are very
large. The asymptotic gain concerns the exponent as the input grows.

\input{sec01-related-work}

\subsection{Why a signed identity is hard to use}
\label{partone:wire}
Represent a formula by a bipartite network. A vertex on the left belongs to a
variable and requires that the bits on its incident wires all agree. A vertex on
the right belongs to a clause and tests whether at least one incident bit makes
its literal true. For each wire, give its two endpoints separate Boolean variables.
Write \(\Phi\) for the product of the vertex predicates and \(W\) for the
indicator that both endpoints agree on every wire. Then \(P=\Phi W\) is a
\(0,1\)-valued function of \(2M\) bits for a network with \(M\) wires. The CNF is
unsatisfiable exactly when \(P\) vanishes everywhere. Allowing the endpoint bits
to vary independently is what makes the algebraic decomposition possible.

\paragraph{A refutation to follow.}
Take \(F_\star=(x\lor y)\land\neg x\land\neg y\). Its three input sequents are
\[
       \Rightarrow x,y \qquad\qquad \Rightarrow\neg x
                       \qquad\qquad \Rightarrow\neg y .
\]
Resolving the first clause with \(\neg x\) gives \(y\), which contradicts
the last clause. To follow the general construction on this input, give
each of the four literal occurrences its own wire. At the variable
vertices let \(a,a'\) be the bits for the positive and negative occurrences
of \(x\), and \(b,b'\) those for \(y\). At the clause vertices let \(u,v\) be
the two bits of the first clause and \(s,t\) the bits of the two unit clauses.
With brackets denoting Boolean indicators, the network tests are
\[
\begin{aligned}
 \Phi_\star &=[a=a'][b=b'][u\lor v](1-s)(1-t),\\
 W_\star    &=[a=u][a'=s][b=v][b'=t],\qquad P_\star=\Phi_\star W_\star .
\end{aligned}
\]
Set all bits except \(a,u\) to zero. On this slice the only factors left
are \((1-a)u\) and \([a=u]=1-a-u+2au\). At \((a,u)=(0,1)\) every vertex
accepts. The wire factor vanishes because its terms \(1\) and \(-u\) cancel.
Thus even in this instance two nonzero contributions survive the local tests.
Write \(p_\star=\ex{P_\star}\) for the arithmetic expression that multiplies
the displayed tables. The network certificate must derive
\(\Rightarrow p_\star=0\) with all eight bits free.
Only after that proof is built will we identify the endpoints with \(x,y\)
and use the three clause sequents to derive the empty sequent.

\paragraph{Two ways to lose the saving.}
Eliminating all \(2M\) bits together would require examining all \(2^{2M}\)
assignments. Eliminating a small group at a time controls the number of
assignments in one step, but writing each successive sum of squares inside the
previous one makes the formula deeper at each step. Naming all the resulting
formulas would require a justification for the names. Our solution writes a
fresh, shallow expression for each level. To use the square argument, we need
proofs that these independently written expressions obey the recurrence. This
is where the layout of the variables becomes important.

\paragraph{Two layouts for one function.}
Take two of the wire factors of \(F_\star\), namely
\(Q(a,b,u,v)=[a=u][b=v]\). In the layout \(\{a,u\},\{b,v\}\), they form
one product of two tables. In the layout \(\{a,b\},\{u,v\}\) we can write
\[
 Q(a,b,u,v)=\sum_{i,j\in\{0,1\}}
       [(a,b)=(i,j)]\,[(u,v)=(i,j)] .
\]
The second expression selects the common two-bit value. More generally, if
the two strings have length \(h\), the same construction uses \(2^h\) terms
in the left-string/right-string layout. Indeed, in that layout a product of
two tables has matrix rank at most one over \(\mathbb Q\), while the equality
matrix has rank \(2^h\). In the layout pairing corresponding bits it is still
one product. Thus moving even a simple function into a prescribed layout can be
expensive. We keep each description in its own layout and prove the identity
using prefix information. The small example isolates the issue that occurs when
a parent and its two children choose their directions in the network.

\subsection{Technical overview}
\label{partone:overview}
The construction first writes a shallow expression for the network test
and certifies a sum-of-squares identity for each group of endpoint bits.
These identities let the proof pass from a closed integer equal to zero
back to a statement about free Boolean variables. We follow both parts of
this argument on \(F_\star\), through to the final cuts on its three clauses.

\subsubsection{The degree saving gives a choice of direction}
Consider first a group of wires indexed by the \(2^D\) vertices of a cube.
After indexing the two ends appropriately, wire \(p\) joins a left bit \(x_p\)
to the right bit \(y_{\bar p}\), where \(\bar p\) is the antipode. The matrix
pencil \(\widetilde M(t)\) of \S\ref{sec:kernel} has integer polynomial entries. At \(t=1\)
its only possibly nonzero entry in row \(p\) is the antipodal entry, with value
\([x_p=y_{\bar p}]\). Consequently
\[
 \det\widetilde M(1)=\operatorname{sgn}(p\mapsto\bar p)
       \prod_{p\in\{0,1\}^D}[x_p=y_{\bar p}] .
\]
It is the degree \emph{before} this specialization that determines how much
information each term must read. A determinant term multiplies one entry from each of the \(2^D\) rows.
Since each entry has degree at most \(D\), this gives the bound \(D2^D\). The high-degree coefficients,
however, have their rows in a nested family of low-dimensional spaces. In the
multilinear expansion of the determinant, too many rows from one of these
spaces force the determinant of that selection to vanish. Summing the available
dimensions over the layers gives
\(\deg_t\det\widetilde M(t)\le\bud(D)\le2\cdot2^D\sqrt D\)
(Theorem~\ref{thm:integerinput}). For \(D=6\) the layer sum is \(172\), while the row-by-row bound
is \(384\). For growing \(D\), the improvement is of order \(\sqrt D\).

To apply this to a graph of maximum degree \(\Delta\), \S\ref{sec:atlas} assigns a word
of length \(d\) over an alphabet of size \(L\) to each vertex. Each edge then
has a pair of words as a signature. A balanced labelling gives at most
\(\lfloor M/K^2\rfloor+4\Delta\) occurrences of any signature, where \(K=L^d\).
Arranging matching signatures into orbits and adding padded positions as needed
produces cubes to which the determinant theorem applies. The completed atlas has
\(N\le M+4\Delta K^2\) cells. Each coordinate of a word gives a way to partition
the endpoint bits into \(L\) blocks. Bounded multiplicities ensure that each
block is small, even when the original graph has little geometric structure.

Expand the determinant of each orbit into coefficient functions and take the
product of the expansions. This gives
\[
       W(\xi)=\varepsilon\sum_{\lambda\in\Lambda}A_\lambda(\xi).
\]
A tag records the direction accessed by a coefficient. If \(r_s(\lambda)\)
is the number of reads in direction \(s\), for an atlas with \(d\ge1\), the degree bound with the sharp
cutoffs gives \(\sum_{s=1}^d r_s(\lambda)\le2N\sqrt d\).
For every \(\lambda\) there is therefore a direction \(s(\lambda)\) with
\(r_{s(\lambda)}(\lambda)\le2N/\sqrt d\). This order of the quantifiers is
essential. To use a term we pick its direction and enumerate a record for the
remaining interaction across blocks. For each fixed record, the local
constraints and the term factor into a product of tables, one per block.
Summing over all assignments can now be done by multiplying the sums of the
individual tables and summing over records and terms (Theorem~\ref{thm:counting}). This is
the counting identity from which we obtain representations usable in a proof.
For \(F_\star\), the expression at the last level represents
\(P_\star\) on its eight independent endpoint bits. Each summand uses the
direction chosen for its own term. The proof will have to relate the sum of
these shallow expressions to the product of vertex and wire tests \(\Phi_\star W_\star\).

\subsubsection{Proving two block descriptions equal}
For an ordered partition \(X_1,\ldots,X_L\), a block-product representation is
an explicit list of terms of the form
\[
        f(x)=\sum_{i=1}^{s} u_i\prod_{j=1}^L f_{ij}(x|_{X_j}).
\]
All coefficients and table entries are integers. We charge for the binary
representations of the entries and for the full tables. For a prefix consisting
of the first \(j\) blocks, form the \(s\)-dimensional vector whose \(i\)-th entry
is the product of the first \(j\) factors of term \(i\). Extending the prefix by
the assignment \(a\) to \(X_{j+1}\) multiplies the vector by a diagonal matrix
whose diagonal is read directly from the tables. It follows that the reachable
vectors at each length span a space of dimension at most \(s\). A basis can be
chosen from actual prefix assignments. At the last block the values of \(f\)
on at most \(s\) such assignments determine whether \(f\) vanishes everywhere
(Theorem~\ref{thm:common}).

There are two issues in turning this observation into a short proof. First,
computing a basis over \(\mathbb Q\) gives rational coordinates, whereas the
certificate uses integer operations. A nonzero minor \(\Delta_j\) of a basis
matrix clears the denominators at level \(j\). The resulting equations involve
integer constants with controlled bit length. The proof may cancel a nonzero
constant after checking it. Second, the identities must hold for a \emph{symbolic}
prefix. By extending each of the preceding basis prefixes by all assignments
to the next block, we obtain the transition identities for a whole level.
The proof combines the cases for that block and cites the invariant already
proved for the preceding level. Every line still contains flat prefix products,
even after many levels. The exponential work in a local truth table depends on
one block only.

Suppose a second representation \(G\) has its own partition of the same variables.
Use prefix bases for \(F\), the first representation, and ask whether restrictions
of \(G\) satisfy the same transition identities. Restricting an explicitly
tabulated factor fixes some of its arguments, so all the terms for one
transition test can still be written in the layout of \(G\). A common-layout
zero test verifies that transition. Agreement on the terminal basis
assignments then implies equality of the two functions (Theorem~\ref{thm:two}, for a
nonempty first list of terms). Empty lists are dealt with directly. This
approach is related to identity tests for sums of read-once oblivious
arithmetic branching programs \cite{gkst}. Here the transition checks
have integer certificates with explicit costs, as required by \S\ref{sec11:sub-table}. In the
four-bit example, fix \((a,u)=(1,1)\) in the two expressions for \(Q\).
The first becomes \([b=v]\), and in the second only the terms with \(i=1\)
survive. The resulting judgement is
\[
 \Rightarrow [b=v]=[b=0][v=0]+[b=1][v=1].
\]
Its four truth-table rows give a certificate. With large tables the prefix
argument keeps each transition test in a single layout. In the refutation,
this is how a child term written in its parent's direction can be replaced
by the same term written in its own direction before assembling the square.

\subsubsection{Reusing a zero at the next level}\label{partone:descentlines}
Partition the \(2M\) endpoint bits into descent blocks \(Z_1,\ldots,Z_r\).
These groups specify which variables to eliminate and need not be the physical
blocks used for tables in an atlas direction. For a partial assignment \(u\) to
the first \(i\) groups define the integer functions
\[
 H_r=P,\qquad H_i(u)=
       \sum_{a\in\{0,1\}^{Z_{i+1}}} H_{i+1}(u,a)^2
       \quad (0\le i<r).
\]
If the network is unsatisfiable, \(P\) vanishes on every full assignment and
the closed integer \(H_0\) is zero. The proof must establish this zero at low
cost and use it to go back down to the symbolic value \(P\). Treating the
display as the syntax of \(H_0\) would require \(r\) levels of nested squares.
Instead, \S\ref{sec:lift} describes each \(H_i\) as a flat sum. In the expansion, a term
is indexed by a tuple of \(T_i=2^{r-i}\) indices of the signed decomposition.
A parent tuple is the ordered pair of its halves. Squaring a sum generates
all such ordered pairs, including the cross terms with their correct signs.

A tuple can be expressed in a single direction together with both its halves.
Indeed, summing the individual read bounds and averaging gives a direction in
which the tuple has at most \(2T_iN/\sqrt d\) reads. Every subtuple has no more
reads in this direction, by nonnegativity. A child can also have a description
in a different direction chosen specifically for that child. The two-layout
test proves that the two descriptions agree, after restricting the variables
of the next descent block as necessary. We can therefore prove each recurrence
between adjacent flat expressions without expanding their definitions through
all remaining levels. The comparison uses individual tuples, avoiding a
requirement that one direction work for the entire sum.

\paragraph{The lines for one free bit.}
For \(F_\star\) choose eight singleton descent blocks for illustration, ordered
\(a,a',b,b',v,s,t,u\). Write \(h_i=\Flat_i\) for the flat expression at level
\(i\). We display only the prefix bits on which its value depends. A
restriction fixes a table argument while keeping the original list of
variables in its syntax. The writer supplies a proof of \(\Rightarrow h_0=0\) by replacing the root
tables by their constant entries and evaluating the resulting integer.
It also certifies the recurrence by the comparisons just described.
In the following judgements, \(h_1(0)\) and \(h_1(1)\) are
the two restrictions of the expression \(h_1(a)\).
\[
\begin{array}{@{}ll@{}}
 \Rightarrow h_0=0 & \text{evaluation of the root},\\
 \Rightarrow h_0=h_1(0)^2+h_1(1)^2 & \text{certified recurrence},\\
 \Rightarrow h_1(0)=0 \quad\text{and}\quad \Rightarrow h_1(1)=0
   & \text{each integer square is nonnegative},\\
 \Rightarrow h_1(a)=0 & \text{the two cases for }a .
\end{array}
\]
The third row consists of two proof lines. In the fourth, under \(\neg a\)
the symbolic expression agrees with its restriction at zero, and under
\(a\) it agrees with its restriction at one. The case distinction removes
both assumptions. Thus the next step starts with a single line whose bit
\(a\) is free.

After seven such steps the available line is \(\Rightarrow h_7(\xi)=0\),
where \(\xi=(a,a',b,b',v,s,t)\). The last recurrence gives
\(\Rightarrow h_8(\xi,0)^2+h_8(\xi,1)^2=0\) with all seven bits still free.
Extract the two zeros and split on \(u\) to obtain
\(\Rightarrow h_8(\xi,u)=0\). The terminal identity
\(\Rightarrow p_\star=h_8\) now gives \(\Rightarrow p_\star=0\).
For example, under \(\xi=\mathbf 0\) the terminal expression represents
\(u(1-u)\). The last case distinction proves its vanishing also when \(u\)
is left as a variable.

For a block of \(q\) bits the same inference has \(2^q\) cases. Each case
can cite the already derived line \(\Rightarrow h_i=0\). The next level
uses the symbolic conclusion once it has been derived. This reuse makes
the costs of successive levels add, while the formula depth depends on the
shallow expressions for one level (Lemma~\ref{sec11:descent}).

\paragraph{Where the exponent comes from.}
With \(L\) of order \(\log M\) and \(d\) of order \(\log M/\log\log M\), the
construction can afford \(r\) of order \(\log\log M\) descent blocks. The longest
tuple then has \(T=2^r\le d^{1/8}\) entries for large \(M\). The factor \(T\)
in the read budget still leaves a saving against \(\sqrt d\). At the same time
each descent block has at most \(b=\lceil 2M/r\rceil\) bits, so all assignments
to one block can be listed within \(2^{O(M/\log\log M)}\) space in the written
proof. Proposition~\ref{sec11:params} bounds the total sizes of the tables, tuple lists and
records together with this truth-table charge. For fixed \(\Delta\), they fit
in the same exponential budget up to constants in the exponent. This balance
sets a limit on how small the blocks can be. More descent levels produce longer
tuples for which a useful common direction must still exist.

\subsubsection{From integer identities to threshold sequents}\label{partone:booleanlines}
The intermediate calculus in \S\ref{sec:cert} has expressions for integer tables, sums and
products and judgements that express equalities, inequalities and sequents of
such assertions. It can appeal to a local truth table, charging for all its
rows. It can also combine a bounded number of layers of unbounded-arity
arithmetic operations. A certificate records each use of an integer law and the
hypotheses it needs. In particular the inference extracting a vanishing
summand from a sum of integer squares is available with an explicit cost.

To interpret a certificate, \S\ref{sec:arith} represents a signed integer by a tuple of
Boolean formulas and gives bounded-depth threshold formulas for binary and
iterated arithmetic. Merely being able to \emph{compute} a product would leave
open whether two different parenthesizations of a sum of products could be
proved equal at low cost. The arithmetic package includes \(\PTK\) derivations
of 22 laws governing these operations. Their depth parameter is \(d_0=250\).
Using these laws, Theorem~\ref{lem:arith} translates a certificate of operation depth \(c\)
and cost \(s\) into a proof of depth \((c+2)(d_0+2)+8\) and size polynomial
in \(s\) for fixed \(c\). Signs, magnitudes, widths of intermediate integers
and the cost of referencing an earlier line are accounted for in the translation.

\paragraph{The Boolean lines and the final cuts.}
The construction discharges the constraints in the arithmetic calculus
and compiles the finished derivation. For example, its arithmetic line
\(\Rightarrow p_\star=0\) becomes the \(\PTK\) sequent
\(\Rightarrow\Eq(\enc{p_\star},\enc{0})\). Here \(\enc{p_\star}\) is a tuple
of threshold formulas for the sign and magnitude bits. The formula \(\Eq\) compares the signs and the corresponding
padded bits. Under the network constraints each factor of \(P_\star\) is
one, so the proof also derives \(p_\star=1\) under those assumptions. The
closed contradiction \(1=0\) gives a sequent with the constraint atoms on
the left and an empty right side.

Now replace \(a,a',u,s\) by \(x\) and \(b,b',v,t\) by \(y\) throughout
the derivation. Each wire or variable-vertex test then asserts equality of
a bit with itself and can be discharged. Let \(K,U,V\) abbreviate the
encoded assertions that the tables for \(x\lor y,\neg x,\neg y\),
respectively, have value one. In \(K\), for instance, the low magnitude bit
of the first clause table is the threshold formula
\[
   \Thr_1\bigl(\Thr_2(\neg x,y),\Thr_2(x,\neg y),\Thr_2(x,y)\bigr).
\]
Its three arguments select the accepting rows \(01,10,11\) of the table.
The sequent left from the network proof is \(K,U,V\Rightarrow\).
The input clauses give a proof of each of its three antecedent formulas.
For instance, the local table gives \(x\Rightarrow K\) and
\(y\Rightarrow K\). Cutting the first with \(\Rightarrow x,y\) gives
\(\Rightarrow y,K\), and cutting on \(y\) gives \(\Rightarrow K\).
The unit clauses similarly give \(\Rightarrow U\) and \(\Rightarrow V\).
Weaken \(\Rightarrow K\) on the left by \(U,V\) and
\(\Rightarrow U\) by \(V\). The three cuts now have the common contexts
required by the \(\PTK\) rule of Table~\ref{sec02:rules}.
\[
 \dfrac{\Rightarrow V \qquad
    \dfrac{V\Rightarrow U \qquad
       \dfrac{U,V\Rightarrow K \qquad K,U,V\Rightarrow}
             {U,V\Rightarrow}\;{\scriptstyle\mathrm{cut}\;K}}
          {V\Rightarrow}\;{\scriptstyle\mathrm{cut}\;U}}
       {\Rightarrow}\;{\scriptstyle\mathrm{cut}\;V}.
\]
The bottom line is the empty sequent. Each occurrence of \(K,U,V\)
stands for a formula over \(x,y\) written out in the proof.

For an arbitrary bounded-degree network the proof of \(P=0\) has operation
depth at most \(16\) (Theorem~\ref{thm:network}). The same return to the
clause hypotheses and the compilation theorem give depth
\((16+2)(250+2)+8=4544\) for fixed width and at most five clauses per
variable (Theorem~\ref{thm:sparse}). A clause may contain repeated
literals, so its wire count includes every literal occurrence.

\subsubsection{Removing the restrictions and writing the proof}
Replace each occurrence of a variable by a fresh copy and force consecutive
copies to agree. Each internal copy belongs to its original clause and to at
most four binary clauses, since equality with each neighbour costs two clauses.
Identifying the copies again in a refutation is a substitution of variables by
variables. For unrestricted clause width we also split long clauses into a
chain of clauses of width at most three. Each splitting variable is removed by
substituting the disjunction of a suffix of the original clause. The substitution
and conversion cost at most two further levels of formula depth. The number of
literal occurrences grows by only a constant factor in this route, yielding
the bound in \(m\) (Theorem~\ref{sec12:size}).

For fixed width there is a second route. The sparsification tree of Lemma~\ref{lem:quantipz}
branches on a common part of a collection of clauses. One child imposes that
common part, the other imposes the residual clauses needed when the common
part fails. A local derivation combines the two child refutations. Its size
charge is additive in the children, and its depth is bounded by the maximum of
the child depths and two. Thus a long branch of the tree costs proof lines
without contributing a long nest of connectives. A parameter \(\alpha\) controls
both the number of leaves and the number of literal occurrences at a leaf.
For fixed \(k\ge2\), the relevant contributions to the exponent are of orders
\(O_k(n\log(\alpha+1)/\alpha)\) for the tree and
\(O_k(n\alpha^{p_k}/\ell_n)\) for the leaves, where \(p_k=2^{k-2}\) and
\(\ell_n=\lceil\log_2\log_2(n+16)\rceil\). Balancing them gives
\eqref{eq:gk} (Lemma~\ref{lem:uniformtransfer}).

For a small example of the branching rule, consider a group of clauses
\((x\lor a_1),\ldots,(x\lor a_t)\) together with a remaining CNF \(G\).
The two children can be taken as \(G\land x\) and
\(G\land a_1\land\cdots\land a_t\). To see how to reuse their refutations,
first assume \(x\). The first child proof yields a contradiction. Under
\(\neg x\), cutting each clause \(x\lor a_i\) against that assumption yields
\(a_i\), so we can invoke the second child proof. The final case distinction
has one copy of each child derivation. An assignment satisfying \(G,x\) and all
the \(a_i\) belongs to both children. Overlap of model sets is harmless here
because the argument only needs a refutation under each case. In \S\ref{sec12:sub-spars} a
whole disjunction can play the role of \(x\), and each residual \(a_i\) can be
a disjunction as well. The quantitative work controls how often such branches
are needed before the literal count of a leaf is small enough.

The remaining issue is how a machine chooses which bound to attain. Existence
of a short certificate permits a proof search that could take much longer than
the asserted time. Section~\ref{sec:uniform} implements each certificate, the atlas, the
prefix bases and the translations as generators. A numerical check decides
whether a particular construction fits a proposed budget, represented by a pad.
At each pad length the machine considers the empty-clause case and the two
constructions of \S\ref{sec:transfer}. It checks the candidate outputs with a sound polynomial-time
verifier and doubles the pad length until one passes. If either construction
is guaranteed to succeed by a given budget, the first accepting pad is at most
twice the corresponding threshold, up to the initial pad convention. The
costs of all earlier attempts are covered by a polynomial in that length.
This proves the two bounds simultaneously for the same output.

\subsection{Proof size and the scope of the formalization}
\label{partone:scope}
The uniform statement bounds the running time of a single machine. The
existence argument gives its own constants and isolates the point at which the
two size estimates can first be asserted for the same refutation. In the
notation of Theorems~\ref{thm:A} and~\ref{thm:B} the three size statements are as follows.
The uniform theorem also implies these size bounds \lean{Uniform.mainTheorem_of_uniform}.
The direct existence proofs give smaller constants. The explicit
rate for the width bound is
\begin{equation}
 p_k=2^{\max(k,2)-2},\qquad
 \ell_n=\lceil\log_2\log_2(n+16)\rceil,\qquad
 g_k(n)=
 n\,\frac{\bigl(\log_2(\ell_n+1)\bigr)^{p_k/(p_k+1)}}{\ell_n^{1/(p_k+1)}} .
 \label{eq:gk}
\end{equation}
The denominator eventually dominates the numerator after division by \(n\)
for each fixed \(k\) (Theorem~\ref{thm:glittleo}).

\begin{theorem}[Size form]\label{thm:size}
There is an absolute constant $C_0$ such that every unsatisfiable CNF $F$ has a $\PTK$
refutation of depth at most $\Dabs$ and of size at most
\[
 2^{\,C_0\,\lits(F)/\loglog(\lits(F)+4)}\,(\size F+2)^{C_0}.
\]
\leans{\mbox{\lean{mainTheorem_size_depth, mainTheorem_size}}}
\end{theorem}

\begin{theorem}[Width form]\label{thm:width}
For every $k\ge0$ there is a constant $C_k$ such that every unsatisfiable CNF $F$ of width at
most $k$ on $n$ declared variables has a $\PTK$ refutation of depth at most $\Dabs$ and of size
at most
\[
 2^{\,C_k\,g_k(n)}\,(\size F+2)^{C_k}.
\]
\leans{\mbox{\lean{mainTheorem_width_depth, mainTheorem_width, g_isLittleO}}}
\end{theorem}

\begin{theorem}[Main theorem]\label{thm:main}
There are constants $C_0$ and $C_k$, $k\ge0$, such that every unsatisfiable CNF $F$ on $n$
declared variables has a $\PTK$ refutation $\pi$ with
\begin{align*}
 \depth(\pi)&\le\Dabs,\\
 \size\pi&\le2^{\,C_0\,\lits(F)/\loglog(\lits(F)+4)}\,(\size F+2)^{C_0},\\
 \size\pi&\le2^{\,C_k\,g_k(n)}\,(\size F+2)^{C_k}\qquad\text{for all }k\ge\width(F).
\end{align*}
\leans{\mbox{\lean{mainTheorem_strong_depth, mainTheorem_strong}}}
\end{theorem}

Take a minimum-size refutation among those of depth at most \(\Dabs{}\).
Each available construction gives an upper bound for that same minimum.
This argument for Theorem~\ref{thm:main} leaves a separate algorithmic question.
Theorem~\ref{thm:uniform} answers it with the verified search described above. Its running
time includes parsing, checks at earlier budgets, verification, and writing
the final sequence of lines.

\begin{corollary}[Frege and algebraic refutations]\label{cor:standard-systems}
There are deterministic algorithms that write ordinary Frege refutations, Extended Frege
refutations, and circuit Ideal Proof System (IPS) refutations with Boolean axioms.
For every unsatisfiable CNF $F$ their time and output size are
$2^{O(\spe(\lits(F)))}\poly(\size F+2)$ and, for each fixed width $k$,
$2^{O_k(g_k(n))}(\size F+2)^{O_k(1)}$ whenever $\width(F)\le k$.
The IPS algorithm writes one circuit over the integers whose interpretation works over
every field.\footnote{This corollary uses paper proofs of the translations to other proof
systems. The Lean theorems establish the bounds for $\PTK$.}
\end{corollary}

\begin{proof}
Apply the machine of Theorem~\ref{thm:uniform}. Remark~\ref{sec02:standard} translates
its output in polynomial time into a Frege derivation of a contradiction from the
input clauses. The same derivation is an Extended Frege refutation.
Section~\ref{sec:other-systems} gives the polynomial-time translation of the Frege
derivation into a circuit IPS certificate. Taking a fixed power of the running time
preserves both displayed bounds, with larger constants.
\end{proof}

Five consequences in \S\ref{sec12:sub-cor} describe how the input parameters specialize.
Bounded width and bounded occurrence give the sparse rate in \(n\)
(Corollary~\ref{cor:occ}). The same rate holds at linear literal density even with
unbounded clause width (Corollary~\ref{cor:linear}). The width bound can count only
variables occurring in the formula (Corollary~\ref{sec12:occurring}). Any fixed-arity Boolean
constraint can be written as one clause per forbidden tuple on its scope,
giving bounds in the number of incidences and in the number of variables
(Corollary~\ref{cor:csp}). Finally, if \(F\) entails a clause \(C\), the clause sequent
of \(C\) has a derivation from \(F\) obtained by refuting \(F\) together
with the unit clauses that falsify \(C\) (Corollary~\ref{cor:derive}).

The Lean~4 development over Mathlib covers the proof writer on the multistack
Turing machine model, the output encoding, its time bound on unsatisfiable
inputs, and soundness of the refutation calculus. The Lean pointers attached to Theorems~\ref{thm:A} and~\ref{thm:B}
identify the two specializations of \leanname{Uniform.uniformMainTheorem_sized}.
For the simultaneous existence theorem, \lean{mainTheorem_strong} gives the
size bounds and \leanname{mainTheorem_strong_depth} also gives the numerical depth.
For the width-only existence result, the
formal theorem even gives depth \(4544\). The occurrence substitution and
sparsification tree preserve the depth of the bounded-occurrence construction.
The uniform theorem uses the common bound \(\Dabs{}\), which also accommodates the
long-clause route.

Section~\ref{sec13:trust} describes the Comparator check of the main refutation theorems.
Appendix~\ref{app:names}
identifies the declarations for individual numbered statements. In particular,
\S\ref{sec13:correspondence} specifies how the literal-count formulation of Theorem~\ref{thm:sparse} follows
from the formal statements. For the 22 arithmetic laws, \S\ref{sec:arith} describes the
method of derivation and the formal development supplies the complete derivations.
Section~\ref{partone:apps} gives paper proofs of three further applications.

The exact depth and rate leave concrete problems open. A construction of
depth below \(100\) would require substantially sharper accounting for the
arithmetic laws or a more economical certificate. A proof writer whose time
is polynomial in the input and its actual output would need to avoid paying
for an unnecessarily large successful budget. A version for a bounded-depth
system with modular gates would also have to replace the use of order in the
descent. Over the integers a zero sum of squares forces each square to vanish, while
over \(\mathbb F_2\) already \(1^2+1^2=0\). Section~\ref{sec:open} formulates these
questions and discusses the relation to ordinary Frege.

%% file: sec01-related-work.tex
\subsection{Related Work}
\label{partone:context}

\paragraph{From counting to refutation.}
The exponential time hypothesis of Impagliazzo and Paturi asserts that
\(3\)-SAT requires exponential time in the number of variables
\cite{ImpagliazzoPaturi}. OpenAI and Anthropic gave deterministic algorithms
for counting the satisfying assignments of a fixed-width CNF
\cite{openai,anthropic}. For \(n\) variables, fixed width \(k\), and at most
\(Dn\) clauses for a fixed \(D\), their counting bounds have exponent
\(O_{k,D}(n/\sqrt{\log n})\). Our proof writer has exponent
\(O_{k,D}(n/\log\log n)\) in this regime. With no density restriction the
counting bound has exponent \(O_k(n\log\log n/\sqrt{\log n})\), while the
proof writer has exponent \(O_k(g_k(n))\) with \(g_k\) from \eqref{eq:gk}.
For example, \(g_3(n)=\Theta(n(\log\log\log n)^{2/3}/(\log\log n)^{1/3})\).
These comparisons suppress polynomial factors in the input size.
A zero count settles the decision problem. To obtain the last line of a
Frege refutation, we must also exhibit derivations of the identities on which
the count relies. Mazor and Pass give a different counting algorithm for
\(3\)-CNF, subexponential in the number of clauses \cite{MazorPass26}.
Combined with the sparsification lemma of Impagliazzo, Paturi, and Zane,
it gives a decision algorithm subexponential in \(n\) \cite{ipz}.
Section~\ref{sec:transfer} gives the proof-theoretic counterpart of the latter
step, including the cost of joining the refutations of the sparse leaves.

\paragraph{Algebraic and propositional certificates.}
Szeider constructs a smooth, decomposable arithmetic circuit for the weighted
model count of a \(3\)-CNF. For an unsatisfiable input, his construction gives
a subexponential-size Hilbert-like IPS refutation over any field of
characteristic different from two. The certificate has formal degree at most
\(n\) and uses only clause axioms \cite[Proposition~2]{szeider}.
His Extended Frege bound assumes an efficient simulation of IPS over an
odd prime field. Grochow and Pitassi obtain such a simulation from short
Extended Frege proofs of the axioms for a family of polynomial identity tests
\cite{gp}. Unconditional quasipolynomial Frege simulations are known for
noncommutative formula IPS over \(\mathbb F_2\) and a partially commutative
extension \cite{ltw,pcips}.

Corollary~\ref{cor:standard-systems} answers Szeider's first question in
\cite[\S7]{szeider} affirmatively. On every unsatisfiable \(3\)-CNF one can
write an ordinary Frege refutation, and hence an Extended Frege refutation,
in subexponential time. Theorem~\ref{thm:B} also gives an upper bound for
his third question, which asks how weak a standard system suffices.
In the opposite simulation direction, the Frege proof yields a circuit IPS
certificate over every field, including characteristic two, when Boolean
axioms are available. Section~\ref{sec:other-systems} gives the construction
and its cost.

\paragraph{The size bound across proof systems.}
For which systems does \emph{every} unsatisfiable \(n\)-variable \(3\)-CNF
have a refutation of size \(2^{o(n)}\)? The comparison below uses distinct
input clauses (there are \(O(n^3)\)) and the indicated native size measures.
A lower bound requires only one family of hard inputs.
\begin{center}
\small
\begin{tabular}{@{}p{.39\linewidth}p{.56\linewidth}@{}}
\hline
System & Status for \(3\)-CNF \\ \hline
Resolution &
 \(2^{\Omega(n)}\) size on random formulas at sufficiently large constant
 density, with high probability \cite{ChvatalSzemeredi88}.\\
\(\mathrm{Res}(r)\) for fixed \(r\ge1\) &
 \(2^{\Omega(n)}\) DAG size on random formulas at fixed density
 \(\Delta\ge8\), with high probability \cite[Theorem~7.2(a) and Corollary~7.5]{pang}.\\
Polynomial calculus over any field &
 \(2^{\Omega(n)}\) monomial size on random \(3\)-CNFs at sufficiently large
 fixed density, with high probability \cite{pcAll,pcRandom,pcDegree}.\\
Sums of squares over the reals &
 \(2^{\Omega(n)}\) monomial size on random formulas at a suitable constant
 density, with high probability \cite[Corollary~14]{AtseriasHakoniemi19}.\\
\(\mathrm{AC}^0\)-Frege, Cutting Planes &
 Open. Szeider asks for \(2^{\Omega(n)}\) lower bounds on \(3\)-CNFs with
 \(O(n)\) clauses \cite[\S\S4,7]{szeider}.\\
\(\mathrm{AC}^0[p]\)-Frege (fixed prime \(p\)) &
 Open. For conditional lower bounds with modular gates, see
 \cite[Proposition~8.2]{pang}.\\
Threshold Frege, Frege, Extended Frege &
 \(2^{o(n)}\) size, with a deterministic proof writer
 (Theorem~\ref{thm:B}, Corollary~\ref{cor:standard-systems}).\\
Circuit IPS with Boolean axioms &
 \(2^{o(n)}\) circuit size over every field (Corollary~\ref{cor:standard-systems}).\\ \hline
\end{tabular}
\end{center}
On the constant-density random instances in the table,
Theorem~\ref{thm:A} writes threshold Frege refutations of the
unsatisfiable formulas with exponent \(O(n/\log\log n)\).
At the higher density of at least \(C n^{1.4}\) clauses for sufficiently large
\(C\), M\"uller and Tzameret give polynomial-size threshold Frege refutations
with high probability \cite{MullerTzameret14}. Filmus, Pitassi, and Santhanam
start with a Frege proof and reduce its depth. Their result gives
subexponential-size \(\mathrm{AC}^0\)-Frege proofs in the formula length
from polynomial-size Frege proofs \cite{fps}. Applied to the subexponential
Frege bound here, that estimate leaves the fixed-depth question open.

\paragraph{Proving the identities at constant depth.}
Tzameret and Cook give uniform polynomial-size proofs of determinant
multiplicativity over the integers with \(\mathrm{NC}^2\)-circuit lines
\cite{tcook}. Here \S\S\ref{sec:kernel}--\ref{sec:global} use a determinant
to express wire equality as a signed sum. The refutation must compare sums
of products of tables on different partitions of the variables.
Section~\ref{sec:arith} uses Chinese remaindering to prove the requisite
integer laws, following Bonet, Pitassi, and Raz \cite{bpr}.
Gurjar, Korwar, Saxena, and Thierauf compare read-once oblivious arithmetic
branching programs in different variable orders by tracking linear dependencies
of prefixes \cite{gkst}. Sections~\ref{sec:blockproduct} and~\ref{sec11:sub-table}
turn such dependencies into integer certificates whose verification can
itself be written in \(\PTK\).

%% file: sec-applications.tex
\section{Applications}\label{partone:apps}
The identity test for sums of products converts an explicit Hitting refutation
into a polynomial-size \(\PTK\) refutation (Theorem~\ref{thm:app-hitting}).
The next two applications encode counting gates by clauses and eliminate
the gate variables from the resulting proof. Theorem~\ref{thm:app-maxsat}
certifies an upper bound on how many clauses one assignment can satisfy in
a sparse random \(3\)-CNF. Theorem~\ref{thm:app-threshold} derives a
threshold formula from any CNF that entails it.

\subsection{A polynomial simulation of Hitting}\label{appsec:hitting}
In the Hitting system of Filmus, Hirsch, Riazanov, Smal and Vinyals
\cite{hitting}, a refutation of \(F\) is a list of clauses \(D_1,\ldots,D_t\).
Each \(D_i\) weakens some input clause \(C_i\), so falsifying \(D_i\) also
falsifies \(C_i\). The sets of assignments falsifying the \(D_i\) are pairwise
disjoint and cover the Boolean cube. These two requirements say that every
assignment falsifies exactly one displayed clause. Filmus et al.\ ask for the weakest proof
system that polynomially simulates Hitting \cite[\S1.2]{hitting}. They give
a polynomial simulation by Extended Frege and a quasipolynomial simulation
by tree-like resolution \cite[Corollary~4.3 and Theorem~3.1]{hitting}.
The common-layout certificate of \S\ref{sec11:sub-table} shows that
bounded-depth threshold Frege already suffices for a polynomial simulation.
The input to this simulation includes the partition.

\begin{theorem}[Simulation of Hitting]\label{thm:app-hitting}
A deterministic algorithm converts an explicit Hitting refutation of a CNF
\(F\) into a \(\PTK\) refutation of \(F\). The output has depth at most an
absolute constant \(D\), and the running time is polynomial in the combined
size of \(F\) and the supplied refutation.\footnote{The Lean
development focuses on the main refutation theorems.
Theorems~\ref{thm:app-hitting}--\ref{thm:app-threshold} are further
applications and have not been formalized in Lean.}
\end{theorem}

\begin{proof}
Consider first the three clauses \(x,\ \neg x\lor y,\ \neg x\lor\neg y\).
Falsifying the first clause fixes \(x=0\) and leaves \(y\) free. The two other
clauses split the remaining assignments according to \(y\). The indicators of
these three events satisfy
\[
                 (1-x)+x(1-y)+xy=1 .
\]
Under the three clause hypotheses each summand must be zero. This is already
a refutation if one is allowed to use the identity. The issue for \(t\) clauses
on many variables is the cost of writing a proof of the identity.

One can see the prefix test at work even on this example. Append the constant
term \(1\) with coefficient \(-1\), so that the final linear functional is
\(u=(1,1,1,-1)\). After fixing \(x=0\) the vector of partial products is
\((1,0,0,1)\). Both choices for \(y\) give the same terminal vector. After
fixing \(x=1\) the prefix vector is \((0,1,1,1)\), and the two choices for
\(y\) give \((0,1,0,1)\) and \((0,0,1,1)\). The dot product with \(u\) is zero
on each of the three terminal vectors. The constant coordinate is what lets
one use a linear zero test for an identity whose right-hand side is one.
For a longer list, distinct prefix vectors can themselves be linearly
dependent. Keeping only a basis controls the number propagated to the next
variable, even when almost every assignment has a different prefix.

For the general construction, let \(I_i(x)=[x\text{ falsifies }D_i]\).
Drop tautological clauses in the list,
whose falsification sets are empty, and remove duplicate literals. On each
variable \(I_i\) uses the factor \(1\), \(x_j\), or \(1-x_j\) according to
the falsifying assignment required there. Thus each term is a product in the
\emph{same} layout, one variable per block. The Hitting conditions give the
integer identity \(\sum_i I_i-1=0\). Append the constant term \(-1\) to the
list. The number of terms in the common-layout test is at most \(s=t+1\).
Only the variables occurring in the list need blocks. If the supplied
refutation uses fresh variables, fix them all to zero first. Discard the cells
incompatible with this restriction and erase the fixed coordinates from the
survivors. They still partition the cube on the original variables and still
falsify their designated input clauses.

At any prefix a reachable vector has coordinates in \(\{0,1\}\). From a basis
at length \(j\), extend each vector by each of the two values of the next
variable and select a basis from the resulting at most \(2s\) candidates.
The extension is diagonal and linear, so these candidates span all reachable
vectors at length \(j+1\). The entries of the required minors and cofactors
have bit lengths \(O(s\log(s+2))\), by the determinant bound for \(0,1\)
matrices. Exact elimination and evaluation on the final basis take polynomial
bit time. Theorem~\ref{thm:common} establishes what these tests certify. The construction
in \S\ref{sec11:sub-table}, Table~\ref{sec11:table}, row~5, writes a bounded-operation-depth certificate of
the zero identity with polynomial cost. Its prefix invariants can be printed
in polynomial time from the computed bases. Each transition truth table has
only one Boolean input.

For each \(i\), under a literal of \(C_i\) the corresponding factor of \(I_i\)
is zero. This follows by checking the one-bit table. Reorder the factors or
use the product recurrence to derive \(I_i=0\) under that literal. All
intermediate prefix products can be written flat. Compile these derivations
and the zero-identity certificate by Theorem~\ref{lem:arith}, and cut against the clause
sequent for \(C_i\), once for each literal. Equivalently, carry out the
same cuts on the literal judgements before compilation. This yields \(I_i=0\)
for each \(i\) from the input clauses. Substitution in the sum gives \(0=1\),
and the closed integer fact finishes the refutation. An empty input clause already
gives the empty sequent. The arithmetic operations have constant nesting, the
certificate and all substituted expressions have polynomial size, and the
compiler has the polynomial-time implementation of \S\ref{sec12b:sub-derivations}.
\end{proof}

The proof uses the singleton-block instance of the identity certificate. Its
polynomial bound can be much smaller than applying Theorem~\ref{thm:A} to \(F\). Indeed,
the supplied partition carries extra information, and the procedure uses
that partition directly. The same zero-identity argument allows explicit
integer weights on the indicators whenever a supplied weighted sum is
identically a nonzero constant and every subcube still falsifies a specified
input clause. The weights enter only the final linear combination, in binary.

\subsection{Certifying a bound on the value of a sparse random formula}\label{appsec:maxsat}
Knowing that some clause fails gives no count of how many clauses must fail
simultaneously. Write \(K_1,\ldots,K_q\) for the clauses of \(F\), with
\(q=\cl F\). The formula \(\Thr_t(K_1(x),\ldots,K_q(x))\) says that
\(x\) satisfies at least \(t\) clauses. A proof of its negation rules out
every such assignment at once.

\begin{theorem}[Strong refutation at constant density]\label{thm:app-maxsat}
Let \(K_1,\ldots,K_{128n}\) be sampled independently on \(n\ge3\) variables.
For each clause, choose a uniform triple of distinct variables and give each
an independent uniform sign. There is a deterministic algorithm that, with probability at least
\(1-(2/e)^n\) over the choice of clauses, writes a constant-depth \(\PTK\)
proof, over the original variables and without hypotheses, of
\[
           \Rightarrow
           \neg\Thr_{120n}\bigl(K_1(x),\ldots,K_{128n}(x)\bigr).
\]
On this event the running time and proof size are at most
\(2^{O(n/\log\log(n+4))}\poly(n)\). The last line certifies that deleting
any \(8n\) clauses still leaves an unsatisfiable formula.
\end{theorem}

\begin{proof}
For a fixed assignment \(x\), the number of clauses it satisfies is
\(\mathrm{Bin}(128n,7/8)\), of mean \(112n\). The upper-tail estimate for
independent bounded variables gives
\(\Pr[\#\text{ satisfied}\ge120n]\le
 \exp(-2(8n)^2/(128n))=e^{-n}\).
Taking a union bound over all \(2^n\) assignments gives \((2/e)^n\).
On the complementary event the displayed threshold is false for every
assignment. It remains to generate a shallow proof of that fact.

Use a bounded fan-in circuit to evaluate the \(q=128n\) clauses, add their truth bits
in a balanced binary tree, and compare the count with \(t=120n\). A node
adding the counts of two lists of combined length at most \(2^j\) needs
\(O(j)\) Boolean gates. Padding the list to the next power of two with zeros
gives \(O(\sum_{j\ge1} qj/2^j)=O(q)\) gates in total. A final comparator
has \(O(\log(q+1))\) gates. Write the definitions of the gates as clauses of
width at most three and require the output bit \(z\) to be one. This CNF has
\(O(q)\) literal occurrences and is unsatisfiable on the event above. Apply
Theorem~\ref{thm:A}. Moving the unit hypothesis for \(z\) to the conclusion gives a
derivation of \(\neg z\) from the gate definitions, by the same context and cut
construction as in Corollary~\ref{cor:derive}.

The resulting refutation initially mentions the gates. To obtain the stated
last line we eliminate them by a simultaneous substitution (Lemma~\ref{sec03:subst}).
For a sublist \(U\) of the clause formulas write
\[
 C_a(U)=\Thr_a(U)\land\neg\Thr_{a+1}(U)
 \qquad(0\le a\le |U|).
\]
A count bit is the disjunction of the \(C_a(U)\) for which that bit of \(a\)
is one. Every internal gate in a binary adder has a value determined by the
two child counts. Substitute the disjunction of \(C_a(U)\land C_b(V)\) over
the pairs giving value one at that gate. The comparator's internal gates
depend on one count, and its output can be represented directly by the
original threshold formula. Gates computing a single clause use its
corresponding subformulas. Thus every substitution has polynomial size and
absolute constant depth. No chain of substitutions follows the height of
the tree.

For completeness, the substituted gate definitions themselves have short
proofs. On the case \(C_a(U)\land C_b(V)\), the concatenation rules of
Lemma~\ref{sec03:threshold}(iv) give both halves of \(C_{a+b}(U,V)\). Monotonicity excludes
the other values and the bits of \(a,b,a+b\) fix the gate values. Each such
case therefore proves the substituted local clause. The cases for a list
are exhaustive by cutting successively on its thresholds, from
\(\Thr_0\) through \(\Thr_{|U|+1}\). There are at most
\((|U|+1)(|V|+1)\) cases for an adder, and the list of their derivations has
polynomial size and constant depth. The same one-list argument handles the
comparator. Appending these proofs discharges all gate hypotheses. The
polynomial cost of substitution, of generating the local proofs and of
printing the result preserves the asserted time and size exponents.
\end{proof}

The proof writer works for every \(3\)-CNF with \(q=O(n)\) and every \(t\)
for which the threshold is universally false. The probability calculation
only supplies one explicit \(t\) and a family of inputs on which it works.
More generally, for any fixed \(0<\varepsilon<1/8\), a density
\(C>(\ln2)/(2\varepsilon^2)\) suffices for \(q=\lceil Cn\rceil\) and
\(t=\lceil(7/8+\varepsilon)q\rceil\) with exponentially high
probability.

Schoenebeck proved linear-level lower bounds for the Lasserre relaxation of
random constraint problems, including \(3\)-SAT \cite{schoenebeck}. For a
comparison in proof \emph{size}, fix \(0<\delta<1/8\). Atserias and
Hakoniemi give constants \(r,\eta>0\) such that, with high probability in their
random-clause model with \(q=\lceil rn\rceil\), the optimum fraction is at most
\(7/8+\delta\), while sums of squares restricted to monomial size
\(2^{\eta n}\) gives value one \cite[\S4.2, Corollary~16]{AtseriasHakoniemi19}.
Their measure counts the monomials in the polynomials being squared and in
the multipliers of the equality axioms. On the very same instances, take
\(t=\lfloor(7/8+\delta)q\rfloor+1\). Our construction writes a proof of
\(\Rightarrow\neg\Thr_t(K_1,\ldots,K_q)\) using
\(2^{O_r(n/\log\log(n+4))}\poly(n)\) symbols and time.
The density in this comparison is the \(r\) from the integrality-gap
theorem. The explicit density \(128\) above gives the separate elementary
probability estimate.

\paragraph{A deterministic optimization example.}
Let \(G\) be an arbitrary graph on \(n\) vertices and \(I\) a maximum
independent set. Use one variable per vertex and the clauses
\(\neg x_u\lor\neg x_v\) for edges \(uv\). From these hypotheses the
construction gives a constant-depth derivation of
\(\neg\Thr_{|I|+1}(x_1,\ldots,x_n)\).
The count circuit on the vertex bits introduces \(O(n)\) variables and
has width-three defining clauses. The edge clauses have width two even
when \(G\) is dense. Theorem~\ref{thm:B} on the resulting \(O(n)\)-variable instance
therefore gives time and size \(2^{o(n)}\poly(|G|)\). For \(|E(G)|=O(n)\),
Theorem~\ref{thm:A} gives the sharper exponent \(O(n/\log\log(n+4))\). In the degenerate
case \(|I|=n\) the threshold is immediately false. One can output \(I\) as
well by binary search on the cardinality followed by fixing vertex bits,
using the counting algorithms \cite{openai,anthropic} as total decision
procedures (the first construction of Remark~\ref{sec12b:rem-total}). The \(O(n+\log(n+1))\)
queries preserve both bounds, including the sparse bound for sparse graphs.
The set and the derivation respectively certify attainability and optimality.

\subsection{Threshold tautologies measured by formula size}\label{appsec:threshold}
The gate-elimination argument has a general logical consequence. It applies
to the syntax of a threshold formula, with a linear bound on the
auxiliary CNF and a direct formula for each substituted bit. This gives a
size parameter even for a tautology presented without clauses.

\Needspace{8\baselineskip}
\begin{theorem}[Threshold consequences]\label{thm:app-threshold}
Let \(F\) be a CNF on \(n\) declared variables, and let \(A\) be a tree formula
on those variables over negation and unweighted thresholds. Suppose \(F\models A\).
Let \(s\) count the symbols of \(A\), put \(m=\lits(F)\), and write
\(\spe(u)=u/\log_2\log_2(u+4)\).
A deterministic algorithm writes a \(\PTK\) derivation of \(\Rightarrow A\) from
the clause sequents of \(F\). The derivation uses only the original variables and
has depth at most \(\operatorname{depth}(A)+O(1)\). Both running time and proof size
are at most \(2^{O(\spe(m+s))}\poly(|F|+|\operatorname{enc}(A)|+2)\).
For each fixed \(k\), the same run also meets the bound
\(2^{o(n+s)}\poly(|F|+|\operatorname{enc}(A)|+2)\) for both whenever \(\width(F)\le k\).
\end{theorem}

\begin{proof}
Encode the value of every connective by a gate output. For a threshold of
arity \(q\) the count circuit and its comparison use \(O(q+1)\) gates.
An index outside the possible range gives a constant output. Summing over
the tree charges each argument occurrence once. Thus the gate definitions
and the unit clause requiring \(A\) to be false add \(O(s)\) literal
occurrences and \(O(s)\) variables, and all new clauses have width at most
three. Refute this augmented formula as in Theorem~\ref{thm:uniform}, then discharge
the unit clause. The two bounds follow from \(m+O(s)\) occurrences in
one case and \(n+O(s)\) variables with bounded width in the other.

For the simultaneous substitution, put the actual subformula at the output of
each original connective. At each internal adder gate use the exact-count
disjunction from the proof of Theorem~\ref{thm:app-maxsat}, this time on the appropriate lists of
child \emph{subformulas}. Each gate formula repeats only polynomially many
of these child formulas. We take each copy from the given input tree. This
gives polynomial size in \(s\) and depth at most
\(\operatorname{depth}(A)+O(1)\) for every substitution. The same
concatenation and exhaustiveness derivations discharge the local definitions.
The original refutation has absolute constant depth, so simultaneous
substitution gives the asserted depth.
\end{proof}

Taking \(F\) empty gives a subexponential proof writer in the tree size for
\emph{every} threshold tautology. One may first number the at most \(s\)
occurring variables consecutively and restore their original names by an
injective renaming. If the input formula has constant depth, so
does the generated proof. The tree-size hypothesis identifies where possible
sharing is paid for. In a circuit, expanding one shared child at many parents
can change the size parameter.

%% file: sec-organization.tex
\section{Organization}\label{partone:organization}
For a worked refutation, start with the four wires of \(F_\star\) in
\S\ref{partone:wire}, follow one step of the descent in
\S\ref{partone:descentlines}, and read the last three cuts in
\S\ref{partone:booleanlines}. The proofs of Theorems~\ref{thm:app-maxsat} and~\ref{thm:app-threshold}
show how to remove the counting gates so that the conclusion only mentions
the original variables.

\begin{figure}[p]
\centering
\input{sec01-proof-map}
\caption{Proof of the refutation theorems. Three inputs meet in \S\ref{sec:network}.
The branches in \S\ref{sec:transfer} yield the two exponents. Compilation gives depth \(4544\),
and the substitution for long clauses raises the bound to \(\Dabs{}\).}
\label{partone:map}
\end{figure}
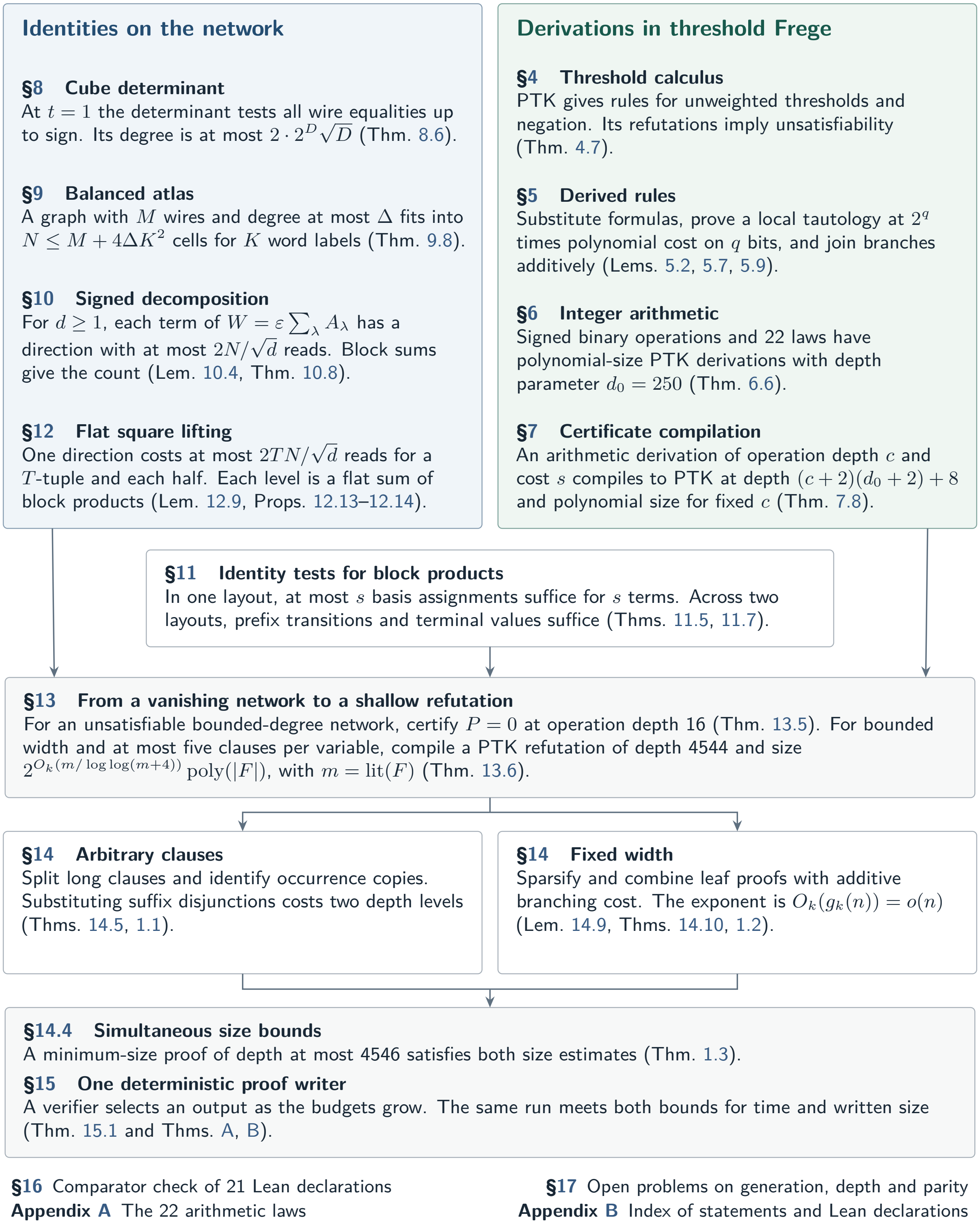

Part~II proves the refutation theorems. Figure~\ref{partone:map} shows where
three ingredients meet in \S\ref{sec:network}. For the exponent, read the cube bound (\S\ref{sec:kernel})
and the balanced atlas (\S\ref{sec:atlas}) as independent inputs to the signed decomposition
(\S\ref{sec:global}), then follow one tuple through a step of the square lifting (\S\ref{sec:lift}).
For the depth, start with the \(\PTK\) rules (\S\S\ref{sec:ptk}--\ref{sec:tools}), the integer laws
(\S\ref{sec:arith}), and their compilation theorem (\S\ref{sec:cert}). To see precisely how a true identity
becomes a proof line, read the two tests in \S\ref{sec:blockproduct} together with their certificates
in \S\ref{sec11:sub-table}, Table~\ref{sec11:table}, rows~5 and~6. Row~5 alone is enough for the Hitting
simulation of Theorem~\ref{thm:app-hitting}.

Theorem~\ref{thm:network} is the result for abstract networks. Theorem~\ref{thm:sparse} is its
bounded-occurrence CNF consequence. From there \S\ref{sec:transfer} has two exits, the
literal-count bound through clause splitting and the variable-count bound
through sparsification. The simultaneous size theorem is proved at the end of
\S\ref{sec12:sub-main}. Section~\ref{sec:uniform} turns the constructions into the single machine of
Theorems~\ref{thm:A} and~\ref{thm:B}. Section~\ref{sec:formal} and Appendix~\ref{app:names} provide the correspondence with
Lean, Appendix~\ref{app:laws} records the arithmetic interface, and \S\ref{sec:open} gives the
remaining open problems.

%% file: sec01-proof-map.tex
\begingroup%
\renewcommand{\baselinestretch}{1}%
\definecolor{mapInk}{HTML}{182735}%
\definecolor{mapRule}{HTML}{5F7080}%
\definecolor{mapBlue}{HTML}{244D72}%
\definecolor{mapBlueBg}{HTML}{F0F5F9}%
\definecolor{mapGreen}{HTML}{18594C}%
\definecolor{mapGreenBg}{HTML}{EFF6F2}%
\definecolor{mapGreyBg}{HTML}{F7F8F8}%
\newcommand{\maprow}[2]{\par\noindent{\bfseries #1}\par\noindent #2\par}%
\newcommand{\maphead}[2]{{\color{#1}\bfseries\fontsize{10.6}{12.4}\selectfont #2}\par}%
\begin{tikzpicture}[
  x=1mm,y=1mm,
  every node/.style={text=mapInk,align=left,
    font=\sffamily\fontsize{9}{10.8}\selectfont},
  card/.style={draw=mapRule!55,rounded corners=2pt,line width=.45pt,
    inner xsep=3mm,inner ysep=2.6mm,outer sep=0pt},
  spine/.style={-{Stealth[length=1.8mm,width=1.5mm]},draw=mapRule,line width=.65pt},
  joinline/.style={draw=mapRule,line width=.65pt}
]
\node[card,fill=mapBlueBg,draw=mapBlue!55,anchor=north] (sem) at (-40.3,0) {%
  \begin{minipage}[t][79.5mm][s]{72mm}\raggedright
  \maphead{mapBlue}{Identities on the network}
  \vfill
  \maprow{\S\ref{sec:kernel}\quad Cube determinant}{At \(t=1\) the determinant tests all wire equalities up to sign. Its degree is at most \(2\cdot2^D\sqrt D\) (Thm.~\ref{thm:integerinput}).}
  \vfill
  \maprow{\S\ref{sec:atlas}\quad Balanced atlas}{A graph with \(M\) wires and degree at most \(\Delta\) fits into \(N\le M+4\Delta K^2\) cells for \(K\) word labels (Thm.~\ref{thm:atlas}).}
  \vfill
  \maprow{\S\ref{sec:global}\quad Signed decomposition}{For \(d\ge1\), each term of \(W=\varepsilon\sum_\lambda A_\lambda\) has a direction with at most \(2N/\sqrt d\) reads. Block sums give the count (Lem.~\ref{lem:orb}, Thm.~\ref{thm:counting}).}
  \vfill
  \maprow{\S\ref{sec:lift}\quad Flat square lifting}{One direction costs at most \(2TN/\sqrt d\) reads for a \(T\)-tuple and each half. Each level is a flat sum of block products (Lem.~\ref{lem:tuple}, Props.~\ref{sec10:direction}--\ref{sec10:level}).}
  \end{minipage}};
\node[card,fill=mapGreenBg,draw=mapGreen!55,anchor=north] (syn) at (40.3,0) {%
  \begin{minipage}[t][79.5mm][s]{72mm}\raggedright
  \maphead{mapGreen}{Derivations in threshold Frege}
  \vfill
  \maprow{\S\ref{sec:ptk}\quad Threshold calculus}{PTK gives rules for unweighted thresholds and negation. Its refutations imply unsatisfiability (Thm.~\ref{thm:ptk-sound}).}
  \vfill
  \maprow{\S\ref{sec:tools}\quad Derived rules}{Substitute formulas, prove a local tautology at \(2^q\) times polynomial cost on \(q\) bits, and join branches additively (Lems.~\ref{sec03:subst}, \ref{lem:smalltaut}, \ref{lem:branch}).}
  \vfill
  \maprow{\S\ref{sec:arith}\quad Integer arithmetic}{Signed binary operations and 22 laws have polynomial-size PTK derivations with depth parameter \(d_0=250\) (Thm.~\ref{thm:arithpackage}).}
  \vfill
  \maprow{\S\ref{sec:cert}\quad Certificate compilation}{An arithmetic derivation of operation depth \(c\) and cost \(s\) compiles to PTK at depth \((c+2)(d_0+2)+8\) and polynomial size for fixed \(c\) (Thm.~\ref{lem:arith}).}
  \end{minipage}};
\node[card,fill=white,anchor=north] (test) at (0,-89) {%
  \begin{minipage}{106mm}\raggedright
  \maprow{\S\ref{sec:blockproduct}\quad Identity tests for block products}{In one layout, at most \(s\) basis assignments suffice for \(s\) terms. Across two layouts, prefix transitions and terminal values suffice (Thms.~\ref{thm:common}, \ref{thm:two}).}
  \end{minipage}};
\node[card,fill=mapGreyBg,anchor=north] (network) at ($(test.south)+(0,-5)$) {%
  \begin{minipage}{152mm}\raggedright
  \maprow{\S\ref{sec:network}\quad From a vanishing network to a shallow refutation}{For an unsatisfiable bounded-degree network, certify \(P=0\) at operation depth 16 (Thm.~\ref{thm:network}). For bounded width and at most five clauses per variable, compile a PTK refutation of depth 4544 and size \(2^{O_k(m/\log\log(m+4))}\operatorname{poly}(|F|)\), with \(m=\mathrm{lit}(F)\) (Thm.~\ref{thm:sparse}).}
  \end{minipage}};
\draw[spine] (test.south) -- (network.north);
\draw[spine] ($(sem.south west)+(8,0)$) -- ($(network.north west)+(8,0)$);
\draw[spine] ($(syn.south east)+(-8,0)$) -- ($(network.north east)+(-8,0)$);
\coordinate (fork) at ($(network.south)+(0,-2.4)$);
\node[card,anchor=north,fill=white] (size) at ($(fork)+(-40.3,-3.1)$) {%
  \begin{minipage}[t][18mm][t]{72mm}\raggedright
  \maprow{\S\ref{sec:transfer}\quad Arbitrary clauses}{Split long clauses and identify occurrence copies. Substituting suffix disjunctions costs two depth levels (Thms.~\ref{sec12:size}, \ref{thm:size}).}
  \end{minipage}};
\node[card,anchor=north,fill=white] (width) at ($(fork)+(40.3,-3.1)$) {%
  \begin{minipage}[t][18mm][t]{72mm}\raggedright
  \maprow{\S\ref{sec:transfer}\quad Fixed width}{Sparsify and combine leaf proofs with additive branching cost. The exponent is \(O_k(g_k(n))=o(n)\) (Lem.~\ref{lem:uniformtransfer}, Thms.~\ref{thm:glittleo}, \ref{thm:width}).}
  \end{minipage}};
\draw[joinline] (network.south) -- (fork);
\draw[spine] (fork) -| (size.north);
\draw[spine] (fork) -| (width.north);
\coordinate (merge) at ($(size.south)!0.5!(width.south)+(0,-2.5)$);
\node[card,fill=mapGreyBg,anchor=north] (tm) at ($(merge)+(0,-3.0)$) {%
  \begin{minipage}{152mm}\raggedright
  \maprow{\S\ref{sec12:sub-main}\quad Simultaneous size bounds}{A minimum-size proof of depth at most \Dabs{} satisfies both size estimates (Thm.~\ref{thm:main}).}
  \smallskip
  \maprow{\S\ref{sec:uniform}\quad One deterministic proof writer}{A verifier selects an output as the budgets grow. The same run meets both bounds for time and written size (Thm.~\ref{thm:uniform} and Thms.~\ref{thm:A}, \ref{thm:B}).}
  \end{minipage}};
\draw[joinline] (size.south) |- (merge);
\draw[joinline] (width.south) |- (merge);
\draw[spine] (merge) -- (tm.north);
\node[anchor=north,inner xsep=0pt,inner ysep=0pt] at ($(tm.south)+(0,-3.5)$) {%
  \begin{minipage}{156mm}\raggedright\fontsize{8.7}{10.3}\selectfont
  \textbf{\S\ref{sec:formal}}\enspace Comparator check of 21 Lean declarations
  \hfill \textbf{\S\ref{sec:open}}\enspace Open problems on generation, depth and parity\\[1pt]
  \textbf{Appendix~\ref{app:laws}}\enspace The 22 arithmetic laws
  \hfill \textbf{Appendix~\ref{app:names}}\enspace Index of statements and Lean declarations
  \end{minipage}};
\end{tikzpicture}%
\endgroup%

%% file: sec02-ptk.tex
\section{The threshold calculus \texorpdfstring{$\PTK$}{PTK}}\label{sec:ptk}

This section fixes the objects of the main theorems: CNFs with their size parameters, formulas
with threshold connectives, the sequent calculus $\PTK$, and the depth and the size of a
derivation. It ends with the soundness of the calculus (Theorem~\ref{thm:ptk-sound}). Every
bound on a depth or a size in the later sections refers to these definitions.

\subsection{CNFs}

\begin{definition}[CNFs and their parameters]\label{sec02:cnf}
Let $n\ge0$. A \emph{literal} on the variables $x_0,\dots,x_{n-1}$ is a pair $(i,b)$ with $i<n$
and $b\in\bits$; it stands for $x_i$ if $b=1$ and for $\neg x_i$ if $b=0$. A \emph{clause} is a
finite list of literals, read as their disjunction, and a \emph{CNF on $n$ declared variables}
is a finite list $F=(C_1,\dots,C_q)$ of clauses, read as their conjunction. Write $\cl F=q$.
Nothing is assumed
about these lists: a clause may be empty, may repeat a literal and may contain complementary
literals; clauses may be repeated; a declared variable need not occur.

An assignment $\sigma\colon\{0,\dots,n-1\}\to\bits$ satisfies the literal $(i,b)$ if
$\sigma(i)=b$, a clause if it satisfies one of its literals, and $F$ if it satisfies every
clause of $F$; $F$ is \emph{satisfiable} if some assignment satisfies it. Literals are
denoted by $a,a_1,a_2,\dots$, and $\bar a$ is the complementary literal $(i,1-b)$ of
$a=(i,b)$. We write
$\size{C}$ for the number of literals of a clause $C$ (its length as a list) and use the
following parameters:
\begin{align*}
 \width(F)&:=\max_{1\le i\le q}\size{C_i}, &
 \lits(F)&:=\sum_{i=1}^q\size{C_i},\\
 \size{F}&:=n+q+\lits(F), &
 \occ(F)&:=\max_{i<n}\#\{1\le j\le q: C_j\text{ contains }x_i\text{ or }\neg x_i\},
\end{align*}
the \emph{width}, the number of \emph{literal occurrences}, the \emph{encoding length} and the
\emph{occurrence number} of $F$ (maxima over empty sets are $0$).
\leans{\mbox{\lean{CNF, CNF.Satisfiable, CNF.width, CNF.numLits, CNF.encLength, CNF.maxOcc}}}
\end{definition}

The encoding length counts one symbol per declared variable, per clause and per literal. A
binary encoding as in Section~\ref{sec:uniform} uses at most $O(\log(n+2))$ bits per input
symbol, and our bounds contain
$\size F$ only through a polynomial factor, so the choice of the encoding does not matter.

\subsection{Formulas}

\begin{definition}[Formulas]\label{sec02:formula}
Let $V$ be a set of propositional variables. The \emph{formulas} over $V$ are the finite trees
built from the variables $v\in V$ by negation $\neg A$ and by the \emph{threshold connectives}
\[
 \Thr_j(A_1,\dots,A_m)\qquad(m\ge0,\ j\ge0),
\]
read as ``at least $j$ of $A_1,\dots,A_m$ are true''. The arguments form a list, and the fan-in
$m$ is its length. For an assignment $\sigma\colon V\to\bits$ the truth value $\sigma(A)$ is
defined by $\sigma(\neg A)=1-\sigma(A)$ and
\[
 \sigma\bigl(\Thr_j(A_1,\dots,A_m)\bigr)=1\iff j\le\#\{i:\sigma(A_i)=1\}.
\]
Conjunction and disjunction are the boundary cases
$\bigwedge(A_1,\dots,A_m):=\Thr_m(A_1,\dots,A_m)$ and
$\bigvee(A_1,\dots,A_m):=\Thr_1(A_1,\dots,A_m)$; the constants are $\top:=\Thr_0()$ and
$\bot:=\Thr_1()$. More generally $\Thr_0(A_1,\dots,A_m)$ is true and $\Thr_j(A_1,\dots,A_m)$
with $j>m$ is false under every assignment. A literal $(v,b)$ is the formula $v$ if $b=1$ and
$\neg v$ if $b=0$.

The \emph{depth} and the \emph{size} of a formula are defined by
\begin{align*}
 \depth(v)&=0, & \depth(\neg A)&=\depth(A)+1, &
 \depth(\Thr_j(A_1,\dots,A_m))&=1+\max_i\depth(A_i),\\
 \size{v}&=1, & \size{\neg A}&=\size A+1, &
 \size{\Thr_j(A_1,\dots,A_m)}&=1+\sum_i\size{A_i},
\end{align*}
with $\depth(\Thr_j())=1$. For a list $\mathbf A=(A_1,\dots,A_m)$ of formulas we write
$\depth(\mathbf A):=\max_i\depth(A_i)$ and $\size{\mathbf A}:=\sum_i\size{A_i}$.
For a map $\theta$ from $V$ to the formulas over a set $W$, the \emph{substitution} $A\theta$
replaces every occurrence of every variable $v$ in $A$ by the formula $\theta(v)$.
\leans{\mbox{\lean{Formula, Formula.eval, Formula.depth, Formula.size, Formula.subst}}}
\end{definition}

Three conventions deserve a comment. First, every connective counts for the depth, negations
included; a negated variable has depth $1$. Conventions that do not count negations, or that
count alternations, give smaller numbers, so an upper bound on our depth is an upper bound on
theirs. Second, a formula is a tree: a subformula that is used twice is written twice, and both
copies are counted in the size. No abbreviation in this paper is a new variable or an extension
axiom. Third, the symbol measure charges one unit for a threshold gate and its index.
For example, $\Thr_{2^B}()$ has size one and its index takes $B+1$ binary digits.
At a gate of arity $r$ one may replace $j$ by $\min(j,r+1)$ without changing its truth
function. In a formula normalized this way each index takes $O(\log(\size A+2))$ bits.
When a conclusion must reproduce an input formula literally, its encoding length is
charged explicitly (Theorem~\ref{thm:app-threshold}). The machine in
Theorem~\ref{thm:uniform} pays for every bit it writes. We write
\[
 C_j(\mathbf A):=\Thr_j(\mathbf A)\wedge\neg\Thr_{j+1}(\mathbf A)
\]
for ``exactly $j$ of the formulas of $\mathbf A$ are true''; this is an abbreviation for a
formula of depth $\depth(\mathbf A)+3$, not a new connective.

\subsection{Sequents, rules and derivations}

A \emph{sequent} $\Gamma\Rightarrow\Delta$ is a pair of finite lists of formulas, the antecedent
$\Gamma$ and the succedent $\Delta$. It is true under $\sigma$ if some formula of $\Gamma$ is
false or some formula of $\Delta$ is true under $\sigma$; the empty sequent $\Rightarrow$ is
false under every assignment. Its size and depth are
\[
 \size{\Gamma\Rightarrow\Delta}:=\size\Gamma+\size\Delta+1,\qquad
 \depth(\Gamma\Rightarrow\Delta):=\max(\depth(\Gamma),\depth(\Delta)).
\]
For lists we write $\Gamma\subseteq\Gamma'$ if every formula of $\Gamma$ occurs in $\Gamma'$,
and $A,\Gamma$ for the list $\Gamma$ with $A$ put in front.

\begin{table}[t]
\centering
\renewcommand{\arraystretch}{1.25}
\begin{tabular}{@{}lll@{}}
\toprule
rule & premises & conclusion\\
\midrule
identity & none & $A\Rightarrow A$\\
truth & none & $\Rightarrow\Thr_0(A_1,\dots,A_m)$\\
falsity ($j>m$) & none & $\Thr_j(A_1,\dots,A_m)\Rightarrow$\\
structural ($\Gamma\subseteq\Gamma'$, $\Delta\subseteq\Delta'$) &
 $\Gamma\Rightarrow\Delta$ & $\Gamma'\Rightarrow\Delta'$\\
negation left & $\Gamma\Rightarrow A,\Delta$ & $\neg A,\Gamma\Rightarrow\Delta$\\
negation right & $A,\Gamma\Rightarrow\Delta$ & $\Gamma\Rightarrow\neg A,\Delta$\\
cut & $\Gamma\Rightarrow A,\Delta$ and $A,\Gamma\Rightarrow\Delta$ & $\Gamma\Rightarrow\Delta$\\
conjunction left & $A_1,\dots,A_m,\Gamma\Rightarrow\Delta$ &
 $\Thr_m(A_1,\dots,A_m),\Gamma\Rightarrow\Delta$\\
conjunction right & $\Gamma\Rightarrow A_i,\Delta$ for $i=1,\dots,m$ &
 $\Gamma\Rightarrow\Thr_m(A_1,\dots,A_m),\Delta$\\
disjunction left & $A_i,\Gamma\Rightarrow\Delta$ for $i=1,\dots,m$ &
 $\Thr_1(A_1,\dots,A_m),\Gamma\Rightarrow\Delta$\\
disjunction right & $\Gamma\Rightarrow A_1,\dots,A_m,\Delta$ &
 $\Gamma\Rightarrow\Thr_1(A_1,\dots,A_m),\Delta$\\
threshold left & $\Thr_{j+1}(\mathbf p),\Gamma\Rightarrow\Delta$ and
 $q,\Thr_j(\mathbf p),\Gamma\Rightarrow\Delta$ &
 $\Thr_{j+1}(q,\mathbf p),\Gamma\Rightarrow\Delta$\\
threshold right & $\Gamma\Rightarrow q,\Thr_{j+1}(\mathbf p),\Delta$ and
 $\Gamma\Rightarrow\Thr_j(\mathbf p),\Delta$ &
 $\Gamma\Rightarrow\Thr_{j+1}(q,\mathbf p),\Delta$\\
\bottomrule
\end{tabular}
\caption{The thirteen rule schemes of $\PTK$. Here $A,A_i,q$ are formulas,
$\Gamma,\Delta,\Gamma',\Delta',\mathbf p$ are lists of formulas, and $m,j\ge0$. In the
threshold rules $(q,\mathbf p)$ is the list $\mathbf p$ with $q$ put in front.}
\label{sec02:rules}
\end{table}

\begin{definition}[The calculus $\PTK$]\label{sec02:ptk}
The \emph{rules} of $\PTK$ are the instances of the thirteen schemes of
Table~\ref{sec02:rules}. Let $\Hyp$ be a set of sequents. A \emph{derivation from $\Hyp$} is a
finite list $\pi=(S_1,\dots,S_t)$ of sequents, its \emph{lines}, such that every $S_i$ belongs
to $\Hyp$ or is the conclusion of a rule all of whose premises occur among
$S_1,\dots,S_{i-1}$. A line may be used as a premise any number of times. The \emph{size} and
the \emph{depth} of $\pi$ are
\[
 \size\pi:=\sum_{i\le t}\size{S_i},\qquad \depth(\pi):=\max_{i\le t}\depth(S_i).
\]
We write
\[
 \PTK[d,s]\vdash_{\Hyp}S
\]
if some derivation from $\Hyp$ of depth at most $d$ and size at most $s$ has last line $S$, and
we omit $\Hyp$ when it is empty.
\leans{\mbox{\lean{PTK.Rule, PTK.IsDerivation, PTK.Derivation.size, PTK.Derivation.depth}} \mbox{\lean{PTK.Derives}}}
\end{definition}

The size counts every symbol occurrence of every line, plus one symbol per line, and the
depth is the largest depth of \emph{any} formula of the derivation, not only of the cut
formulas. A derivation is a sequence in which lines are reused, that is, a proof in dag form.

\begin{definition}[Refutations]\label{sec02:refutation}
The \emph{clause sequent} of a clause $C=(a_1,\dots,a_k)$ is
$\Rightarrow a_1,\dots,a_k$, with the literals as formulas. For a CNF $F$ we write $\Hyp_F$
for the set of the clause sequents of its clauses. A \emph{$\PTK$ refutation} of $F$ is a
derivation from $\Hyp_F$ whose last line is the empty sequent.
\leans{\mbox{\lean{PTK.Refutation, PTK.Refutation.size, PTK.Refutation.depth}}}
\end{definition}

\begin{example}\label{sec02:example}
The CNF $x_0\wedge\neg x_0$ has the refutation
\[
 \Rightarrow x_0;\qquad \Rightarrow\neg x_0;\qquad \neg x_0\Rightarrow;\qquad\Rightarrow
\]
(two clause sequents, negation left from the first line, cut on $\neg x_0$) of depth $1$ and
size $2+3+3+1=9$. A CNF that contains the empty clause has the one-line refutation
$\Rightarrow$ of depth $0$ and size $1$.
\end{example}

\begin{remark}[Relation to the standard presentation]\label{sec02:standard}
We describe the translation used in Corollary~\ref{cor:standard-systems}.
In the standard $\PTK$ of Cook and Nguyen \cite[Section X.4.1]{cooknguyen},
translate a threshold of index zero to $\top$, one of index greater than its arity to
$\bot$, and $\Thr_1(A)$ to the translation of $A$. All other connectives are
translated argument by argument. Identity, truth and falsity become initial sequents.
Exchange, contraction and weakening implement our structural rule in polynomially many
steps. Negation and cut are preserved. The conjunction and disjunction rules are the
standard all- and one-introduction rules, with singleton cases reduced to identities
and empty cases handled by the constant axioms and cut.

For a threshold rule with principal formula $\Thr_a(q,\mathbf p)$, write
$\mathbf p=(p_1,\dots,p_{s-1})$. For $1<a<s$ both rules are the standard threshold
rules, with the same endpoint conventions applied to the shorter list in the premises.
For example, at $s=3$ and $a=2$ the two premise thresholds are
$\Thr_2(p_1,p_2)=p_1\wedge p_2$ and $\Thr_1(p_1,p_2)=p_1\vee p_2$.
Consider $a=1$, $s\ge2$. On the left, cut the first premise
$\bigvee\mathbf p,\Gamma\Rightarrow\Delta$ with each $p_i\Rightarrow\bigvee\mathbf p$.
Cut $\Rightarrow\top$ into the second premise to obtain $q,\Gamma\Rightarrow\Delta$.
Disjunction left combines the resulting cases. On the right, the first premise has
$q$ and $\bigvee\mathbf p$ in its succedent. Each implies $\bigvee(q,\mathbf p)$
by disjunction introduction, so two cuts and contraction give the conclusion.
For $a=s\ge2$, use the left-rule premise containing both $q$ and
$\bigwedge\mathbf p$. The conjunction of all $s$ formulas implies each of
these two formulas, so two cuts suffice. On the right, cutting away $\bot$
in the first premise gives $q$ in the succedent. Projecting the conjunction
in the second premise gives each $p_i$ in turn. Conjunction right completes
the inference. For $s=a=1$ the principal formula is $q$,
and a cut removes the constant from the relevant premise. For $a>s$ the left conclusion
follows from $\bot\Rightarrow$, and the second right premise already has the translated
conclusion. Each replacement has polynomial size and can reuse the translated
premises. For the writer's unannotated output, the polynomial-time verifier of
\S\ref{sec12b:sub-arch} enumerates the eligible rule instances and checks for
their premises among the earlier lines. Recording the first successful instance
and its premise indices supplies the annotations at polynomial cost.

Cook and Nguyen's polynomial-time simulation of standard $\PTK$ by $\mathrm{PK}$
\cite[p.~431]{cooknguyen}, followed by the usual polynomial-time translation from
sequent proofs with cut to Frege \cite{krajicek}, gives a Frege refutation from
the input clauses. A clause sequent is read as the disjunction of its literals and
the empty sequent as contradiction. The simulation applies line by line with these
hypotheses, or one can carry their conjunction as a common antecedent.
All polynomial costs here are in the encoded proof and input length. The running
time of the writer already accounts for that encoding. The resulting Frege proof
may have unbounded depth. This translation is proved on paper.
\end{remark}

\subsection{Soundness}

\begin{theorem}[Soundness]\label{thm:ptk-sound}
Let $\pi$ be a derivation from a set $\Hyp$ of sequents, and let $\sigma$ be an assignment under
which every sequent of $\Hyp$ is true. Then every line of $\pi$ is true under $\sigma$. In
particular a CNF that has a $\PTK$ refutation is unsatisfiable.
\leans{\mbox{\lean{PTK.IsDerivation.sound, PTK.Refutation.not_satisfiable}}}
\end{theorem}

\begin{proof}
We first check that every rule is sound: if its premises are true under $\sigma$, so is its
conclusion. For the initial sequents, the structural rule, the negation rules and cut this is
immediate from the definition of the truth of a sequent, and for the falsity sequent one uses
that at most $m$ of $m$ formulas are true. A conjunction $\Thr_m(A_1,\dots,A_m)$ is true if
and only if all $A_i$ are, and a disjunction $\Thr_1(A_1,\dots,A_m)$ if and only if some $A_i$
is, which gives the four Boolean rules. For the threshold rules, let $c$ be the number of
formulas of $\mathbf p$ that are true under $\sigma$. If $\Thr_{j+1}(q,\mathbf p)$ is true,
then $c\ge j+1$, or $q$ is true and $c\ge j$; so the antecedent of one of the two premises of
the left rule consists of true formulas whenever that of the conclusion does, and the
conclusion is true. Conversely, if $c\ge j$, and $q$ is true or $c\ge j+1$, then at least $j+1$
of the formulas $q,\mathbf p$ are true, which is the right rule.

The first assertion follows by induction on the number of lines: a line is in $\Hyp$, or it is
the conclusion of a rule whose premises are earlier lines, which are true by the induction
hypothesis. For the second, an assignment that satisfies $F$ makes every clause sequent of $F$
true, hence every line of a refutation, but the empty sequent is false.
\end{proof}

A sequent is \emph{valid} if it is true under every assignment. By
Theorem~\ref{thm:ptk-sound}, a sequent that is derivable without hypotheses is valid.

%% file: sec03-tools.tex
\section{Tools for building derivations}\label{sec:tools}

This section collects the derived rules of $\PTK$ on which all later constructions rest, each
with an explicit bound on depth and size. The two results with names are the small-tautology
lemma (Lemma~\ref{lem:smalltaut}): a valid sequent on $q$ variables has a derivation of size
$2^q$ times a polynomial and of the depth of the sequent itself; and the branching lemma
(Lemma~\ref{lem:branch}): one node of a branching tree over clauses costs an additive
polynomial overhead and no depth. The first is used in Sections~\ref{sec:arith}
and~\ref{sec:cert} for every finite verification, the second in Section~\ref{sec:transfer} for
the sparsification tree. Throughout, $\Hyp$ is an arbitrary set of hypotheses, and statements
without hypotheses hold from every $\Hyp$.

\subsection{Composition, substitution and case distinction}

The judgement $\PTK[d,s]\vdash_\Hyp S$ is monotone in $d$, in $s$ and in $\Hyp$, and the last
line may be replaced by any line: a derivation in which $S$ occurs can be cut after $S$. The
basic principle of composition is that sizes add up, because a derived line can be reused.

\begin{lemma}[Composition]\label{sec03:compose}
\begin{enumerate}[label=\textup{(\roman*)},leftmargin=*]
\item If a rule has premises $P_1,\dots,P_t$ and conclusion $S$, and
$\PTK[d,s_i]\vdash_\Hyp P_i$ for all $i$, then
$\PTK[\max(d,\depth(S)),\ \sum_is_i+\size S]\vdash_\Hyp S$.
\item \emph{(Chaining.)} If $\PTK[d,s_1]\vdash_\Hyp S_1$ and
$\PTK[d,s_2]\vdash_{\Hyp\cup\{S_1\}}S_2$, then $\PTK[d,s_1+s_2]\vdash_\Hyp S_2$.
\item \emph{(Weakening.)} If $\PTK[d,s]\vdash_\Hyp\Gamma\Rightarrow\Delta$,
$\Gamma\subseteq\Gamma'$ and $\Delta\subseteq\Delta'$, then
$\PTK[\max(d,\depth(\Gamma'\Rightarrow\Delta')),\ s+\size{\Gamma'\Rightarrow\Delta'}]
\vdash_\Hyp\Gamma'\Rightarrow\Delta'$.
\item \emph{(Cut.)} If $\PTK[d,s_1]\vdash_\Hyp\Gamma\Rightarrow A,\Delta$ and
$\PTK[d,s_2]\vdash_\Hyp A,\Gamma\Rightarrow\Delta$, then
$\PTK[d,\ s_1+s_2+\size{\Gamma\Rightarrow\Delta}]\vdash_\Hyp\Gamma\Rightarrow\Delta$. If the
two premises have contexts $\Gamma_1,\Delta_1$ and $\Gamma_2,\Delta_2$ contained in
$\Gamma,\Delta$, the same holds with depth $\max(d,\depth(\Gamma\Rightarrow\Delta))$ and size
$s_1+s_2+3\size{\Gamma\Rightarrow\Delta}+2\size A$.
\item \emph{(Case distinction on a formula.)} If $\PTK[d,s_1]\vdash_\Hyp A,\Gamma\Rightarrow\Delta$
and $\PTK[d,s_2]\vdash_\Hyp\neg A,\Gamma\Rightarrow\Delta$, then
$\PTK[d,\ s_1+s_2+2\size{\Gamma\Rightarrow\Delta}+\size A+1]\vdash_\Hyp\Gamma\Rightarrow\Delta$.
\end{enumerate}
\leans{\mbox{\lean{PTK.Derives.of_rule, PTK.Derives.chain, PTK.Derives.weaken, PTK.Derives.cut}} \mbox{\lean{PTK.Derives.cut_of_subset, PTK.Derives.by_cases}}}
\end{lemma}

\begin{proof}
(i) Concatenate derivations of the premises and append $S$. (ii) Concatenate the two
derivations; a line of the second that is the hypothesis $S_1$ is now justified as a line of
the first. (iii) is (i) for the structural rule, and the first part of (iv) is (i) for cut,
where the formulas of the conclusion occur in the premises, so the depth does not grow. For the
second part weaken the two premises to $\Gamma\Rightarrow A,\Delta$ and
$A,\Gamma\Rightarrow\Delta$ first. (v) Negation right on the first premise gives
$\Gamma\Rightarrow\neg A,\Delta$, a line of size $\size{\Gamma\Rightarrow\Delta}+\size A+1$;
cut on $\neg A$ with the second premise. The formula $\neg A$ occurs in the second premise, so
the depth is still $d$.
\end{proof}

For a sequent $S$ and a substitution $\theta$ we write $S\theta$ for the sequent obtained by
applying $\theta$ to every formula, and $\Hyp\theta:=\{H\theta:H\in\Hyp\}$.

\begin{lemma}[Substitution]\label{sec03:subst}
Let $\theta$ be a substitution with $\size{\theta(v)}\le M$ and $\depth(\theta(v))\le e$ for
every variable $v$, where $M\ge1$. If $\PTK[d,s]\vdash_\Hyp S$, then
$\PTK[d+e,\ s\cdot M]\vdash_{\Hyp\theta}S\theta$. In particular, renaming variables by an
arbitrary map (which may identify variables) changes neither the depth nor the size bound.
\leans{\mbox{\lean{PTK.Derives.subst, PTK.Derives.rename}}}
\end{lemma}

\begin{proof}
Apply $\theta$ to every line. The image of an instance of a rule scheme is an instance of the
same scheme, because substitution changes neither the threshold indices nor the lengths of the
argument lists; hence the image of a derivation from $\Hyp$ is a derivation from $\Hyp\theta$.
By induction on formulas, $\size{A\theta}\le\size A\cdot M$ (a variable becomes a formula of
size at most $M$, and a connective is one symbol before and after) and
$\depth(A\theta)\le\depth(A)+e$. A renaming has $M=1$ and $e=0$.
\end{proof}

For a list $x_1,\dots,x_q$ of variables and $a\in\bits^q$ let $\Lit_a$ be the list of the
literals $(x_1,a_1),\dots,(x_q,a_q)$, which fix $x_i$ to $a_i$.

\begin{lemma}[Case distinction on $q$ variables]\label{sec03:casesplit}
Let $x_1,\dots,x_q$ be a list of variables. If
$\PTK[d,s_a]\vdash_\Hyp\Lit_a,\Gamma\Rightarrow\Delta$ for every $a\in\bits^q$, then
\[
 \PTK\Bigl[d,\ \sum_{a\in\bits^q}s_a+4\cdot2^q\bigl(q+\size{\Gamma\Rightarrow\Delta}\bigr)\Bigr]
 \vdash_\Hyp\Gamma\Rightarrow\Delta .
\]
\leans{\mbox{\lean{PTK.Derives.caseSplit_le}}}
\end{lemma}

\begin{proof}
Induction on $q$, for all families $(s_a)$; for $q=0$ there is nothing to prove. For the
variables $x,x_1,\dots,x_q$ and every $a\in\bits^q$, Lemma~\ref{sec03:compose}(v) applied to
$x$ in the context $\Lit_a,\Gamma\Rightarrow\Delta$ gives this sequent with two new lines of
total size at most $4q+2\size{\Gamma\Rightarrow\Delta}+2$, since $\size{\Lit_a}\le2q$. The
induction hypothesis for $x_1,\dots,x_q$ finishes the proof; the overheads add up to
$\sum_{k<q}2^k(4k+2\size{\Gamma\Rightarrow\Delta}+2)\le4\cdot2^q(q+\size{\Gamma\Rightarrow\Delta})$.
\end{proof}

\subsection{The threshold connective}

The next lemma contains the facts about the threshold connective that we need. In each of them
the sequents are derived for all indices at once by an induction along the argument list, and
this uses that lines of a derivation can be reused: the derivation for
a list keeps, for every suffix of the list, one line for each index, and each such line is a
premise of several inferences. A tree-like arrangement of the same inferences would be
exponentially large.

\begin{lemma}[Threshold toolkit]\label{sec03:threshold}
Let $\mathbf A$, $\mathbf B$ be lists of formulas.
\begin{enumerate}[label=\textup{(\roman*)},leftmargin=*]
\item \emph{(Monotonicity.)} For $i\le j$:
$\PTK[\depth(\mathbf A)+1,\ 63(\size{\mathbf A}+1)^4]\vdash
\Thr_j(\mathbf A)\Rightarrow\Thr_i(\mathbf A)$.
\item \emph{(Congruence.)} Let $\mathbf A=(A_1,\dots,A_m)$, $\mathbf B=(B_1,\dots,B_m)$ and let
$\Gamma$ be a list of formulas. If $\PTK[d,t_k]\vdash_\Hyp A_k,\Gamma\Rightarrow B_k$ for all
$k$, where $d\ge\max(\depth(\mathbf A)+1,\depth(\mathbf B)+1,\depth(\Gamma))$, then for every
$j$
\[
 \PTK\Bigl[d,\ \sum_kt_k+120\,(\size{\mathbf A}+\size{\mathbf B}+\size\Gamma+1)^5\Bigr]
 \vdash_\Hyp\Thr_j(\mathbf A),\Gamma\Rightarrow\Thr_j(\mathbf B).
\]
\item \emph{(Permutation.)} If $\mathbf B$ is a permutation of $\mathbf A$, then
$\PTK[\depth(\mathbf A)+1,\ 2622(\size{\mathbf A}+1)^6]\vdash
\Thr_j(\mathbf A)\Rightarrow\Thr_j(\mathbf B)$ for every $j$.
\item \emph{(Concatenation.)} Let $(\mathbf A,\mathbf B)$ be the concatenated list,
$e:=\depth(\mathbf A,\mathbf B)+1$ and $n:=\size{\mathbf A}+\size{\mathbf B}$. For all $i,j$:
\begin{align*}
 \PTK[e,\ 246(n+1)^5]&\vdash\Thr_i(\mathbf A),\Thr_j(\mathbf B)\Rightarrow
   \Thr_{i+j}(\mathbf A,\mathbf B),\\
 \PTK[e,\ 246(n+1)^5]&\vdash\Thr_{i+j+1}(\mathbf A,\mathbf B)\Rightarrow
   \Thr_{i+1}(\mathbf A),\Thr_{j+1}(\mathbf B).
\end{align*}
\end{enumerate}
\leans{\mbox{\lean{PTK.Derives.thr_mono, PTK.Derives.thr_congr, PTK.Derives.thr_perm}} \mbox{\lean{PTK.Derives.thr_append, PTK.Derives.thr_append_split}}}
\end{lemma}

\begin{proof}
We describe the inferences; in every case the number of lines is polynomial in the number of
arguments, every line consists of at most four formulas of the statement or of subformulas of
them besides $\Gamma$, and the stated bounds follow by counting.

(i) It suffices to derive $\Thr_{j+1}(\mathbf A)\Rightarrow\Thr_j(\mathbf A)$ for all $j$ below
a bound $J$, since for $j$ larger than the length of $\mathbf A$ the sequent
$\Thr_j(\mathbf A)\Rightarrow$ is initial, so at most as many cuts as $\mathbf A$ has entries
are needed. For the empty list the sequents follow from the falsity sequents. For a list
$(A,\mathbf A)$ and $j=0$ the succedent is a truth sequent. For $j=i+1$ apply threshold left to
$\Thr_{i+2}(A,\mathbf A)$: its premises are
\[
 \Thr_{i+2}(\mathbf A)\Rightarrow\Thr_{i+1}(A,\mathbf A)\qquad\text{and}\qquad
 A,\Thr_{i+1}(\mathbf A)\Rightarrow\Thr_{i+1}(A,\mathbf A).
\]
Both follow by threshold right: the first from
$\Thr_{i+2}(\mathbf A)\Rightarrow A,\Thr_{i+1}(\mathbf A)$ and
$\Thr_{i+2}(\mathbf A)\Rightarrow\Thr_i(\mathbf A)$, the second from
$A,\Thr_{i+1}(\mathbf A)\Rightarrow A,\Thr_{i+1}(\mathbf A)$ and
$A,\Thr_{i+1}(\mathbf A)\Rightarrow\Thr_i(\mathbf A)$; these four sequents are weakenings of an
identity or of the sequents for $\mathbf A$ with the indices $i$ and $i+1$, or a cut of the two
latter. The same pattern gives the four \emph{cons rules}
\begin{align*}
 \Thr_{j+1}(A,\mathbf A)&\Rightarrow\Thr_{j+1}(\mathbf A),A, &
 \Thr_{j+1}(A,\mathbf A)&\Rightarrow\Thr_j(\mathbf A),\\
 A,\Thr_j(\mathbf A)&\Rightarrow\Thr_{j+1}(A,\mathbf A), &
 \Thr_j(\mathbf A)&\Rightarrow\Thr_j(A,\mathbf A),
\end{align*}
each by one threshold rule from identities and monotonicity for $\mathbf A$.

(ii) Induction on $m$, for all indices $j<J$ at once. For $m=0$ the sequent is a weakened
identity, and for $j=0$ a weakened truth sequent. For the lists $(A,\mathbf A)$,
$(B,\mathbf B)$ and the index $j+1$, threshold left reduces
$\Thr_{j+1}(A,\mathbf A),\Gamma\Rightarrow\Thr_{j+1}(B,\mathbf B)$ to the two sequents with the
antecedents $\Thr_{j+1}(\mathbf A),\Gamma$ and $A,\Thr_j(\mathbf A),\Gamma$, and threshold right
reduces each of them to two sequents with $B,\Thr_{j+1}(\mathbf B)$ and with
$\Thr_j(\mathbf B)$ in the succedent. The four resulting sequents are weakenings of
$A,\Gamma\Rightarrow B$, of the sequents for $\mathbf A,\mathbf B$ with the indices $j$ and
$j+1$, or of a cut of the latter with $\Thr_{j+1}(\mathbf B)\Rightarrow\Thr_j(\mathbf B)$ from
(i). The given derivation of $A,\Gamma\Rightarrow B$ is used once.

(iii) An adjacent transposition at the head,
$\Thr_j(A,B,\mathbf C)\Rightarrow\Thr_j(B,A,\mathbf C)$, follows by threshold left on the
antecedent and threshold right on the succedent from the cons rules for $(B,\mathbf C)$ and
$(A,\mathbf C)$. A transposition below a common prefix follows from it by (ii) with identities
for the entries of the prefix; here the family of the sequents for all indices is carried
through the prefix. A permutation is a product of at most $m^2$ adjacent transpositions, where
$m$ is the length of $\mathbf A$, and the sequents are composed by cuts.

(iv) Induction on $\mathbf A$, for all $i$ at once and fixed $j$. For the empty list the first
sequent is a weakened identity if $i=0$ and a weakened falsity sequent otherwise, and the
second is an instance of (i). For $(A,\mathbf A)$ apply threshold left to the formula that
contains $A$ in the antecedent. In the first sequent the two premises
$\Thr_{i+1}(\mathbf A),\Thr_j(\mathbf B)\Rightarrow\Thr_{i+j+1}(A,\mathbf A,\mathbf B)$ and
$A,\Thr_i(\mathbf A),\Thr_j(\mathbf B)\Rightarrow\Thr_{i+j+1}(A,\mathbf A,\mathbf B)$ follow
from the induction hypothesis with the indices $i+1$ and $i$ by a cut with the fourth and the
third cons rule. In the second sequent the two premises follow in the same way from the
induction hypothesis and the cons rules for $(A,\mathbf A)$.
\end{proof}

A \emph{formula congruence} follows from (ii) by induction on a formula.

\begin{lemma}[Formula congruence]\label{sec03:congr}
Let $C$ be a formula over $V$, let $\theta,\theta'$ be substitutions with
$\size{\theta(v)},\size{\theta'(v)}\le M$ and $\depth(\theta(v)),\depth(\theta'(v))\le e$ for
all $v$, where $M\ge1$, and let $\Gamma$ be a list of formulas of depth at most $d$. If for
every variable $v$ of $C$
\[
 \PTK[d,s]\vdash_\Hyp\theta(v),\Gamma\Rightarrow\theta'(v)\qquad\text{and}\qquad
 \PTK[d,s]\vdash_\Hyp\theta'(v),\Gamma\Rightarrow\theta(v),
\]
then, with $d':=\max(d,\depth(C)+e)$ and $s':=\size C\,s+3840\,\size C^6(M(\size\Gamma+1))^5$,
\[
 \PTK[d',s']\vdash_\Hyp C\theta,\Gamma\Rightarrow C\theta'\qquad\text{and}\qquad
 \PTK[d',s']\vdash_\Hyp C\theta',\Gamma\Rightarrow C\theta .
\]
\leans{\mbox{\lean{PTK.Derives.subst_congr}}}
\end{lemma}

\begin{proof}
Induction on $C$, for both directions at once. For a variable the two sequents are given. For
$C=\neg A$, each direction for $C$ is obtained from the opposite direction for $A$ by negation
left and negation right. For $C=\Thr_j(\mathbf A)$ each direction follows from the same
direction for the entries of $\mathbf A$ by Lemma~\ref{sec03:threshold}(ii). Each direction for
$C$ uses one direction for each immediate subformula once, so the sizes add up along the tree.
\end{proof}

\subsection{Evaluation and small tautologies}

\begin{lemma}[Evaluation]\label{sec03:eval}
Let $C$ be a formula, $x_1,\dots,x_q$ a list of variables that contains all variables of $C$,
$\sigma$ an assignment, and $\Lit_\sigma$ the list of the literals $(x_i,\sigma(x_i))$. Put
$d:=\max(\depth(C),1)$ and $s:=78\,\size C^5(q+1)$. If $\sigma(C)=1$ then
$\PTK[d,s]\vdash\Lit_\sigma\Rightarrow C$, and if $\sigma(C)=0$ then
$\PTK[d,s]\vdash C,\Lit_\sigma\Rightarrow$.
\leans{\mbox{\lean{PTK.Derives.eval_true, PTK.Derives.eval_false}}}
\end{lemma}

\begin{proof}
Induction on $C$. For a variable $v$ the literal of $v$ is in $\Lit_\sigma$, and the sequent
is a weakening of $v\Rightarrow v$ or of $\neg v,v\Rightarrow$. For a negation apply negation
right or left to the derivation for the negated formula. Let $C=\Thr_j(A_1,\dots,A_m)$, and let
$c_i$ be the number of the formulas $A_i,\dots,A_m$ that are true under $\sigma$. By the
induction hypothesis each $A_i$ is proved or refuted under $\Lit_\sigma$. By descending
induction on $i$ we derive
\[
 \Lit_\sigma\Rightarrow\Thr_k(A_i,\dots,A_m)\quad(k\le c_i)\qquad\text{and}\qquad
 \Thr_k(A_i,\dots,A_m),\Lit_\sigma\Rightarrow\quad(k>c_i)
\]
for the indices $k$ with $j-i<k\le j$, which are the only ones needed for the index $j$ at
$i=1$. For the empty suffix these are the truth and falsity sequents. In the step, a sequent of
the first kind follows by threshold right and one of the second kind by threshold left; each of
their two premises is a weakening of a sequent for the suffix from $i+1$ or of the sequent that
proves or refutes $A_i$, according to whether $A_i$ is true, in which case $c_i=c_{i+1}+1$, or
false, in which case $c_i=c_{i+1}$. There are at most $m^2$ such sequents, each of size at most
$\size C+2q+1$.
\end{proof}

\begin{lemma}[Small tautologies]\label{lem:smalltaut}
Let $\Gamma\Rightarrow\Delta$ be a valid sequent of size $N$, and let $x_1,\dots,x_q$ be a list
of variables, possibly with repetitions, that contains every variable of the sequent. Then for
every set $\Hyp$ of hypotheses
\[
 \PTK\bigl[\depth(\Gamma\Rightarrow\Delta),\ 2^q\cdot89\,N^5(q+1)\bigr]
 \vdash_\Hyp\Gamma\Rightarrow\Delta .
\]
\leans{\mbox{\lean{PTK.Derives.of_valid}}}
\end{lemma}

\begin{proof}
Removing repetitions from the list decreases $q$, so we may assume that the $x_i$ are distinct.
Suppose first that the sequent has depth at least $1$. Let $a\in\bits^q$ and let $\sigma$ be an
assignment with $\sigma(x_i)=a_i$, so that $\Lit_a=\Lit_\sigma$. The sequent is true under
$\sigma$, so some formula of $\Gamma$ is false or some formula of $\Delta$ is true under
$\sigma$. Lemma~\ref{sec03:eval} for this formula, followed by a weakening, gives
\[
 \PTK\bigl[\depth(\Gamma\Rightarrow\Delta),\ 78N^5(q+1)+2q+N\bigr]\vdash
 \Lit_a,\Gamma\Rightarrow\Delta .
\]
Lemma~\ref{sec03:casesplit} now yields $\Gamma\Rightarrow\Delta$ with size at most
$2^q\bigl(78N^5(q+1)+2q+N+4(q+N)\bigr)\le2^q\cdot89N^5(q+1)$ and without new depth, since the
literals have depth at most $1$.

If the sequent has depth $0$, all its formulas are variables. The assignment that makes exactly
the variables of $\Gamma$ true shows that some variable $v$ occurs in $\Gamma$ and in $\Delta$,
and the sequent follows from $v\Rightarrow v$ by the structural rule, with two lines of depth
$0$.
\end{proof}

A finite verification never costs depth: whenever a
sequent on few variables is semantically true, it may be used as a line at the price of
$2^q$ times a polynomial in its own size. Consequences that we use without further mention are
the corresponding statements for a valid formula ($\Rightarrow A$), a valid implication
($A\Rightarrow B$) and an unsatisfiable list of formulas ($\Gamma\Rightarrow$).

\subsection{Clauses as formulas, and branching}

A refutation in the sense of Definition~\ref{sec02:refutation} uses the clauses of a CNF as
hypothesis sequents. For branching arguments it is better to put them into the antecedent as
formulas. For a clause $C$ we write $\bigvee C$ for the disjunction of its literals, its
\emph{clause formula}; it has depth at most $2$. A list $\Gamma$ of clause formulas is
\emph{refuted} by a derivation of $\Gamma\Rightarrow$. The two conventions are related as
follows.

\begin{lemma}[Hypotheses and antecedent formulas]\label{sec03:convert}
Let $F$ be a CNF.
\begin{enumerate}[label=\textup{(\roman*)},leftmargin=*]
\item Let $C_1,\dots,C_m$ be clauses each of which contains all literals of some clause of $F$.
If $\PTK[d,s]\vdash_{\Hyp_F}\bigvee C_1,\dots,\bigvee C_m\Rightarrow$, then $F$ has a refutation
of depth at most $d$ and size at most $s+m\,(2\width(F)+1+6N)$, where $N$ is the size of the
derived sequent.
\item Let $\pi$ be a refutation of $F=(C_1,\dots,C_m)$ of depth at most $d$, where $d\ge2$, and
let $\mu$ be the total size of the clause formulas of $F$. Then
$\PTK[d,\ \size\pi\cdot6(\mu+1)^2]\vdash\bigvee C_1,\dots,\bigvee C_m\Rightarrow$.
\end{enumerate}
\leans{\mbox{\lean{PTK.exists_refutation_of_clauses, PTK.Refutation.derives_formulas}}}
\end{lemma}

\begin{proof}
(i) The sequent $\Rightarrow C_i$, with the literals of $C_i$ in the succedent, follows from a
clause sequent of $F$ by the structural rule; disjunction right and a weakening give
$\bigvee C_{i+1},\dots,\bigvee C_m\Rightarrow\bigvee C_i$, and $m$ cuts remove the clause
formulas from the antecedent one by one.

(ii) Let $\Gamma_0$ be the list $\bigvee C_1,\dots,\bigvee C_m$. We add $\Gamma_0$ to the
antecedent of every line of $\pi$. An instance of a rule with side formulas remains an instance
of the same rule when formulas are added to the contexts of its premises and of its
conclusion; an initial sequent with the context is obtained from the initial sequent by one
weakening. A hypothesis $\Rightarrow C_i$ becomes $\Gamma_0\Rightarrow C_i$, which is a
weakening of $\bigvee C_i\Rightarrow C_i$; the latter follows by disjunction left from the
weakened identities of the literals of $C_i$. Every line of $\pi$ is thus replaced by at most
two lines of size at most its own size plus $\mu$, or by a derivation of size at most
$6(\mu+1)^2$, and the last line becomes $\Gamma_0\Rightarrow$. The depth is at most
$\max(d,2)=d$.
\end{proof}

The conversion (ii) multiplies the size by a polynomial in the size of the CNF. It is applied
once for each leaf of a branching tree, never at an inner node; at the inner nodes the
following lemma applies, whose overhead is additive.

\begin{lemma}[Branching]\label{lem:branch}
Let $\Gamma,\Delta$ be lists of formulas. Let $H$ be a list of formulas (the \emph{heart}) and
$P_1,\dots,P_t$ lists of formulas (the \emph{petals}) such that for every $i\le t$ the list
$\Gamma$ contains a disjunction $\bigvee C_i$ with $C_i\subseteq H\cup P_i$. Let $U$ be a list
of formulas each of which is the negation of a formula of $H$, or a formula whose negation
belongs to $H$. Let $d$ bound the depth and $N$ the size of the sequent
\begin{equation}\label{sec03:frame}
 \bigvee P_1,\dots,\bigvee P_t,\ U,\ \Gamma\ \Rightarrow\ \bigvee H,\ \Delta .
\end{equation}
Suppose that
\[
 \PTK[d,s_1]\vdash_\Hyp\Gamma_1\Rightarrow\Delta_1\qquad\text{and}\qquad
 \PTK[d,s_2]\vdash_\Hyp\Gamma_2\Rightarrow\Delta_2,
\]
where $\Gamma_1\subseteq\{\bigvee H\}\cup\Gamma$ and $\Delta_1\subseteq\Delta$, and where
$\Gamma_2\Rightarrow\Delta_2$ is contained in \eqref{sec03:frame} on both sides. Then
\[
 \PTK\bigl[d,\ s_1+s_2+(t+r+1)(8N^2+24N)\bigr]\vdash_\Hyp\Gamma\Rightarrow\Delta,
\]
where $r$ is the number of formulas of $U$. In particular, if $\Gamma$ is a list of
formulas of depth at most $d$, where $d\ge2$, if $H,P_1,\dots,P_t$ are clauses of width at most
$k$ such that $\Gamma$ contains the clause formula of a clause $C_i\subseteq H\cup P_i$ for
every $i$, and if $\Gamma_1\subseteq\{\bigvee H\}\cup\Gamma$ and
$\Gamma_2\subseteq\{\bigvee P_1,\dots,\bigvee P_t\}\cup\Gamma$ are lists with
\[
 \PTK[d,s_1]\vdash_\Hyp\Gamma_1\Rightarrow\qquad\text{and}\qquad
 \PTK[d,s_2]\vdash_\Hyp\Gamma_2\Rightarrow,
\]
then
\[
 \PTK\bigl[d,\ s_1+s_2+8\,(\size\Gamma+(2k+1)(t+1)+2)^3\bigr]\vdash_\Hyp\Gamma\Rightarrow .
\]
\leans{\mbox{\lean{PTK.Derives.branch, PTK.Derives.branch_node}}}
\end{lemma}

In the application, $\Gamma$ is the list of the clause formulas of a node of the
sparsification tree, the first child adds the heart $H$ as a new clause, and the second child
adds the petals; subsumed clauses may be deleted in the children, since only inclusions are
required. The first derivation refutes the node under the assumption that the heart holds, the
second under the assumption that it fails.

\begin{proof}
All sequents below are contained in \eqref{sec03:frame}, up to the side of $\bigvee H$, so
every line has size at most $N+\size{\bigvee H}\le2N$ and depth at most $d$.

\emph{Step 1.} Weaken the two given sequents to $\bigvee H,\Gamma\Rightarrow\Delta$ and to
\eqref{sec03:frame}.

\emph{Step 2.} For every $i$ we derive $\bigvee C_i\Rightarrow\bigvee P_i,\bigvee H$: every
formula $c$ of $C_i$ occurs in $H$ or in $P_i$, so $c\Rightarrow\bigvee P_i,\bigvee H$ follows
from the identity for $c$ by a weakening and disjunction right, and disjunction left on
$\bigvee C_i$ collects these sequents. Since $\bigvee C_i$ is a formula of $\Gamma$, a
weakening gives $U,\Gamma\Rightarrow\bigvee P_i,\bigvee H,\Delta$.

\emph{Step 3.} Cut the formulas $\bigvee P_1,\dots,\bigvee P_t$ out of \eqref{sec03:frame}, one
after the other, against the sequents of Step 2 (weakened by the petals that are still
present). This gives $U,\Gamma\Rightarrow\bigvee H,\Delta$.

\emph{Step 4.} For every $u$ in $U$ we derive $\Rightarrow u,\bigvee H$. If $u=\neg h$ with $h$
in $H$, this is negation right applied to $h\Rightarrow\bigvee H$. If $h=\neg u$ is in $H$,
negation right applied to $u\Rightarrow u$ gives $\Rightarrow h,u$, and a cut with
$h\Rightarrow\bigvee H$ gives the sequent. Cutting the formulas of $U$ one after the other
gives $\Gamma\Rightarrow\bigvee H,\Delta$.

\emph{Step 5.} Cut on $\bigvee H$ with the first sequent of Step 1.

Each of the $t+r+1$ cuts is preceded by a derivation with a number of lines that is
linear in the number of formulas of the sequents involved, which gives the overhead
$(t+r+1)(8N^2+24N)$. Each of the two given derivations is used once. The cut formulas are
the formulas $\bigvee P_i$, the formulas of $U$ and $\bigvee H$, all of which occur in
\eqref{sec03:frame}, so there is no new depth.

For the second statement take $\Delta$ and $U$ empty. Clause formulas have depth at most $2$,
and the size of \eqref{sec03:frame} is at most $\size\Gamma+(2k+1)(t+1)+1$, because a clause
formula of width at most $k$ has size at most $2k+1$; the stated bound follows from the first
one by a calculation.
\end{proof}

%% file: sec04-arith.tex
\section{Bounded-depth arithmetic in \texorpdfstring{$\PTK$}{PTK}}\label{sec:arith}

The refutations of this paper compute with integers: signed sums of products of table entries
whose binary length is polynomial in the size of the proof. This section provides the
arithmetic. An integer is a tuple of formulas, its sign and magnitude bits; the four operations
addition, multiplication, iterated addition and iterated multiplication are families of such
tuples of constant depth (\emph{templates}); and what a proof may use about them is a list of
$22$ \emph{laws}, each a small set of sequents that must be derivable in $\PTK$ with constant
depth and polynomial size. Definition~\ref{def:arithpackage} states this interface, and
Theorem~\ref{thm:arithpackage} says that it can be met. Section~\ref{sec:cert} builds on the
interface only, never on the construction. The templates are defined completely in this
section. The derivations of the laws are described by their method; they are complete in the
formal development, which is the proof of Theorem~\ref{thm:arithpackage} that we rely on.

\subsection{Integers as tuples of formulas}

\begin{definition}[Interfaces]\label{sec04:interface}
Let $B\ge0$. A \emph{$B$-interface} over a set $V$ of variables is a tuple
$x=(x^\pm;x_0,\dots,x_{B-1})$ of formulas over $V$: the \emph{sign bit} $x^\pm$ (true means
negative) and the \emph{magnitude bits}, least significant first. Its \emph{value} under an
assignment $\sigma$ is the integer
\[
 \val_\sigma(x):=(-1)^{\sigma(x^\pm)}\sum_{i<B}2^i\sigma(x_i),
\]
and $x$ is \emph{canonical} under $\sigma$ if it is not a negative zero, that is, if
$\sigma(x^\pm)=1$ implies $\sigma(x_i)=1$ for some $i$. The size $\size x$ is the sum of the
sizes of the $B+1$ bits and the depth $\depth(x)$ the maximum of their depths. We use the
following constructions.
\begin{itemize}[leftmargin=*]
\item For $B\le B'$ the \emph{padding} $\pad_{B'}(x)$ has the bits of $x$ and the bits $\bot$
at the positions $B\le i<B'$.
\item For an integer $c$ with $\lvert c\rvert<2^B$ the \emph{constant} $\underline c$ of width
$B$ has the bits $\top$ or $\bot$ according to the sign and the binary digits of $c$.
\item The \emph{negative} $\Neg(x)$ has the magnitude bits of $x$ and the sign bit
$\neg x^\pm\wedge\bigvee_{i<B}x_i$; it is canonical and has the value $-\val_\sigma(x)$ under
every assignment.
\end{itemize}
\leans{\mbox{\lean{Interface, Interface.val, Interface.IsCan, Interface.pad, Interface.const}} \mbox{\lean{Interface.neg}}}
\end{definition}

Statements about interfaces are expressed by sequents, not by formulas, so that they add no
connectives to the bits.

\begin{definition}[Judgements on interfaces and laws]\label{sec04:laws}
Let $x$ be a $B$-interface and $y$ a $B'$-interface over $V$, and let $W:=\max(B,B')$,
$\tilde x:=\pad_W(x)$, $\tilde y:=\pad_W(y)$.
\begin{itemize}[leftmargin=*]
\item $\Can(x)$ is the sequent $x^\pm\Rightarrow x_0,\dots,x_{B-1}$ (``$x$ is canonical'').
\item $x\deq y$ is the list of the $2(W+1)$ sequents $x^\pm\Rightarrow y^\pm$,
$y^\pm\Rightarrow x^\pm$, $\tilde x_i\Rightarrow\tilde y_i$, $\tilde y_i\Rightarrow\tilde x_i$
for $i<W$ (``$x$ and $y$ agree bit by bit after padding''). For interfaces that are canonical
under $\sigma$, all of them are true under $\sigma$ if and only if
$\val_\sigma(x)=\val_\sigma(y)$.
\item $x\ge0$ is the sequent $x^\pm\Rightarrow$, and $x\ne0$ is the sequent
$\Rightarrow x_0,\dots,x_{B-1}$.
\end{itemize}
A \emph{law} is a pair of finite lists of sequents, written $H_1,\dots,H_r\vdash S_1,\dots,S_t$.
It is \emph{derivable with depth $d$ and size $s$} if
$\PTK[d,s]\vdash_{\{H_1,\dots,H_r\}}S_j$ for every $j\le t$.
\leans{\mbox{\lean{Interface.canSeq, Interface.eqSeqs, Interface.nnSeq, Interface.nzSeq, Law}} \mbox{\lean{Law.Derivable}}}
\end{definition}

\begin{definition}[Templates]\label{sec04:templates}
For $m,B\ge0$ let $V_{m,B}$ be a set of $m(B+1)$ variables, the \emph{formal input bits}: a sign
bit and $B$ magnitude bits for each of $m$ inputs; the $t$-th \emph{formal input} is the
$B$-interface $x_t$ whose bits are these variables. \emph{Arithmetic templates} are four
families of interfaces,
\begin{align*}
 &\Add_B\ \text{of width }B+1, & &\Mul_B\ \text{of width }2B,\\
 &\Sum_{m,B}\ \text{of width }B+\lceil\log_2(m+1)\rceil, & &\Prod_{m,B}\ \text{of width }mB+1,
\end{align*}
the first two over $V_{2,B}$ and the last two over $V_{m,B}$. For $B$-interfaces
$X_1,\dots,X_m$ over a set $V$ we write $\Sum_m(X_1,\dots,X_m)$ for the interface over $V$
obtained from $\Sum_{m,B}$ by substituting the bits of $X_t$ for the bits of the $t$-th formal
input, and similarly $\Add(X_1,X_2)$, $\Mul(X_1,X_2)$ and $\Prod_m(X_1,\dots,X_m)$. For two
operands of different widths, $\Add$ and $\Mul$ are applied after padding both to the larger
width.
\leans{\mbox{\lean{ArithTemplates, ArithTemplates.addOf, ArithTemplates.mulOf}} \mbox{\lean{ArithTemplates.sumOf, ArithTemplates.prodOf}}}
\end{definition}

The widths are those that never overflow: for $\lvert a\rvert,\lvert b\rvert,\lvert
a_t\rvert<2^B$ one has $\lvert a+b\rvert<2^{B+1}$, $\lvert ab\rvert<2^{2B}$,
$\lvert\sum_{t\le m}a_t\rvert<2^{B+\lceil\log_2(m+1)\rceil}$ and
$\lvert\prod_{t\le m}a_t\rvert<2^{mB+1}$.

\begin{definition}[Arithmetic package]\label{def:arithpackage}
An \emph{arithmetic package} consists of arithmetic templates and two constants
$d_0,c_0\in\N$ such that the following holds for all $m\ge0$ and all $B'\ge B\ge1$, with
$s_B:=c_0B^{c_0}$ and $s_{m,B}:=c_0(m+B)^{c_0}$.
\begin{itemize}[leftmargin=*]
\item[\textup{(I0)}] \emph{Syntax.} $\Add_B$ and $\Mul_B$ have depth at most $d_0$ and size at
most $s_B$; $\Sum_{m,B}$ and $\Prod_{m,B}$ have depth at most $d_0$ and size at most $s_{m,B}$.
\item[\textup{(I1)}] \emph{Semantics.} Under every assignment $\sigma$ of the formal input
bits the four templates are canonical and
\begin{align*}
 \val_\sigma\Add_B&=\val_\sigma x_1+\val_\sigma x_2, &
 \val_\sigma\Mul_B&=\val_\sigma x_1\cdot\val_\sigma x_2,\\
 \val_\sigma\Sum_{m,B}&=\sum_{t\le m}\val_\sigma x_t, &
 \val_\sigma\Prod_{m,B}&=\prod_{t\le m}\val_\sigma x_t .
\end{align*}
\item[\textup{(I2)--(I4)}] \emph{Laws.} Each of the $22$ laws of Table~\ref{appA:table} in
Appendix~\ref{app:laws} is derivable with depth $d_0$ and with size $s_B$ for the laws on
$\Add$ and $\Mul$, $s_{m,B}$ for the laws on $\Sum_m$ and $\Prod_m$, $s_{m+1,B}$ for the two
recurrences, and with $B'$ in place of $B$ for the padding laws.
\end{itemize}
\leans{\mbox{\lean{ArithPackage}}}
\end{definition}

The laws are stated for the formal inputs and have the canonicality sequents of all their
inputs among the hypotheses. They are: the outputs are canonical, and the template of a larger
width applied to padded inputs gives the padded output (I2, eight laws); the axioms of a
commutative ring for $\Add$, $\Mul$, $\underline0$, $\underline1$, $\Neg$, and four laws of
order and integrality, namely $x\cdot x\ge0$, closure of nonnegative numbers under addition,
$x,y\ge0$ and $x+y=0$ imply $x=0$, and $x\ne0$ and $x\cdot y=0$ imply $y=0$ (I3, twelve laws);
and the recurrences
\begin{align*}
 \Sum_{m+1}(x_1,\dots,x_{m+1})&\deq\Add\bigl(\Sum_m(x_1,\dots,x_m),x_{m+1}\bigr),\\
 \Prod_{m+1}(x_1,\dots,x_{m+1})&\deq\Mul\bigl(\Prod_m(x_1,\dots,x_m),x_{m+1}\bigr)
\end{align*}
(I4, two laws). Nothing else is required. In particular reflexivity, symmetry and transitivity
of $\deq$ and the congruence of the operations are not part of the package; they are instances
of cut and of Lemma~\ref{sec03:congr}. A law is used at arbitrary operands by substitution:

\begin{lemma}[Instances of a law]\label{sec04:instance}
Let a law of an arithmetic package on $m$ formal inputs of width $B$ be derivable with depth
$d_0$ and size $s$, and let $S$ be one of its conclusions. Let $X_1,\dots,X_m$ be $B$-interfaces
over $V$ of size at most $M$ and depth at most $e$, where $M\ge1$, and let $\theta$ be the
substitution of their bits for the formal input bits. Then
$\PTK[d_0+e,\ s\cdot M]\vdash_{\Hyp\theta}S\theta$, where $\Hyp$ is the set of the hypotheses of
the law; the hypotheses $\Can(x_t)\theta$ are the sequents $\Can(X_t)$.
\leans{\mbox{\lean{Law.Derivable.subst}}}
\end{lemma}

\begin{proof}
This is Lemma~\ref{sec03:subst}.
\end{proof}

\begin{theorem}[Existence of an arithmetic package]\label{thm:arithpackage}
There is an arithmetic package with $d_0=250$. Its templates have depth at most $34$; more
precisely $\Add_B$, $\Mul_B$, $\Sum_{m,B}$ and $\Prod_{m,B}$ have depth at most $19$, $15$,
$23$ and $34$, and sizes at most
\[
 1830\,(B+2)^5,\qquad 6539\,(B+1)^7,\qquad 15150\,(m+1)^4(m+B+1)^5,\qquad c\,(m+B)^{36}
\]
for an explicit constant $c$ and $B\ge1$.
\leans{\mbox{\lean{ArithImpl.arithPackage, ArithImpl.arithPackage_templates}} \mbox{\lean{ArithImpl.depth_addTemplate_le, ArithImpl.depth_mulTemplate_le}} \mbox{\lean{ArithImpl.depth_sumTemplate_le, ArithImpl.depth_prodTemplate_le}} \mbox{\lean{ArithImpl.size_prodTemplate_le_pow}}}
\end{theorem}

Bounded-depth threshold formulas for these four operations are classical, and so is the fact
that their basic properties have short threshold-Frege proofs: the route through the theory
$VTC^0$ and its propositional translation \cite{cooknguyen,nguyencookjournal,jerabek} gives such
proofs, and Bonet, Pitassi and Raz \cite[Sections 3 and 7]{bpr} construct them directly,
including iterated multiplication by Chinese remaindering with hardwired data. We need the
exact list of Definition~\ref{def:arithpackage} for one fixed choice of formulas, with all
bounds for all widths, and therefore give a self-contained construction, which follows the
direct route. The rest of this section describes the templates
(Section~\ref{sec04:construction}) and the derivations of the laws
(Section~\ref{sec04:derivations}). The verification of (I0) and (I1) is a matter of counting
and of elementary number theory. The derivations of the $22$ laws are long, more than one hundred
auxiliary laws in total, and all of the same nature. We describe the two devices that they use
and, for each operation, the chain of auxiliary laws. This description is not a complete
proof: the individual derivations, with their bounds on depth and size, are carried out in the
formal development (Section~\ref{sec:formal}), where they take more than $40{,}000$ lines, and we
do not reproduce them.

\subsection{The templates}\label{sec04:construction}

\emph{Unsigned numbers.} An unsigned number is a \emph{bit sequence} $X=(X_0,X_1,\dots)$ of
formulas, without a width; the value of its first $n$ bits is
$\val^n_\sigma(X):=\sum_{i<n}2^i\sigma(X_i)$, and statements about the first $n$ bits are
statements modulo $2^n$. For three formulas let
$a\oplus b\oplus c:=(\Thr_1(a,b,c)\wedge\neg\Thr_2(a,b,c))\vee\Thr_3(a,b,c)$. Addition is
carry-lookahead:
\[
 c_i(X,Y):=\bigvee_{j<i}\Bigl(X_j\wedge Y_j\wedge\bigwedge_{j<k<i}(X_k\vee Y_k)\Bigr),\qquad
 (X+Y)_i:=X_i\oplus Y_i\oplus c_i(X,Y),
\]
where $c_i$ is the carry into position $i$. The borrow into position $i$ of $X-Y$ is
$b_i(X,Y):=c_i(\neg X,Y)$ with $\neg X$ the bitwise negation, the difference is
$(X-Y)_i:=X_i\oplus Y_i\oplus b_i(X,Y)$, and the comparison of the first $n$ bits is
$X<_nY:=b_n(X,Y)$.

\emph{Addition.} For an interface $x$ let $x^+$ and $x^-$ be the bit sequences
$\neg x^\pm\wedge x_i$ and $x^\pm\wedge x_i$ (and $\bot$ above the width), so that
$\val_\sigma(x)=\val_\sigma(x^+)-\val_\sigma(x^-)$ under every assignment. For bit sequences
$P,N$ the \emph{normal form} $\mathrm{nf}_W(P,N)$ of the difference $P-N$ is the $W$-interface
with the sign bit $P<_WN$ and the magnitude bits
$\bigl((P<_WN)\wedge(N-P)_i\bigr)\vee\bigl(\neg(P<_WN)\wedge(P-N)_i\bigr)$. It is canonical for
all $P,N$ and has the value $P-N$ when $P,N<2^W$. We put
\[
 \Add(x,y):=\mathrm{nf}_{B+1}\bigl(x^++y^+,\ x^-+y^-\bigr):
\]
the positive and the negative parts are added separately and the result is normalized. No case
distinction on the signs occurs in the formulas.

\emph{Iterated addition.} The threshold connective gives the number of true formulas of a list
$\mathbf A$ of length $h$ in unary. Its \emph{tally} writes this number in binary: bit $k$
is
\[
 \mathrm{tb}_k(\mathbf A):=\bigvee_{q\ \mathrm{odd},\ q2^k\le h}
 \Bigl(\Thr_{q2^k}(\mathbf A)\wedge\neg\Thr_{(q+1)2^k}(\mathbf A)\Bigr).
\]
A number is counted with weights by repeating formulas: in the \emph{weighted block} of the
bits $X_a,\dots,X_{a+b-1}$ the bit $X_{a+j}$ is repeated $2^j$ times, so that the number of true
formulas of this list is the value of the block. To add $m\le2^b$ bit sequences, cut the
positions into the blocks $[qb,(q+1)b)$. The sum $T_q$ of the values of the blocks number $q$
of the $m$ numbers is the number of true formulas of the concatenation of their weighted
blocks; it is below $2^{2b}$, so its tally fits into the window $[qb,qb+2b)$. The windows of
the even blocks are pairwise disjoint, and so are those of the odd blocks. Hence the two bit
sequences $E$ and $O$ that hold the tallies of the $T_q$ for even and for odd $q$ in their
windows are well defined, $\sum_tX^{(t)}=E+O$, and the unsigned iterated sum is defined as this
one carry-lookahead addition. The template is
\[
 \Sum_m(x_1,\dots,x_m):=\mathrm{nf}_{B+\lceil\log_2(m+1)\rceil}
 \Bigl(\sum_tx_t^+,\ \sum_tx_t^-\Bigr)
\]
with the unsigned iterated sums at the block length $b=\max(1,\lceil\log_2m\rceil)$.

\emph{Multiplication.} The unsigned product $X\cdot_BY$ of the first $B$ bits of $X$ with $Y$ is
the unsigned iterated sum of the $B$ partial products $X_j2^jY$, where $X_j2^jY$ is the bit
sequence with the formula $X_j\wedge Y_{i-j}$ at the positions $i\ge j$ and $\bot$ below. The
template $\Mul(x,y)$ is in sign and magnitude form: its magnitude bits are the first $2B$ bits
$m_i$ of the product of the magnitudes, and its sign bit is
$\bigl((x^\pm\wedge\neg y^\pm)\vee(\neg x^\pm\wedge y^\pm)\bigr)\wedge\bigvee_{i<2B}m_i$.

\emph{Iterated multiplication.} We use Chinese remaindering in the form of Beame, Cook and
Hoover \cite{bch}, following the proof-theoretic treatment of Bonet,
Pitassi and Raz \cite[\S3.4]{bpr}. Hesse, Allender and Barrington give uniform
constant-depth threshold circuits for division and iterated multiplication
\cite{hab}. Here we also need short $\PTK$ derivations of the integer laws
for the chosen formulas. All number-theoretic data are written into them as constants. For $N$ bits the \emph{basis} is the list $q_1<\dots<q_t$ of all
primes up to $P(N)$, the least number such that the product $Q$ of these primes exceeds $2^N$;
one has $P(N)\le4N+290$. For every prime $q$ of the basis we fix the least primitive root and
the table $\operatorname{dlog}_q$ of discrete logarithms. A number below a small bound $k$ is
never written in binary in this construction: it is given by an \emph{indicator family}
$\rho_0,\dots,\rho_{k-1}$ of formulas of which exactly one is true, and a table is applied to
it by a disjunction. All moduli in this construction are positive: they are the primes of
the basis, their predecessors $q-1$ (for the logarithms) and the product $Q$; every statement
about residues below is made for a modulus $q\ge1$.
\begin{itemize}[leftmargin=*]
\item \emph{Residues.} Since $z\equiv\sum_{k<W}(2^k\bmod q)z_k\pmod q$, the residue of the
first $W$ bits of $X$ modulo $q$ is found by counting: in the list $\mathrm{ml}_q(X;W)$ the bit
$X_k$ is repeated $2^k\bmod q$ times, so that the list has at most $W(q-1)$ formulas
\lean{ArithImpl.modList}, and the indicator of the residue $r$ is the disjunction
of the exact counts $C_v(\mathrm{ml}_q(X;W))$ over all $v\equiv r\pmod q$.
\item \emph{The product modulo $q$.} Given the residue indicators of $m$ factors, the
\emph{zero flag} says that some residue is $0$. For each factor take the $q-2$ formulas
``$\operatorname{dlog}_q$ of the residue is at least $a$'', $a=1,\dots,q-2$, each a disjunction
of indicators; the number of true formulas of the concatenation of these lists is the sum of
the logarithms. The indicator of the residue $r\ne0$ of the product is ``the zero flag is
false, and this number is congruent to $\operatorname{dlog}_q(r)$ modulo $q-1$'', again a
disjunction of exact counts, and the indicator of the residue $0$ is the zero flag.
\item \emph{Reconstruction.} Let $u_q:=(Q/q)\cdot((Q/q)^{q-2}\bmod q)$, so that
$u_q\equiv1\pmod q$ and $u_q\equiv0$ modulo the other primes of the basis. From the indicator
of the residue $r_q$ select the constant $u_qr_q\bmod Q$ (bit $i$ is the disjunction of the
indicators of the residues $r$ for which $u_qr\bmod Q$ has the binary digit $1$ at position
$i$), and let $R$ be the unsigned iterated sum of the $t$ selected constants, so that $R<tQ$.
The quotient $\lfloor R/Q\rfloor$ is given by the indicator family
``$iQ\le R<(i+1)Q$'', defined by comparisons with constants, and bit $j$ of $R\bmod Q$ is the
disjunction over $i$ of this indicator in conjunction with $(R-iQ)_j$.
\end{itemize}
The magnitude of $\Prod_m(x_1,\dots,x_m)$ consists of the first $mB+1$ bits of the
reconstruction, over the basis for $N=mB+1$ bits, of the residues of the product of the
magnitudes. Its sign bit says that the number of true sign bits is odd (bit $0$ of their tally)
and that the magnitude is not zero.

\medskip
Every construction step adds a constant number of levels of connectives, which gives (I0); the
depths and sizes of Theorem~\ref{thm:arithpackage} are obtained by counting. (I1) is proved
for all assignments by the corresponding facts about natural numbers: the correctness of
carry-lookahead addition and of counting in blocks, the Chinese remainder theorem, the
existence of primitive roots modulo primes, and the bound $2^N<\prod_{p\le4N+290}p$.

\subsection{Deriving the laws}\label{sec04:derivations}

All derivations use two devices.

\emph{Local steps by truth tables.} Call a law \emph{valid} if every assignment that makes its
hypotheses true makes its conclusions true. A valid law of size $L$ on $q$ variables is
derivable with depth at most its own depth plus $2$ and size $2^q\cdot2866\,(L+q+1)^6$: write
each hypothesis sequent as one formula, apply Lemma~\ref{lem:smalltaut} to the conclusion with
these formulas in the antecedent, and cut. This is applied only to laws on a bounded number of
atoms, for which it gives a constant, and never to a statement on $n$-bit numbers. The atoms
are then replaced by the actual formulas by Lemma~\ref{sec03:subst}, and the hypotheses of the
instance are discharged by chaining.

\emph{Unrolled inductions.} An induction over the bit positions, over the entries of a list or
over the primes of the basis is carried out inside one derivation: its invariants
$\mathrm{Inv}_0,\dots,\mathrm{Inv}_n$ are finite lists of sequents, and the sequents of
$\mathrm{Inv}_{i+1}$ are derived from the lines $\mathrm{Inv}_0,\dots,\mathrm{Inv}_i$. If each
step has size at most $t$ and each invariant at most $h$ sequents, the size is at most
$nht$ plus the size of the base. Chaining the steps as separate derivations would double
the size at every step.

\emph{Addition.} We first derive the \emph{carry recurrence}
$c_{i+1}(X,Y)\Leftrightarrow\Thr_2(X_i,Y_i,c_i(X,Y))$ from the lookahead formula using the rules for disjunctions and conjunctions. Every other statement about
addition sees the carries through this recurrence only. For example, commutativity
$X+Y\equiv Y+X$ on the first $n$ bits has the invariant $c_i(X,Y)\Leftrightarrow c_i(Y,X)$; its
step is the valid law on six atoms
\[
 u\Leftrightarrow\Thr_2(a,b,c),\quad u'\Leftrightarrow\Thr_2(b,a,c'),\quad
 c\Leftrightarrow c'\ \vdash\ u\Leftrightarrow u',
\]
instantiated at $a=X_i$, $b=Y_i$ and the four carries, and the equivalence of the sum bits
follows from the invariant by a law on four atoms. Associativity, the laws of zero, of
subtraction ($(X-Y)+Y\equiv X$ together with the carry of this addition) and of the comparison
are proved in the same way. The signed laws are reduced to these. Say that an interface $w$
\emph{represents} a pair $(P,N)$ of bit sequences modulo $2^n$ if $w^++N\equiv w^-+P$, and that
two pairs are \emph{equivalent} if $P+N'\equiv P'+N$. Then $\mathrm{nf}_W(P,N)$ represents
$(P,N)$ and is canonical; equivalence is transitive and compatible with addition; and two
canonical interfaces that represent equivalent pairs agree bit by bit. Each of the eight laws
of the package about $\Add$ is one unsigned identity between pairs, combined with these three
facts.

\emph{Iterated addition.} For a list $\mathbf A$ of length $h$ the sequent
$\Rightarrow C_0(\mathbf A),\dots,C_h(\mathbf A)$ is derivable. In the case $C_v(\mathbf A)$
every $\Thr_u(\mathbf A)$ is proved or refuted by monotonicity
(Lemma~\ref{sec03:threshold}(i)), hence every disjunct of every tally bit, and the tally is
bitwise equal to the constant $v$. With the concatenation rules
(Lemma~\ref{sec03:threshold}(iv)) this gives the law that the tally of a concatenation is the
sum of the tallies, by a flat case distinction over the pairs of counts. From it one obtains,
by unrolled inductions over the windows and over the numbers, the unsigned recurrence
$\sum(X,\mathbf X)\equiv\sum(\mathbf X)+X$, the independence of the block length, and the bound
that the sum of $m$ numbers below $2^B$ has no true bit from position
$B+\lceil\log_2(m+1)\rceil$ on. The signed laws follow as for addition.

\emph{Multiplication.} From the recurrence one derives, by unrolled inductions over lists, the
laws of unsigned iterated sums: congruence, homogeneity
($a2^j\sum_kZ^{(k)}\equiv\sum_ka2^jZ^{(k)}$) and the interchange of two summations. They give
the law of left commutativity
\[
 X\cdot(Z\cdot Y)\equiv Z\cdot(X\cdot Y),
\]
since both sides are the double sum of the bit sequences $X_j2^j(Z_k2^kY)$ and
$Z_k2^k(X_j2^jY)$, which agree bit by bit. Commutativity follows from it with $Y\equiv Y\cdot1$,
associativity from commutativity and left commutativity, and distributivity from the
interchange. The laws for signs are propositional statements on two or three sign bits, and
the absence of zero divisors is derived for magnitudes from the partial products.

\emph{Iterated multiplication.} Here every law is derived at the level of residues. First, the
list $\mathrm{ml}_q(X;W+1)$ is the list $\mathrm{ml}_q(X;W)$ with copies of $X_W$ in front, and
all statements about residue indicators (exactly one is true, compatibility with addition and
with the partial products of multiplication) follow from this prefix recurrence by unrolled
inductions over the bit positions whose invariants consist of $q$ or $q^2$ sequents. Second,
the residue indicators of the product of a list of factors satisfy the recurrence ``the residue
of the product with one more factor is the product of the residues''; it is derived by a flat
case distinction over the residue of the new factor, the exact count of the list of logarithms
and the zero flag, since in each case every formula of the construction is decided, and the
consistency of the cases is the identity
$\operatorname{dlog}_q(ab)\equiv\operatorname{dlog}_q(a)+\operatorname{dlog}_q(b)\pmod{q-1}$.
Third, \emph{a number below $Q$ is the reconstruction of its own residues}; this injectivity
law is derived by linearity over the bits of the number, and it is the only place where the
modulus $Q$ enters. The recurrence (I4) for $\Prod$ now follows: both sides are below $Q$ and
have, for every prime of the basis, the same residue indicators, so both are bitwise equal to
the same reconstruction. No division formula and no induction over partial moduli is needed.
The padding law compares the constructions over two bases in the same way, and the law for the
sign is the recurrence of the parity of a tally.

\medskip
In the formal development the laws about $\Add$ are derived with depth at most $80$, those
about $\Sum$ with depth at most $100$, those about $\Mul$ with depth at most $120$ and those
about $\Prod$ with depth at most $250$, all with polynomial size; the constant $d_0=250$ of the
package is the largest of these four bounds, which were fixed as margins before the
derivations were written. The constant $c_0$ exists by the formal proof and is not written
out. This completes our account of Theorem~\ref{thm:arithpackage}: the templates and the
statements (I0) and (I1) are as described in Section~\ref{sec04:construction}, and for the
laws (I2) to (I4) the formal development is the proof.
(These four bounds are the definitions \texttt{addD\textsubscript{0}},
\texttt{sumD\textsubscript{0}}, \texttt{mulD\textsubscript{0}} and
\texttt{prodD\textsubscript{0}} of the namespace \texttt{ArithImpl} of the library.)

%% file: sec05-cert.tex
\section{A calculus of certified arithmetic}\label{sec:cert}

The identities of Sections~\ref{sec:kernel} to~\ref{sec:lift} are identities between integer
expressions: sums and products of entries of explicit tables. To turn their proofs into $\PTK$
derivations one could translate each proof separately; instead we define one intermediate
calculus whose lines are equalities between integer expressions, show once that its derivations
compile into $\PTK$ derivations of constant depth and polynomial size
(Theorem~\ref{lem:arith}), and in Section~\ref{sec:network} write every proof in this
calculus. The calculus is small: $24$ axiom schemes, cut, and the reuse of derived lines. Its
cost measure charges the total size of the expressions that are written down, and $2^q$ for
every verification by a truth table on $q$ variables. A semantically valid identity is \emph{not} an axiom, unless it lives on few variables.

\subsection{Expressions}

\begin{definition}[Integer expressions]\label{sec05:expr}
Let $V$ be a set of Boolean variables. The \emph{integer expressions} over $V$ are the trees
built from the constants $\underline c$, $c\in\Z$, and the \emph{table terms}
$\Tab_f(x_1,\dots,x_q)$, where $x_1,\dots,x_q$ is a list of variables and
$f\colon\bits^q\to\Z$ an arbitrary table, by negation $-a$, binary sum $a+b$, binary product
$a\cdot b$, and the iterated sum $\sum(e_1,\dots,e_m)$ and iterated product
$\prod(e_1,\dots,e_m)$ of a finite list ($m\ge0$). The value $\eval_\sigma(e)\in\Z$ under an
assignment $\sigma$ is defined in the obvious way, with
$\eval_\sigma(\Tab_f(x_1,\dots,x_q))=f(\sigma(x_1),\dots,\sigma(x_q))$. The \emph{bit} of a
variable $v$ is the table term of the identity table on $v$, with value $\sigma(v)$.

Let $\blen(k)$ be the number of binary digits of $k\in\N$, and $w(f):=\max_a\blen(\lvert
f(a)\rvert)$ for a table $f$. The \emph{width} $w(e)\ge1$, the \emph{size} $\size e\ge1$ and
the \emph{operation depth} $\od(e)$ of an expression are defined by recursion:
\begin{center}
\renewcommand{\arraystretch}{1.15}
\begin{tabular}{@{}llll@{}}
\toprule
$e$ & $w(e)$ & $\size e$ & $\od(e)$\\
\midrule
$\underline c$ & $\max(1,\blen(\lvert c\rvert))$ & $\blen(\lvert c\rvert)+2$ & $0$\\
$\Tab_f(x_1,\dots,x_q)$ & $\max(1,w(f))$ & $2^q\,(w(f)+2)$ & $0$\\
$-a$ & $w(a)$ & $\size a+1$ & $\od(a)+1$\\
$a+b$ & $\max(w(a),w(b))+1$ & $\size a+\size b+1$ & $\max(\od(a),\od(b))+1$\\
$a\cdot b$ & $2\max(w(a),w(b))$ & $\size a+\size b+1$ & $\max(\od(a),\od(b))+1$\\
$\sum(e_1,\dots,e_m)$ & $B+\lceil\log_2(m+1)\rceil$ & $1+\sum_i\size{e_i}$ &
 $1+\max_i\od(e_i)$\\
$\prod(e_1,\dots,e_m)$ & $mB+1$ & $1+\sum_i\size{e_i}$ & $1+\max_i\od(e_i)$\\
\bottomrule
\end{tabular}
\end{center}
where $B:=\max(1,\max_iw(e_i))$ in the last two lines.
\leans{\mbox{\lean{Cert.Expr, Cert.Expr.eval, Cert.Expr.width, Cert.Expr.size, Cert.Expr.opDepth}}}
\end{definition}

A table term on $q$ variables is charged all its $2^q$ entries. The widths are the output
widths of the templates of Definition~\ref{sec04:templates}, and they are chosen so that
nothing ever overflows:

\begin{lemma}[Widths]\label{sec05:width}
For every expression $e$ and every assignment $\sigma$: $\lvert\eval_\sigma(e)\rvert<2^{w(e)}$.
Moreover $w(e)\le\size e^{\,\od(e)+1}$.
\leans{\mbox{\lean{Cert.Expr.natAbs_eval_lt, Cert.Expr.width_le_size_pow}}}
\end{lemma}

\begin{proof}
Both statements follow by induction on $e$. For the first, the cases are the inequalities
stated after Definition~\ref{sec04:templates}. For the second, a sum or product of $m$
expressions has $m\le\size e$, and the common width $B$ of its entries is at most
$\size e^{\,\od(e)}$ by the induction hypothesis, so $mB+1\le\size e^{\,\od(e)+1}$.
\end{proof}

So in a derivation of bounded operation depth all numbers have polynomially many bits in the
size of the expressions, and no side condition on magnitudes is needed.

\subsection{Judgements, axioms and derivations}

\begin{definition}[Judgements]\label{sec05:judgement}
An \emph{atom} is a \emph{literal} $v=b$ with $v\in V$ and $b\in\bits$, an \emph{equality}
$a=b$ of two expressions, or a statement $0\le a$. A \emph{judgement} $\Gamma\Rightarrow\Delta$
is a pair of finite lists of atoms. It \emph{holds} under $\sigma$ if some atom of $\Gamma$
fails or some atom of $\Delta$ holds under $\sigma$, and it is \emph{valid} if it holds under
every assignment. The size of an atom is $1$ for a literal, $\size a+\size b+1$ for $a=b$ and
$\size a+1$ for $0\le a$; the \emph{weight} $\wt(J)$ of a judgement is $1$ plus the sizes of
its atoms, and its operation depth $\od(J)$ is the largest operation depth of an expression in
it.
\leans{\mbox{\lean{Cert.Atom, Cert.Judgement, Cert.Judgement.Valid, Cert.Judgement.weight}}}
\end{definition}

An identity under Boolean side conditions, such as ``$a=b$ whenever the variables of a block
have given values'', is a judgement with the literals of the side conditions in $\Gamma$.

\begin{table}[t]
\centering
\renewcommand{\arraystretch}{1.2}
\small
\begin{tabular}{@{}lp{.80\linewidth}@{}}
\toprule
\textup{(TT)} & every \emph{valid} judgement $\Gamma\Rightarrow\Delta$ all of whose variables
 belong to a given list $X$ of variables\\
\textup{(E)} & $\Rightarrow a=a$;\quad $a=b\Rightarrow b=a$;\quad $a=b,\ b=c\Rightarrow a=c$;
 \quad $a=a'\Rightarrow-a=-a'$;\quad $a=a',\ b=b'\Rightarrow a+b=a'+b'$;\quad
 $a=a',\ b=b'\Rightarrow a\cdot b=a'\cdot b'$;\quad
 $e_1=e_1',\dots,e_m=e_m'\Rightarrow\sum(e_1,\dots,e_m)=\sum(e_1',\dots,e_m')$, and the same
 for $\prod$;\quad $a=b,\ 0\le a\Rightarrow0\le b$\\
\textup{(R)} & $\Rightarrow a+b=b+a$;\quad $\Rightarrow(a+b)+c=a+(b+c)$;\quad
 $\Rightarrow a+\underline0=a$;\quad $\Rightarrow a+(-a)=\underline0$;\quad
 $\Rightarrow a\cdot b=b\cdot a$;\quad $\Rightarrow(a\cdot b)\cdot c=a\cdot(b\cdot c)$;\quad
 $\Rightarrow a\cdot\underline1=a$;\quad $\Rightarrow a\cdot(b+c)=a\cdot b+a\cdot c$\\
\textup{(I)} & $\Rightarrow\sum(e_1,\dots,e_m,e)=\sum(e_1,\dots,e_m)+e$;\quad
 $\Rightarrow\prod(e_1,\dots,e_m,e)=\prod(e_1,\dots,e_m)\cdot e$\\
\textup{(O)} & $\Rightarrow0\le a\cdot a$;\quad $0\le a,\ 0\le b\Rightarrow0\le a+b$;\quad
 $0\le a,\ 0\le b,\ a+b=\underline0\Rightarrow a=\underline0$;\quad
 $a\cdot b=\underline0\Rightarrow a=\underline0,\ b=\underline0$\\
\bottomrule
\end{tabular}
\caption{The $24$ axiom schemes of the certified calculus: truth tables \textup{(TT)}, equality
\textup{(E)}, commutative ring \textup{(R)}, recurrences \textup{(I)}, order and integrality
\textup{(O)}. Here $a,a',b,b',c,e,e_i,e_i'$ are arbitrary expressions.}
\label{sec05:axioms}
\end{table}

\begin{definition}[Certified derivations]\label{sec05:derives}
The \emph{axioms} are the instances of the schemes of Table~\ref{sec05:axioms}. The
\emph{cost} of an axiom is the weight of its judgement, except for an axiom \textup{(TT)} with
a list $X$ of $q$ variables, whose cost is $2^q$ times the weight of its judgement. For a set
$\Hyp$ of judgements, the relation
\[
 \Cert[c,s]\vdash_\Hyp J
\]
(``$J$ has a certified derivation from $\Hyp$ of operation depth at most $c$ and cost at most
$s$'') is the least relation with the following closure properties, in which every judgement
that is mentioned is required to have operation depth at most $c$.
\begin{itemize}[leftmargin=*]
\item \emph{Hypothesis and axiom:} $\Cert[c,\wt(J)]\vdash_\Hyp J$ for $J\in\Hyp$, and
$\Cert[c,s]\vdash_\Hyp J$ for an axiom with judgement $J$ and cost $s$.
\item \emph{Structural rule:} if $\Cert[c,s]\vdash_\Hyp\Gamma\Rightarrow\Delta$,
$\Gamma\subseteq\Gamma'$ and $\Delta\subseteq\Delta'$, then
$\Cert[c,\ s+\wt(\Gamma'\Rightarrow\Delta')]\vdash_\Hyp\Gamma'\Rightarrow\Delta'$.
\item \emph{Cut:} if $\Cert[c,s_1]\vdash_\Hyp\Gamma\Rightarrow P,\Delta$ and
$\Cert[c,s_2]\vdash_\Hyp P,\Gamma\Rightarrow\Delta$ for an atom $P$, then
$\Cert[c,\ s_1+s_2+\wt(\Gamma\Rightarrow\Delta)]\vdash_\Hyp\Gamma\Rightarrow\Delta$.
\item \emph{Chain:} if $\Cert[c,s_1]\vdash_\Hyp J_1$ and
$\Cert[c,s_2]\vdash_{\Hyp\cup\{J_1\}}J_2$, then $\Cert[c,s_1+s_2]\vdash_\Hyp J_2$.
\item \emph{Monotonicity} in $c$ and in $s$.
\end{itemize}
\leans{\mbox{\lean{Cert.Axiom, Cert.Axiom.cost, Cert.Derives}}}
\end{definition}

The chain rule is the reuse of a derived line: $J_1$ is derived once and may then be used as a
hypothesis any number of times, each use costing the weight of $J_1$. The parameter $c$ bounds
the operation depth of \emph{every} expression that occurs in the derivation.

\begin{theorem}[Soundness of the certified calculus]\label{sec05:sound}
If $\Cert[c,s]\vdash_\Hyp J$ and every judgement of $\Hyp$ holds under an assignment $\sigma$,
then $J$ holds under $\sigma$. In particular a judgement derived without hypotheses is valid.
\leans{\mbox{\lean{Cert.Derives.sound}}}
\end{theorem}

\begin{proof}
Every axiom is valid: \textup{(TT)} by its side condition, \textup{(E)} because equality of
values is a congruence, \textup{(R)} and \textup{(I)} because $\Z$ is a commutative ring and
finite sums and products satisfy the recurrences, \textup{(O)} because $\Z$ is an ordered
integral domain. The rules preserve the property of holding under $\sigma$, and the claim
follows by induction on the derivation.
\end{proof}

\subsection{Derived rules}

The usual equational reasoning is available with linear overhead: reflexivity, symmetry,
transitivity and the congruences in an arbitrary context $\Gamma$, modus ponens for a derived
judgement, and cuts of lists of atoms. We record the rules that the later sections use by
name.

\begin{proposition}[Derived rules]\label{sec05:derived}
Let $\Hyp$ be a set of judgements and $c\in\N$.
\begin{enumerate}[label=\textup{(\roman*)},leftmargin=*]
\item \emph{(Truth-table equality.)} If the variables of $a$ and $b$ lie in a list of $q$
variables, $\eval_\sigma(a)=\eval_\sigma(b)$ for all $\sigma$ and $\od(a),\od(b)\le c$, then
$\Cert[c,\ 2^q(\size a+\size b+2)]\vdash\ \Rightarrow a=b$.
\item \emph{(Case distinction on a bit.)} If $\Cert[c,s_1]\vdash_\Hyp(v=1),\Gamma\Rightarrow\Delta$
and $\Cert[c,s_0]\vdash_\Hyp(v=0),\Gamma\Rightarrow\Delta$, then
$\Cert[c,\ s_1+s_0+4\wt(\Gamma\Rightarrow\Delta)+12]\vdash_\Hyp\Gamma\Rightarrow\Delta$.
\item \emph{(Rectangular distributivity.)} Let $a_1,\dots,a_m$ and $b_1,\dots,b_n$ be
expressions of operation depth at most $d$, where $d+5\le c$, and let $N:=\size L+\size R$ for the
expressions $L$, $R$ below. Then
\begin{gather*}
 \Cert\bigl[c,\ 20000\,(m+1)(n+1)N\bigr]\vdash\ \Rightarrow L=R,\qquad\text{where}\\
 L:=\textstyle\sum(a_1,\dots,a_m)\cdot\sum(b_1,\dots,b_n),\qquad
 R:=\sum\bigl(\sum(a_i\cdot b_1,\dots,a_i\cdot b_n)\bigr)_{i\le m}.
\end{gather*}
\item \emph{(Cancellation of a nonzero constant.)} Let $k\ne0$ be an integer. If
$\Cert[c,s]\vdash_\Hyp\Gamma\Rightarrow\underline k\cdot a=\underline0$, then
$\Cert[c,\ s+12(\size a+\size{\underline k})+8\size\Gamma+72]\vdash_\Hyp
\Gamma\Rightarrow a=\underline0$, where $\size\Gamma$ is the total size of the atoms of
$\Gamma$.
\item \emph{(Vanishing sum of squares.)} Let $g_1,\dots,g_m$ be expressions of operation depth
at most $d$, where $d+3\le c$, and let $W\ge\sum_i\size{g_i\cdot g_i}+4$. If
$\Cert[c,s]\vdash_\Hyp\ \Rightarrow\sum(g_1\cdot g_1,\dots,g_m\cdot g_m)=\underline0$, then
$\Cert[c,\ s+500(m+1)^2W]\vdash_\Hyp\ \Rightarrow g_j=\underline0$ for every $j\le m$.
\item \emph{(Renaming.)} Let $\theta\colon V\to V'$ be an arbitrary map of variables, and
write $J\theta$ for the judgement $J$ with $\theta$ applied to all variables. If
$\Cert[c,s]\vdash_\Hyp J$, then $\Cert[c,s]\vdash_{\Hyp\theta}J\theta$, with the same operation
depth and the same cost.
\end{enumerate}
\leans{\mbox{\lean{Cert.Derives.tt_eq, Cert.Derives.cases_lit, Cert.Example.sum_mul_sum}} \mbox{\lean{Cert.Derives.eq_zero_of_const_mul, Cert.Example.eq_zero_of_sum_sq}} \mbox{\lean{Cert.Derives.rename}}}
\end{proposition}

\begin{proof}
(i) is one axiom \textup{(TT)}. For (ii), the judgement $\Rightarrow(v=1),(v=0)$ is an axiom
\textup{(TT)} on one variable; cut twice.

(iii) We first note two consequences of the ring axioms. From $x+x=x$ one derives
$x=\underline0$, by $x=x+\underline0=x+(x+(-x))=(x+x)+(-x)=x+(-x)=\underline0$; and hence
$a\cdot\underline0=\underline0$, since $a\cdot\underline0+a\cdot\underline0
=a\cdot(\underline0+\underline0)=a\cdot\underline0$. Scalar distributivity
$a\cdot\sum(b_1,\dots,b_n)=\sum(a\cdot b_1,\dots,a\cdot b_n)$ is derived for all prefixes of
the list in turn: the step from $j$ to $j+1$ entries uses the recurrence \textup{(I)} on both
sides, the distributive law and congruence, and the base is $a\cdot\sum()=\sum()$, which
follows from $\sum()=\underline0$ (an axiom \textup{(TT)} on no variables) and
$a\cdot\underline0=\underline0$. For every prefix the two sides are written with the original
entries $b_i$, so the operation depth of the expressions does not grow with $n$; the
derivations for the prefixes are joined by the chain rule. The identity of (iii) follows by
the same argument for the left factor, with commutativity, and by scalar distributivity in
every entry together with the congruence of iterated sums.

(iv) The axiom on zero divisors and a cut give
$\Gamma\Rightarrow\underline k=\underline0,\ a=\underline0$. The judgement
$\underline k=\underline0\Rightarrow$ is valid and has no variables, so it is an axiom
\textup{(TT)} of cost equal to its weight; cut.

(v) Let $S$ be the sum of the first $m-1$ squares. By \textup{(I)} the given sum equals
$S+g_m\cdot g_m$. Every sum of squares is nonnegative, by \textup{(I)}, the axioms
$0\le g\cdot g$ and the closure of nonnegativity under addition, along the prefixes. The third
axiom of \textup{(O)}, applied in both orders of the summands, gives $S=\underline0$ and
$g_m\cdot g_m=\underline0$, and the axiom on zero divisors with both factors equal gives
$g_m=\underline0$. Repeating the argument with $S$ gives the statement for the other entries.

(vi) Induction on the derivation. An instance of an axiom scheme is mapped to an instance of
the same scheme with the same weight; for \textup{(TT)}, the renamed judgement is valid,
because $\sigma\circ\theta$ is an assignment of $V$ for every assignment $\sigma$ of $V'$, and
its variables lie in the image of the list $X$, which has the same length, so the cost is the
same. The rules commute with the renaming.
\end{proof}

Rule (v) is the integer positivity principle: from the vanishing of
an aggregate that has been written as a sum of squares one obtains the vanishing of each term.
Rule (vi) allows several variables of a derivation to be identified afterwards; it is used in
Section~\ref{sec:network} to pass from the endpoint variables of a network to the variables
of a CNF.

\subsection{Compilation into \texorpdfstring{$\PTK$}{PTK}}

Fix arithmetic templates. Every expression is translated into an interface of its own width,
and every judgement into a sequent.

\begin{definition}[Encoding]\label{sec05:enc}
The \emph{encoding} $\enc e$ of an expression is the $w(e)$-interface defined by recursion:
$\enc{\underline c}$ is the constant $\underline c$ of Definition~\ref{sec04:interface};
the bits of $\enc{\Tab_f(x_1,\dots,x_q)}$ are the disjunctions, over the assignments
$a\in\bits^q$ at which the table has the bit in question, of the conjunctions of the literals
$(x_i,a_i)$; and
\begin{gather*}
 \enc{-a}:=\Neg(\enc a),\qquad \enc{a+b}:=\Add(\enc a,\enc b),\qquad
 \enc{a\cdot b}:=\Mul(\enc a,\enc b),\\
 \enc{\textstyle\sum(e_1,\dots,e_m)}:=\Sum_m\bigl(\pad_B\enc{e_1},\dots,\pad_B\enc{e_m}\bigr),
\end{gather*}
and similarly for $\prod$, where $B$ is the common width of the list as in
Definition~\ref{sec05:expr}. For a $B$-interface $x$ and a $B'$-interface $y$ let
\[
 \Eq(x,y):=(x^\pm\leftrightarrow y^\pm)\wedge
 \bigwedge_{i<W}\bigl(\pad_W(x)_i\leftrightarrow\pad_W(y)_i\bigr),\qquad W:=\max(B,B'),
\]
where $F\leftrightarrow G$ abbreviates $(\neg F\vee G)\wedge(\neg G\vee F)$. The \emph{formula
of an atom} is the literal for $v=b$, the formula $\Eq(\enc a,\enc b)$ for $a=b$, and
$\neg\enc a^\pm$ for $0\le a$. The \emph{sequent} $\enc J$ of a judgement consists of the
formulas of its atoms, in the same order and on the same sides, and
$\enc\Hyp:=\{\enc J:J\in\Hyp\}$.
\leans{\mbox{\lean{Cert.enc, Cert.eqFormula, Cert.encAtom, Cert.encJ}}}
\end{definition}

The encoding is a function of the expression: an expression that occurs at several places of a
derivation is represented by the same tuple of formulas at each of them, and no formula is ever
abbreviated by a variable.

\begin{theorem}[Compilation]\label{lem:arith}
Let an arithmetic package with constants $d_0,c_0$ be given, and let $c\in\N$. There is a
constant $K$, depending only on the package and on $c$, such that for every set $V$ of
variables, every set $\Hyp$ of judgements over $V$, every judgement $J$ and every $s$:
\[
 \Cert[c,s]\vdash_\Hyp J\qquad\Longrightarrow\qquad
 \PTK\bigl[(c+2)(d_0+2)+8,\ K\,s^K\bigr]\vdash_{\enc\Hyp}\enc J .
\]
Moreover, if $\Cert[c,s]\vdash\ \Rightarrow a=b$ without hypotheses, then every sequent of the
list $\enc a\deq\enc b$ has a $\PTK$ derivation of depth at most $(c+2)(d_0+2)+8$ and size at
most $Ks^K$.
\leans{\mbox{\lean{Cert.compile, Cert.compile_eqSeqs}}}
\end{theorem}

The depth depends on the operation depth of the expressions and on the templates only: not on
the number of steps of the derivation, not on the lengths of the sums and products, and not on
the widths. The size is polynomial in the cost.

\begin{proof}
Write $D:=(c+2)(d_0+2)+8$. All constants below depend on the package and on $c$ only.

\emph{Step 1: the encodings are shallow and small.} For an expression $e$ with $\od(e)\le c$
the bits of $\enc e$ have depth at most $3+c\max(d_0,2)$: the bits of a constant or of a table
term have depth at most $3$, negation adds $2$, and a template adds at most $d_0$ by (I0) and
Lemma~\ref{sec03:subst}. An equality formula adds $4$. So every formula of $\enc J$ has depth
at most $3+c\max(d_0,2)+4\le D$ when $\od(J)\le c$. For the size there is $K_0$ with
$\size{\enc e}\le K_0\size e^{K_0}$: an operation substitutes the bits of at most $\size e$
operands into a template whose size is polynomial in the number of operands and in their
common width by (I0), and this width is at most $\size e^{c+1}$ by Lemma~\ref{sec05:width};
the claim follows by induction on $c$. Finally, if $\Cert[c,s]\vdash_\Hyp J$ then
$\wt(J)\le s$, since every rule pays at least the weight of its conclusion. Hence the size of
$\enc J$ is polynomial in $s$.

\emph{Step 2: the encodings are correct.} By induction on $e$, using (I1) and
Lemma~\ref{sec05:width}, the interface $\enc e$ is canonical and
$\val_\sigma(\enc e)=\eval_\sigma(e)$ under every assignment. Consequently $\enc J$ is true
under $\sigma$ if and only if $J$ holds under $\sigma$. Moreover every variable of $\enc J$ is
a variable of $J$, because substitution into a template creates no variables.

\emph{Step 3: canonicality is derivable.} For every $e$ with $\od(e)\le c$ the sequent
$\Can(\enc e)$ has a $\PTK$ derivation of depth at most $D$ and size polynomial in $\size e$.
For a constant it is a valid sequent without variables, and for a table term on $q$ variables
it is a valid sequent on $q$ variables of size at most polynomial in $\size e\ge2^q$; both are
given by Lemma~\ref{lem:smalltaut}. For $\Neg$ it follows from the definition of the sign bit.
For an operation it is the instance of one of the laws $1$ to $4$ of Table~\ref{appA:table} at
the padded encodings of the operands (Lemma~\ref{sec04:instance}), whose hypotheses are the
canonicality sequents of the operands; these are derived first and chained.

\emph{Step 4: every axiom compiles.} We show that there is $K_1$ such that for every axiom with
judgement $J$ of operation depth at most $c$ and cost $s$ we have $\PTK[D,K_1s^{K_1}]\vdash\enc
J$.

\textup{(TT)}. Let $q$ be the length of the list $X$. By Step 2 the sequent $\enc J$ is valid
and its variables lie in $X$. Lemma~\ref{lem:smalltaut} gives a derivation of the depth of
$\enc J$, which is at most $D$, and of size $2^q\cdot89N^5(q+1)$ with $N=\size{\enc J}$.
Since $N$ is polynomial in $\wt(J)$ and the cost is $2^q\wt(J)$, this is polynomial in the
cost. This is the only place where an exponential enters, and it is paid for by the cost. It is
essential here that Lemma~\ref{lem:smalltaut} adds no depth.

\textup{(E)}, \emph{without templates.} From $\Eq(x,y)$ one derives each equivalence of two
corresponding bits by eliminating the conjunction, and conversely $\Eq(x,y)$ from the
equivalences. Reflexivity, symmetry and transitivity of $\Eq$ and the transport of $0\le a$
along an equality follow bit by bit. For $-a$ the sign bit of $\Neg$ is a fixed formula in the
bits, and Lemma~\ref{sec03:congr} applies.

\textup{(E)}, \emph{congruence of an operation.} Let the operands $x$ have the common width
$W$, the operands $x'$ the common width $W'$, and let $U:=\max(W,W')$. The padding law of the
operation (laws $5$ to $8$), instantiated at the padded operands, gives
$\Rightarrow\Eq(\mathrm{Op}_U(\pad_Ux),\mathrm{Op}_W(\pad_Wx))$, and likewise for $x'$. At the
common width $U$, Lemma~\ref{sec03:congr} applied to every output bit of the template gives
$\Eq(\mathrm{Op}_U(\pad_Ux),\mathrm{Op}_U(\pad_Ux'))$ from the equivalences of the bits of the
operands, which follow from the equality formulas in the antecedent. Symmetry and transitivity
finish the case. This is the statement that the encoding respects derivable equality, also
across different widths.

\textup{(R)} \emph{and} \textup{(I)}. A law of the package speaks about formal inputs of one
width $U$ and about the templates at this width, whereas the two sides of the axiom are
encodings whose nested operations have the widths of their own operands. Let $U$ be the
largest width that occurs. Both sides are first shown equal to the corresponding sides of the
law at the operands padded to $U$: an interface is derivably equal to its paddings, the
encoding of an operation is derivably equal to the template of a larger width at padded
operands by the padding laws, and for nested operations one uses the congruence of the outer
operation. Then the law itself (laws $9$ to $16$, and $21$, $22$) is instantiated at the
padded operands by Lemma~\ref{sec04:instance}; its hypotheses are derivable by Step 3. Symmetry
and transitivity join the three equalities.

\textup{(O)}. The four axioms are obtained in the same way from the laws $17$ to $20$. Three of
these laws have hypothesis sequents besides canonicality ($x\ge0$, $u\deq\underline0$,
$x\ne0$), where the judgement has formulas in its antecedent. We therefore derive the instance
of the law with the context of the judgement added to every line, as in the proof of
Lemma~\ref{sec03:convert}(ii); each hypothesis sequent with this context is derivable from the
formula of the corresponding atom. For the axiom on zero divisors the hypothesis $x\ne0$ of
law $20$ is supplied by a case distinction: the sequent $\Rightarrow x_0,\dots,x_{B-1},
\Eq(x,\underline0)$, ``$x\ne0$ or $x=0$'', is derivable from $\Can(x)$, and it turns the law
into the disjunctive conclusion $a=\underline0,\ b=\underline0$ of the axiom.

In all cases the instances of laws have depth at most $d_0$ plus the depth of the operands,
which are bits of expressions of operation depth below $c$ or formulas $\Eq$ of such, and one
checks that $D$ bounds all depths that occur.

\emph{Step 5: induction on the derivation.} A hypothesis $J\in\Hyp$ is compiled into the
one-line derivation $\enc J$ from $\enc\Hyp$, and an axiom by Step 4. The encoding of a
judgement is formed atom by atom, so the structural rule, cut and chain of the calculus are
compiled into weakening, cut and chaining of Lemma~\ref{sec03:compose}, which add no depth
beyond that of the sequents involved. For the sizes let $K\ge K_1$ be so large that
$\size{\enc J}\le K\wt(J)^K$ for all $J$ of operation depth at most $c$. Since
$Ks_1^K+Ks_2^K+Kw^K\le K(s_1+s_2+w)^K$, the bound $Ks^K$ is preserved by every rule.

For the last statement, the sequents of $\enc a\deq\enc b$ follow from the formula
$\Eq(\enc a,\enc b)$ by eliminating the conjunction and one equivalence, at a cost that is
polynomial in the sizes of the encodings, hence in $s$.
\end{proof}

%% file: sec06-kernel.tex
\section{The integer determinantal input}\label{sec:kernel}

This section treats one cube $\{0,1\}^D$, whose points index $2^D$ wires. It constructs a
matrix of integer polynomials in one variable $t$ whose determinant at $t=1$ is the signed
indicator that the two endpoint labels of every wire agree, and whose degree in $t$ is at
most $2\cdot2^D\sqrt D$, although the matrix has $2^D$ rows with entries of degree up to $D$
(Theorem~\ref{thm:integerinput}). Marking every use of a direction of the cube by a variable
then gives a decomposition of the indicator into integer coefficient functions
(Lemma~\ref{lem:orbit}), and a row expansion along one direction writes each of these
functions as a sum of products of two functions of disjoint sets of labels
(Proposition~\ref{sec06:prop-rowsplit}). Section~\ref{sec:global} applies the construction to
every orbit of an atlas, and the row expansion is what makes the functions of
Section~\ref{sec:lift} block products.

Throughout, $D\ge0$ is an integer, $[D]=\{1,\dots,D\}$ is the set of \emph{directions}, and a
\emph{position} is a point $p\in\{0,1\}^D$, which we identify with the set
$\{s\in[D]:p_s=1\}$. For positions (or sets of directions) $p$ and $S$ we write $p\oplus S$
for the symmetric difference, $\lvert p\rvert$ for the number of elements of $p$, and
$\bar p:=p\oplus[D]$ for the \emph{antipodal} position. Vectors and matrices are indexed by
the $q:=2^D$ positions. The bracket $[\,\cdot\,]$ is the $0/1$ indicator of a statement, and
$\binom{x}{\ell}=x(x-1)\cdots(x-\ell+1)/\ell!$ is the generalized binomial coefficient, an
integer for every integer $x$ and every $\ell\ge0$.

\subsection{Parity windows}\label{sec06:windows}

For $0\le j\le D$ put
\[
  a_j:=\Bigl\lfloor\frac{D-j}{2}\Bigr\rfloor,\qquad
  I_j:=\{a_j,a_j+1,\dots,a_j+j\},\qquad
  \phi_j(k):=(-1)^{a_j}\sum_{\ell=0}^{j}(-2)^{\ell}\binom{k-a_j}{\ell}\quad(k\in\Z).
\]
The set $I_j$ is the $j$-th \emph{parity window}: a set of $j+1$ consecutive weights around
$D/2$ on which the polynomial $\phi_j$ of degree $j$ interpolates the parity $(-1)^k$. For a
weight $0\le k\le D$ let
\[
  \vartheta(k):=\begin{cases}2k-D&\text{if }2k\ge D,\\ D-2k-1&\text{if }2k<D,\end{cases}
\]
and for $0\le r\le j$ let
$c_{j,r}:=(-1)^{a_j}\sum_{\ell=r}^{j}(-2)^{\ell-r}\binom{-a_j}{\ell-r}\in\Z$.

\begin{lemma}[Windows]\label{sec06:lem-windows}
Let $0\le j\le D$.
\begin{enumerate}[label=\textup{(\roman*)}]
\item $I_0\subseteq I_1\subseteq\dots\subseteq I_D=\{0,\dots,D\}$.
\item For $0\le k\le D$ we have $k\in I_j$ if and only if $\vartheta(k)\le j$; moreover
  $\vartheta(k)\le D$ and $\vartheta(k)\le\lvert 2k-D\rvert$.
\item $\phi_j(k)=(-1)^k$ for every $k\in I_j$.
\item $\phi_j(k)=\sum_{r=0}^{j}c_{j,r}\,(-2)^r\binom{k}{r}$ for every integer $k$.
\end{enumerate}
\leans{\mbox{\lean{Kernel.window_subset_succ, Kernel.window_top}} \mbox{\lean{Kernel.mem_window_iff_leastWindow_le}} \mbox{\lean{Kernel.winPoly_eq_of_mem, Kernel.winPoly_eq_sum_winCoeff}}}
\end{lemma}

\begin{proof}
(i) Since $a_{j+1}\in\{a_j,a_j-1\}$, we have $a_{j+1}\le a_j$ and $a_{j+1}+j+1\ge a_j+j$;
and $a_D=0$.
(ii) Let $2k\ge D$. Then $a_j\le D/2\le k$, and $k\le a_j+j=\lfloor(D+j)/2\rfloor$ holds if
and only if $2k\le D+j$. Let $2k<D$. Then $k\le\lfloor D/2\rfloor\le a_j+j$, and
$\lfloor(D-j)/2\rfloor\le k$ holds if and only if $D-j\le 2k+1$. The two bounds on
$\vartheta(k)$ are read off the definition.
(iii) Write $k=a_j+m$ with $0\le m\le j$. Since $\binom m\ell=0$ for $\ell>m$, the binomial
theorem gives $\sum_{\ell=0}^{j}(-2)^\ell\binom m\ell=(1-2)^m$, hence
$\phi_j(k)=(-1)^{a_j+m}$.
(iv) By the Chu--Vandermonde identity,
$\binom{k-a_j}{\ell}=\sum_{r=0}^{\ell}\binom kr\binom{-a_j}{\ell-r}$ for all integers $k$.
Insert this in the definition of $\phi_j$, write $(-2)^\ell=(-2)^r(-2)^{\ell-r}$ and exchange
the summations over $0\le r\le\ell\le j$.
\end{proof}

\subsection{Swaps, characters and layers}\label{sec06:swaps}

For $S\subseteq[D]$ the \emph{swap} $\tau_S$ is the permutation matrix of the involution
$p\mapsto p\oplus S$, that is, $(\tau_S)_{p,p'}=[p\oplus S=p']$; it acts on vectors by
$(\tau_Sv)(p)=v(p\oplus S)$. The swaps commute, $\tau_S\tau_T=\tau_{S\oplus T}$, and
$\tau_{[D]}$ is the antipodal map. For a direction $s$ put $\partial_s:=\tau_{\{s\}}-I$, and
let
\[
  e_r(\partial):=\sum_{S\subseteq[D],\ \lvert S\rvert=r}\ \prod_{s\in S}\partial_s
\]
be the elementary symmetric polynomial of degree $r$ in the commuting matrices
$\partial_1,\dots,\partial_D$. The \emph{character} of $c\subseteq[D]$ is the vector
$\chi_c(p):=(-1)^{\lvert c\cap p\rvert}$; its \emph{weight} is $\lvert c\rvert$.

\begin{lemma}[Characters]\label{sec06:lem-char}
\begin{enumerate}[label=\textup{(\roman*)}]
\item For all $S,c\subseteq[D]$ and $r\ge0$:
  $\tau_S\chi_c=(-1)^{\lvert S\cap c\rvert}\chi_c$, and
  $e_r(\partial)\chi_c=(-2)^r\binom{\lvert c\rvert}{r}\chi_c$.
\item For every integer matrix $B$ indexed by positions and all positions $p,p'$,
  \[
    2^D\,B_{p,p'}=\sum_{c\subseteq[D]}\chi_c(p')\,(B\chi_c)(p).
  \]
  In particular, two integer matrices that agree on all characters are equal.
\end{enumerate}
\leans{\mbox{\lean{Kernel.tau_mulVec_chi, Kernel.swapESymm_mulVec_chi}} \mbox{\lean{Kernel.two_pow_mul_apply, Kernel.eq_of_mulVec_chi_eq}}}
\end{lemma}

\begin{proof}
(i) $\lvert c\cap(p\oplus S)\rvert\equiv\lvert c\cap p\rvert+\lvert c\cap S\rvert\pmod 2$
gives the first formula. Hence $\partial_s\chi_c=-2\chi_c$ if $s\in c$ and
$\partial_s\chi_c=0$ otherwise, so that $\prod_{s\in S}\partial_s\,\chi_c$ equals
$(-2)^{\lvert S\rvert}\chi_c$ if $S\subseteq c$ and $0$ otherwise; there are
$\binom{\lvert c\rvert}{r}$ sets $S\subseteq c$ with $r$ elements.
(ii) The characters are orthogonal:
$\sum_c\chi_c(p')\chi_c(p'')=\sum_c(-1)^{\lvert c\cap(p'\oplus p'')\rvert}=2^D[p'=p'']$.
Therefore $\sum_c\chi_c(p')(B\chi_c)(p)=\sum_{p''}B_{p,p''}\sum_c\chi_c(p')\chi_c(p'')
=2^DB_{p,p'}$.
\end{proof}

\begin{definition}[Window operators and layers]\label{sec06:def-layers}
For $0\le j\le D$ the \emph{window operator} is the integer matrix
$A_j:=\sum_{r=0}^{j}c_{j,r}\,e_r(\partial)$. The \emph{layers} are $L_0:=A_0$ and
$L_j:=A_j-A_{j-1}$ for $1\le j\le D$.
\leans{\mbox{\lean{Kernel.opA, Kernel.layer}}}
\end{definition}

The window operator $A_j$ is built from swaps $\tau_S$ with $\lvert S\rvert\le j$ only, and
it acts as the antipodal map on the characters whose weight lies in the window $I_j$. The
layers telescope to the antipodal map, and a layer of high index is invisible to the
characters of central weight. These are the two properties that the degree bound uses.

\begin{lemma}[Layers]\label{sec06:lem-layers}
\begin{enumerate}[label=\textup{(\roman*)}]
\item $A_j\chi_c=\phi_j(\lvert c\rvert)\chi_c$ for all $0\le j\le D$ and $c\subseteq[D]$.
\item $A_D=\tau_{[D]}$; hence $\sum_{j=0}^{D}L_j=\tau_{[D]}$.
\item If $1\le j\le\ell\le D$ and $\lvert c\rvert\in I_{j-1}$, then $L_\ell\chi_c=0$.
\item There are integers $\gamma_j(m)$, with $\gamma_j(m)=0$ for $m>j$, such that
  $L_j=\sum_{\lvert S\rvert\le j}\gamma_j(\lvert S\rvert)\,\tau_S$; equivalently
  $(L_j)_{p,p'}=\gamma_j(\lvert p\oplus p'\rvert)$ for all positions $p,p'$. Explicitly,
  $\gamma_0:=\gamma^A_0$ and $\gamma_j:=\gamma^A_j-\gamma^A_{j-1}$ with
  $\gamma^A_j(m):=\sum_{r=m}^{j}c_{j,r}(-1)^{r-m}\binom{D-m}{r-m}$.
\end{enumerate}
\leans{\mbox{\lean{Kernel.opA_mulVec_chi, Kernel.opA_top, Kernel.sum_layer_top}} \mbox{\lean{Kernel.layer_mulVec_chi_eq_zero, Kernel.layer_eq_sum_tau, Kernel.layer_apply}}}
\end{lemma}

\begin{proof}
(i) follows from Lemma~\ref{sec06:lem-char}(i) and Lemma~\ref{sec06:lem-windows}(iv).
(ii) By (i) and Lemma~\ref{sec06:lem-windows}(i),(iii),
$A_D\chi_c=(-1)^{\lvert c\rvert}\chi_c=\tau_{[D]}\chi_c$ for every $c$, so
$A_D=\tau_{[D]}$ by Lemma~\ref{sec06:lem-char}(ii); the sum of the layers telescopes to
$A_D$.
(iii) By (i), $L_\ell\chi_c=(\phi_\ell(\lvert c\rvert)-\phi_{\ell-1}(\lvert c\rvert))\chi_c$.
Since $I_{j-1}\subseteq I_{\ell-1}\subseteq I_\ell$, both values are $(-1)^{\lvert c\rvert}$
by Lemma~\ref{sec06:lem-windows}(iii).
(iv) Expanding the product,
$\prod_{s\in S}(\tau_{\{s\}}-I)=\sum_{T\subseteq S}(-1)^{\lvert S\rvert-\lvert T\rvert}\tau_T$.
A set $T$ with $\lvert T\rvert\le r$ is contained in $\binom{D-\lvert T\rvert}{r-\lvert
T\rvert}$ sets $S$ with $r$ elements, so
$e_r(\partial)=\sum_{\lvert T\rvert\le r}(-1)^{r-\lvert T\rvert}
\binom{D-\lvert T\rvert}{r-\lvert T\rvert}\tau_T$ and
$A_j=\sum_{\lvert S\rvert\le j}\gamma^A_j(\lvert S\rvert)\tau_S$. The formula for the entries
holds because $(\tau_S)_{p,p'}=1$ exactly when $S=p\oplus p'$.
\end{proof}

\subsection{The masked pencil and its degree}\label{sec06:pencil}

The cube carries one wire for every position $p$: it joins the \emph{row} at position $p$
with the \emph{column} at the antipodal position $\bar p$. Rows and columns carry Boolean
\emph{labels} $x,y\colon\{0,1\}^D\to\{0,1\}$ (in Section~\ref{sec:global} these are the
endpoint bits of the wires of an orbit). The wires of the cube are consistent if
$x_p=y_{\bar p}$ for all $p$.

\begin{definition}[Masked pencil, degree budget]\label{sec06:def-pencil}
For labels $x,y$, the \emph{masked pencil} is the matrix $\tilde M(t)$ with entries in
$\Z[t]$ given by
\[
  \tilde M(t)_{p,p'}:=[x_p=y_{p'}]\sum_{j=0}^{D}t^j\,(L_j)_{p,p'} .
\]
The \emph{degree budget} of the cube is
\[
  \bud(D):=\sum_{j=1}^{D}\min\bigl\{2^D,\ 2\cdot\#\{c\subseteq[D]:\lvert c\rvert\notin
  I_{j-1}\}\bigr\}.
\]
\leans{\mbox{\lean{Kernel.pencil, Kernel.degBudget}}}
\end{definition}

\begin{theorem}[Integer determinantal input]\label{thm:integerinput}
Let $D\ge0$, $q=2^D$, and let $x,y\colon\{0,1\}^D\to\{0,1\}$ be arbitrary labels.
\begin{enumerate}[label=\textup{(\alph*)}]
\item $\det\tilde M(1)=\sgn(p\mapsto\bar p)\prod_{p\in\{0,1\}^D}[x_p=y_{\bar p}]$, where
  the sign of the antipodal map is $-1$ if $D=1$ and $+1$ otherwise.
\item $\deg_t\det\tilde M(t)\le\bud(D)$.
\item $\bud(D)\le 2\,q\sqrt D$.
\end{enumerate}
\leans{\mbox{\lean{Kernel.det_pencil_eval_one, Atlas.sign_swapPerm_univ_eq_ite}} \mbox{\lean{Kernel.natDegree_det_pencil_le, Kernel.degBudget_le_sqrt}}}
\end{theorem}

The bound of (b) holds for every pair of labels, including the labels of padded positions
introduced in Section~\ref{sec:global}. The trivial bound is $D\,2^D$. For $D=1,\dots,6$
the budget $\bud(D)$ is $2,6,14,34,76,172$, against $D\,2^D=2,8,24,64,160,384$.

The proof of (b) rests on a general bound for the degree of the determinant of a matrix
pencil whose coefficients of high index have rows in a small space.

\begin{lemma}[Pencils with nested row spaces]\label{sec06:lem-pencil}
Let $B_0,\dots,B_m$ be $n\times n$ integer matrices and let $W_1,\dots,W_m\subseteq\Q^n$ be
subspaces such that for all $1\le j\le\ell\le m$ every row of $B_\ell$ lies in $W_j$. Then
\[
  \deg_t\det\Bigl(\sum_{j=0}^{m}t^jB_j\Bigr)\le\sum_{j=1}^{m}\min\{n,\dim W_j\}.
\]
\leans{\mbox{\lean{ToMathlib.natDegree_det_sum_X_pow_smul_le_int}}}
\end{lemma}

\begin{proof}
The determinant is multilinear in the rows. Expanding every row of $\sum_jt^jB_j$ gives
\[
  \det\Bigl(\sum_{j=0}^{m}t^jB_j\Bigr)=\sum_{r\colon[n]\to\{0,\dots,m\}}
  \det(B^{(r)})\;t^{\sum_ir(i)},
\]
where the $i$-th row of the mixed matrix $B^{(r)}$ is the $i$-th row of $B_{r(i)}$. Let $r$
be a choice with $\det B^{(r)}\ne0$. The rows of $B^{(r)}$ are linearly independent over
$\Q$, and for $1\le j\le m$ the rows $i$ with $r(i)\ge j$ lie in $W_j$; hence
$\#\{i:r(i)\ge j\}\le\min\{n,\dim W_j\}$. Summing over $j$,
$\sum_ir(i)=\sum_{j=1}^{m}\#\{i:r(i)\ge j\}\le\sum_{j=1}^{m}\min\{n,\dim W_j\}$.
\end{proof}

\begin{proof}[Proof of Theorem~\ref{thm:integerinput}]
(a) By Lemma~\ref{sec06:lem-layers}(ii), $\tilde M(1)_{p,p'}=[x_p=y_{p'}][\bar p=p']$, so
$\tilde M(1)$ is the product of the diagonal matrix with entries $[x_p=y_{\bar p}]$ and the
permutation matrix $\tau_{[D]}$. For $D\ge1$ the antipodal map is an involution without
fixed points on $2^D$ points, a product of $2^{D-1}$ transpositions; this number is odd only
for $D=1$.

(b) For $1\le j\le D$ let $V_j\subseteq\Q^{\{0,1\}^D}$ be the span of the characters
$\chi_c$ with $\lvert c\rvert\notin I_{j-1}$. Let $1\le j\le\ell\le D$. By
Lemma~\ref{sec06:lem-char}(ii) the row $p$ of $L_\ell$ is the vector
$2^{-D}\sum_c(L_\ell\chi_c)(p)\,\chi_c$, and by Lemma~\ref{sec06:lem-layers}(iii) only the
characters with $\lvert c\rvert\notin I_{j-1}$ contribute: every row of $L_\ell$ lies in
$V_j$. For $b\in\{0,1\}$ let $\Pi_b$ be the coordinate projection
$(\Pi_bv)(p'):=[y_{p'}=b]\,v(p')$. The row $p$ of the masked layer
$L_\ell^{x,y}:=([x_p=y_{p'}](L_\ell)_{p,p'})_{p,p'}$ is $\Pi_{x_p}$ applied to the row $p$ of
$L_\ell$, so it lies in $W_j:=\Pi_0V_j+\Pi_1V_j$, a space of dimension at most
$2\dim V_j\le2\cdot\#\{c:\lvert c\rvert\notin I_{j-1}\}$. Since
$\tilde M(t)=\sum_{j=0}^{D}t^jL_j^{x,y}$, Lemma~\ref{sec06:lem-pencil} with $n=2^D$ and
$m=D$ gives the claim.

(c) Dropping the minimum and exchanging the summations,
\[
  \bud(D)\le2\sum_{c\subseteq[D]}\#\{j\in\{1,\dots,D\}:\lvert c\rvert\notin I_{j-1}\}
  =2\sum_{k=0}^{D}\binom Dk\vartheta(k),
\]
because by Lemma~\ref{sec06:lem-windows}(ii) a weight $k$ is missed exactly by the windows
$I_0,\dots,I_{\vartheta(k)-1}$. By $\vartheta(k)\le\lvert2k-D\rvert$, the Cauchy--Schwarz
inequality and the variance $\sum_k\binom Dk(2k-D)^2=D\,2^D$ of the binomial distribution,
\[
  \Bigl(\sum_{k=0}^{D}\binom Dk\vartheta(k)\Bigr)^2\le
  \Bigl(\sum_{k=0}^{D}\binom Dk\Bigr)\Bigl(\sum_{k=0}^{D}\binom Dk(2k-D)^2\Bigr)=D\,(2^D)^2 .
\]
Hence $\bud(D)\le2\cdot2^D\sqrt D$.
\end{proof}

\subsection{Tags and the decomposition of one orbit}\label{sec06:tags}

To record which directions an entry of the pencil uses, let $z_1,\dots,z_D$ be new
variables, the \emph{tags}, and write $z^S:=\prod_{s\in S}z_s$ for $S\subseteq[D]$ and
$z^\alpha:=\prod_sz_s^{\alpha_s}$ for $\alpha\in\N^D$. A swap $\tau_S$ \emph{reads across}
the directions of $S$; it is tagged by $z^S$.

\begin{definition}[Tagged pencil]\label{sec06:def-tagged}
The \emph{tagged layers} are
$L_j(z):=\sum_{\lvert S\rvert\le j}\gamma_j(\lvert S\rvert)\,z^S\,\tau_S$, matrices over
$\Z[z_1,\dots,z_D]$. For labels $x,y$ the \emph{tagged pencil} is the matrix $M(t,z)$ over
$\Z[z_1,\dots,z_D][t]$ with
\[
  M(t,z)_{p,p'}:=[x_p=y_{p'}]\sum_{j=0}^{D}t^j\,L_j(z)_{p,p'} .
\]
For $\beta=(k,\alpha)\in\N\times\N^D$ the \emph{tagged coefficient} is the integer
$A_\beta(x,y):=[t^kz^\alpha]\det M(t,z)$, the coefficient of the monomial $t^kz^\alpha$.
\leans{\mbox{\lean{Kernel.taggedLayer, Kernel.taggedPencil, Kernel.tagCoeff}}}
\end{definition}

\begin{lemma}[Reads]\label{sec06:lem-reads}
Put $e_m(t):=\sum_{j=0}^{D}\gamma_j(m)\,t^j\in\Z[t]$ for $0\le m\le D$.
\begin{enumerate}[label=\textup{(\roman*)}]
\item $M(t,z)_{p,p'}=[x_p=y_{p'}]\;z^{p\oplus p'}\,e_{\lvert p\oplus p'\rvert}(t)$, and
  $t^m$ divides $e_m(t)$.
\item The substitution $z_1=\dots=z_D=1$ sends $M(t,z)$ to $\tilde M(t)$ and
  $\det M(t,z)$ to $\det\tilde M(t)$.
\item Every monomial $t^kz^\alpha$ with a nonzero coefficient in $\det M(t,z)$ satisfies
  $\lvert\alpha\rvert_1:=\sum_s\alpha_s\le k$ and $\alpha_s\le2^D$ for every direction $s$.
\end{enumerate}
\leans{\mbox{\lean{Kernel.taggedPencil_apply_eq, Kernel.det_taggedPencil_map}} \mbox{\lean{Kernel.sum_le_of_coeff_det_taggedPencil_ne_zero}} \mbox{\lean{Kernel.le_of_coeff_det_taggedPencil_ne_zero}}}
\end{lemma}

\begin{proof}
(i) In $L_j(z)_{p,p'}$ only the swap with $S=p\oplus p'$ contributes, as in
Lemma~\ref{sec06:lem-layers}(iv), and $\gamma_j(m)=0$ for $j<m$.
(ii) holds entry by entry, and ring homomorphisms commute with determinants.
(iii) Give $t$ the weight $1$ and every $z_s$ the weight $-1$. The polynomials all of whose
monomials have nonnegative weight form a subring. By (i) every entry of $M(t,z)$ lies in
it, hence so does the determinant; this is $\lvert\alpha\rvert_1\le k$. Every entry has
degree at most one in $z_s$, and the determinant is a signed sum of products of $2^D$
entries; this is $\alpha_s\le2^D$.
\end{proof}

By (i), the entry in row $p$ and column $p'$ carries the tag $z_s$ exactly when the two
positions differ in the direction $s$. The exponent $\alpha_s$ of a monomial of the
determinant therefore counts the rows that read across the direction $s$, and
$\lvert\alpha\rvert_1$ is the total number of reads. By (iii) a term of low degree in $t$
has few reads; by Theorem~\ref{thm:integerinput}(b) the terms of high degree in $t$ cancel
once the tags are forgotten. For a cutoff $W\in\N$ let
\[
  \Lambda(D,W):=\bigl\{(k,\alpha)\in\N\times\N^D:\ k\le W,\ \alpha_s\le2^D\ (s\in[D]),\
  \lvert\alpha\rvert_1\le k\bigr\}.
\]

\begin{lemma}[Decomposition of one orbit]\label{lem:orbit}
Let $D\ge0$ and let $W\ge\bud(D)$. For all labels $x,y\colon\{0,1\}^D\to\{0,1\}$,
\[
  \sgn(p\mapsto\bar p)\prod_{p\in\{0,1\}^D}[x_p=y_{\bar p}]
  =\sum_{\beta\in\Lambda(D,W)}A_\beta(x,y).
\]
\leans{\mbox{\lean{Kernel.orbit_decomposition}}}
\end{lemma}

\begin{proof}
By Lemma~\ref{sec06:lem-reads}(iii), for every $k$ the sum of $A_{(k,\alpha)}(x,y)$ over
the $\alpha$ with $(k,\alpha)\in\Lambda(D,W)$ is the sum of all coefficients of the
polynomial $[t^k]\det M(t,z)\in\Z[z_1,\dots,z_D]$, that is, its value at $z=\one$. By
Lemma~\ref{sec06:lem-reads}(ii) this value is $[t^k]\det\tilde M(t)$. Summing over
$k\le W$ gives $\sum_{k\le W}[t^k]\det\tilde M(t)$, which is $\det\tilde M(1)$ because
$\deg_t\det\tilde M(t)\le\bud(D)\le W$ by Theorem~\ref{thm:integerinput}(b). Now apply
Theorem~\ref{thm:integerinput}(a).
\end{proof}

\begin{remark}\label{sec06:rem-trunc}
In other words, the truncation $P_W(z):=\sum_{k\le W}[t^k]\det M(t,z)$ has total degree at
most $W$ and satisfies $P_W(\one)=\det\tilde M(1)$. The cancellation of the terms with
$k>W$ is used at $z=\one$ only: the lemma does not say that the tagged coefficients
$A_{(k,\alpha)}$ with $k>W$ vanish. The lemma holds for every cutoff $W\ge\bud(D)$; in
Section~\ref{sec:global} we take $W=\bud(D)$.
\leans{\mbox{\lean{Kernel.tagTrunc_spec}}}
\end{remark}

\subsection{Row splitting along a direction}\label{sec06:rowsplit}

Fix a direction $s\in[D]$ (so $D\ge1$) and let $R_g:=\{p:p_s=g\}$ for $g\in\{0,1\}$, the two
\emph{blocks} of the direction $s$. We expand $\det M(t,z)$ along the rows that read across
$s$. The result is a sum of products of two factors, one for each block, where the factor
of $R_g$ depends only on the labels of the rows and columns at the positions of $R_g$. To
achieve this, the label of a row that is moved to the other block is replaced by a
constant, its \emph{pin}, and tested against the constant in its own block.

Let $E^{(s)}_{p,p'}:=z^{(p\oplus p')\setminus\{s\}}\,e_{\lvert p\oplus p'\rvert}(t)$ be the
unmasked entry of Lemma~\ref{sec06:lem-reads}(i) with $z_s$ removed, and split the tagged
pencil as $M(t,z)=\Stay+z_s\Cross$ with
\[
  \Stay_{p,p'}:=[p_s=p'_s]\,[x_p=y_{p'}]\,E^{(s)}_{p,p'},\qquad
  \Cross_{p,p'}:=[p_s\ne p'_s]\,[x_p=y_{p'}]\,E^{(s)}_{p,p'} .
\]
Neither matrix involves $z_s$. For a set $C$ of positions, the \emph{crossing rows}, let
$\Mix_C$ be the matrix whose row $p$ is the row $p$ of $\Cross$ if $p\in C$ and the row $p$
of $\Stay$ otherwise. The \emph{destination} of a row $p$ is $\dest_C(p):=1-p_s$ if
$p\in C$ and $\dest_C(p):=p_s$ otherwise; the row $p$ of $\Mix_C$ is supported in the
columns of $R_{\dest_C(p)}$.

\begin{definition}[Balanced sets, pins, adapted permutations, block factors]
\label{sec06:def-split}
A set $C$ of positions is \emph{balanced} (in the direction $s$) if
$\lvert C\cap R_0\rvert=\lvert C\cap R_1\rvert$. A \emph{pin} of $C$ is an assignment
$c\in\{0,1\}^C$. A permutation $\pi$ of the positions is \emph{adapted} to $C$ if
$\dest_C(\pi(p))=p_s$ for every position $p$, that is, if $\pi$ maps each block $R_g$ onto
the set $(R_g\setminus C)\cup(C\cap R_{1-g})$ of the rows with destination $g$. Given $C$, a
pin $c$ and an adapted permutation $\pi$, the \emph{block matrix} $N_g^{C,c}$ of
$g\in\{0,1\}$ is the square matrix indexed by $R_g$ with entries
\[
  (N_g^{C,c})_{p,p'}:=[\ell_{\pi(p)}=y_{p'}]\,E^{(s)}_{\pi(p),p'}\quad(p,p'\in R_g),
  \qquad \ell_r:=\begin{cases}c_r&\text{if }r\in C,\\ x_r&\text{if }r\notin C,\end{cases}
\]
and the \emph{block factor} is
\[
  F_g^{C,c}:=\prod_{p\in C\cap R_g}[x_p=c_p]\cdot\det N_g^{C,c}
  \in\Z[z_1,\dots,z_D][t].
\]
\leans{\mbox{\lean{Kernel.balancedSets, Kernel.RowAdapted, Kernel.pinLabel, Kernel.blockFactor}}}
\end{definition}

A balanced set has an adapted permutation, because for each $g$ the set of the rows with
destination $g$ has $\lvert R_g\setminus C\rvert+\lvert C\cap R_{1-g}\rvert=\lvert
R_g\rvert$ elements; conversely a set with an adapted permutation is balanced.

\begin{proposition}[Row splitting]\label{sec06:prop-rowsplit}
Let $s\in[D]$ and, for every balanced set $C$, let $\pi_C$ be a permutation adapted to $C$.
Then for all labels $x,y$
\[
  \det M(t,z)=\sum_{C\text{ balanced}}\ \sum_{c\in\{0,1\}^C}\sgn(\pi_C)\;z_s^{\lvert
  C\rvert}\;F_0^{C,c}\,F_1^{C,c}.
\]
The block factor $F_g^{C,c}$ does not involve $z_s$, and it depends on the labels only
through $x_p$ and $y_p$ with $p\in R_g$.
\leans{\mbox{\lean{Kernel.det_taggedPencil_rowSplit, Kernel.exists_rowAdapted}} \mbox{\lean{Kernel.readBounded_blockFactor, Kernel.blockFactor_congr}}}
\end{proposition}

\begin{proof}
\emph{Step 1.} By multilinearity in the rows,
$\det(\Stay+z_s\Cross)=\sum_Cz_s^{\lvert C\rvert}\det\Mix_C$, the sum over all sets $C$ of
positions.

\emph{Step 2.} If $C$ is not balanced then $\det\Mix_C=0$. Indeed, the rows with
destination $g$ are supported in the $\lvert R_g\rvert$ columns of $R_g$, and their number
$\lvert R_g\setminus C\rvert+\lvert C\cap R_{1-g}\rvert$ differs from $\lvert R_g\rvert$. A
permutation with a nonzero term in the Leibniz formula would map the rows with destination
$g$ bijectively onto the columns of $R_g$.

\emph{Step 3.} For Booleans, $[x_p=y_{p'}]=\sum_{b\in\{0,1\}}[x_p=b]\,[b=y_{p'}]$. Applying
this to every crossing row, and using multilinearity in these rows, gives
$\det\Mix_C=\sum_{c\in\{0,1\}^C}\prod_{p\in C}[x_p=c_p]\cdot\det\Mix_C^{\,c}$, where
$\Mix_C^{\,c}$ is the matrix $\Mix_C$ for the row labels $\ell$ of
Definition~\ref{sec06:def-split}.

\emph{Step 4.} Let $C$ be balanced. The entry
$(\Mix_C^{\,c})_{\pi_C(p),p'}$ vanishes unless $p_s=p'_s$, because the row $\pi_C(p)$ has
destination $p_s$. After the row permutation $\pi_C$ the matrix is therefore block
diagonal with the two square blocks $N_0^{C,c}$ and $N_1^{C,c}$, and
$\det\Mix_C^{\,c}=\sgn(\pi_C)\det N_0^{C,c}\det N_1^{C,c}$. Distributing the pin tests
$[x_p=c_p]$, $p\in C$, to the block of $p$ gives the formula.

The entries of $N_g^{C,c}$ do not involve $z_s$. A row $\pi_C(p)$ of $N_g^{C,c}$ either lies
in $R_g\setminus C$, and then its label is $x_{\pi_C(p)}$ with $\pi_C(p)\in R_g$, or it
lies in $C$, and then its label is a pin; the columns and the pin tests of $F_g^{C,c}$
belong to $R_g$.
\end{proof}

Taking coefficients turns the product of the two block factors into a convolution. For
$\beta=(k,\alpha)\in\N\times\N^D$ the \emph{allocations} of $\beta$ in the direction $s$
are the exponents given to the block $R_0$,
\[
  \Alloc_s(\beta):=\bigl\{(k^0,\alpha^0)\in\N\times\N^D:\ k^0\le k,\ \alpha^0_s=0,\
  \alpha^0_j\le\alpha_j\ (j\ne s)\bigr\},
\]
and the \emph{rest} of an allocation $a=(k^0,\alpha^0)$ is $\beta\ominus a:=(k-k^0,\alpha')$
with $\alpha'_s:=0$ and $\alpha'_j:=\alpha_j-\alpha^0_j$ for $j\ne s$.

\begin{corollary}[Row splitting of a tagged coefficient]\label{sec06:cor-coeff}
With the notation of Proposition~\ref{sec06:prop-rowsplit}, for all labels $x,y$ and every
$\beta=(k,\alpha)\in\N\times\N^D$,
\[
  A_\beta(x,y)=\sum_{\substack{C\text{ balanced}\\ \lvert C\rvert=\alpha_s}}\
  \sum_{c\in\{0,1\}^C}\ \sum_{a\in\Alloc_s(\beta)}\sgn(\pi_C)\;
  \bigl([t^{k^0}z^{\alpha^0}]F_0^{C,c}\bigr)\,
  \bigl([t^{k-k^0}z^{\alpha'}]F_1^{C,c}\bigr),
\]
where $a=(k^0,\alpha^0)$ and $\beta\ominus a=(k-k^0,\alpha')$. In particular
$A_\beta(x,y)=0$ unless all the exponents $\alpha_1,\dots,\alpha_D$ are even.
\leans{\mbox{\lean{Kernel.tagCoeff_eq_sum_orbitRecs, Kernel.tagCoeff_eq_zero_of_odd}}}
\end{corollary}

\begin{proof}
Let $\alpha^\flat$ be $\alpha$ with the coordinate $s$ replaced by $0$. Since $F_0^{C,c}$
and $F_1^{C,c}$ do not involve $z_s$, the coefficient of $t^kz^\alpha$ in
$z_s^{\lvert C\rvert}F_0^{C,c}F_1^{C,c}$ vanishes unless $\lvert C\rvert=\alpha_s$, and then
it is the coefficient of $t^kz^{\alpha^\flat}$ in the product $F_0^{C,c}F_1^{C,c}$, which
is the stated sum over the allocations. A balanced set has an even number of elements, so
there is no term if $\alpha_s$ is odd; this holds for every direction $s$.
\end{proof}

A triple $(C,c,a)$ as in the corollary is called a \emph{record} of $\beta$ in the
direction $s$. The number of crossing rows of a record is the exponent $\alpha_s$ of the
tag of the direction: a coefficient with few reads across $s$ is a sum of few products.
Section~\ref{sec:global} counts the records.

%% file: sec07-atlas.tex
\section{Atlases}\label{sec:atlas}

The determinantal input of Section~\ref{sec:kernel} concerns one cube of wires. This section
distributes the wires of an arbitrary bipartite multigraph of bounded degree into cubes: the
vertices are labelled by words, wires with the same pattern of letters are grouped into
\emph{orbits}, and the orbits are completed to full cubes by \emph{padded} cells. The
resulting structure is an \emph{atlas}. The main result, Theorem~\ref{thm:atlas}, gives an
atlas with $M+O(\Delta K^2)$ cells for $M$ wires and $K$ words in which every block of a
direction carries its fair share of the cells. It is used in Section~\ref{sec:global} and,
with growing parameters, in Section~\ref{sec:network}. The labelling comes from a rounding
argument in the style of Beck and Fiala~\cite{BeckFiala,DoerrSrivastav}.

\subsection{Weighted rounding}\label{sec07:rounding}

\begin{lemma}[Rounding, two colours]\label{sec07:lem-two}
Let $R$ and $C$ be finite sets, let $A\in\Q_{\ge0}^{R\times C}$ be a matrix with nonnegative
entries, and let $\delta\ge0$ be such that every column sum of $A$ is at most $\delta$. Then
there is a colouring $\psi\colon C\to\{0,1\}$ of the columns such that for every row $i$ and
each colour $b$
\[
  \Bigl\lvert\sum_{j:\,\psi(j)=b}A_{ij}-\frac12\sum_{j\in C}A_{ij}\Bigr\rvert\le\delta .
\]
\leans{\mbox{\lean{Atlas.exists_two_coloring}}}
\end{lemma}

\begin{proof}
For $x\in[0,1]^C$ let $F(x):=\{j:0<x_j<1\}$ be the set of its fractional coordinates. We
show, by induction on $\lvert F(x)\rvert+\lvert S\rvert$: \emph{for every $x\in[0,1]^C$
with rational entries and every set $S\subseteq R$ of rows there is $y\in\{0,1\}^C$ that
agrees with $x$ outside $F(x)$ and satisfies
$\lvert\sum_jA_{ij}(y_j-x_j)\rvert\le\delta$ for every $i\in S$.}

If $F(x)=\emptyset$, take $y=x$. If $\lvert S\rvert<\lvert F(x)\rvert$, the homogeneous
system $\sum_{j\in F(x)}A_{ij}v_j=0$, $i\in S$, has fewer equations than unknowns, so it
has a rational solution $v\ne0$, which we extend by $0$ outside $F(x)$. Moving from $x$
along $v$ until the first coordinate reaches $0$ or $1$ gives a point $x'=x+\theta v\in[0,1]^C$
with $F(x')\subsetneq F(x)$ and $\sum_jA_{ij}x'_j=\sum_jA_{ij}x_j$ for $i\in S$; the
induction hypothesis for $(x',S)$ gives $y$. Otherwise $\lvert S\rvert\ge\lvert
F(x)\rvert\ge1$. Since the column sums are at most $\delta$,
$\sum_{i\in S}\sum_{j\in F(x)}A_{ij}\le\lvert F(x)\rvert\,\delta\le\lvert S\rvert\,\delta$,
so some row $i_0\in S$ has $\sum_{j\in F(x)}A_{i_0j}\le\delta$. The induction hypothesis
for $(x,S\setminus\{i_0\})$ gives $y$, and for the row $i_0$ we have
$\lvert\sum_jA_{i_0j}(y_j-x_j)\rvert\le\sum_{j\in F(x)}A_{i_0j}\le\delta$, because $y$ and
$x$ differ only on $F(x)$, by at most $1$.

Apply the claim to $x\equiv\frac12$ and $S=R$, and put $\psi(j):=y_j$. The load of the
colour $1$ in the row $i$ is $\sum_jA_{ij}y_j=\frac12\sum_jA_{ij}+\sum_jA_{ij}(y_j-\frac12)$,
and the load of the colour $0$ is $\frac12\sum_jA_{ij}-\sum_jA_{ij}(y_j-\frac12)$.
\end{proof}

\begin{corollary}[Rounding, $2^Q$ colours]\label{sec07:cor-colours}
Under the hypotheses of Lemma~\ref{sec07:lem-two}, for every $Q\ge0$ there is a colouring
$\chi\colon C\to\{0,1\}^Q$ such that for every row $i$ and every colour $a\in\{0,1\}^Q$
\[
  \Bigl\lvert\sum_{j:\,\chi(j)=a}A_{ij}-\frac1{2^Q}\sum_{j\in C}A_{ij}\Bigr\rvert
  \le\delta\Bigl(2-\frac2{2^Q}\Bigr).
\]
\leans{\mbox{\lean{Atlas.exists_coloring}}}
\end{corollary}

\begin{proof}
Induction on $Q$; for $Q=0$ there is one colour and the left-hand side is $0$. Let $\chi$
be a colouring for $Q$. The matrix with rows $(i,a)\in R\times\{0,1\}^Q$ and entries
$[\chi(j)=a]A_{ij}$ has the same column sums as $A$. Lemma~\ref{sec07:lem-two} gives
$\psi\colon C\to\{0,1\}$ which splits the load of every class $(i,a)$ into two halves with
error at most $\delta$. For the colouring $j\mapsto(\psi(j),\chi(j))$ the error is at most
$\delta+\frac12\delta(2-2/2^Q)=\delta(2-2/2^{Q+1})$.
\end{proof}

\subsection{Balanced labellings}\label{sec07:labelling}

A finite \emph{bipartite multigraph} $G=(U,V,E)$ is given by finite sets $U$, $V$, $E$ and
two maps $\src\colon E\to U$ and $\tgt\colon E\to V$, the two endpoints of every edge;
parallel edges are distinct elements of $E$. We write $M:=\lvert E\rvert$. The graph has
\emph{maximum degree at most $\Delta$} if every vertex of $U$ and every vertex of $V$ is an
endpoint of at most $\Delta$ edges. A \emph{labelling} of $G$ by a finite set $\calW$ of
\emph{words} is a pair of maps $\ell_U\colon U\to\calW$, $\ell_V\colon V\to\calW$. For a
partition $E=\dot\bigcup_{t\in T}E_t$ into \emph{strata} and words $a,b$ we put
\[
  m^{(t)}_{ab}:=\#\{e\in E_t:\ \ell_U(\src e)=a,\ \ell_V(\tgt e)=b\},\qquad
  m_{ab}:=\sum_{t\in T}m^{(t)}_{ab},
\]
and $r_a:=\sum_bm_{ab}$, $c_b:=\sum_am_{ab}$. The number $m_{ab}$ is the \emph{load} of the
ordered pair $(a,b)$.

\begin{theorem}[Constant-discrepancy labelling]\label{sec07:thm-discrepancy}
Let $G=(U,V,E)$ be a bipartite multigraph of maximum degree at most $\Delta$ with $M$
edges, let $E=\dot\bigcup_{t\in T}E_t$ be a partition, let $Q\ge0$ and $K:=2^Q$. There is a
labelling of $G$ by the $K$ words of $\{0,1\}^Q$ such that for all $t\in T$ and all words
$a,b$
\[
  \Bigl\lvert m^{(t)}_{ab}-\frac{\lvert E_t\rvert}{K^2}\Bigr\rvert
  \le4\Delta\Bigl(1-\frac1{K^2}\Bigr),\qquad
  \Bigl\lvert r_a-\frac MK\Bigr\rvert\le4\Delta\Bigl(1-\frac1K\Bigr),\qquad
  \Bigl\lvert c_b-\frac MK\Bigr\rvert\le4\Delta\Bigl(1-\frac1K\Bigr).
\]
Consequently $m^{(t)}_{ab}\le\lfloor\lvert E_t\rvert/K^2\rfloor+4\Delta$, and for every map
$\mathrm{sg}$ from the ordered pairs of words to a set,
\[
  \sum_{t\in T}\ \sum_{a,b}\ \max\bigl\{m^{(t)}_{a'b'}:\ \mathrm{sg}(a',b')=\mathrm{sg}(a,b)
  \bigr\}\le M+4\Delta\,\lvert T\rvert\,K^2 .
\]
\leans{\mbox{\lean{Atlas.constant_discrepancy_atlas}}}
\end{theorem}

\begin{proof}
Put $\delta:=2\Delta(2-2/K)=4\Delta(1-1/K)$. On the $U$ side consider the matrix with one
column for every $u\in U$, one row for every stratum $t$ with entry
$\#\{e\in E_t:\src e=u\}$, and one more row with entry $\deg(u)$. Its column sums are
$2\deg(u)\le2\Delta$. Corollary~\ref{sec07:cor-colours} gives $\ell_U\colon U\to\{0,1\}^Q$
such that $r^{(t)}_a:=\#\{e\in E_t:\ell_U(\src e)=a\}$ satisfies
$\lvert r^{(t)}_a-\lvert E_t\rvert/K\rvert\le\delta$ and $\lvert r_a-M/K\rvert\le\delta$.
On the $V$ side consider the matrix with one column for every $v\in V$, one row for every
pair $(t,a)$ with entry $\#\{e\in E_t:\tgt e=v,\ \ell_U(\src e)=a\}$, and one more row with
entry $\deg(v)$. Its column sums are again at most $2\Delta$, and
Corollary~\ref{sec07:cor-colours} gives $\ell_V\colon V\to\{0,1\}^Q$ with
$\lvert m^{(t)}_{ab}-r^{(t)}_a/K\rvert\le\delta$ and $\lvert c_b-M/K\rvert\le\delta$. Hence
$\lvert m^{(t)}_{ab}-\lvert E_t\rvert/K^2\rvert\le\delta+\delta/K=4\Delta(1-1/K^2)$.

For the consequences, $K^2m^{(t)}_{ab}\le\lvert E_t\rvert+4\Delta K^2$ and
$m^{(t)}_{ab}$ is an integer, which gives the bound with the floor. Each of the $K^2$
maxima of a stratum $t$ is then at most $\lfloor\lvert E_t\rvert/K^2\rfloor+4\Delta$, and
$K^2\lfloor\lvert E_t\rvert/K^2\rfloor\le\lvert E_t\rvert$; sum over $t$.
\end{proof}

The bounds do not depend on the names of the words. They therefore hold for a labelling by
any set of $2^Q$ words, in particular by $[L]^d$ when $L$ is a power of two. Only the case
of one stratum is used in this paper.

\subsection{Words, signatures and atlases}\label{sec07:atlases}

Let $d\ge0$ and $L\ge1$. A \emph{word} is an element $a=(a_s)_{s\in[d]}$ of $[L]^d$: one
\emph{letter} of $[L]$ for each of the $d$ \emph{directions}; there are $K:=L^d$ words. A
\emph{signature} is a family $\sigma=(\sigma_s)_{s\in[d]}$ of unordered pairs of letters
(the two letters of a pair may coincide). The signature of an ordered pair of words is
$\sigma(a,b):=(\{a_s,b_s\})_{s\in[d]}$. The \emph{active set} of $\sigma$ is the set
$D_\sigma$ of the directions $s$ in which $\sigma_s$ consists of two different letters, and
$r_\sigma:=2^{\lvert D_\sigma\rvert}$.

\begin{definition}[Atlas]\label{sec07:def-atlas}
An \emph{atlas} $\calA$ of a bipartite multigraph $G=(U,V,E)$ with words in $[L]^d$
consists of a labelling $\ell_U\colon U\to[L]^d$, $\ell_V\colon V\to[L]^d$, of a number
$c_\sigma\in\N$ of \emph{copies} for every signature $\sigma$, and of a \emph{copy index}
$\iota(e)\in\N$ for every edge $e$, such that
$\iota(e)<c_{\sigma(\ell_U(\src e),\ell_V(\tgt e))}$ and such that two different edges with
the same pair of words $(\ell_U(\src e),\ell_V(\tgt e))$ have different copy indices.
A \emph{cell} of $\calA$ is a triple $(a,b,i)$ of a \emph{source word} $a$, a \emph{target
word} $b$ and an index $i<c_{\sigma(a,b)}$. An \emph{orbit} is a pair $\omega=(\sigma,i)$
with $i<c_\sigma$; the cell $(a,b,i)$ \emph{belongs} to the orbit $(\sigma(a,b),i)$. The
edge $e$ is \emph{placed} in the cell $(\ell_U(\src e),\ell_V(\tgt e),\iota(e))$; a cell in
which no edge is placed is \emph{padded}. We write $N$ for the number of cells. For a
direction $s$ and a letter $g$, the \emph{physical block} $(s,g)$ has as \emph{row
positions} the cells with $a_s=g$ and as \emph{column positions} the cells with $b_s=g$.
\leans{\mbox{\lean{Atlas.Bigraph, Atlas.Sig, Atlas.Atlas, Atlas.Atlas.Orbit}}}
\end{definition}

Different edges are placed in different cells, so $M\le N$. The source word of the cell of
an edge is the word of its $U$-endpoint and the target word is the word of its
$V$-endpoint. Hence, for every direction $s$, all edges at a vertex $u\in U$ occupy row
positions of the single block $(s,\ell_U(u)_s)$, and all edges at $v\in V$ occupy column
positions of the block $(s,\ell_V(v)_s)$.

\begin{lemma}[Orbits and completion]\label{sec07:lem-completion}
\begin{enumerate}[label=\textup{(\roman*)}]
\item There are $\binom{L+1}{2}^d$ signatures. Exactly $r_\sigma$ ordered pairs of words
  have the signature $\sigma$, and $\sum_\sigma r_\sigma=K^2$.
\item In every atlas, an orbit $(\sigma,i)$ has exactly $r_\sigma$ cells, one for every
  ordered pair of words of signature $\sigma$; thus
  $N=\sum_{a,b}c_{\sigma(a,b)}=\sum_\sigma r_\sigma c_\sigma$, and there are
  $\sum_\sigma c_\sigma$ orbits.
\item In every atlas, $c_\sigma\ge\max\{m_{ab}:\sigma(a,b)=\sigma\}$ for every $\sigma$.
  Conversely, every labelling has an atlas with equality for every $\sigma$; it has
  $N=\sum_\sigma r_\sigma\max\{m_{ab}:\sigma(a,b)=\sigma\}$ cells, the least possible
  number for this labelling.
\end{enumerate}
\leans{\mbox{\lean{Atlas.card_sig, Atlas.card_sig_fiber, Atlas.sum_orbitSize}}
\mbox{\lean{Atlas.Atlas.card_orbit_cells, Atlas.Atlas.numCells_eq_sum_sig}}
\mbox{\lean{Atlas.exact_completion}}}
\end{lemma}

\begin{proof}
(i) A pair of words of signature $\sigma$ is chosen direction by direction: there is one
orientation of $\sigma_s$ if its letters coincide and there are two otherwise. Every
ordered pair of words has exactly one signature.
(ii) holds by the definition of cells and orbits.
(iii) The $m_{ab}$ edges from the word $a$ to the word $b$ have pairwise different copy
indices below $c_{\sigma(a,b)}$. Conversely, let $c_\sigma$ be the maximum and number the
edges from $a$ to $b$ by $0,\dots,m_{ab}-1$.
\end{proof}

An atlas is thus a completion of the labelling by full cubes: an orbit of signature
$\sigma$ is a cube of dimension $\lvert D_\sigma\rvert$, whose cells correspond to the
orientations of the pairs $\sigma_s$, $s\in D_\sigma$. Section~\ref{sec:global} makes this
identification explicit.

\subsection{Bounded atlases}\label{sec07:bounded}

\begin{definition}[Bounded atlas]\label{sec07:def-bounded}
Let $c\in\N$. An atlas of a bipartite multigraph with $M$ edges and words in $[L]^d$ is
\emph{bounded with the constant $c$} if, with $K=L^d$,
\begin{enumerate}[label=\textup{(\roman*)}]
\item every signature has at most $\lfloor M/K^2\rfloor+c$ copies;
\item the number of cells is $N\le M+cK^2$;
\item every physical block has at most $(M+cK^2)/L$ row positions and at most
  $(M+cK^2)/L$ column positions.
\end{enumerate}
\leans{\mbox{\lean{Atlas.Atlas.Bounded}}}
\end{definition}

\begin{lemma}[Block balance]\label{sec07:lem-balance}
Let an atlas with words in $[L]^d$ have at most $\lfloor M/K^2\rfloor+c$ copies of every
signature. Then it is bounded with the constant $c$. More generally, for every set
$J\subseteq[d]$ of directions and all letters $w_s$, $s\in J$, the set
$F:=\{a\in[L]^d:a_s=w_s\ (s\in J)\}$ satisfies
\[
  L^{\lvert J\rvert}\cdot\#\{\text{cells with source word in }F\}\le M+cK^2
\]
and the same bound for the cells with target word in $F$.
Moreover a bounded atlas has at most $\binom{L+1}{2}^d\bigl(\lfloor M/K^2\rfloor+c\bigr)$
orbits.
\leans{\mbox{\lean{Atlas.Atlas.fiber_balance, Atlas.Atlas.block_balance}}
\mbox{\lean{Atlas.Atlas.Bounded.of_copies_le, Atlas.Atlas.Bounded.numOrbits_le}}}
\end{lemma}

\begin{proof}
By Lemma~\ref{sec07:lem-completion}(ii) the number of cells with source word in $F$ is
$\sum_{a\in F}\sum_bc_{\sigma(a,b)}\le\lvert F\rvert\,K\,(\lfloor M/K^2\rfloor+c)$. Since
$L^{\lvert J\rvert}\lvert F\rvert=K$ and $K^2\lfloor M/K^2\rfloor\le M$, the first
inequality follows; the second is symmetric. The case $J=\emptyset$ is the bound on $N$,
and the case $J=\{s\}$ is the bound for the block $(s,w_s)$. The number of orbits is
$\sum_\sigma c_\sigma$ by Lemma~\ref{sec07:lem-completion}(ii), and there are
$\binom{L+1}{2}^d$ signatures.
\end{proof}

No relation between $K$ and $M$ is needed for the block balance: for small $M$ the bounds
are dominated by the term $cK^2$.

\begin{theorem}[Existence of bounded atlases]\label{thm:atlas}
Let $G=(U,V,E)$ be a bipartite multigraph of maximum degree at most $\Delta$ with $M$
edges, let $d\ge0$, and let $L=2^\kappa$ be a power of two; put $K:=L^d$. Then $G$ has an
atlas with words in $[L]^d$ that is bounded with the constant $4\Delta$: every signature
has at most $\lfloor M/K^2\rfloor+4\Delta$ copies, the number of cells is
\[
  N\le M+4\Delta K^2,
\]
and every physical block has at most $(M+4\Delta K^2)/L$ row positions and at most
$(M+4\Delta K^2)/L$ column positions.
\leans{\mbox{\lean{Atlas.exists_atlas}}}
\end{theorem}

\begin{proof}
The set $[L]^d$ has $K=2^{\kappa d}$ elements. By Theorem~\ref{sec07:thm-discrepancy} with
$Q=\kappa d$ and one stratum, transported along a bijection between $\{0,1\}^Q$ and
$[L]^d$, there is a labelling by $[L]^d$ with $m_{ab}\le\lfloor M/K^2\rfloor+4\Delta$ for
all words $a,b$. The atlas of Lemma~\ref{sec07:lem-completion}(iii) for this labelling has
$c_\sigma\le\lfloor M/K^2\rfloor+4\Delta$ for every $\sigma$, and
Lemma~\ref{sec07:lem-balance} applies.
\end{proof}

The theorem is a statement of existence, and the proof of Lemma~\ref{sec07:lem-two} chooses
its solution vectors by an existence argument of linear algebra. The formal development also
contains a computed labelling and its computed atlas with the same properties, bounded with
the constant $4\Delta$, and a proof that they are computed in time polynomial in the size of
the graph and in $K$ \lean{Uniform.Side.atlasOf_spec, atlasPadL_polyTime}; the construction of
Section~\ref{sec:uniform} uses this atlas.

%% file: sec08-global.tex
\section{The global decomposition and the counting identity}\label{sec:global}

A CNF, or more generally a system of local
constraints, is encoded as an \emph{incidence network}: a bipartite multigraph with a
Boolean predicate at every vertex. Its wire-equality function $W$ is decomposed, over an
atlas, into integer coefficient functions $A_\lambda$ with a bounded number of reads
(Lemma~\ref{lem:orb}); this is the decomposition to which the square lifting of
Section~\ref{sec:lift} is applied. The row splitting of Section~\ref{sec06:rowsplit} then
writes the number of solutions of the network as a signed sum of products over the blocks
of one direction (Theorem~\ref{thm:counting}); the number of terms is $2^{\gamma M}$ for
every $\gamma>0$ and suitable fixed parameters (Corollary~\ref{sec08:cor-subexp}). The
counting identity is the case of a single copy of the tuple functions of
Section~\ref{sec:lift}, and it shows where the saving of the main theorem comes from.

\subsection{Incidence networks}\label{sec08:networks}

\begin{definition}[Incidence network]\label{sec08:def-network}
A \emph{Boolean incidence network} $\calG$ consists of a finite bipartite multigraph
$G=(U,V,E)$, whose edges are called \emph{wires}, and of a \emph{local predicate} for every
vertex: $f_u\colon\{0,1\}^{E_u}\to\{0,1\}$ for $u\in U$, where $E_u:=\{e:\src e=u\}$, and
$f_v\colon\{0,1\}^{E_v}\to\{0,1\}$ for $v\in V$, where $E_v:=\{e:\tgt e=v\}$. Every wire $e$
has two independent \emph{endpoint bits}, $x_e$ at its $U$-end and $y_e$ at its $V$-end; an
\emph{assignment} is a pair $\xi=(x,y)\in\{0,1\}^E\times\{0,1\}^E$. We put
\[
  \Phi(\xi):=\prod_{u\in U}f_u(x|_{E_u})\prod_{v\in V}f_v(y|_{E_v}),\qquad
  W(\xi):=\prod_{e\in E}[x_e=y_e],\qquad P(\xi):=\Phi(\xi)\,W(\xi),
\]
and call $W$ the \emph{wire-equality function} and $Z:=\sum_{\xi}P(\xi)\in\Z$, the sum over all
$2^{2M}$ assignments, the \emph{number of solutions}. The network has maximum degree at
most $\Delta$ if $G$ has.
\leans{\mbox{\lean{Network, Network.Phi, wireEq, Network.numSolutions, CNF.toNetwork}}}
\end{definition}

The number $Z$ counts the assignments $z\in\{0,1\}^E$ of one bit to every wire for which
all local predicates hold at $x=y=z$.
\leans{\mbox{\lean{Network.numSolutions_eq_card}}}

The
\emph{incidence network of a CNF} $F$ with $q=\cl F$ clauses on $n$ declared
variables (Section~\ref{sec:ptk}) has $U=[n]$, $V=[q]$, and one wire for every literal
occurrence of $F$, joining the variable of the literal with its clause; so $M=\lits(F)$.
The predicate of a variable holds if all its bits are equal, and the predicate of a clause
holds if some occurrence $e$ of the clause carries the bit that makes its literal true
($y_e=1$ for a positive literal, $y_e=0$ for a negated one).

\begin{lemma}[The network of a CNF]\label{sec08:lem-cnf}
Let $F$ be a CNF on $n$ declared variables, and let $\calG_F$ be its incidence network.
\begin{enumerate}[label=\textup{(\roman*)}]
\item If $F$ has width at most $k$ and $\occ(F)\le\Delta$, then $\calG_F$ has maximum degree
  at most $k\Delta$.
\item The number of satisfying assignments of $F$ is $2^{u}Z$, where $Z$ is the number of
  solutions of $\calG_F$ and $u$ is the number of declared variables that do not occur in
  $F$. In particular $F$ is unsatisfiable if and only if $Z=0$.
\end{enumerate}
\leans{\mbox{\lean{CNF.toNetwork_maxDegLE, CNF.card_sat_eq}}}
\end{lemma}

\begin{proof}
(i) A clause vertex has as many wires as the clause has literals, at most $k$, and a
nonempty clause forces $\Delta\ge1$. A variable vertex has at most $k$ wires for each of
the at most $\Delta$ clauses that mention the variable (a clause may repeat a variable).
(ii) An assignment $z$ of the wires satisfies the predicates of the variables if and only
if it gives the same bit to all occurrences of each variable, that is, if it is induced by
an assignment of the occurring variables; the predicates of the clauses then say that
every clause contains a true literal. The $u$ remaining variables are free.
\end{proof}

\subsection{The cube of an orbit}\label{sec08:cube}

Fix a network $\calG$ and an atlas $\calA$ of its graph with words in $[L]^d$
(Definition~\ref{sec07:def-atlas}), with set of orbits $\Omega$ and $N$ cells. For an orbit
$\omega=(\sigma,i)$ let $D_\omega:=D_\sigma$, $d_\omega:=\lvert D_\sigma\rvert\le d$ and
$q_\omega:=2^{d_\omega}$, and let $s_1<\dots<s_{d_\omega}$ be the active directions of
$\sigma$. We identify the cells of $\omega$ with the positions of the cube
$\{0,1\}^{d_\omega}$ of Section~\ref{sec:kernel}. For a position $p$ let $a^\sigma(p)$ be
the word whose letter in the direction $s_j$ is the larger letter of $\sigma_{s_j}$ if
$p_j=1$ and the smaller one if $p_j=0$, and whose letter in a direction $s\notin D_\sigma$
is the letter of $\sigma_s$. The ordered pairs of words of signature $\sigma$ are exactly
the pairs $(a^\sigma(p),a^\sigma(\bar p))$, so by
Lemma~\ref{sec07:lem-completion}(ii) the orbit has exactly one cell
$(a^\sigma(p),a^\sigma(\bar p),i)$ for every position $p$, the \emph{cell at position $p$};
in particular $N=\sum_{\omega\in\Omega}q_\omega$.

The \emph{row} of $\omega$ at position $p$ is the $U$-side of the cell at position $p$,
and the \emph{column} at position $p'$ is the $V$-side of the cell at the antipodal
position $\bar p'$, whose target word is $a^\sigma(p')$. Thus a wire placed in the cell at
position $p$ joins the row $p$ with the column $\bar p$, as in
Section~\ref{sec06:pencil}, and the row and the column at a position $p$ both belong to the
vertices labelled by the word $a^\sigma(p)$.

\begin{definition}[Labels of an orbit, dummy labels]\label{sec08:def-labels}
Let $\xi=(x,y)$ be an assignment. The label of the row of $\omega$ at position $p$ is
$x^\omega_p:=x_e$ if a wire $e$ is placed in the cell at position $p$, and $x^\omega_p:=0$
if this cell is padded. The label of the column at position $p'$ is $y^\omega_{p'}:=y_e$ if
a wire $e$ is placed in the cell at position $\bar p'$, and $y^\omega_{p'}:=0$ if this
cell is padded. The \emph{wire function} of the orbit is
$W_\omega(\xi):=\prod_{p\in\{0,1\}^{d_\omega}}[x^\omega_p=y^\omega_{\bar p}]$.
\leans{\mbox{\lean{Atlas.Atlas.rowLabel, Atlas.Atlas.colLabel, Atlas.Atlas.orbitWire}}}
\end{definition}

The labels $0$ of the padded cells are the \emph{dummy labels}. A padded cell contributes
the factor $[0=0]=1$ to $W_\omega$, and every wire is placed in exactly one cell. Hence,
for every assignment $\xi$,
\begin{equation}\label{sec08:eq-wire-product}
  W(\xi)=\prod_{\omega\in\Omega}W_\omega(\xi).
\end{equation}
\leans{\mbox{\lean{Atlas.Atlas.existsUnique_cell, Atlas.Atlas.sum_two_pow_orbitDim}}
\mbox{\lean{Atlas.Atlas.wireEq_eq_prod_orbitWire}}}

\subsection{The global decomposition}\label{sec08:orb}

For every orbit $\omega$ let $M_\omega(t,z)$ be the tagged pencil
(Definition~\ref{sec06:def-tagged}) of the cube $\{0,1\}^{d_\omega}$ for the labels
$x^\omega,y^\omega$. An \emph{index} is a family $\lambda=(\beta_\omega)_{\omega\in\Omega}$
with $\beta_\omega=(k_\omega,\alpha_\omega)\in\N\times\N^{d_\omega}$. Its \emph{coefficient
function} and its \emph{read vector} are
\[
  A_\lambda(\xi):=\prod_{\omega\in\Omega}[t^{k_\omega}z^{\alpha_\omega}]\det M_\omega(t,z)
  \in\Z,\qquad
  r_s(\lambda):=\sum_{\omega:\ s\in D_\omega}(\alpha_\omega)_{j(\omega,s)}\quad(s\in[d]),
\]
where $j(\omega,s)$ is the index of $s$ among the active directions of $\omega$, that is,
$s=s_{j(\omega,s)}$. The number $r_s(\lambda)$ is the total number of reads across the
direction $s$. For \emph{cutoffs} $w=(w_\omega)_{\omega\in\Omega}$ the \emph{index set} is
$\Lambda:=\prod_{\omega\in\Omega}\Lambda(d_\omega,w_\omega)$; the \emph{sharp cutoffs} are
$w_\omega:=\bud(d_\omega)$. The \emph{global sign} of the atlas is the product
$\varepsilon:=(-1)^{\#\{\omega:\,d_\omega=1\}}$ of the signs of the antipodal maps of the
orbits.

\begin{lemma}[Global decomposition]\label{lem:orb}
Let $\calA$ be an atlas with words in $[L]^d$ of the graph of an incidence network, with
$N$ cells and set of orbits $\Omega$, and let $w_\omega\ge\bud(d_\omega)$ for every orbit.
\begin{enumerate}[label=\textup{(\roman*)}]
\item For every assignment $\xi$,
  \[
    W(\xi)=\varepsilon\sum_{\lambda\in\Lambda}A_\lambda(\xi).
  \]
\item Every $\lambda\in\Lambda$ satisfies $\sum_{s\in[d]}r_s(\lambda)\le\sum_\omega
  w_\omega$. For the sharp cutoffs, $\sum_\omega w_\omega\le2N\sqrt d$.
\item If $d\ge1$, every $\lambda\in\Lambda$ has a direction $s$ with
  $r_s(\lambda)\le\frac1d\sum_\omega w_\omega$; for the sharp cutoffs,
  $r_s(\lambda)\le2N/\sqrt d$.
\item For the sharp cutoffs, $\lvert\Lambda\rvert\le2^{\lvert\Omega\rvert(d^2+3d)}$. If
  moreover $\calA$ is bounded with the constant $c$, then
  $\log_2\lvert\Lambda\rvert\le(M+cK^2)\,\eta^d\,(d^2+3d)$ with $K=L^d$ and
  $\eta:=(1+1/L)/2$.
\end{enumerate}
\leans{\mbox{\lean{Atlas.Atlas.orb_decomposition}}
\mbox{\lean{Atlas.Atlas.sum_readVec_le, Atlas.Atlas.sum_readVec_le_sqrt}}
\mbox{\lean{Atlas.Atlas.exists_dir_readVec_le, Atlas.Atlas.exists_dir_readVec_le_sqrt}}
\mbox{\lean{Atlas.Atlas.card_globalIndex_sharp_le, Atlas.Atlas.logb_card_globalIndex_le}}}
\end{lemma}

\begin{proof}
(i) By Lemma~\ref{lem:orbit} for the orbit $\omega$, the product of $W_\omega(\xi)$ and the
sign of the antipodal map of $\{0,1\}^{d_\omega}$ is the sum of
$[t^kz^\alpha]\det M_\omega(t,z)$ over $(k,\alpha)\in\Lambda(d_\omega,w_\omega)$. Multiply
these identities over the orbits, expand the product of the sums, and use
\eqref{sec08:eq-wire-product} and $\varepsilon^2=1$.

(ii) By the definition of $\Lambda(d_\omega,w_\omega)$,
$\sum_sr_s(\lambda)=\sum_\omega\lvert\alpha_\omega\rvert_1\le\sum_\omega k_\omega
\le\sum_\omega w_\omega$. By Theorem~\ref{thm:integerinput}(c) and $d_\omega\le d$,
$\sum_\omega\bud(d_\omega)\le2\sqrt d\sum_\omega q_\omega=2N\sqrt d$.

(iii) follows from (ii) by averaging over the $d$ directions.

(iv) For $D\le d$ we have $\lvert\Lambda(D,W)\rvert\le(W+1)(2^D+1)^D$ and
$\bud(D)\le D\,2^D$, hence
$\lvert\Lambda(D,\bud(D))\rvert\le(D2^D+1)(2^D+1)^D\le2^{2D}\,2^{(D+1)D}\le2^{d^2+3d}$;
multiply over the orbits. In a bounded atlas
$\lvert\Omega\rvert\le\binom{L+1}{2}^d(\lfloor M/K^2\rfloor+c)\le\eta^d(M+cK^2)$ by
Lemma~\ref{sec07:lem-balance}, because $\binom{L+1}{2}=\eta L^2$.
\end{proof}

Part (i) holds for every choice of the cutoffs above the budgets. With larger cutoffs the
identity has more terms, and the bounds of (ii) and (iii) hold with $\sum_\omega w_\omega$
in place of $2N\sqrt d$. The base $\eta<1$ in (iv) reflects the fact that most signatures
have many active directions, so that most cells lie in large orbits.

\subsection{Records and block weights}\label{sec08:records}

Fix, for every $D$, every direction $j\in[D]$ and every balanced set $C$ of positions of
$\{0,1\}^D$, a permutation $\pi(C)$ adapted to $C$ in the direction $j$
(Definition~\ref{sec06:def-split}). All statements below hold for every such choice.
\leans{\mbox{\lean{Kernel.exists_isAdaptedFamily}}}

Let $s\in[d]$ be a direction of the atlas and let $\omega=(\sigma,i)$ be an orbit. If
$s\in D_\omega$, say $s=s_j$, then a position $p$ with $p_j=0$ has the smaller letter of
$\sigma_s$ in the direction $s$ and a position with $p_j=1$ the larger one. The two blocks
$R_0$, $R_1$ of the direction $j$ of the cube (Section~\ref{sec06:rowsplit}) are therefore
the parts of the orbit in the physical blocks $(s,\min\sigma_s)$ and $(s,\max\sigma_s)$. If
$s\notin D_\omega$, the whole orbit lies in the physical block of the letter of $\sigma_s$.

\begin{definition}[Records, block weights]\label{sec08:def-records}
Let $\lambda=(\beta_\omega)_\omega$ be an index and $s\in[d]$. A \emph{record} $\rho$ of
$\lambda$ in the direction $s$ assigns to every orbit $\omega$ with $s\in D_\omega$ a
record $\rho_\omega=(C_\omega,c_\omega,a_\omega)$ of $\beta_\omega$ in the direction
$j(\omega,s)$ of its cube: a balanced set $C_\omega$ with
$\lvert C_\omega\rvert=(\alpha_\omega)_{j(\omega,s)}$, a pin $c_\omega$ of $C_\omega$ and
an allocation $a_\omega\in\Alloc_{j(\omega,s)}(\beta_\omega)$. We write $\Rec(s,\lambda)$
for the set of these records and
$\sgn(\rho):=\prod_{\omega:\,s\in D_\omega}\sgn\pi(C_\omega)$. For a letter $g\in[L]$, the
\emph{weight} of the physical block $(s,g)$ is the integer
\[
  \wt_{s,g}(\lambda,\rho;\xi):=\prod_{\omega\in\Omega}\varphi_{\omega,g},
\]
where, for an orbit $\omega$ with $s\in D_\omega$, record $(C,c,a)$, $a=(k^0,\alpha^0)$ and
$\beta_\omega\ominus a=(k',\alpha')$,
\[
  \varphi_{\omega,g}:=\begin{cases}
  [t^{k^0}z^{\alpha^0}]F_0^{C,c}&\text{if }g=\min\sigma_s,\\
  [t^{k'}z^{\alpha'}]F_1^{C,c}&\text{if }g=\max\sigma_s,\\
  1&\text{otherwise,}\end{cases}
\]
with the block factors of Definition~\ref{sec06:def-split} for the labels
$x^\omega,y^\omega$; and for an orbit with $s\notin D_\omega$,
$\varphi_{\omega,g}:=[t^{k_\omega}z^{\alpha_\omega}]\det M_\omega(t,z)$ if $g$ is the
letter of $\sigma_s$ and $\varphi_{\omega,g}:=1$ otherwise.
\leans{\mbox{\lean{Atlas.Atlas.records, Atlas.Atlas.recordSign, Atlas.Atlas.blockWeight}}}
\end{definition}

The \emph{endpoint bits of the physical block} $(s,g)$ are the bits $x_e$ of the wires
whose $U$-endpoint has a word with $s$-th letter $g$ and the bits $y_e$ of the wires whose
$V$-endpoint has a word with $s$-th letter $g$. For a fixed direction $s$ every endpoint
bit belongs to exactly one block.

\begin{lemma}[Block-product form of a coefficient function]\label{sec08:lem-blockform}
For every direction $s\in[d]$, every index $\lambda$ and every assignment $\xi$,
\[
  A_\lambda(\xi)=\sum_{\rho\in\Rec(s,\lambda)}\sgn(\rho)\prod_{g\in[L]}\wt_{s,g}(\lambda,\rho;\xi),
\]
and $\wt_{s,g}(\lambda,\rho;\xi)$ depends on $\xi$ only through the endpoint bits of the
physical block $(s,g)$.
\leans{\mbox{\lean{Atlas.Atlas.globalCoeff_eq_sum_records, Atlas.Atlas.blockWeight_congr}}}
\end{lemma}

\begin{proof}
Apply Corollary~\ref{sec06:cor-coeff} to every orbit in which $s$ is active, multiply over
all orbits, and expand the product of the sums into a sum over the families of records.
In each term, collect the factors by the letter $g$ of their block. For the locality, let
$\omega$ be an orbit with $s=s_j\in D_\omega$. By Proposition~\ref{sec06:prop-rowsplit}
the factor $F_0^{C,c}$ depends only on the labels $x^\omega_p$, $y^\omega_p$ with $p_j=0$.
Such a label is $0$ or an endpoint bit of a wire at a vertex labelled by $a^\sigma(p)$,
whose $s$-th letter is $\min\sigma_s$. The same holds for $F_1^{C,c}$ and $\max\sigma_s$,
and for an orbit with $s\notin D_\omega$ all labels belong to the block of the letter of
$\sigma_s$.
\end{proof}

\begin{lemma}[Number of records]\label{sec08:lem-records}
\begin{enumerate}[label=\textup{(\roman*)}]
\item Let $\lambda\in\Lambda$ for cutoffs $w$, and let $s$ be a direction with
  $r_s(\lambda)\le J$. Then
  \[
    \lvert\Rec(s,\lambda)\rvert\le\Bigl(\sum_{j=0}^{J}\binom Nj2^j\Bigr)
    \prod_{\omega\in\Omega}(w_\omega+1)(q_\omega+1)^{d_\omega}.
  \]
\item For the sharp cutoffs and a map $\lambda\mapsto s(\lambda)$ with
  $r_{s(\lambda)}(\lambda)\le J$ for all $\lambda\in\Lambda$,
  \[
    \sum_{\lambda\in\Lambda}\lvert\Rec(s(\lambda),\lambda)\rvert
    \le2^{2\lvert\Omega\rvert(d^2+3d)}\sum_{j=0}^{J}\binom Nj2^j .
  \]
\item For $d\ge1$ and $J=\lfloor2N/\sqrt d\rfloor$,
  $\sum_{j=0}^{J}\binom Nj2^j\le(e\sqrt d)^{2N/\sqrt d}$.
\item For one orbit: let $\lambda\in\Lambda$ for cutoffs $w$, let $s$ be a direction and
  $\omega$ an orbit, and let $r_\omega$ be the exponent $(\alpha_\omega)_{j(\omega,s)}$ if
  $s\in D_\omega$ and $r_\omega:=0$ otherwise. Then $\omega$ has at most
  $\binom{q_\omega}{r_\omega}2^{r_\omega}(w_\omega+1)(q_\omega+1)^{d_\omega}$ records
  $\rho_\omega$ of $\beta_\omega$ in the direction $s$ (one if $s\notin D_\omega$). For the
  sharp cutoffs this is at most $2^{2\cdot2^d+d^2+3d}$, whatever $r_s(\lambda)$ is.
\end{enumerate}
\leans{\mbox{\lean{Atlas.Atlas.card_records_le, Atlas.Atlas.sum_card_records_le}}
\mbox{\lean{Kernel.sum_choose_mul_two_pow_le, Atlas.Atlas.card_orbitRecs_dirIndex_le}}}
\end{lemma}

\begin{proof}
(i) Let $r_\omega:=(\alpha_\omega)_{j(\omega,s)}$ for $s\in D_\omega$ and $r_\omega:=0$
otherwise, so that $\sum_\omega r_\omega=r_s(\lambda)$. An orbit with $s\in D_\omega$ has
at most $\binom{q_\omega}{r_\omega}$ balanced sets with $r_\omega$ elements, each with
$2^{r_\omega}$ pins, and at most $(w_\omega+1)(q_\omega+1)^{d_\omega}$ allocations, because
$k^0\le k_\omega\le w_\omega$ and $\alpha^0_i\le(\alpha_\omega)_i\le q_\omega$. By
Vandermonde's identity
$\prod_\omega\binom{q_\omega}{r_\omega}\le\binom{N}{r_s(\lambda)}$, since
$\sum_\omega q_\omega=N$; and $\binom Nr2^r$ with $r=r_s(\lambda)\le J$ is one term of the
sum.
(ii) As in the proof of Lemma~\ref{lem:orb}(iv),
$(\bud(D)+1)(2^D+1)^D\le2^{d^2+3d}$ for $D\le d$, and
$\lvert\Lambda\rvert\le2^{\lvert\Omega\rvert(d^2+3d)}$.
(iii) Put $t:=2N/\sqrt d$, so $J\le t$. For $j\le J$, since $\sqrt d\ge1$,
$\binom Nj2^j\le(2N)^j/j!=(\sqrt d)^jt^j/j!\le(\sqrt d)^Jt^j/j!$. Hence the sum is at
most $(\sqrt d)^Je^{t}\le(e\sqrt d)^{t}$.
(iv) The first bound is the count in the proof of (i) for the single orbit $\omega$. For the
sharp cutoffs, $\binom{q_\omega}{r_\omega}2^{r_\omega}\le2^{q_\omega}2^{q_\omega}\le
2^{2\cdot2^d}$, and $(\bud(d_\omega)+1)(q_\omega+1)^{d_\omega}\le2^{d^2+3d}$ as in (ii).
\end{proof}

Part (iv) does not follow from (i): (i) bounds the records of an index, which are families of
records of all orbits, and another orbit may have no record, so that $\Rec(s,\lambda)$ is
empty while the orbit $\omega$ has many.

\subsection{The counting identity}\label{sec08:counting}

For a direction $s$ and a letter $g$ let $\Phi_{s,g}(\xi)$ be the product of the local
predicates of the vertices whose word has $s$-th letter $g$. Every vertex has exactly one
$s$-th letter, so the local predicates factor over the blocks of the direction $s$:
\begin{equation}\label{sec08:eq-phi-product}
  \Phi(\xi)=\prod_{g\in[L]}\Phi_{s,g}(\xi)\qquad\text{for every direction }s\in[d],
\end{equation}
and $\Phi_{s,g}$ depends only on the endpoint bits of the block $(s,g)$, because all endpoint
bits at a vertex lie in the block of its letter. Together with
Lemma~\ref{sec08:lem-blockform} this writes $\Phi\cdot A_\lambda$ as a sum of products over the
blocks of one direction; Section~\ref{sec:lift} uses the factorization in this form. The
\emph{block-local sum} of the block $(s,g)$ for an index $\lambda$ and a record $\rho$ is
\[
  S_{s,g}(\lambda,\rho):=\sum_{\xi_g}\Phi_{s,g}(\xi_g)\,\wt_{s,g}(\lambda,\rho;\xi_g),
\]
the sum over the $2^b$ assignments $\xi_g$ of the $b$ endpoint bits of the block, all other
bits being set to $0$.

\begin{theorem}[Counting identity]\label{thm:counting}
Let $\calG$ be a Boolean incidence network, $\calA$ an atlas of its graph with words in
$[L]^d$, $w_\omega\ge\bud(d_\omega)$ cutoffs, and $\lambda\mapsto s(\lambda)\in[d]$ an
arbitrary choice of a direction for every index. Then the number of solutions of $\calG$
is
\[
  Z=\varepsilon\sum_{\lambda\in\Lambda}\ \sum_{\rho\in\Rec(s(\lambda),\lambda)}
  \sgn(\rho)\prod_{g\in[L]}S_{s(\lambda),g}(\lambda,\rho).
\]
If $\calA$ is bounded with the constant $c$, every physical block has at most
$2(M+cK^2)/L$ endpoint bits, $K=L^d$.
\leans{\mbox{\lean{Network.numSolutions_eq_sum_blockSum, Atlas.Atlas.blockBits_le}}}
\end{theorem}

\begin{proof}
By Lemma~\ref{lem:orb}(i),
$Z=\sum_{\xi}\Phi(\xi)W(\xi)=\varepsilon\sum_{\lambda\in\Lambda}\sum_{\xi}\Phi(\xi)A_\lambda(\xi)$. Fix
$\lambda$ and put $s:=s(\lambda)$. By Lemma~\ref{sec08:lem-blockform},
\[
  \Phi(\xi)\,A_\lambda(\xi)=\sum_{\rho\in\Rec(s,\lambda)}\sgn(\rho)
  \prod_{g\in[L]}\Phi_{s,g}(\xi)\,\wt_{s,g}(\lambda,\rho;\xi),
\]
where the factor of $g$ depends only on the endpoint bits of the block $(s,g)$. Since
these blocks partition the endpoint bits, the sum over $\xi$ of the product is the product
over $g$ of the sums over the assignments of one block, which are the numbers
$S_{s,g}(\lambda,\rho)$. For the last claim, the wires whose $U$-endpoint has the letter
$g$ in the direction $s$ are placed in different cells that are row positions of the block
$(s,g)$, of which there are at most $(M+cK^2)/L$; the same holds on the $V$ side.
\end{proof}

The identity holds for every choice of the directions. A good choice, as in
Lemma~\ref{lem:orb}(iii), is needed only to bound the number of terms.

\begin{corollary}[Fixed parameters]\label{sec08:cor-fixed}
Let $\calG$ be a network of maximum degree at most $\Delta$ with $M$ wires, let $d\ge1$,
$L=2^\kappa$ and $K=L^d$. There are an atlas $\calA$ of $\calG$ with words in $[L]^d$, bounded
with the constant $4\Delta$, and a map $\lambda\mapsto s(\lambda)$ with
$r_{s(\lambda)}(\lambda)\le2N/\sqrt d$ for all $\lambda\in\Lambda$ (sharp cutoffs), such
that the identity of Theorem~\ref{thm:counting} holds and the number of its terms
$(\lambda,\rho)$ is at most
\[
  2^{2\lvert\Omega\rvert(d^2+3d)}\sum_{j=0}^{J}\binom Nj2^j,\qquad
  J=\lfloor2N/\sqrt d\rfloor ,
\]
where $N\le M+4\Delta K^2$ and
$\lvert\Omega\rvert\le\binom{L+1}{2}^d(\lfloor M/K^2\rfloor+4\Delta)$.
\leans{\mbox{\lean{Network.counting_fixed_parameter}}}
\end{corollary}

\begin{proof}
Take the atlas of Theorem~\ref{thm:atlas}, the directions of Lemma~\ref{lem:orb}(iii), and
apply Theorem~\ref{thm:counting} and Lemmas~\ref{sec08:lem-records}(ii)
and~\ref{sec07:lem-balance}.
\end{proof}

\begin{corollary}[Counting with $2^{\gamma M}$ terms]\label{sec08:cor-subexp}
For every real $\gamma>0$ and every $\Delta$ there are $d\ge1$, $\kappa\ge0$ and a constant
$C$ such that every Boolean incidence network of maximum degree at most $\Delta$ with $M$
wires has an atlas with words in $[2^\kappa]^d$ and a choice of directions for which the
identity of Theorem~\ref{thm:counting} holds, with the sharp cutoffs, with at most
$C\,2^{\gamma M}$ terms $(\lambda,\rho)$, every physical block having at most $\gamma M+C$
endpoint bits.
\leans{\mbox{\lean{counting_subexponential}}}
\end{corollary}

\begin{proof}
Take as the nonnegative parameter $\kappa$ any positive integer with
$2/2^\kappa\le\gamma$. Then choose $d\ge1$ with
\[
  2(d^2+3d)\Bigl(\frac34\Bigr)^d+\nu_d\le\gamma,\qquad
  \nu_d:=\frac2{\sqrt d}\log_2(e\sqrt d);
\]
this is possible because both terms tend to $0$ as $d\to\infty$. Let $L=2^\kappa\ge2$,
$K=L^d$, $c=4\Delta$ and $B:=\binom{L+1}{2}\le\frac34L^2$. For the atlas and the directions
of Corollary~\ref{sec08:cor-fixed} we have
$\lvert\Omega\rvert\le B^d(\lfloor M/K^2\rfloor+c)\le(\frac34)^dM+cB^d$ and
$N\le M+cK^2$. By Lemma~\ref{sec08:lem-records}(iii) the number of terms is at most
$2^{2\lvert\Omega\rvert(d^2+3d)+\nu_dN}$, and
\[
  2\lvert\Omega\rvert(d^2+3d)+\nu_dN\le\gamma M+C',\qquad
  C':=2(d^2+3d)\,cB^d+\nu_d\,cK^2 .
\]
By Theorem~\ref{thm:counting} a block has at most $(2/L)(M+cK^2)\le\gamma M+\gamma cK^2$
endpoint bits. Take $C:=2^{C'}+\gamma cK^2$.
\end{proof}

\begin{remark}\label{sec08:rem-scope}
The corollaries bound the sizes of the index sets of an identity between integers: the
number of solutions is a signed sum of at most $C\,2^{\gamma M}$ products of $L$ numbers,
each of which is a sum over the assignments of at most $\gamma M+C$ bits. They contain no
cost model or bound on the time needed to evaluate the right-hand side.
The refutation compares the terms inside the proof system (Sections~\ref{sec:blockproduct}
and~\ref{sec:lift}), and the parameters $d$ and $L$ grow slowly with $M$
(Section~\ref{sec:network}).
\end{remark}

%% file: sec09-blockproduct.tex
\section{Block-product representations and identity tests}\label{sec:blockproduct}

A block-product representation writes an integer-valued function of Boolean variables as a
sum of products of functions of the blocks of a partition of the variables; the right-hand
side of the counting identity (Theorem~\ref{thm:counting}) and the two sides of the lifted
identities of Section~\ref{sec:lift} are of this form. This section shows that the
vanishing of such a function (Theorem~\ref{thm:common}), and the equality of two functions
represented over two \emph{different} partitions (Theorem~\ref{thm:two}), are equivalent
to finitely many evaluations and integer linear identities, without a common refinement of
the partitions. The proofs use only ring identities and the cancellation of a nonzero
integer constant. Section~\ref{sec:network} turns them into derivations of the calculus of
Section~\ref{sec:cert}; here we prove the statements about the functions.

\subsection{Representations}\label{sec09:rep}

Let $X$ be a finite set of Boolean variables. A \emph{layout} is an ordered partition
$X=X_1\sqcup\dots\sqcup X_L$ into \emph{blocks}; empty blocks are allowed. For an
assignment $x\in\{0,1\}^X$ we write $x_j$ for its restriction to $X_j$ and $x_{\le j}$,
$x_{>j}$ for its restrictions to the first $j$ blocks and to the remaining blocks. For
assignments $p$ and $x$, the assignment $(p_{\le j},x_{>j})$ equals $p$ on the first $j$
blocks and $x$ elsewhere; when only $p_{\le j}$ matters we call $p$ a \emph{prefix of
length $j$}.

\begin{definition}[Block-product representation]\label{sec09:def-rep}
An \emph{explicit integer block-product representation} $F$ in the layout
$X_1,\dots,X_L$, with a finite set $I$ of \emph{terms}, consists of \emph{coefficients}
$u\in\Z^I$ and of \emph{tables} $f_{ij}\colon\{0,1\}^{X_j}\to\Z$ for $i\in I$ and
$1\le j\le L$. It \emph{represents} the function
\[
  f(x):=\sum_{i\in I}u_i\prod_{j=1}^{L}f_{ij}(x_j).
\]
For $0\le j\le L$ the \emph{reachable vector} of length $j$ at $x$ is $v_j(x)\in\Z^I$ with
$v_j(x)_i:=\prod_{k\le j}f_{ik}(x_k)$; it depends only on $x_{\le j}$. With
$D_j(a):=\diag(f_{ij}(a))_{i\in I}$ for $a\in\{0,1\}^{X_j}$ we have
\[
  v_0=\one,\qquad v_j(x)=D_j(x_j)\,v_{j-1}(x),\qquad f(x)=u^{T}v_L(x).
\]
The \emph{width} of $F$ is the least $B$ such that all coefficients and all table entries
are less than $2^B$ in absolute value, and its \emph{size} is
$\lvert I\rvert\,(1+\sum_j2^{\lvert X_j\rvert})(B+1)$, the number of bits of its
coefficients and table entries.
\leans{\mbox{\lean{BlockProduct, BlockProduct.eval, BlockProduct.width, BlockProduct.size}}}
\end{definition}

We also use the row vector $w_j(x)\in\Z^I$, $w_j(x)_i:=u_i\prod_{k>j}f_{ik}(x_k)$, which
depends only on $x_{>j}$. For every $j$ and all assignments $p,x$,
\begin{equation}\label{sec09:eq-split}
  f(p_{\le j},x_{>j})=w_j(x)\cdot v_j(p).
\end{equation}

\begin{lemma}[Operations in a common layout]\label{sec09:lem-ops}
Let $F$ and $F'$ be representations in the same layout, with $s$ and $s'$ terms and
widths $B$ and $B'$, representing $f$ and $f'$.
\begin{enumerate}[label=\textup{(\roman*)}]
\item \emph{Restriction.} For a partial assignment $\rho$ of $X$, replacing every table by
  $a\mapsto f_{ij}(a[\rho])$, where $a[\rho]$ is $a$ overridden by $\rho$, gives a
  representation $F^\rho$ in the same layout with the same coefficients, $s$ terms and
  width at most $B$. It represents $x\mapsto f(x[\rho])$.
\item $f+f'$ and $f-f'$ have representations with $s+s'$ terms and width $\max(B,B')$;
  $f\cdot f'$ has a representation with $s\,s'$ terms and width at most $B+B'$; an integer
  multiple $c\,f$ has a representation with $s$ terms and the tables of $F$.
\item For a set $S\subseteq X$, the function $x\mapsto\sum_{a\in\{0,1\}^S}f(x[S\mapsto a])$
  has a representation with $2^{\lvert S\rvert}s$ terms whose tables are tables of
  restrictions of $F$.
\end{enumerate}
\leans{\mbox{\lean{BlockProduct.eval_restrict, BlockProduct.width_restrict_le}}
\mbox{\lean{BlockProduct.eval_add, BlockProduct.eval_sub, BlockProduct.eval_mul}}
\mbox{\lean{BlockProduct.width_add_le, BlockProduct.width_mul_le, BlockProduct.eval_sumRestrict}}}
\end{lemma}

\begin{proof}
(i) is immediate from the definition; the variables fixed by $\rho$ are kept as dummy
variables of their blocks, so that all restrictions have the same layout.
(ii) For the sum take the disjoint union of the terms; for the difference negate the
coefficients of $F'$; for the product take the terms $(i,i')$ with coefficients
$u_iu'_{i'}$ and tables $f_{ij}f'_{i'j}$.
(iii) is the sum of the $2^{\lvert S\rvert}$ restrictions of $F$ to the assignments of $S$.
\end{proof}

\subsection{Fraction-free prefix bases}\label{sec09:basis}

The reachable vectors of length $j$ span a subspace of $\Q^I$ of dimension at most
$\lvert I\rvert$, however many prefixes there are. A prefix basis selects prefixes whose
reachable vectors form a basis of this space, together with integer data that express
every reachable vector in this basis without division.

\begin{definition}[Prefix basis]\label{sec09:def-basis}
Let $0\le j\le L$. A \emph{prefix basis of length $j$} of $F$ consists of prefixes
$p_{j,1},\dots,p_{j,r}$ and of terms $i_1,\dots,i_r\in I$ such that the square matrix
$C_j:=\bigl(v_j(p_{j,h})_{i_k}\bigr)_{k,h\le r}$ has a nonzero determinant and every
reachable vector $v_j(x)$, $x\in\{0,1\}^X$, lies in the $\Q$-span of
$v_j(p_{j,1}),\dots,v_j(p_{j,r})$. Its data are
\[
  B_j:=\bigl(v_j(p_{j,h})\bigr)_{h\le r}\in\Z^{I\times r},\qquad
  \Delta_j:=\det C_j\ne0,\qquad
  M_j\in\Z^{r\times I},\quad M_jv:=\adj(C_j)\,(v_{i_k})_{k\le r},
\]
and the \emph{coordinates} $c_j(x):=M_jv_j(x)\in\Z^r$.
\leans{\mbox{\lean{BlockProduct.PrefixBasis}}}
\end{definition}

\begin{lemma}[Fraction-free prefix bases]\label{lem:basis}
Let $F$ be a block-product representation with $s$ terms in the layout $X_1,\dots,X_L$.
\begin{enumerate}[label=\textup{(\roman*)}]
\item $F$ has a prefix basis of every length $0\le j\le L$. The bases can be chosen
  \emph{nested}: every basis prefix of length $j$ agrees on the first $j-1$ blocks with a
  basis prefix of length $j-1$.
\end{enumerate}
For every prefix basis of length $j$, with $r$ prefixes:
\begin{enumerate}[label=\textup{(\roman*)},resume]
\item $r\le s$, the columns of $B_j$ are a basis of the $\Q$-span of the reachable vectors
  of length $j$, and $M_jB_j=\Delta_jI$.
\item $\Delta_j\,v_j(x)=B_j\,c_j(x)$ for every assignment $x$. More generally
  $\Delta\,v_j(x)=B_jMv_j(x)$ for every integer matrix $M$ and integer $\Delta$ with
  $MB_j=\Delta I$.
\item If $j\ge1$ and a prefix basis of length $j-1$ is given, then for every assignment
  $x$
  \[
    \Delta_j\,D_j(x_j)B_{j-1}=B_jM_j\,D_j(x_j)B_{j-1},\qquad
    M_jD_j(x_j)B_{j-1}\,c_{j-1}(x)=\Delta_{j-1}\,c_j(x).
  \]
\item If all table entries of $F$ are at most $T$ in absolute value, then
  $\lvert\Delta_j\rvert\le r!\,T^{jr}$, every entry of $M_j$ is at most
  $(r-1)!\,T^{j(r-1)}$ in absolute value, and $\lvert c_j(x)_h\rvert\le r!\,T^{jr}$ for
  all $x$ and $h$. If $F$ has width $B$, these three quantities are at most
  $2^{r(\blen(r)+jB)}$, where $\blen(r)$ is the number of binary digits of $r$.
\end{enumerate}
\leans{\mbox{\lean{BlockProduct.prefix_bases, BlockProduct.PrefixBasis.smul_vec_of_mul_mat}}
\mbox{\lean{BlockProduct.PrefixBasis.trans_mulVec_coord, BlockProduct.PrefixBasis.abs_coord_le}}
\mbox{\lean{BlockProduct.PrefixBasis.natAbs_den_le}}}
\end{lemma}

\begin{proof}
(ii), (iii). Let $v\in\Z^I$ lie in the $\Q$-span of the columns of $B_j$, say $v=B_j\mu$
with $\mu\in\Q^r$. Restricting to the rows $i_1,\dots,i_r$ gives $(v_{i_k})_k=C_j\mu$,
hence $M_jv=\adj(C_j)C_j\mu=\Delta_j\mu$ and $B_jM_jv=\Delta_jv$. For $v=v_j(x)$ this is
the first identity of (iii); for $v$ the $h$-th column of $B_j$, where $\mu$ is the $h$-th
unit vector, it gives $M_jB_j=\Delta_jI$. The columns of $B_j$ are independent because
$\det C_j\ne0$, so $r\le s$. If $MB_j=\Delta I$ and $v=B_j\mu$, then $Mv=\Delta\mu$ and
$B_jMv=\Delta v$.

(iv) The $k$-th column of $D_j(x_j)B_{j-1}$ is $D_j(x_j)v_{j-1}(p_{j-1,k})$, the reachable
vector of length $j$ at the assignment $(p_{j-1,k},x_j)$; apply (iii) to each column. For
the second identity, by (iii) for the length $j-1$,
$M_jD_j(x_j)B_{j-1}c_{j-1}(x)=\Delta_{j-1}M_jD_j(x_j)v_{j-1}(x)=\Delta_{j-1}M_jv_j(x)$.

(i) Among the finitely many reachable vectors of length $j$ choose a maximal linearly
independent family $v_j(p_{j,1}),\dots,v_j(p_{j,r})$. The matrix with these columns has
rank $r$, so $r$ of its rows are independent; they give the terms $i_1,\dots,i_r$. For a
nested family, note that by (iii) for the length $j-1$ we have
$\Delta_{j-1}v_j(x)=D_j(x_j)B_{j-1}c_{j-1}(x)$, so the reachable vectors of length $j$ lie
in the span of the columns of the matrices $D_j(a)B_{j-1}$, $a\in\{0,1\}^{X_j}$, which are
the reachable vectors at the extensions $(p_{j-1,k},a)$ of the basis prefixes of length
$j-1$. Choose the maximal independent family among these.

(v) An entry of $v_j$ is a product of $j$ table entries. The Leibniz formula bounds
$\det C_j$ by $r!\,(T^j)^r$ and the entries of $\adj(C_j)$, which are minors of order
$r-1$, by $(r-1)!\,(T^j)^{r-1}$. Since $\det C_j\ne0$ the terms $i_1,\dots,i_r$ are
distinct, so an entry of $M_j$ is an entry of $\adj(C_j)$ or $0$. By Cramer's rule,
$c_j(x)_h$ is the determinant of $C_j$ with its $h$-th column replaced by
$(v_j(x)_{i_k})_k$. For the last claim use $T=2^B-1$ and $r!\le2^{r\blen(r)}$.
\end{proof}

The identity $\Delta_jv_j=B_jc_j$ does not depend on how the left inverse $M_j$ of $B_j$
was obtained, by the second part of (iii). Multiplying it by the row vector $w_j(x)$ and
using \eqref{sec09:eq-split} gives the expansion of $f$ along a prefix basis of length
$j$:
\begin{equation}\label{sec09:eq-expand}
  \Delta_j\,f(x)=\sum_{h\le r}c_{j,h}(x)\,f(p_{j,h},x_{>j})\qquad\text{for every
  assignment }x,
\end{equation}
where $f(p_{j,h},x_{>j})$ abbreviates the value of $f$ at $((p_{j,h})_{\le j},x_{>j})$.
\leans{\mbox{\lean{BlockProduct.PrefixBasis.den_mul_eval}}}

\subsection{The common-layout test}\label{sec09:common}

\begin{theorem}[Common-layout zero test]\label{thm:common}
Let $F$ be a block-product representation of $f$ in the layout $X_1,\dots,X_L$, with
coefficients $u$, and let a prefix basis of length $L$ be given, with data
$B_L,\Delta_L,M_L$.
\begin{enumerate}[label=\textup{(\roman*)}]
\item $(u^{T}B_L)_h=f(p_{L,h})$ for every basis prefix $p_{L,h}$.
\item $\Delta_L\,f(x)=(u^{T}B_L)\cdot\bigl(M_Lv_L(x)\bigr)$ for every assignment $x$.
\item $f(x)=0$ for all $x$ if and only if $u^{T}B_L=0$, that is, if and only if $f$
  vanishes at the at most $s$ basis prefixes.
\end{enumerate}
Two representations in the same layout represent the same function if and only if the
difference representation of Lemma~\ref{sec09:lem-ops}(ii) passes the test of
\textup{(iii)}.
\leans{\mbox{\lean{BlockProduct.common_layout, BlockProduct.eval_eq_iff}}}
\end{theorem}

\begin{proof}
(i) $u^{T}v_L(p)=f(p)$ by definition. (ii) Multiply
$\Delta_Lv_L(x)=B_LM_Lv_L(x)$ (Lemma~\ref{lem:basis}(iii)) by $u^{T}$. (iii) If
$u^{T}B_L=0$ then $\Delta_Lf(x)=0$ by (ii), and $\Delta_L\ne0$; the converse is (i).
\end{proof}

\subsection{The two-layout test}\label{sec09:two}

Now let $g\colon\{0,1\}^X\to\Z$ be a second function, typically given by a representation
in another layout of the same variables. To compare $g$ with $f$ we walk through the
layout of $f$: at each level the restrictions of $g$ to the basis prefixes of $f$ must
transform as those of $f$ do.

\begin{definition}[Transition test]\label{sec09:def-transition}
Let prefix bases of $F$ of all lengths $0\le j\le L$ be given. A function
$g\colon\{0,1\}^X\to\Z$ \emph{passes the transition test of level $j$}, $1\le j\le L$, if
for every basis prefix $p_{j-1,k}$ of length $j-1$ and every assignment $x$
\begin{equation}\label{sec09:eq-transition}
  \Delta_j\,g(p_{j-1,k},x_j,x_{>j})
  =\sum_{h\le r_j}\bigl(M_jD_j(x_j)B_{j-1}\bigr)_{hk}\;g(p_{j,h},x_{>j}),
\end{equation}
where $(p_{j-1,k},x_j,x_{>j})$ equals $p_{j-1,k}$ on the first $j-1$ blocks and $x$
elsewhere.
\leans{\mbox{\lean{BlockProduct.TransitionTest}}}
\end{definition}

\begin{theorem}[Two-layout test]\label{thm:two}
Let $F$ be a block-product representation of $f$ in the layout $X_1,\dots,X_L$ with at
least one term, let prefix bases of $F$ of all lengths $0\le j\le L$ be given, and let
$g\colon\{0,1\}^X\to\Z$ be an arbitrary function. Then $f=g$ if and only if
\begin{enumerate}[label=\textup{(\alph*)}]
\item $g$ passes the transition tests of the levels $1,\dots,L$, and
\item $g(p_{L,h})=f(p_{L,h})$ for every basis prefix of length $L$.
\end{enumerate}
\leans{\mbox{\lean{BlockProduct.two_layout}}}
\end{theorem}

\begin{proof}
\emph{Completeness.} Let $g=f$; only (a) needs a proof. Apply \eqref{sec09:eq-expand} for
the length $j$ to the assignment $y:=(p_{j-1,k},x_j,x_{>j})$:
$\Delta_jf(y)=\sum_hc_{j,h}(y)f(p_{j,h},x_{>j})$. Here
$c_j(y)=M_jv_j(y)=M_jD_j(x_j)v_{j-1}(p_{j-1,k})$ is the $k$-th column of
$M_jD_j(x_j)B_{j-1}$, which gives \eqref{sec09:eq-transition}.

\emph{Soundness.} Assume (a) and (b), and put
$E_j(x):=\sum_hc_{j,h}(x)\,g(p_{j,h},x_{>j})$ for $0\le j\le L$. Since $F$ has a term, the
reachable vectors of length $0$ are all equal to $\one\ne0$; so the prefix basis of length
$0$ has one prefix, $C_0=(1)$, $\Delta_0=1$ and $c_0(x)=1$, and $E_0=g$. For $1\le j\le L$
we claim
\begin{equation}\label{sec09:eq-step}
  \Delta_j\,E_{j-1}(x)=\Delta_{j-1}\,E_j(x).
\end{equation}
Indeed, by \eqref{sec09:eq-transition} for each $k$,
\[
  \Delta_jE_{j-1}(x)=\sum_kc_{j-1,k}(x)\,\Delta_j\,g(p_{j-1,k},x_j,x_{>j})
  =\sum_h\bigl(M_jD_j(x_j)B_{j-1}c_{j-1}(x)\bigr)_h\,g(p_{j,h},x_{>j}),
\]
and $M_jD_j(x_j)B_{j-1}c_{j-1}(x)=\Delta_{j-1}c_j(x)$ by Lemma~\ref{lem:basis}(iv).
Multiplying the identities \eqref{sec09:eq-step} for the levels $1,\dots,L$, we obtain by
induction on $j$
\[
  \Bigl(\prod_{i\le j}\Delta_i\Bigr)\,g(x)=\Bigl(\prod_{i<j}\Delta_i\Bigr)\,E_j(x),
\]
without any division. Cancelling the nonzero integer $\prod_{i<L}\Delta_i$ at $j=L$ gives
$\Delta_L\,g(x)=E_L(x)=\sum_hc_{L,h}(x)\,g(p_{L,h})$. By (b) and \eqref{sec09:eq-expand}
for the length $L$ this is $\sum_hc_{L,h}(x)f(p_{L,h})=\Delta_Lf(x)$, and cancelling
$\Delta_L\ne0$ gives $g(x)=f(x)$.
\end{proof}

The theorem makes no assumption on $g$, and it holds for every choice of the prefix
bases; nested bases matter only for the cost. The hypothesis that $F$ has a term is
necessary: for a representation without terms, $f=0$, all prefix bases are empty, and
every function $g$ passes all the tests.
\leans{\mbox{\lean{BlockProduct.tests_of_isEmpty}}}

\begin{corollary}[Two representations]\label{sec09:cor-tworep}
In the situation of Theorem~\ref{thm:two}, let $g$ be represented by $G$, with $s_G$
terms, in an arbitrary layout of the same variables. For $1\le j\le L$, $k\le r_{j-1}$ and
$a\in\{0,1\}^{X_j}$, the difference of the two sides of \eqref{sec09:eq-transition} at
$x_j=a$, as a function of $x$, is represented in the layout of $G$ by
\[
  \Delta_j\,G^{(p_{j-1,k},a)}-\sum_{h\le r_j}\bigl(M_jD_j(a)B_{j-1}\bigr)_{hk}\,G^{p_{j,h}},
\]
where $G^{(p_{j-1,k},a)}$ and $G^{p_{j,h}}$ are the restrictions of $G$
(Lemma~\ref{sec09:lem-ops}(i)) that fix the first $j$ blocks of the layout of $F$ to
$(p_{j-1,k},a)$ and to $p_{j,h}$. It has $(1+r_j)\,s_G$ terms and the table entries of $G$; if the table entries of $F$ are
bounded by $T$ and the coefficients of $G$ by $U$, its coefficients are bounded by
$r_j!\,T^{jr_j}\,U$. Hence $f=g$ if and only if these representations pass the zero test
of Theorem~\ref{thm:common} in the layout of $G$, for all $j$, $k$ and $a$, and
$f(p_{L,h})=g(p_{L,h})$ for all $h$.
\leans{\mbox{\lean{BlockProduct.two_layout_rep, BlockProduct.transDiff_coeffBound}}}
\end{corollary}

\begin{proof}
A restriction of $G$ to a partial assignment is a representation in the layout of $G$
with the same number of terms (Lemma~\ref{sec09:lem-ops}(i)), whatever the relation of the
two layouts. The coefficients $(M_jD_j(a)B_{j-1})_{hk}$ are coordinates
$c_{j,h}(p_{j-1,k},a)$, as in the proof of Theorem~\ref{thm:two}, and are bounded by
Lemma~\ref{lem:basis}(v). The rest is Theorem~\ref{thm:two}.
\end{proof}

No common refinement of the two layouts occurs: both sides of every test live in the
layout of $G$, and the layout of $F$ enters only through the at most $s$ basis prefixes
per level and the $2^{\lvert X_j\rvert}$ assignments of one block. The principle is related
to identity testing for sums of read-once oblivious arithmetic branching
programs~\cite{gkst}; here the coefficients are integers, the tables are explicit, and the
only non-ring step is the cancellation of a nonzero constant.

%% file: sec10-lift.tex
\section{Nested square lifting and tuple contractions}\label{sec:lift}

The decomposition $P=\sum_{\lambda}B_\lambda$ of the target function of a network into signed
block products (Section~\ref{sec:global}) does not by itself show that an unsatisfiable network
has $P=0$: the summands cancel, they do not vanish. This section replaces $P$ by nonnegative
functions $H_r=P,H_{r-1},\dots,H_0$ obtained by summing squares over successive blocks of
variables, expands every $H_i$ as a flat sum of \emph{tuple functions} (products of $2^{r-i}$
copies of the summands $B_\lambda$ with shared variables), and shows that every tuple function
of a network is an explicit block-product representation of controlled size. The identities
between adjacent levels (Lemma~\ref{lem:lift}) and the descent from $H_0=0$ to $P=0$
(Proposition~\ref{prop:abstractlift}) are what Section~\ref{sec:network} turns into
derivations; the size bounds (Propositions~\ref{sec10:cost} and~\ref{sec10:level}) are what its
resource analysis uses. Everything in this section is a statement about integer-valued
functions; no proof system occurs.

\subsection{Square lifting}\label{sec10:sub-lift}

Let $X$ be a set of Boolean variables. An \emph{assignment} is an element $x\in\bits^X$. For a
finite set $S\subseteq X$, an assignment $x$ and $a\in\bits^S$ we write $x\fix Sa$ for the
assignment that equals $a$ on $S$ and $x$ elsewhere. All functions are integer-valued functions
of total assignments; a function \emph{does not depend} on a set $S$ of variables if it takes
the same value on any two assignments that agree outside $S$.

\begin{definition}[Square lifting]\label{sec10:def-lift}
Let $P\colon\bits^X\to\Z$ and let $Z_1,\dots,Z_r$ be finite subsets of $X$, the \emph{descent
blocks}. The \emph{square-lifted functions} $H_r,H_{r-1},\dots,H_0\colon\bits^X\to\Z$ are
\[
 H_r:=P,\qquad H_i(x):=\sum_{a\in\bits^{Z_{i+1}}}H_{i+1}\bigl(x\fix{Z_{i+1}}a\bigr)^2
 \quad(0\le i<r).
\]
\leans{\mbox{\lean{Lift.sqLift, Lift.liftLevel}}}
\end{definition}

The blocks are arbitrary finite sets: they need not be disjoint, nonempty, or cover $X$. By
induction on $r-i$, the function $H_i$ does not depend on $Z_{i+1}\cup\dots\cup Z_r$; one may
think of it as a function of a \emph{prefix}, an assignment of the remaining variables, and of
$H_i(x)$ as a weighted count of the extensions of the prefix of $x$. If the blocks cover $X$,
then $H_0$ is a constant. The application has $X$ finite and $Z_1,\dots,Z_r$ a partition of
$X$, but neither assumption is used before Section~\ref{sec:network}.

\begin{lemma}[Values of the square-lifted functions]\label{sec10:values}
Let $P$ take values in $\{0,1\}$, let $|Z_j|\le b$ for all $j$, and let $0\le i\le r$. Put
$E_i:=\sum_{j=i+1}^{r}2^{\,j-i-1}|Z_j|$. For every assignment $x$:
\begin{enumerate}[label=\textup{(\roman*)}]
\item $H_i(x)\ge0$;
\item $H_i(x)>0$ if and only if $P(y)=1$ for some $y$ that agrees with $x$ outside
 $Z_{i+1}\cup\dots\cup Z_r$;
\item $H_i(x)\le2^{E_i}$, and $E_i\le b\,(2^{r-i}-1)$.
\end{enumerate}
More generally, if $P$ is integer-valued with $|P|\le m$, then $|H_i|\le2^{E_i}m^{2^{r-i}}$,
and $H_i(x)\ne0$ if and only if $P(y)\ne0$ for some $y$ as in \textup{(ii)}.
\leans{\mbox{\lean{Lift.liftLevel_values, Lift.abs_sqLift_le}} \mbox{\lean{Lift.sqLift_ne_zero_iff}}}
\end{lemma}

\begin{proof}
We use downward induction on $i$. For $i=r$ all claims hold because $H_r=P$ and $E_r=0$. Let
$i<r$. A sum of squares of integers is nonnegative, and it is nonzero if and only if one of
the squared numbers is nonzero. Hence $H_i(x)\ne0$ if and only if
$H_{i+1}(x\fix{Z_{i+1}}a)\ne0$ for some $a$, which by the induction hypothesis holds if and
only if $P(y)\ne0$ for some $y$ that agrees with $x\fix{Z_{i+1}}a$ outside
$Z_{i+2}\cup\dots\cup Z_r$ for some $a$, that is, with $x$ outside
$Z_{i+1}\cup\dots\cup Z_r$. For the bound, the sum has $2^{|Z_{i+1}|}$ terms, each at most
$(2^{E_{i+1}}m^{2^{r-i-1}})^2$, and $E_i=|Z_{i+1}|+2E_{i+1}$. Finally
$E_i\le b\sum_{j=i+1}^r2^{j-i-1}=b(2^{r-i}-1)$. For $P$ with values in $\{0,1\}$ we have
$m=1$, and nonzero values of $P$ and of $H_i$ are positive.
\end{proof}

The bound in (iii) is attained by $P\equiv1$. In particular the values of $H_0$ may have
$b\,(2^r-1)$ bits; the parameters of Section~\ref{sec:network} keep $2^r$ small.

\subsection{Tuple functions and the level identities}\label{sec10:sub-tuple}

Let $\Lambda$ be a finite set and $(B_\lambda)_{\lambda\in\Lambda}$ a family of functions
$\bits^X\to\Z$; in the application, $P=\sum_\lambda B_\lambda$ is the decomposition of
Lemma~\ref{lem:orb}. Squaring a sum of $|\Lambda|$ terms produces $|\Lambda|^2$ products, and
$r-i$ nested squarings produce products of $T_i:=2^{r-i}$ factors. We index them by the leaves
of a binary tree.

\begin{definition}[Tuples and tuple functions]\label{sec10:def-tuple}
For $0\le i\le r$ let $\mathcal T_i$ be the complete binary tree of depth $r-i$; it has
$T_i=2^{r-i}$ leaves. A \emph{tuple of level $i$} is a labelling
$\boldsymbol\lambda\in\Lambda^{T_i}$ of the leaves of $\mathcal T_i$ by elements of $\Lambda$.
For $i<r$ its \emph{halves} $\boldsymbol\lambda_L,\boldsymbol\lambda_R\in\Lambda^{T_{i+1}}$
are its restrictions to the leaves below the left and the right child of the root;
$\boldsymbol\lambda\mapsto(\boldsymbol\lambda_L,\boldsymbol\lambda_R)$ is a bijection
$\Lambda^{T_i}\to\Lambda^{T_{i+1}}\times\Lambda^{T_{i+1}}$. The \emph{tuple functions}
$G_{i,\boldsymbol\lambda}\colon\bits^X\to\Z$ are defined by $G_{r,(\lambda)}:=B_\lambda$ and
the \emph{parent identity}
\begin{equation}\label{sec10:eq-parent}
 G_{i,\boldsymbol\lambda}(x):=\sum_{a\in\bits^{Z_{i+1}}}
 G_{i+1,\boldsymbol\lambda_L}\bigl(x\fix{Z_{i+1}}a\bigr)\,
 G_{i+1,\boldsymbol\lambda_R}\bigl(x\fix{Z_{i+1}}a\bigr)\qquad(0\le i<r).
\end{equation}
The \emph{flat sum} of level $i$ is
$F_i:=\sum_{\boldsymbol\lambda\in\Lambda^{T_i}}G_{i,\boldsymbol\lambda}$.
\leans{\mbox{\lean{Lift.Tuple, Lift.tupleFn, Lift.flatSum}}}
\end{definition}

\begin{lemma}[Level identities]\label{lem:lift}
Let $(B_\lambda)_{\lambda\in\Lambda}$ be a finite family of integer-valued functions on
$\bits^X$ and $Z_1,\dots,Z_r$ finite sets of variables.
\begin{enumerate}[label=\textup{(\roman*)}]
\item For every $i<r$ and every assignment $x$,
 \begin{equation}\label{sec10:eq-adjacent}
 F_i(x)=\sum_{a\in\bits^{Z_{i+1}}}F_{i+1}\bigl(x\fix{Z_{i+1}}a\bigr)^2 .
 \end{equation}
\item If $P=\sum_{\lambda\in\Lambda}B_\lambda$, then
 $H_i=F_i=\sum_{\boldsymbol\lambda\in\Lambda^{T_i}}G_{i,\boldsymbol\lambda}$ for every
 $0\le i\le r$.
\item There are $|\Lambda|^{2^{r-i}}$ tuples of level $i$.
\end{enumerate}
\leans{\mbox{\lean{Lift.lift_sem, Lift.flatSum_drop}}}
\end{lemma}

\begin{proof}
(i) Sum the parent identity~\eqref{sec10:eq-parent} over all tuples of level $i$, exchange
the two sums, and reindex the tuples by their halves:
\[
 F_i(x)=\sum_{a}\ \sum_{\boldsymbol\mu,\boldsymbol\nu\in\Lambda^{T_{i+1}}}
 G_{i+1,\boldsymbol\mu}(x\fix{Z_{i+1}}a)\,G_{i+1,\boldsymbol\nu}(x\fix{Z_{i+1}}a)
 =\sum_{a}\Bigl(\sum_{\boldsymbol\mu}G_{i+1,\boldsymbol\mu}(x\fix{Z_{i+1}}a)\Bigr)^2 ,
\]
by the distributive law for a product of two sums. (ii) For $i=r$ both sides are
$\sum_\lambda B_\lambda=P$. If $H_{i+1}=F_{i+1}$, then (i) and the definition of $H_i$ give
$H_i=F_i$. (iii) A tuple is a function on a set of $2^{r-i}$ leaves.
\end{proof}

The identity~\eqref{sec10:eq-adjacent} relates two \emph{flat} sums: neither side is
defined in terms of the other. This is the form in which Section~\ref{sec:network} certifies
it, and the reason why the depth of the resulting proofs does not grow with $r$. The tuple
functions obey the same bound as the lifted values: by the induction of
Lemma~\ref{sec10:values}, if $|B_\lambda|\le m$ for all $\lambda$, then
$|G_{i,\boldsymbol\lambda}|\le2^{E_i}m^{T_i}$ for every tuple
\lean{Lift.abs_tupleFn_le}.

\begin{proposition}[Descent]\label{prop:abstractlift}
Let $P=\sum_{\lambda\in\Lambda}B_\lambda$ with integer-valued functions $B_\lambda$ on
$\bits^X$ (no assumption on the values of $P$), let $Z_1,\dots,Z_r$ be finite sets of
variables, and let $F_0,\dots,F_r$ be the flat sums.
\begin{enumerate}[label=\textup{(\roman*)}]
\item If $P$ vanishes identically, then every $F_i$ vanishes identically.
\item If $i<r$ and $F_i(x)=0$, then $F_{i+1}(x\fix{Z_{i+1}}a)=0$ for every
 $a\in\bits^{Z_{i+1}}$.
\item If $F_0$ vanishes identically, then $P$ vanishes identically.
\end{enumerate}
If the blocks cover $X$, then $F_0$ is a constant, and $F_0=0$ if and only if $P\equiv0$.
\leans{\mbox{\lean{Lift.abstractLift_sem, Lift.flatSum_eq_zero_iff_of_cover}}}
\end{proposition}

\begin{proof}
(i) By Lemma~\ref{lem:lift}\,(ii), $F_i=H_i$, and $H_i\equiv0$ when $P\equiv0$ by the general
form of Lemma~\ref{sec10:values}. (ii) By~\eqref{sec10:eq-adjacent}, $F_i(x)$ is a sum of
squares of the integers $F_{i+1}(x\fix{Z_{i+1}}a)$; a sum of squares of integers vanishes only
if every term does. (iii) We show by induction on $i$ that $F_i\equiv0$. For $i=0$ this is the
hypothesis. If $F_i\equiv0$ and $y$ is any assignment, then $y=y\fix{Z_{i+1}}a$ for
$a:=y|_{Z_{i+1}}$, so $F_{i+1}(y)=0$ by (ii) applied to $x:=y$. At $i=r$ we get
$P=F_r\equiv0$. The last assertion follows from (i), (iii) and the remark after
Definition~\ref{sec10:def-lift}.
\end{proof}

The proof of (iii) uses three ingredients only: the adjacent-level
identities~\eqref{sec10:eq-adjacent}, the fact that a vanishing sum of squares has vanishing
terms, and the terminal identity $F_r=P$. It does not use that the individual tuple functions
vanish, and in general they do not: the summands $B_\lambda$ are signed and cancel (already
for $\Lambda=\{\lambda,\mu\}$ and $B_\mu=-B_\lambda\ne0$ all four tuple functions of level $r-1$ can be
nonzero while their sum is zero). Positivity can be used only after the signed sums have been
formed; the squares are what makes this possible level by level.

\subsection{Tuple functions are contractions with sharing}\label{sec10:sub-sharing}

Unfolding the recursion~\eqref{sec10:eq-parent} shows that $G_{i,\boldsymbol\lambda}$ is a
sum of products of $T_i$ copies of leaf functions, in which the copies share the assignments
chosen at their common ancestors. We make this explicit, because it is the reason why tuple
functions inherit the block structure of the functions $B_\lambda$.

\begin{definition}[Contraction with sharing]\label{sec10:def-contraction}
Let $J$ be a finite set of \emph{copies}, $V$ a finite set of \emph{summed variables}, and
$\rho=(\rho_j)_{j\in J}$ a \emph{sharing pattern}: maps $\rho_j\colon X\to V\sqcup\{\ast\}$.
For $\xi\in\bits^X$ and $y\in\bits^V$, the assignment $x^{(j)}(\xi,y)\in\bits^X$ \emph{seen by
the copy $j$} has the value $y(v)$ at a variable $x$ with $\rho_j(x)=v\in V$, and the value
$\xi(x)$ at a variable with $\rho_j(x)=\ast$. The \emph{contraction} of functions
$F_j\colon\bits^X\to\Z$ $(j\in J)$ along $\rho$ is
\[
 \Con_\rho(F)(\xi):=\sum_{y\in\bits^V}\ \prod_{j\in J}F_j\bigl(x^{(j)}(\xi,y)\bigr).
\]
The pattern has \emph{common origins} if there is a map $o\colon V\to X$ such that
$\rho_j(x)=v$ implies $o(v)=x$: a summed variable is read, by every copy that reads it, in
place of one and the same original variable.
\leans{\mbox{\lean{Lift.contraction, Lift.HasOrigin}}}
\end{definition}

For level $i$, the \emph{sharing pattern of the squaring tree} has the leaves of
$\mathcal T_i$ as copies and one summed variable $(\nu,x)$ for every inner node $\nu$ of
$\mathcal T_i$ of depth $t$ $(0\le t<r-i)$ and every $x\in Z_{i+1+t}$, with origin
$o(\nu,x):=x$. The leaf $p$ reads a variable $x$ from $(\nu,x)$, where $\nu$ is the ancestor of
$p$ of depth $t$ and $t$ is the largest index with $x\in Z_{i+1+t}$; it reads $x$ from the
retained assignment $\xi$ if $x\notin Z_{i+1}\cup\dots\cup Z_r$.

\begin{lemma}[Tuple functions as contractions]\label{sec10:contraction}
For every level $i$, every tuple $\boldsymbol\lambda\in\Lambda^{T_i}$ and every
$\xi\in\bits^X$,
\[
 G_{i,\boldsymbol\lambda}(\xi)=\Con_\rho\bigl((B_{\lambda_p})_{p}\bigr)(\xi)
 =\sum_{y\in\bits^{V}}\ \prod_{p\text{ leaf of }\mathcal T_i}
 B_{\lambda_p}\bigl(x^{(p)}(\xi,y)\bigr),
\]
where $\rho$ is the sharing pattern of the squaring tree of level $i$. This pattern has
common origins; it has $|V|=E_i=\sum_{j>i}2^{j-i-1}|Z_j|$ summed variables, and every original
variable is the origin of at most $T_i-1$ of them.
\leans{\mbox{\lean{Lift.tupleFn_eq_contraction, Lift.card_treeVar}} \mbox{\lean{Lift.card_treeVar_orig_le}}}
\end{lemma}

\begin{proof}
Downward induction on $i$. For $i=r$ the tree is a single leaf, $V=\emptyset$, the leaf sees
$\xi$, and both sides are $B_\lambda(\xi)$. For $i<r$, the summed variables of $\mathcal T_i$
are those of the root, a copy of $Z_{i+1}$, and those of the two subtrees below the children
of the root, each a copy of $\mathcal T_{i+1}$. An assignment $y$ of $V$ is a triple
$(a,y_L,y_R)$, and a leaf $p$ below the left child sees the assignment
$x^{(p)}(\xi\fix{Z_{i+1}}a,y_L)$ computed in the left subtree: a variable that is summed in
the subtree is read there, and any other variable of $Z_{i+1}$ is read from the root. Hence
the sum over $y$ of the product over all leaves is the sum over $a$ of the product of the two
sums over $y_L$ and $y_R$, which by the induction hypothesis are the two factors
of~\eqref{sec10:eq-parent}. The counts follow from the same decomposition: the numbers
$v_i$ of summed variables satisfy $v_i=|Z_{i+1}|+2v_{i+1}$, and the number $n_i(x)$ of summed
variables with origin $x$ satisfies $n_i(x)\le1+2n_{i+1}(x)$, so $n_i(x)\le2^{r-i}-1$.
\end{proof}

\begin{lemma}[Contractions of block-local products]\label{sec10:blockfactor}
Let $\mathrm{blk}\colon X\to\beta$ be a partition of the variables into finitely many
\emph{blocks}, let $\rho$ be a sharing pattern with common origins $o$, and let every copy be a
product $F_j=\prod_{g\in\beta}f_{j,g}$ of functions $f_{j,g}$ that depend only on the
variables of the block $g$. Then
\[
 \Con_\rho(F)(\xi)=\prod_{g\in\beta}\ \sum_{y\in Y_g}\ \prod_{j\in J}
 f_{j,g}\bigl(x^{(j)}(\xi,y)\bigr),
\]
where $Y_g$ is the set of assignments of $V$ that vanish outside
$V_g:=\{v:\mathrm{blk}(o(v))=g\}$, the summed copies of the variables of the block $g$. The
factor of $g$ depends only on the values of $\xi$ on the block $g$.
\leans{\mbox{\lean{Lift.contraction_blockProduct, Lift.tupleFn_blockProduct}}}
\end{lemma}

\begin{proof}
The sets $V_g$ partition $V$. By the common origins, the value that the copy $j$ sees at a
variable $x$ of the block $g$ is either $\xi(x)$ or $y(v)$ for some $v$ with $o(v)=x$, hence
$v\in V_g$. So $f_{j,g}(x^{(j)}(\xi,y))$ depends only on $\xi|_g$ and on the restriction of $y$
to $V_g$. Writing $y=(y_g)_g$, the summand $\prod_j\prod_gf_{j,g}$ is a product over $g$ of
functions of $y_g$, and the sum over $y$ of such a product is the product over $g$ of the sums
over $y_g$.
\end{proof}

When the summands $B_\lambda$ are sums of products over the blocks of one partition, the
tuple functions are sums of products over the same blocks, whatever the descent blocks are:
the descent blocks and the blocks of the partition are unrelated.

\subsection{A direction that is good for a tuple and all its subtuples}\label{sec10:sub-heredity}

The number of terms of the representation of a summand $B_\lambda$ in the blocks of a
direction $s$ is governed by the read $r_s(\lambda)$ of $\lambda$ in that direction
(Section~\ref{sec:global}). For a tuple $\boldsymbol\lambda=(\lambda_j)_{j\in J}$, indexed by
any finite set $J$, the \emph{read budget} in direction $s$ is
$R_s(\boldsymbol\lambda):=\sum_{j\in J}r_s(\lambda_j)$. A \emph{subtuple} of
$\boldsymbol\lambda$ is $(\lambda_{e(j')})_{j'\in J'}$ for an injective map $e\colon J'\to J$;
the halves of a tuple of the squaring tree are subtuples.

\begin{lemma}[Hereditary good direction]\label{lem:tuple}
Let $r_s(\lambda)\in\N$ be given for $\lambda\in\Lambda$ and $s$ in a set of $d\ge1$
directions, and let $\boldsymbol\lambda=(\lambda_j)_{j\in J}$ be a tuple of length $T=|J|$
with $\sum_sr_s(\lambda_j)\le w$ for every $j$. Then there is a direction $s$ with
\[
 d\cdot R_s(\boldsymbol\lambda)\le T\,w ,
\]
and for this $s$ every subtuple $\boldsymbol\mu$ of $\boldsymbol\lambda$ satisfies
$R_s(\boldsymbol\mu)\le R_s(\boldsymbol\lambda)$, hence $d\cdot R_s(\boldsymbol\mu)\le T\,w$.
In particular, for an atlas with $N$ cells and words in $[L]^d$, $d\ge1$, and a tuple
$\boldsymbol\lambda$ of $T$ indices of the sharp index set $\Lambda$ of Lemma~\ref{lem:orb},
there is a direction $s$ with
\[
 R_s(\boldsymbol\mu)\le R_s(\boldsymbol\lambda)\le\frac{2\,T\,N}{\sqrt d}
 \qquad\text{for every subtuple }\boldsymbol\mu\text{ of }\boldsymbol\lambda .
\]
\leans{\mbox{\lean{Lift.tuple_heredity}} \mbox{\lean{Atlas.Atlas.exists_dir_tuple_readBudget_le_sqrt}}}
\end{lemma}

\begin{proof}
We have $\sum_sR_s(\boldsymbol\lambda)=\sum_j\sum_sr_s(\lambda_j)\le T\,w$, so some direction
has $d\,R_s(\boldsymbol\lambda)\le T\,w$. The reads are nonnegative, so the sum over a
subfamily of the entries is at most the sum over all entries. For the atlas, every index of
the sharp index set has total read $\sum_sr_s(\lambda)\le2N\sqrt d$ by Lemma~\ref{lem:orb};
take $w=2N\sqrt d$ and divide by $d=\sqrt d\cdot\sqrt d$.
\end{proof}

The bound for a subtuple is in terms of the length $T$ of the parent. The bound
$2T'N/\sqrt d$ with the length $T'$ of the subtuple fails in general for the direction chosen
for the parent; this is harmless, because the cost bounds below are monotone in the length.

\subsection{The leaves and the tuple functions of a network}\label{sec10:sub-network}

We fix a Boolean incidence network on a bipartite multigraph $(U,V,E)$ with $M=|E|$ wires
(Section~\ref{sec:global}). Its variables are the $2M$ endpoint bits, the bit $x_e$ at the
$U$-end and the bit $y_e$ at the $V$-end of every wire $e$; so $X=E\sqcup E$ and
$\xi\in\bits^{E\sqcup E}$. Its target function is $P=\Phi\cdot W$, the product of the
indicators of all local predicates and of all wire equalities. We also fix an atlas with
words in $[L]^d$, $L\ge1$, with $N$ cells and with the set $\Omega$ of orbits, the orbit
$\omega$ having dimension $d_\omega\le d$ and $q_\omega=2^{d_\omega}$ cells, and we assume
that the atlas is bounded with a constant $c$ (Definition~\ref{sec07:def-bounded}). We write
$K:=L^d$, $M^+:=M+cK^2$ and $\eta:=(1+1/L)/2$, so that $N\le M^+$ and
$\orb\le M^+\eta^d$. Let $\Lambda$ be the index set of the sharp cutoffs. We use the
following facts from Sections~\ref{sec:kernel} to~\ref{sec:global}.
\begin{enumerate}[label=\textup{(\alph*)}]
\item (Lemma~\ref{lem:orb}.) $W=\varepsilon\sum_{\lambda\in\Lambda}A_\lambda$ with a sign
 $\varepsilon=\pm1$, where $A_\lambda$ is a product over the orbits of coefficient functions
 of their tagged determinants; and $\log_2|\Lambda|\le\orb\,(d^2+3d)$.
\item (Physical blocks.) For a direction $s\in[d]$, the \emph{physical block} $(s,g)$ of a
 letter $g\in[L]$ consists of the bits $x_e$ with $s$-th letter $g$ in the word of the
 $U$-end of $e$, and the bits $y_e$ with $s$-th letter $g$ in the word of the $V$-end. The
 blocks $(s,g)$, $g\in[L]$, partition the $2M$ endpoint bits; this partition is the
 \emph{layout of the direction $s$}. A block has at most $2M^+/L$ bits
 (Theorem~\ref{thm:counting}). The predicate indicators factor as
 $\Phi=\prod_g\Phi_{s,g}$ by~\eqref{sec08:eq-phi-product}, where $\Phi_{s,g}$ is the product
 of the predicates of the vertices whose word has $s$-th letter $g$ and depends only on the
 bits of the block $(s,g)$.
\item (Row splitting; Definition~\ref{sec08:def-records} and
 Lemma~\ref{sec08:lem-blockform}.) For a direction $s$ and an index $\lambda$ there is a
 finite set $\Rec(s,\lambda)$ of \emph{records} (for every orbit in which $s$ is active: a
 set of crossing rows, a pin for each of them, and an allocation of the exponents of
 $\lambda$ to the two letters that the orbit meets in direction $s$), signs
 $\sgn(\rho)=\pm1$ and integer \emph{block weights} $\wt_{s,g}(\lambda,\rho;\xi)$, depending
 only on the bits of the block $(s,g)$, such that
 \begin{equation}\label{sec10:eq-rowsplit}
 \Phi(\xi)\,A_\lambda(\xi)=\sum_{\rho\in\Rec(s,\lambda)}\sgn(\rho)
 \prod_{g\in[L]}\Phi_{s,g}(\xi)\,\wt_{s,g}(\lambda,\rho;\xi)
 \end{equation}
 \lean{Network.Phi_mul_globalCoeff}. The crossing rows of a record of $\lambda$ form a set of
 exactly $r_s(\lambda)$ of the $N$ cells, so that
 \begin{equation}\label{sec10:eq-reccount}
 |\Rec(s,\lambda)|\le\binom{N}{r_s(\lambda)}2^{r_s(\lambda)}\cdot Q,\qquad
 Q\le2^{\orb\,(d^2+3d)},
 \end{equation}
 where $Q$ bounds the number of allocations. This is the count of
 Lemma~\ref{sec08:lem-records} with the binomial coefficient at the exact read
 \lean{Atlas.Atlas.card_records_le_choose}.
\end{enumerate}
The signs in (c) depend on the family of adapted row permutations, which is fixed in
Section~\ref{sec:global}. The \emph{leaf functions} of the network are
\[
 B_\lambda:=\varepsilon\,\Phi\,A_\lambda\qquad(\lambda\in\Lambda),
\]
with the sign inside, so that $P=\sum_\lambda B_\lambda$ holds literally.

\begin{lemma}[Terminal expansion]\label{lem:terminal}
For the network, the atlas and the index set $\Lambda$ fixed above:
\begin{enumerate}[label=\textup{(\roman*)}]
\item $P=\sum_{\lambda\in\Lambda}B_\lambda$, and $P$ is the $0/1$ indicator of the solutions:
 $P(\xi)=1$ if $x_e=y_e$ for every wire and all local predicates hold, and $P(\xi)=0$
 otherwise;
\item for every direction $s$ and every $\lambda$, the function $B_\lambda$ is the value of
 the block-product representation $\rep_s(\lambda)$ in the layout of the direction $s$ that has
 one term for every record $\rho\in\Rec(s,\lambda)$, with coefficient
 $\varepsilon\sgn(\rho)=\pm1$ and with the table of the block $g$ given by
 $f_{\lambda,\rho,g}:=\Phi_{s,g}\cdot\wt_{s,g}(\lambda,\rho;\cdot)$;
\item consequently $P=\sum_{\lambda\in\Lambda}\rep_{s(\lambda)}(\lambda)$ for every choice
 $\lambda\mapsto s(\lambda)$ of a direction for every index.
\end{enumerate}
\leans{\mbox{\lean{Network.terminal_sem}}}
\end{lemma}

\begin{proof}
(i) Multiply $W=\varepsilon\sum_\lambda A_\lambda$ by $\Phi$. The second statement holds
because $\Phi$ and $W$ are products of $0/1$ indicators. (ii) This is~\eqref{sec10:eq-rowsplit}
multiplied by $\varepsilon$; the factor of the block $g$ depends only on the bits of that
block, so it is a table on the block. (iii) Replace every summand of (i) by its
representation.
\end{proof}

The identity (iii) holds for every choice of directions; a good direction matters only for
the number of terms. The same is true for tuples.

\begin{proposition}[Representation of a tuple function]\label{sec10:tuplerep}
Let $Z_1,\dots,Z_r$ be finite sets of endpoint bits, $0\le i\le r$, and
$\boldsymbol\lambda=(\lambda_p)_p$ a tuple of level $i$ of indices of the atlas. For every
direction $s$, the tuple function $G_{i,\boldsymbol\lambda}$ of the leaf functions is the
value of the block-product representation $\rep_s(\boldsymbol\lambda)$ in the layout of the
direction $s$ defined as follows:
\begin{enumerate}[label=\textup{(\roman*)}]
\item it has one term for every family $\boldsymbol\rho=(\rho_p)_p$ of records
 $\rho_p\in\Rec(s,\lambda_p)$, so $\prod_p|\Rec(s,\lambda_p)|$ terms;
\item the coefficient of $\boldsymbol\rho$ is $\prod_p\varepsilon\sgn(\rho_p)=\pm1$;
\item the table of $\boldsymbol\rho$ in the block $g$ is
 \[
 S_g(\boldsymbol\lambda,\boldsymbol\rho;\xi):=\sum_{y\in Y_g}\ \prod_{p}
 f_{\lambda_p,\rho_p,g}\bigl(x^{(p)}(\xi,y)\bigr),
 \]
 the sum over the assignments of the summed copies of the bits of the physical block $(s,g)$
 in the squaring tree of level $i$; it depends only on the bits of the block $(s,g)$.
\end{enumerate}
For $i=r$ this is the representation $\rep_s(\lambda)$ of Lemma~\ref{lem:terminal}.
\leans{\mbox{\lean{Network.tuple_sem}}}
\end{proposition}

\begin{proof}
By Lemma~\ref{sec10:contraction}, $G_{i,\boldsymbol\lambda}$ is the contraction of the copies
$B_{\lambda_p}$ along the sharing pattern of the squaring tree, which has common origins. A
contraction is additive in every copy. Expanding every copy by
Lemma~\ref{lem:terminal}\,(ii) therefore gives
\[
 G_{i,\boldsymbol\lambda}=\sum_{\boldsymbol\rho}\Bigl(\prod_p\varepsilon\sgn(\rho_p)\Bigr)
 \Con_\rho\Bigl(\bigl(\textstyle\prod_gf_{\lambda_p,\rho_p,g}\bigr)_p\Bigr),
\]
and by Lemma~\ref{sec10:blockfactor}, applied to the partition into the physical blocks of
$s$, the contraction of the term $\boldsymbol\rho$ is $\prod_gS_g(\boldsymbol\lambda,
\boldsymbol\rho;\cdot)$ with $S_g$ depending only on the block $(s,g)$.
\end{proof}

The list of terms is the full product of the record sets of the leaves. A pin of one copy
may contradict a pin of another copy of the same bit; such terms have a zero table and are
kept, so that the index set does not depend on the values of the functions. The layout is the
same at every level: a bit of the block that is summed at level $i$ is a variable of the
table on which the table does not depend.

We measure a block-product representation by its \emph{size}, the number of bits of all its
coefficients and table entries written with a common width
(Definition~\ref{sec09:def-rep}).

\begin{proposition}[Cost of a tuple representation]\label{sec10:cost}
Let $\boldsymbol\lambda$ be a tuple of level $i$ of indices of the sharp index set,
$T=2^{r-i}$, let $s$ be a direction and $J\ge R_s(\boldsymbol\lambda)$. With
$\beta:=\lfloor2M^+/L\rfloor$, the representation $\rep_s(\boldsymbol\lambda)$ has size at most
\begin{equation}\label{sec10:eq-SB}
 \SB(T,J):=2^{\,T\,\orb\,(d^2+3d)}\cdot\sum_{j\le J}\binom{TN}{j}2^j\cdot
 \bigl(1+L\,2^{\beta}\bigr)\cdot\bigl((T-1)\beta+T(8d+1)N+2\bigr).
\end{equation}
If moreover $J\le2TN$, then
\begin{equation}\label{sec10:eq-SBclosed}
 \SB(T,J)\le2^{\,T M^+\eta^d(d^2+3d)}\cdot\Bigl(\frac{2e\,TN}{J}\Bigr)^{J}\cdot
 \bigl(1+L\,2^{2M^+/L}\bigr)\cdot\Bigl((T-1)\frac{2M^+}{L}+T(8d+1)N+2\Bigr),
\end{equation}
where the second factor is read as $1$ for $J=0$.
\leans{\mbox{\lean{Network.tuple_cost, Atlas.Atlas.tupleSizeBound}}}
\end{proposition}

\begin{proof}
The size of a representation is the product of its number of terms, of the number of table
entries of a term plus one, and of the number of magnitude bits of an entry plus one. The
first two factors of~\eqref{sec10:eq-SB} bound the number of terms, the third and the fourth
the other two quantities.

\emph{Terms.} By~\eqref{sec10:eq-reccount} the number of terms is at most
$Q^T\prod_p\binom{N}{r_s(\lambda_p)}2^{r_s(\lambda_p)}$. The product of the binomial
coefficients is at most $\binom{TN}{R_s(\boldsymbol\lambda)}$, by the Vandermonde identity:
the crossing rows of the $T$ copies together form a set of exactly
$R_s(\boldsymbol\lambda)$ of the $TN$ cells of the copies. Since
$R_s(\boldsymbol\lambda)\le J$, after multiplication by $2^{R_s(\boldsymbol\lambda)}$ this
is at most $\sum_{j\le J}\binom{TN}j2^j$.

\emph{Entries.} The table of a term in the block $g$ is indexed by the assignments of the
bits of the block, at most $2^{\beta}$ of them; there are $L$ blocks.

\emph{Bits.} Every block weight satisfies $|\wt_{s,g}|\le2^{(8d+1)N}$: it is a product over
the orbits of coefficients of determinants of size at most $q_\omega$ whose entries are
polynomials with coefficient sums at most $2^{7d_\omega+1}$, the Leibniz expansion bounds
each such coefficient by $q_\omega!\,2^{(7d_\omega+1)q_\omega}\le2^{(8d_\omega+1)q_\omega}$,
and $\sum_\omega q_\omega=N$ \lean{Atlas.Atlas.abs_blockWeight_le_two_pow}. An entry of $S_g$
is a sum, over the at most $2^{(T-1)\beta}$ assignments of the summed copies of the bits of
the block (Lemma~\ref{sec10:contraction}), of products of $T$ such weights and $T$ indicators.
So $(T-1)\beta+T(8d+1)N+1$ magnitude bits suffice.

\emph{Closed form.} Use $\orb\le M^+\eta^d$ and $\beta\le2M^+/L$. For the second factor, let
$n:=TN$ and let $t$ be real with $J\le t\le2n$, $t>0$. Then
\begin{equation}\label{sec10:eq-binom}
 \sum_{j\le J}\binom nj2^j\le\sum_{j\le J}\frac{(2n)^j}{j!}
 \le\Bigl(\frac{2n}{t}\Bigr)^{t}\sum_{j\le J}\frac{t^j}{j!}\le\Bigl(\frac{2en}{t}\Bigr)^{t},
\end{equation}
because $(2n/t)^j\le(2n/t)^t$ for $j\le t$. Take $t=J$.
\end{proof}

The tables of a block are indexed by the bits of the block only, so the third factor does not
grow with $T$; the summed copies enter the size only through the bit length of an entry.

\begin{proposition}[A tuple and its halves in one layout]\label{sec10:direction}
Let $d\ge1$, $i<r$, and let $\boldsymbol\lambda$ be a tuple of level $i$ of indices of the
sharp index set, $T=2^{r-i}$, and $J_T:=\lfloor2TN/\sqrt d\rfloor$. There is a direction $s$
such that:
\begin{enumerate}[label=\textup{(\roman*)}]
\item $R_s(\boldsymbol\lambda)$, $R_s(\boldsymbol\lambda_L)$ and $R_s(\boldsymbol\lambda_R)$
 are at most $J_T$;
\item the three representations $\rep_s(\boldsymbol\lambda)$ (of level $i$) and
 $\rep_s(\boldsymbol\lambda_L)$, $\rep_s(\boldsymbol\lambda_R)$ (of level $i+1$), all in the layout
 of the direction $s$, have size at most $\SB(T,J_T)$;
\item the representation
 $\sum_{a\in\bits^{Z_{i+1}}}\bigl(\rep_s(\boldsymbol\lambda_L)\cdot
 \rep_s(\boldsymbol\lambda_R)\bigr)^{Z_{i+1}\mapsto a}$, the sum of the $2^{|Z_{i+1}|}$
 restrictions of the product of the representations of the halves, is a representation in
 the layout of the direction $s$ of the same function as $\rep_s(\boldsymbol\lambda)$.
\end{enumerate}
Moreover $\SB(T,J_T)$ is at most the right-hand side of~\eqref{sec10:eq-SBclosed} with the
second factor replaced by $(e\sqrt d)^{2TN/\sqrt d}$.
\leans{\mbox{\lean{Network.tuple_direction, Network.eval_parent_rep}}}
\end{proposition}

\begin{proof}
(i) is Lemma~\ref{lem:tuple}. (ii) Proposition~\ref{sec10:cost} bounds the size of the
parent by $\SB(T,J_T)$ and the size of each half, a tuple of length $T/2$ with read budget at
most $J_T$, by $\SB(T/2,J_T)$; and $\SB$ is nondecreasing in its first argument. (iii) Sums of
restrictions and products of representations in one layout are representations in that
layout (Lemma~\ref{sec09:lem-ops}); the represented function is the right-hand side
of~\eqref{sec10:eq-parent}, by Proposition~\ref{sec10:tuplerep} for the halves, and
$G_{i,\boldsymbol\lambda}$ is the value of $\rep_s(\boldsymbol\lambda)$ by the same proposition.
The last assertion is~\eqref{sec10:eq-binom} with $t=2TN/\sqrt d$, which satisfies
$J_T\le t\le2TN$ (if $N=0$ the sum is $1$) \lean{Atlas.Atlas.goodSizeBound_le_real}.
\end{proof}

By Proposition~\ref{sec10:tuplerep} a half $\boldsymbol\mu$ of $\boldsymbol\lambda$ has two
representations of the same function: $\rep_s(\boldsymbol\mu)$ in the layout of the direction
$s$ chosen for the parent, and $\rep_{s'}(\boldsymbol\mu)$ in the layout of the direction $s'$
chosen for $\boldsymbol\mu$ itself. They live in two different layouts, with no useful common
refinement; comparing them is the task of the two-layout test of Theorem~\ref{thm:two}.
Summing up:

\begin{proposition}[A level of the square lifting of a network]\label{sec10:level}
Let $d\ge1$, let $Z_1,\dots,Z_r$ be finite sets of endpoint bits and $0\le i\le r$,
$T_i=2^{r-i}$, $J_i:=\lfloor2T_iN/\sqrt d\rfloor$. There is a choice
$\boldsymbol\lambda\mapsto s(\boldsymbol\lambda)$ of a direction for every tuple of level
$i$ of indices of the sharp index set $\Lambda$ such that
\[
 H_i(\xi)=\sum_{\boldsymbol\lambda\in\Lambda^{T_i}}
 \rep_{s(\boldsymbol\lambda)}(\boldsymbol\lambda)(\xi)\qquad\text{for every }\xi ,
\]
every representation $\rep_{s(\boldsymbol\lambda)}(\boldsymbol\lambda)$ has size at most
$\SB(T_i,J_i)$, and the number of tuples is
$|\Lambda|^{T_i}\le2^{\,T_i\,\orb\,(d^2+3d)}$. Here $H_i$ is the square-lifted function of
the target function $P$ of the network.
\leans{\mbox{\lean{Network.lift_level_sem}}}
\end{proposition}

\begin{proof}
Lemma~\ref{lem:terminal}\,(i) and Lemma~\ref{lem:lift}\,(ii) give
$H_i=\sum_{\boldsymbol\lambda}G_{i,\boldsymbol\lambda}$;
Proposition~\ref{sec10:tuplerep} replaces every tuple function by its representation in any
direction; Lemma~\ref{lem:tuple} and Proposition~\ref{sec10:cost} give the direction and the
size; the count is Lemma~\ref{lem:lift}\,(iii) with fact~(a).
\end{proof}

%% file: sec11-network.tex
\section{The network theorem and the bounded-occurrence case}\label{sec:network}

This section proves that an unsatisfiable Boolean incidence network of bounded degree with
$M$ wires has a short certified derivation of $P=0$ (Theorem~\ref{thm:network}), and deduces
that unsatisfiable CNFs of bounded width in which every variable occurs in at most five
clauses have $\PTK$ refutations of size $2^{O(M/\loglog(M+4))}$ and of a depth that does not
depend on the width (Theorem~\ref{thm:sparse}). There are three steps: the choice of the
parameters of the atlas and of the square lifting, for which the total size of all
representations of Section~\ref{sec:lift} is $2^{O(M/\loglog M)}$
(Proposition~\ref{sec11:params}); the translation of every identity of
Sections~\ref{sec:global} to~\ref{sec:lift} into a derivation of the calculus of
Section~\ref{sec:cert} (Subsections~\ref{sec11:sub-expr} to~\ref{sec11:sub-table}); and the
assembly. Section~\ref{sec:transfer} removes the bound on the occurrences. Throughout we write
\[
 \spe(m):=\frac{m}{\loglog(m+4)}\qquad(m\in\N);
\]
the denominator is at least $1$, and $\spe$ is nondecreasing (Lemma~\ref{sec12:spe}).

\subsection{The parameters}\label{sec11:sub-params}

For a number $M$ of wires we choose the alphabet size $L$ and the dimension $d$ of the atlas,
the number $r$ of descent blocks and their size $b$ as follows (all logarithms are binary):
\begin{equation}\label{sec11:eq-params}
 \kappa:=\lceil\loglog(M+4)\rceil,\quad L:=2^{\kappa},\quad
 d:=\Bigl\lfloor\frac{\lfloor\log_2M\rfloor}{3\kappa}\Bigr\rfloor,\quad
 r:=\max\bigl(1,\lfloor\tfrac18\lfloor\log_2d\rfloor\rfloor\bigr),\quad
 b:=\Bigl\lceil\frac{2M}{r}\Bigr\rceil .
\end{equation}
So $L$ is of the order of $\log M$, $d$ of the order of $\log M/\loglog M$, and the longest
tuples have $T:=2^r\le d^{1/8}$ entries. For an atlas with these parameters, bounded with a
constant $c$, the \emph{charge} of the square lifting is
\begin{equation}\label{sec11:eq-charge}
 S:=\sum_{i=0}^{r}|\Lambda|^{T_i}\cdot3\cdot\SB(T_i,J_i),\qquad
 T_i=2^{r-i},\quad J_i=\lfloor2T_iN/\sqrt d\rfloor,
\end{equation}
with $\SB$ as in~\eqref{sec10:eq-SB}. By Propositions~\ref{sec10:direction}
and~\ref{sec10:level} it bounds the total size of all block-product representations that the
lifting uses: every tuple of every level in its good direction, together with its two halves
in the same direction.

\begin{proposition}[Parameters and charge]\label{sec11:params}
Let $M_0:=2^{2^{14}}$. For every $\Delta$ and every Boolean incidence network of maximum
degree at most $\Delta$ with $M\ge M_0$ wires, the parameters~\eqref{sec11:eq-params} satisfy
$d\ge1$ and $r\ge1$, and there are an atlas with words in $[L]^d$ that is bounded with the
constant $c_{\rm bal}=4\Delta$ and an ordered partition of the $2M$ endpoint bits into $r$ descent
blocks of at most $b$ bits, such that for every natural number $a$
\[
 S^{a}\cdot2^{a\,b}\le2^{\,408\,a\,(4\Delta+1)\,\spe(M)} .
\]
The threshold $M_0$ depends neither on $\Delta$ nor on $a$.
\leans{\mbox{\lean{network_sem, Atlas.Atlas.liftCharge_pow_mul_le}}}
\end{proposition}

\begin{proof}
\emph{Step 1 (the parameters).} For $M\ge M_0$ the following hold, with $K=L^d$ and
$n=\lfloor\log_2M\rfloor$: (A1) $\kappa\ge1$ and $r\ge1$; (A2) $T^8\le d<(2T)^8$, in
particular $d\ge256$; (A3) $K^2\le M$; (A4) $r\le L$; (A5)
$\loglog(M+4)\le\kappa\le34\,r$. Indeed $\kappa\ge15$ and $2^{\kappa-1}-1\le n<2^\kappa$, so
$n\ge768\kappa$ and $d\ge256$; then $r=\lfloor\frac18\lfloor\log_2d\rfloor\rfloor$ gives
(A2); $K^2=2^{2\kappa d}\le2^{n}\le M$; $r\le d\le n<L$; and
$2^{\kappa-1}\le n+1\le3\kappa(d+1)$ gives $\kappa\le2\lfloor\log_2d\rfloor+4\le34r$. These
are inequalities between natural numbers \lean{netAdmissible_of_threshold_le}. The rest of the
proof uses (A1) to (A5) only.

\emph{Step 2 (the objects).} Theorem~\ref{thm:atlas} gives an atlas with words in $[L]^d$
bounded with $c_{\rm bal}=4\Delta$. Enumerating the $2M$ endpoint bits and taking residues modulo $r$
gives a partition into $r$ blocks of at most $\lceil2M/r\rceil$ bits.

\emph{Step 3 (the charge).} Write $M^+=M+c_{\rm bal}K^2$; by (A3), $N\le M^+\le(c_{\rm bal}+1)M$. We bound the
binary logarithm of one term of~\eqref{sec11:eq-charge}, using the closed form of
Proposition~\ref{sec10:direction}, by a sum of five contributions.
\begin{enumerate}[label=\textup{(\arabic*)}]
\item \emph{Tuples and allocations.} The factor $|\Lambda|^{T_i}$ and the first factor of
 $\SB$ contribute at most $2\,T\,\orb\,(d^2+3d)$. Since $L\ge2$, the number of orbits
 satisfies $4^d\,\orb\le3^dM^+$, and $r\,T\,(d^2+3d)\,3^d\le4^d$ by (A2); so this contribution
 is at most $2M^+/r$.
\item \emph{Crossing rows and pins.} The second factor contributes at most
 $(2TN/\sqrt d)\log_2(e\sqrt d)$. By (A2), $T/\sqrt d\le T^{-3}=8^{-r}$ and
 $e\sqrt d\le2^{4r+6}$, and $(4r+6)\,r\le2\cdot8^r$; so this contribution is at most $4N/r$.
\item \emph{Tables.} $\log_2(1+L\,2^{\beta})\le\kappa+\beta+1$, and
 $\beta\le2M^+/L\le2M^+/r$ by (A4).
\item \emph{Bits.} The last factor is at most $T(8d+4)M^+\le(c_{\rm bal}+1)M^2\le2^{c_{\rm bal}+2n+2}$.
\item \emph{Levels.} The factor $3$ and the number $r+1$ of levels contribute at most
 $2+r$.
\end{enumerate}
Adding up, $r\log_2S\le2M^++4N+2M^++r(\kappa+2n+c_{\rm bal}+r+5)\le9(c_{\rm bal}+1)M$, where the terms of lower
order satisfy $r(\kappa+2n+r+5)\le M$. Hence $S\le2^{9(c_{\rm bal}+1)M/r}$
\lean{Atlas.Atlas.liftCharge_le}.

\emph{Step 4 (comparison).} $b\le3M/r$ because $r\le M$, and $M/r\le34\,M/\kappa\le34\,\spe(M)$
by (A5). Therefore $a(\log_2S+b)\le12\,a\,(c_{\rm bal}+1)\,M/r\le408\,a\,(c_{\rm bal}+1)\,\spe(M)$.
\end{proof}

The saving comes from the descent blocks: $b\approx2M/r$ with $r$ of the order of
$\loglog M$. All other contributions are of lower order asymptotically, but for the smallest
admissible $M$ one has $r=1$ and a single descent block; the bound
$2^{O(M/\loglog M)}$ holds there through its constant only. The exponent $a$ is the degree of
the polynomial overhead of the certificates below.

\subsection{From representations to expressions}\label{sec11:sub-expr}

We work in the calculus of Section~\ref{sec:cert}: expressions with table terms
(Definition~\ref{sec05:expr}), judgements (Definition~\ref{sec05:judgement}) and the relation
$\Cert[c,s]\vdash_{\Hyp}\Gamma\Rightarrow\Delta$ of Definition~\ref{sec05:derives}. Two
features of its cost matter below. First, an axiom \textup{(TT)}, which we call a
\emph{truth-table axiom}, derives any valid judgement whose variables lie in a list of $q$
variables at the cost $2^q$ times its weight. Second, by the chain rule a derived judgement
can be used as a hypothesis in the rest of a derivation: its derivation is paid once, and
each later use costs its weight only. One notion is new. The \emph{restriction} $e^{\rho}$ of
an expression $e$ by a partial assignment $\rho$ replaces every table by the table of the
restricted function on the same variables; for a finite set $S$ of variables and
$a\in\bits^S$ we write $e^{S\mapsto a}$, and $\Lit_\rho$, $\Lit_a$ for the list of the
literals $v=\rho(v)$ that fix the variables as $\rho$ or $a$ does (compare the lists $\Lit_a$ of
Section~\ref{sec:tools}). Restriction changes neither the size nor the operation depth.

The objects of Sections~\ref{sec:global} to~\ref{sec:lift} become expressions as follows.
For a block-product representation $F$ with coefficients $u_i$ and tables $f_{ij}$ in a
layout with blocks $X_1,\dots,X_L$, its \emph{expression} is
\[
 \ex F:=\sum_{i}\Bigl(u_i\cdot\prod_{j}\Tab_{f_{ij}}(X_j)\Bigr),
\]
an iterated sum over the terms of a constant times an iterated product over the blocks of
table terms. The brackets $\ex{\,\cdot\,}$ turn a semantic object into an expression of the
calculus; they are not the encoding $\enc{\,\cdot\,}$ of Definition~\ref{sec05:enc}, which
turns an expression into formulas and is applied only at the very end, by
Theorem~\ref{lem:arith}. For a network,
\[
 \ex P:=\Bigl(\prod_{u}\Tab_{f_u}(X_u)\cdot\prod_{v}\Tab_{f_v}(X_v)\Bigr)\cdot
 \prod_{e}\Tab_{[x_e=y_e]}(x_e,y_e),
\]
the product of the tables of all local predicates (on the endpoint bits at the vertex) and of
all wire equalities; the \emph{constraint atoms} of the network are the atoms $t=1$ for these
table terms $t$. For descent blocks $Z_1,\dots,Z_r$, a level $i$ and a direction
$s(\boldsymbol\lambda)$ for every tuple of level $i$, the \emph{flat expression} is
\[
 \Flat_i:=\sum_{\boldsymbol\lambda\in\Lambda^{T_i}}
 \ex{\rep_{s(\boldsymbol\lambda)}(\boldsymbol\lambda)},
\]
and for a finite set $S$ of variables and an expression $e$,
\[
 \SqSum_S(e):=\sum_{a\in\bits^S}\bigl(e^{S\mapsto a}\cdot e^{S\mapsto a}\bigr).
\]

\emph{Enumerations.} An iterated sum or product of the calculus is formed from a list, so
each of these expressions, and the expression $\varepsilon\cdot\sum_\lambda\prod_\omega(\dots)$
of line~7 of Table~\ref{sec11:table} below, is written in an order of its index set: the
terms and the blocks of a representation, the vertices and the wires of a network, the orbits,
the global index set $\Lambda$, the tuples of a level, the records of a tuple, and the
assignments $a\in\bits^S$. The enumeration of each of these finite sets is part of the data:
the definitions of this section take it as an argument \lean{Certified.enum}, and every
statement of this section holds for every choice of the enumerations. The value, the size,
the width and the operation depth of an expression do not depend on the order of the entries
of its sums and products. The existence proofs use arbitrary enumerations. The construction of
Section~\ref{sec:uniform} uses the following ones. The bits are ordered $0,1$; the assignments
of a set $S$ are listed as the binary numbers below $2^{|S|}$, the first variable of $S$ most
significant \lean{CertFO.enum_pi_bool}; products and dependent sums of enumerated sets (the
global indices as families over the orbits, the tuples as families over the leaves, the records
as families over the orbits or over the leaves) are listed lexicographically, the first
coordinate most significant; the orbits $(\sigma,i)$ are listed by the first wire, in the order
of the wires, whose cell has the signature $\sigma$, and then by the copy index $i$
\lean{Uniform.Side.orbEnumL, Uniform.Side.Enum.globalIndexEnum, Uniform.Side.Enum.tupleEnum}
\lean{Uniform.Side.recordsEnumL, Uniform.Side.tupleRecordsEnumL}; and for the network of a CNF
the variables, the clauses and the literal occurrences are taken in the order of the input
\lean{Certified.enum_occ}.

\begin{lemma}[Values, depths and sizes]\label{sec11:translate}
The expression $\ex F$ has the value $F(\sigma)$ under every assignment $\sigma$, operation
depth at most $3$ and size at most $4\,\mathrm{size}(F)+1$. The expression $\ex P$ has the
value $P(\sigma)$ and operation depth at most $2$; for a network of maximum degree at most
$\Delta$ on vertex sets $U,V$ with $M$ wires, $|\ex P|+2\le12\cdot2^{\Delta}(|U|+|V|+M+2)$;
all constraint atoms hold under $\sigma$ if and only if $P(\sigma)=1$. The expression
$\Flat_i$ has operation depth at most $4$ and, for the sharp index set and every choice of
the directions, the value $H_i(\sigma)$. The expression $\SqSum_S(e)$ has operation depth
$\od(e)+2$ and the value $\sum_{a}v_a^2$, where $v_a$ is the value of $e$ under
$\sigma\fix Sa$.
\leans{\mbox{\lean{BlockProduct.eval_toExpr, Network.eval_targetExpr}} \mbox{\lean{Network.eval_flatExpr_eq_sqLift, Certified.eval_sqSumExpr}}}
\end{lemma}

\begin{proof}
The values are computed from the definitions and Proposition~\ref{sec10:level}; a table
term on the variables of a block has the value of the table because the table depends only on
these variables. The depths are read off: table $0$, product over the blocks $1$, term $2$,
sum over the terms $3$, sum over the tuples $4$; a restriction does not change the depth, a
square adds $1$ and the sum over $a$ adds $1$. The size of $\ex F$ is the number of terms
times the size of a term, which is at most four times the number of bits of its coefficient
and table entries.
\end{proof}

Each level has its own flat expression, written from tables whose entries are integers
computed outside the calculus. The expression
$\Flat_i$ does not contain $\Flat_{i+1}$; a recursive definition of $H_i$ by nested squares
would have operation depth growing with $r$. The integers in the tables have bit lengths
bounded by the sizes of the representations, so that Theorem~\ref{lem:arith} applies with
polynomial bounds.

\subsection{A model certificate: the descent}\label{sec11:sub-descent}

We work out one certificate completely: the descent of
Proposition~\ref{prop:abstractlift}\,(iii). It involves no network, only expressions, and it
shows the two mechanisms that keep the cost and the depth under control: sharing through the
chain rule, and levels that are separate lines.

\begin{lemma}[Certified descent]\label{sec11:descent}
There is an absolute constant $K$ with the following property. Let $Z_1,\dots,Z_r$ be sets
of at most $b$ variables, let $h_0,\dots,h_r$ and $p$ be expressions and $c$ a number with
$\od(h_i)+3\le c$ for all $i$ and $\od(p)\le c$. Let $\Hyp$ consist of the judgements
\[
 \Rightarrow h_0=0,\qquad
 \Rightarrow h_i=\SqSum_{Z_{i+1}}(h_{i+1})\quad(0\le i<r),\qquad
 \Rightarrow p=h_r .
\]
Then
\[
 \Cert\Bigl[c,\ K\bigl(2^{b}(\textstyle\sum_i|h_i|+|p|+2)\bigr)^{K}\Bigr]
 \vdash_{\Hyp}\ \Rightarrow p=0 .
\]
\leans{\mbox{\lean{Certified.descent_cert}}}
\end{lemma}

\begin{proof}
\emph{Step 1 (a vanishing sum of squares).} Let $g_1,\dots,g_m$ be expressions of operation
depth at most $c-3$, and suppose that $\Rightarrow\sum_{j\le m}g_j\cdot g_j=0$ has been derived
at cost $s$. By Proposition~\ref{sec05:derived}\,(v), each of the judgements
$\Rightarrow g_j=0$ is derived at a cost of at most $s+500\,(m+1)^2\,(w+4)$, where $w$ is the
total size of the squares. The expressions of this derivation have operation depth at most
$\od(g_j)+3$ (a square, an iterated sum, a binary sum).

\emph{Step 2 (one level).} Let $S$ be a set of $q\le b$ variables, and suppose that
$\Rightarrow h=0$ and $\Rightarrow h=\SqSum_S(h')$ are available, with $\od(h')+3\le c$. By
symmetry and transitivity of equality, $\Rightarrow\SqSum_S(h')=0$. This is a vanishing sum
of the $m=2^q$ squares of the restrictions $g_a:=h'^{S\mapsto a}$, so Step~1 gives
$\Rightarrow h'^{S\mapsto a}=0$ for every $a\in\bits^S$. It remains to remove the
restrictions. Fix $a$ and let $\Lit_a$ be the list of the literals $v=a_v$, $v\in S$.
Then
\begin{equation}\label{sec11:eq-restrict}
 \Lit_a\Rightarrow h'=h'^{S\mapsto a}
\end{equation}
is derivable: for a table term this is a single truth-table axiom on the variables of the
table (under the literals, the table and the restricted table select the same entry), for a
constant it is reflexivity, and for a composite expression it follows from the judgements for
its arguments by the congruence axioms of equality for $-$, $+$, $\cdot$ and iterated sums and
products. The cost is at most $40\,|h'|\,(|h'|+q+1)$, and no expression other than
subexpressions of $h'$ and $h'^{S\mapsto a}$ occurs \lean{Cert.Derives.restrict_eq}.
Transitivity with $\Rightarrow h'^{S\mapsto a}=0$ gives $\Lit_a\Rightarrow h'=0$ for all
$2^q$ assignments $a$. Finally the literals are removed by the case distinction on a bit
(Proposition~\ref{sec05:derived}\,(ii)). Applying it to the variables of $S$ one after the
other, a binary tree with $2^q$ leaves, yields $\Rightarrow h'=0$
\lean{Cert.Derives.cases_list}. If $s_1,s_2$ are the costs of the two premises, the cost of
the level is at most
\[
 2^{q}\bigl(s_1+s_2+20\,|h|\bigr)+4200\,(2^{q})^{4}\,(|h'|+3)^{2}
\]
\lean{Certified.descent_level}.

\emph{Step 3 (all levels).} Apply Step~2 to $(h,h')=(h_0,h_1)$: both premises are hypotheses,
so $s_1,s_2$ are their sizes. By the chain rule the conclusion $\Rightarrow h_1=0$ becomes a
hypothesis for the rest of the derivation; apply Step~2 to $(h_1,h_2)$, and so on. After $r$
levels $\Rightarrow h_r=0$ is derived, and transitivity with the hypothesis
$\Rightarrow p=h_r$ gives $\Rightarrow p=0$. The costs of the levels add up: with
$m:=\max_i|h_i|$ the total is at most $(r+1)\cdot4300\,(2^{b})^{4}(m+3)^{2}$ plus the cost of
the last transitivity, and this is at most $K(2^{b}(\sum_i|h_i|+|p|+2))^{K}$ for $K=12$.
All expressions have operation depth at most $\max_i\od(h_i)+3$ or $\od(p)$.
\end{proof}

Three features of this proof recur in all certificates. The zero $\Rightarrow h_i=0$ is used
$2^{|Z_{i+1}|}$ times at level $i$, but it is a line, derived once; a tree-like derivation
would cost $2^{br}$. The equality at the symbolic assignment is obtained from the equalities
at all constants by~\eqref{sec11:eq-restrict} and a case split; no derivation is ever
specialized at constants. And the operation depth is that of one level plus $3$, whatever
$r$ is: with $h_i=\Flat_i$ it is $7$.

\subsection{The other certificates}\label{sec11:sub-table}

Table~\ref{sec11:table} lists the certificates of the layer. Each line asserts: there is an
absolute constant $K$ such that, for all data as described, the judgement has a derivation
without hypotheses (or from the hypotheses indicated) of operation depth at most
\[
 \cstar:=16
\]
and of cost at most $K\,X^{K}$, where $X$ is the quantity in the column ``cost base''. The
constant $\cstar$ is not optimized. We summarize the derivations; in each case the derivation
follows the semantic proof of the cited statement, and what has to be checked is that every
step is available in the calculus at polynomial cost and bounded depth.

\begin{table}[t]
\centering\small
\renewcommand{\arraystretch}{1.25}
\begin{tabular}{@{}r>{\raggedright\arraybackslash}p{0.35\textwidth}%
>{\raggedright\arraybackslash}p{0.28\textwidth}>{\raggedright\arraybackslash}p{0.26\textwidth}@{}}
\toprule
 & Judgement & Cost base $X$ & Formal statement\\
\midrule
1 & $\Lit_\rho\Rightarrow e=e^{\rho}$, for $p$ literals containing those of $\rho$
 & $|e|\,(p+1)$ & \leanin{Certified}{restrict_eq_cert}\\
2 & $\Lit_\rho\Rightarrow\ex F=\ex{F^{\rho}}$
 & $(\mathrm{size}(F)+2)(p+1)$ & \leanin{Certified}{tablerestrict_cert}\\
3 & $\Rightarrow\ex F^{\rho}=\ex{F^{\rho}}$
 & $\mathrm{size}(F)+2$ & \leanin{Certified}{tablerestrict_syn_cert}\\
4 & $\Rightarrow\Delta_j\cdot V_{j,i}=\sum_h(B_j)_{ih}\cdot C_{j,h}$ (prefix bases,
 $j\le L$) & $\mathrm{size}(F)+2$ & \leanin{Certified}{basis_cert}\\
5 & $\Rightarrow\ex F=0$, if $F$ represents $0$
 & $\mathrm{size}(F)+2$ & \leanin{Certified}{common_cert}\\
6 & $\Rightarrow\ex F=\ex G$, if $F,G$ represent the same function in two layouts
 & $\mathrm{size}(F)+\mathrm{size}(G)+2$ & \leanin{Certified}{two_layout_cert}\\
7 & $\Rightarrow\ex W=\varepsilon\cdot\sum_{\lambda}\prod_\omega
 \Tab_{A_{\omega,\lambda_\omega}}(X_\omega)$
 & $2^{2^{d+1}}$ times the size of the two sides & \leanin{Certified}{orb_cert}\\
8 & $\Rightarrow\ex P=\Flat_r$
 & $2^{2^{d+1}}(|\Lambda|+1)(S_{\max}+2)\allowbreak(N+1)(|\ex P|+2)$ & \leanin{Certified}{terminal_cert}\\
9 & $\Rightarrow\Flat_i=\SqSum_{Z_{i+1}}(\Flat_{i+1})$
 & $2^{|Z_{i+1}|}(|\Lambda|^{T_i}+1)(S_{\max}+2)$ & \leanin{Certified}{lift_cert}\\
10 & $\Rightarrow\Flat_0=0$, if the blocks cover all bits and $P\equiv0$
 & $(|\Lambda|^{T_0}+1)(S_{\max}+2)$ & \leanin{Certified}{root_cert}\\
11 & $\Rightarrow p=0$ from the hypotheses of Lemma~\ref{sec11:descent}
 & $2^{b}(\sum_i|h_i|+|p|+2)$ & \leanin{Certified}{descent_cert}\\
12 & constraint atoms $\Rightarrow$\ , from a derivation of $\Rightarrow\ex P=0$ of cost $s$
 & cost $s+K(|\ex P|+2)^{K}$ & \leanin{Certified}{network_refute_cert}\\
13 & $\Rightarrow$\ from the clause judgements of a CNF $H$, from a derivation of line 12
 for its network of cost $s$ & $s+|H|+2$ & \leanin{Certified}{cnf_of_network_cert}\\
\bottomrule
\end{tabular}
\caption{The certificates. $S_{\max}$ bounds the sizes of all block-product representations
that occur in the judgement (in line 9: every tuple of level $i$ in its direction, its two
halves in that direction, and every tuple of level $i+1$ in its own direction); $N$ is the
number of cells; in line 11 the operation depth is the parameter $c$ of
Lemma~\ref{sec11:descent}. The formal statements are declarations of the namespace
\texttt{Certified} of the library.}\label{sec11:table}
\end{table}

\emph{Lines 1 to 3 (restrictions).} Line 1 is~\eqref{sec11:eq-restrict} for an arbitrary
partial assignment. The restriction $F^{\rho}$ of a representation is again a representation
in the same layout (Lemma~\ref{sec09:lem-ops}); the expressions $\ex F^{\rho}$ and
$\ex{F^{\rho}}$ differ only in how their tables are written, and line 3 identifies them by
one truth-table axiom per table. So restricted representations are the syntactic restrictions
of the expressions, and lines 5 and 6 can be applied to them.

\emph{Lines 4 and 5 (one layout).} For $0\le j\le L$ let
$V_{j,i}:=\prod_{k\le j}\Tab_{f_{ik}}(X_k)$ be the prefix product of the term $i$, a flat
product of tables, and let $B_j$, $M_j$, $\Delta_j$ be fraction-free prefix bases as in
Lemma~\ref{lem:basis}, with $M_jB_j=\Delta_j\,\mathrm{I}$ and $\Delta_j\ne0$; put
$C_{j,h}:=\sum_{i}(M_j)_{hi}\cdot V_{j,i}$. Line 4 is the entry $i$ of the vector identity
$\Delta_jv_j=B_jM_jv_j$. The derivation proves the lines
$\Delta_j\cdot V_{j,i}=\sum_{i'}(B_jM_j)_{ii'}\cdot V_{j,i'}$ by induction on $j$, the lines
of each level being shared. The step uses $V_{j+1,i}=V_{j,i}\cdot
\Tab_{f_{i,j+1}}(X_{j+1})$ (the recurrence axiom for iterated products), a truth-table axiom
on the variables of the block $X_{j+1}$ for the constant matrix identity
$\Delta_{j+1}D_{j+1}(a)B_j=B_{j+1}M_{j+1}D_{j+1}(a)B_j$ at every assignment $a$ of the block,
where $D_{j+1}(a)$ is the diagonal matrix of the table entries, the rules for linear
combinations, and one cancellation of the nonzero constant $\Delta_j$, which is a derived
rule of linear cost. The prefix products are flat, so the depth does not depend on $j$. For
line 5, $\Delta_L\cdot\ex F=\sum_{i'}(u^{T}B_LM_L)_{i'}\cdot V_{L,i'}$, the constant vector
$u^{T}B_L$ is zero because $F$ represents $0$ (Theorem~\ref{thm:common}), and $\Delta_L$ is
cancelled.

\emph{Line 6 (two layouts).} With the prefix bases of $F$, the derivation proves by induction
on $j\le L$ the invariant $\Delta_j\cdot\ex G=\sum_hC_{j,h}\cdot\ex G^{\,p_{j,h}}$, where
$p_{j,h}$ are the basis prefixes and the $C_{j,h}$ are formed for $F$. The
transition tests of Theorem~\ref{thm:two} are zero tests of representations in the layout of
$G$ (line 5); the symbolic assignment of the next block of $F$ is reached by line 1 and a
case split over that block; and one constant is cancelled per level. At $j=L$ the
restrictions of $\ex G$ are closed, their values $g(p_{L,h})=f(p_{L,h})$ are computed by
truth-table axioms, and line 4 for $F$ finishes the proof. No common refinement of the two
layouts is formed.

\emph{Lines 7 and 8 (the leaves).} For line 7 the wire tables are regrouped by orbit; for
every orbit one truth-table axiom on its at most $2^{d+1}$ endpoint bits proves the local
identity between the product of its wire tables and the sum of its coefficient tables
(Lemma~\ref{lem:orbit}); and the product over the orbits of these sums is expanded into the
sum over $\Lambda$, one orbit at a time, with prefix lists of length at most $|\Lambda|$. For
line 8, multiply by $\ex\Phi$, distribute over $\Lambda$, and for every $\lambda$ with
direction $s$ prove $\ex\Phi\cdot\prod_\omega\Tab_{A_{\omega,\lambda_\omega}}
=\ex{\rep_s(\lambda)}$: one truth table per orbit for its row-splitting identity, the expansion
of the product over the orbits into the sum over the records, an interchange of the product
over the orbits with the product over the physical blocks, and one truth table per block and
record that replaces the product inside a block by the table $f_{\lambda,\rho,g}$. The last
truth tables are on the bits of a physical block; their number of rows is bounded by the
size of the representation. An index $\lambda$ with $\Rec(s,\lambda)=\emptyset$ is treated
separately: some orbit has no record, its coefficient function vanishes, and one truth table
on that orbit gives $\ex\Phi\cdot\prod_\omega\Tab_{A_{\omega,\lambda_\omega}}=0$, which is the
expression of the representation without terms. For an index with at least one record, $L$,
the number of records and $2^{|X_g|}$ for every block are at most $4S_{\max}+1$, so the truth
tables on the blocks are paid for by the representations.

\emph{Line 9 (adjacent levels).} For a parent tuple $\boldsymbol\lambda$ with direction $s$
and halves $\boldsymbol\lambda_L,\boldsymbol\lambda_R$ with their own directions $s_L,s_R$,
the derivation proves
\begin{equation}\label{sec11:eq-parentcert}
 \ex{\rep_s(\boldsymbol\lambda)}=\sum_{a\in\bits^{Z_{i+1}}}
 \ex{\rep_{s_L}(\boldsymbol\lambda_L)}^{Z_{i+1}\mapsto a}\cdot
 \ex{\rep_{s_R}(\boldsymbol\lambda_R)}^{Z_{i+1}\mapsto a}
\end{equation}
in three moves. By Proposition~\ref{sec10:direction}\,(iii) the parent and the sum of the
restricted products of the halves \emph{in the direction $s$} are two representations of one
function in one layout, and line 6 identifies them. The algebra of representations (products
and sums of expressions of representations are expressions of representations, by truth
tables on single blocks) rewrites the right side as a sum of products of restricted
expressions. And each of the $2\cdot2^{|Z_{i+1}|}$ restricted halves in the direction $s$ is
replaced by the same restriction of the half in its own direction: these are representations
of the same function in two layouts (Proposition~\ref{sec10:tuplerep}), so line 6 applies
again, to the restricted representations themselves. Summing~\eqref{sec11:eq-parentcert} over
all parent tuples, exchanging the sums, reindexing by the halves, and applying rectangular
distributivity backwards gives $\SqSum_{Z_{i+1}}(\Flat_{i+1})$, as in the proof of
Lemma~\ref{lem:lift}\,(i).

\emph{Line 10 (the root).} When the descent blocks cover all endpoint bits, every table of
every representation of level $0$ is a constant function, although it is written as a table
on a physical block. One truth-table axiom per table replaces it by its constant; the
resulting closed expression has the value $H_0=0$ (Proposition~\ref{prop:abstractlift}), and
a closed valid equality is a truth-table axiom without variables.

\emph{Lines 12 and 13 (back to the constraints).} Under the constraint atoms every factor of
$\ex P$ equals $1$, so $\ex P=1$ by congruence, and with $\ex P=0$ this gives $1=0$, which is
refuted by a truth-table axiom without variables. For line 13, let $H$ be a CNF and consider
its incidence network (defined in Subsection~\ref{sec11:sub-sparse}), whose endpoint bits
are the literal occurrences of $H$, twice. Derivations of the calculus are closed under
renaming of variables, also when variables are identified, at the same depth and cost
\lean{Cert.Derives.rename}. Rename both endpoint bits of every occurrence to the variable
that occurs there. A renamed wire atom or variable-vertex atom is then a valid judgement in
one variable, a truth-table axiom; a renamed clause-vertex atom follows from the clause
judgement $\Rightarrow a_1,\dots,a_j$ by one truth table per literal on the variables of the
clause and $j$ cuts (for an empty clause, $j=0$, the clause judgement is already the empty
judgement). Cutting all constraint atoms leaves the empty judgement. The truth
tables for a clause have $2^{j}$ rows; they are paid for by $s$, because the table of the
clause vertex is part of the line that was derived at cost $s$.

\subsection{The network theorem}\label{sec11:sub-network}

\begin{proposition}[Certified lifting for a network]\label{sec11:liftcert}
There is an absolute constant $K_1$ such that for every Boolean incidence network with
$P\equiv0$, every atlas with words in $[L]^d$, $d\ge1$, bounded with a constant $c$, and
every ordered partition of the endpoint bits into $r$ descent blocks of at most $b$ bits,
\[
 \Cert\Bigl[\cstar,\ K_1\bigl(2^{b}\cdot2^{2^{d+1}}\cdot(S+1)\cdot(|\ex P|+2)\bigr)^{K_1}
 \Bigr]\vdash\ \Rightarrow\ex P=0,
\]
where $S$ is the charge~\eqref{sec11:eq-charge}.
\leans{\mbox{\lean{Certified.network_lift_cert}}}
\end{proposition}

\begin{proof}
Choose a good direction for every tuple of every level (Proposition~\ref{sec10:level}) and
let $\Flat_0,\dots,\Flat_r$ be the flat expressions. Every representation that occurs in
lines 8, 9 and 10 of Table~\ref{sec11:table} has size at most $S$: a tuple of level $i$ in
its direction and its halves in that direction have size at most $\SB(T_i,J_i)$
(Proposition~\ref{sec10:direction}), and $\SB(T_i,J_i)\le S$ because $\Lambda$ is not empty.
So these lines apply with $S_{\max}=S$, and $|\Lambda|^{T_i}\le S$, $N\le S$, $r+1\le S$. By
Lemma~\ref{sec11:translate}, $\sum_i|\Flat_i|\le(r+1)(S(4S+1)+1)$ and $\od(\Flat_i)+3=7\le
\cstar$. Derive line 10, line 8 and the $r$ instances of line 9; by the chain rule they
become hypotheses, and they are exactly the hypotheses of Lemma~\ref{sec11:descent} with
$h_i=\Flat_i$ and $p=\ex P$. The costs add up, and each is bounded by a fixed power of
$X:=2^{b}\cdot2^{2^{d+1}}(S+1)(|\ex P|+2)$.
\end{proof}

\begin{theorem}[Bounded-degree Boolean incidence networks]\label{thm:network}
There is an absolute constant $K_q$, and for every $\Delta$ a constant $K_e(\Delta)$, such
that for every Boolean incidence network of maximum degree at most $\Delta$ with $M$ wires
whose constraints are unsatisfiable, that is $P\equiv0$, there is $s$ with
\[
 \Cert[\cstar,s]\vdash\ \Rightarrow\ex P=0,\qquad
 s\le2^{K_e(\Delta)\,\spe(M)}\,\bigl(|\ex P|+2\bigr)^{K_q} .
\]
One may take $K_e(\Delta)=\max\bigl(30,(204+408(4\Delta+1))K_1\bigr)$ and
$K_q=\max(2,3K_1)$ with $K_1$ from Proposition~\ref{sec11:liftcert}. The operation depth
$\cstar$ and the degree $K_q$ do not depend on $\Delta$.
\leans{\mbox{\lean{Certified.network_target_cert}}}
\end{theorem}

\begin{proof}
\emph{Small networks.} If $M<M_0=2^{2^{14}}$, the judgement $\Rightarrow\ex P=0$ is valid
and all its variables are among the $2M$ endpoint bits, so it is a truth-table axiom of cost
$2^{2M}(|\ex P|+4)$. Since $\loglog(M+4)\le15$ for $M<M_0$, we have $2M\le30\,\spe(M)$.

\emph{Large networks.} Let $M\ge M_0$ and take the atlas and the descent blocks of
Proposition~\ref{sec11:params}, with $c_{\rm bal}=4\Delta$. Proposition~\ref{sec11:liftcert} gives a
derivation of cost at most $K_1X^{K_1}$. The orbit tables are absorbed by the descent
blocks: by (A2) and (A3) of the proof of Proposition~\ref{sec11:params},
$r\,2^{d}\le4^{d}\le M$, and $2M\le r\,b$, so $2^{d+1}\le b$ and
$X\le2^{2b}(S+1)(|\ex P|+2)$. By Proposition~\ref{sec11:params} with $a=1$, and by
$b\le102\,\spe(M)$ from its Step~4, $2^{2b}(S+1)\le2\cdot2^{(204+408(4\Delta+1))\spe(M)}$.
Hence
\[
 K_1X^{K_1}\le2^{(204+408(4\Delta+1))K_1\,\spe(M)}\,\bigl(|\ex P|+2\bigr)^{3K_1},
\]
where the factors $K_1$ and $2^{K_1}$ are absorbed by $(|\ex P|+2)^{2K_1}$.
\end{proof}

The records of a single orbit are bounded by the descent blocks in the same way. For the
parameters of Proposition~\ref{sec11:params} one has $(8d+1)2^d\le b$, hence
$2\cdot2^d+d^2+3d\le b$, and by Lemma~\ref{sec08:lem-records}\,(iv) every orbit has at most
$2^{b}$ records of every index of the sharp index set in every direction
\lean{Uniform.Threshold.orbitExp_le_block, Uniform.Threshold.card_orbitRecs_le_pad_of_block}.
The bound~\eqref{sec10:eq-reccount} on the records of an index does not give this.

By Theorem~\ref{lem:arith}, the derivation of Theorem~\ref{thm:network} compiles into a
$\PTK$ derivation, on the independent endpoint bits, of the sequent
$\enc{\,\Rightarrow\ex P=0\,}$, of depth $(\cstar+2)(d_0+2)+8$ and size polynomial in $s$.
The formal
development contains a generator that computes such a derivation for the incidence
networks of the CNFs of Subsection~\ref{sec11:sub-sparse}, in time polynomial in the input and
in the length of a pad that bounds the cost
\lean{Certified.cnfCertGen, Certified.cnfCertGen_polyTime_gated}; Section~\ref{sec:uniform}
uses it.

\subsection{The bounded-occurrence theorem}\label{sec11:sub-sparse}

Recall from Section~\ref{sec:global} the \emph{incidence network} of a CNF $H$: the
variables are one vertex class, the clauses the other, and there is one wire for every
literal occurrence; the predicate of a variable vertex says that all bits at the vertex are
equal, and the predicate of a clause vertex says that some occurrence of the clause carries
the bit that makes its literal true. By Lemma~\ref{sec08:lem-cnf}, if $H$ is unsatisfiable
then the network has no solution, that is $P\equiv0$; and if $H$ has width at most $k$ and
every variable occurs in at most $\Delta$ clauses, the network has maximum degree at most
$k\Delta$ (a clause may repeat a variable).

Let $d_0$ be the depth constant of the arithmetic package of Theorem~\ref{thm:arithpackage},
and
\[
 \Dsp:=(\cstar+2)(d_0+2)+8=18\,(d_0+2)+8 ;
\]
for the package constructed in Section~\ref{sec:arith}, $d_0=250$ and $\Dsp=4544$.

\begin{theorem}[Bounded occurrence]\label{thm:sparse}
For every $k\ge0$ there is a constant $c$ such that every unsatisfiable CNF $H$ of width at
most $k$ in which every variable occurs in at most five clauses has a $\PTK$ refutation of
depth at most $\Dsp$ and size at most
\[
 2^{c\,\spe(M)}\,(|H|+2)^{c},
\]
where $M=\lits(H)$ is the number of literal occurrences of $H$. In particular, if $H$ has
$n'$ declared variables, the size is at most $2^{5kc\,\spe(n')}(|H|+2)^{c}$. The depth $\Dsp$
does not depend on $k$.
\leans{\mbox{\lean{Certified.cnf_cert, boundedOccRefutable_of_arithPackage}} \mbox{\lean{compileDepth_arithPackage}}}
\end{theorem}

\begin{proof}
The incidence network of $H$ has $M$ wires, maximum degree at most $5k$ and $P\equiv0$. By
Theorem~\ref{thm:network} there is a derivation of $\Rightarrow\ex P=0$ of operation depth
$\cstar$ and cost $s_1\le2^{K_e(5k)\spe(M)}(|\ex P|+2)^{K_q}$, and by
Lemma~\ref{sec11:translate}, $|\ex P|+2\le12\cdot2^{5k}(|H|+2)$, since the numbers of
vertices and wires add up to the encoding length $|H|$. Line 12 of Table~\ref{sec11:table}
gives a derivation of the constraint atoms $\Rightarrow$ of cost
$s_2\le s_1+K(|\ex P|+2)^{K}$, and line 13 a derivation of the empty judgement from the
clause judgements of $H$, of operation depth $\cstar$ and cost $s_3\le K'(s_2+|H|+2)^{K'}$.
By Theorem~\ref{lem:arith} it compiles into a $\PTK$ derivation of depth $\Dsp$ and size at
most $K''s_3^{K''}$ from the encoded hypotheses. A \emph{clause judgement} of $H$ is the
judgement $\Rightarrow a_1,\dots,a_j$ whose atoms are the literals of a clause
$(a_1,\dots,a_j)$ of $H$; its encoding (Definition~\ref{sec05:enc}) is the clause sequent, and
the encoding of the empty judgement is the empty sequent. So this is a $\PTK$ refutation of
$H$. Collecting the
constants, its size is at most $2^{c\,\spe(M)}(|H|+2)^{c}$ for a constant $c$ that depends on
$k$ only (the factor $12\cdot2^{5k}$ is absorbed by the degree of the polynomial factor,
because $|H|+2\ge2$). For the last statement, $M\le5kn'$, and
$\spe(5kn')\le5k\,\spe(n')$ by Lemma~\ref{sec12:spe}.
\end{proof}

In the library, the certified refutation is stated with the bound in $\lits(H)$, and the
$\PTK$ refutation with the bound in the number $n'$ of declared variables; the first bound for
the $\PTK$ refutation is the intermediate step of the proof of the latter.
\leans{\mbox{\lean{Certified.cnf_cert}} \mbox{\lean{boundedOccRefutable_of_arithPackage}}}
Section~\ref{sec:transfer} uses the bound in $n'$ only. The derivation of $P=0$ is made on independent endpoint bits, and only the finished
derivation is renamed to the variables of $H$; identifying the endpoint bits before choosing
the layouts would couple the physical blocks.

%% file: sec12-transfer.tex
\section{From bounded occurrence to all CNFs}\label{sec:transfer}

Theorem~\ref{thm:sparse} refutes CNFs of bounded width in which every variable occurs at
most five times. This section removes both restrictions by three reductions, each of which
transforms refutations at an explicit cost. \emph{Occurrence copies}
(Lemma~\ref{lem:copy}) remove the bound on the occurrences and give a bound in the number of
literal occurrences. \emph{Clause splitting} (Lemma~\ref{lem:split}) removes the bound on the
width and proves Theorem~\ref{thm:size}. \emph{Sparsification} (Lemmas~\ref{lem:quantipz}
to~\ref{lem:uniformtransfer}) trades the number of literal occurrences for the number of
variables at bounded width and proves Theorem~\ref{thm:width}. Theorem~\ref{thm:main} and the
corollaries follow. We use the notation of Section~\ref{sec:ptk}: for a CNF $F$ on $n$
declared variables, $\cl F$ is its number of clauses, $\lits(F)$ its number of literal
occurrences, $\size F=n+\cl F+\lits(F)$ its encoding length, and $\Hyp_F$ the set of its
clause sequents; literals are written $a,a_1,a_2,\dots$, and $\bar a$ is the complementary
literal. Recall $\spe(m)=m/\loglog(m+4)$.

\begin{lemma}\label{sec12:spe}
The function $\spe$ is nondecreasing on $\N$, and $\spe(m)\le a\,\spe(n)$ for all natural
numbers with $m\le a\,n$.
\leans{\mbox{\lean{sparseExponent_mono, sparseExponent_le_mul}}}
\end{lemma}

\begin{proof}
Let $\psi(x):=\loglog(x+4)$, so $\psi\ge1$ on $[0,\infty)$. For $x\ge1$,
$\psi'(x)=1/((x+4)\ln(x+4)\ln2)\le1/x$, because $\ln5\cdot\ln2>1$. Hence for
$1\le x\le y$ we have $x(\psi(y)-\psi(x))\le y-x\le(y-x)\psi(x)$, that is
$x/\psi(x)\le y/\psi(y)$; for $x=0$ this is trivial. For the second claim,
$\spe(m)\le\spe(an)$ and, for $a\ge1$, $\psi(an)\ge\psi(n)$.
\end{proof}

\subsection{Occurrence copies}\label{sec12:sub-copy}

Let $G$ be a CNF with $m=\lits(G)$ literal occurrences, numbered $0,\dots,m-1$ clause by
clause. The \emph{copy} $G^{\cp}$ is the CNF on the $m$ variables $x_0,\dots,x_{m-1}$, one
for each occurrence, with the following clauses: for every clause of $G$, the clause in
which the literal at the occurrence $p$ is replaced by the literal on $x_p$ of the same
sign; and for every pair $p<q$ of consecutive occurrences of the same variable of $G$ (no
occurrence of that variable strictly between them), the two clauses $(\neg x_p\vee x_q)$ and
$(\neg x_q\vee x_p)$. So the copies of one variable are joined by a path of equalities.

\begin{lemma}[Occurrence copies]\label{lem:copy}
Let $G$ be a CNF with $m$ literal occurrences.
\begin{enumerate}[label=\textup{(\roman*)}]
\item $G^{\cp}$ is satisfiable if and only if $G$ is.
\item Every variable of $G^{\cp}$ occurs in at most $5$ clauses of $G^{\cp}$, and
 $\width(G^{\cp})\le\max(\width(G),2)$.
\item $G^{\cp}$ has $m$ variables, at most $\cl G+2m$ clauses and at most $5m$ literal
 occurrences; $\size{G^{\cp}}\le8\,\size G$.
\item Every $\PTK$ refutation $\pi$ of $G^{\cp}$ gives a $\PTK$ refutation of $G$ of depth
 at most $\depth(\pi)$ and size at most $\size\pi+7m$.
\end{enumerate}
\leans{\mbox{\lean{CNF.copy_satisfiable_iff, CNF.maxOcc_copy_le}} \mbox{\lean{CNF.width_copy_le, CNF.size_copy_le, PTK.Refutation.of_copy}}}
\end{lemma}

\begin{proof}
(i) An assignment satisfies the equality clauses if and only if it is constant on the copies
of every variable of $G$; such assignments correspond to the assignments of the occurring
variables of $G$, and the rewritten clauses then say that $G$ is satisfied. (ii) The copy
$x_p$ occurs in one rewritten clause, in the two clauses of the link to the next copy of its
variable and in the two of the link from the previous copy. (iii) There are fewer than $m$
links, each with two clauses of two literals. (iv) Replace in every line of $\pi$ each copy
$x_p$ by the variable of the occurrence $p$. By Lemma~\ref{sec03:subst} this renaming gives
a derivation of the same depth and size whose hypotheses are the renamed clause sequents. A
renamed rewritten clause is a clause sequent of $G$. A renamed equality clause is
$\Rightarrow\neg x,x$, which has the two-line derivation $x\Rightarrow x$,
$\Rightarrow\neg x,x$ of size $7$; one such derivation for each link is placed in front.
\end{proof}

For $k\ge0$ let $c_k$ be a constant such that every unsatisfiable CNF $H$ of width at most
$k$ in which every variable occurs in at most five clauses, on $m$ declared variables, has a
$\PTK$ refutation of depth at most $\Dsp$ and size at most
$2^{c_k\spe(m)}(\size H+2)^{c_k}$; it exists by Theorem~\ref{thm:sparse}.

\begin{corollary}[Bounded width, any number of occurrences]\label{sec12:lits}
Let $k\ge2$. Every unsatisfiable CNF $G$ of width at most $k$ has a $\PTK$ refutation of
depth at most $\Dsp$ and size at most
\[
 2^{c_k\,\spe(\lits(G))}\,(\size G+2)^{4c_k+4}.
\]
\leans{\mbox{\lean{exists_refutation_of_sparse}}}
\end{corollary}

\begin{proof}
By Lemma~\ref{lem:copy}, $G^{\cp}$ is unsatisfiable, of width at most $k$, with every
variable in at most five clauses, on $m=\lits(G)$ variables. It has a refutation of depth at
most $\Dsp$ and size at most $A\,(8\size G+2)^{c_k}$ with $A:=2^{c_k\spe(m)}\ge1$, hence $G$
has one of size at most $A\,(8\size G+2)^{c_k}+7m$. With $x:=\size G+2\ge2$ we have
$8\size G+2\le x^4$ and $7m\le x^4-1$, so the size is at most
$A\,x^{4c_k}+x^4-1\le A\,x^{4c_k+4}$.
\end{proof}

\subsection{Clause splitting and the size form}\label{sec12:sub-split}

Let $F$ be a CNF. For every list $S$ of literals of $F$ introduce a \emph{suffix variable}
$y_S$, which stands for the disjunction of $S$. The \emph{split} of a clause
$C=(a_1,\dots,a_w)$ is $C$ itself if $w\le3$, and for $w\ge4$ the list of the $w-2$ clauses
\[
 (a_1\vee a_2\vee y_{S_2}),\qquad(\neg y_{S_j}\vee a_{j+1}\vee y_{S_{j+1}})\quad(2\le j\le
 w-3),\qquad(\neg y_{S_{w-2}}\vee a_{w-1}\vee a_w),
\]
where $S_j:=(a_{j+1},\dots,a_w)$. The \emph{split CNF} $F^{\spl}$ consists of the splits of
all clauses of $F$, with the variables that occur in them (original variables and suffix
variables) numbered consecutively, so that every declared variable of $F^{\spl}$ occurs. Equal
suffixes of different clauses share one suffix variable, and a clause with $w\ge4$ literals
is replaced by exactly $w-2$ clauses with three literals.

\begin{lemma}[Clause splitting]\label{lem:split}
Let $F$ be a CNF with $m$ literal occurrences and width $w$.
\begin{enumerate}[label=\textup{(\roman*)}]
\item $F^{\spl}$ has width at most $3$, at most $3m$ variables, at most $\cl F+m$ clauses
 and at most $3m$ literal occurrences; $\size{F^{\spl}}\le7\,\size F$.
\item $F^{\spl}$ is satisfiable if and only if $F$ is satisfiable.
\item Every $\PTK$ refutation $\pi$ of $F^{\spl}$ gives a $\PTK$ refutation $\pi'$ of $F$
 with
 \[
 \depth(\pi')\le\max(\depth(\pi)+2,\,3),\qquad
 \size{\pi'}\le\size\pi\,(2w+1)+\cl{F^{\spl}}\bigl(10(w+1)^2+12(w+2)\bigr).
 \]
\end{enumerate}
\leans{\mbox{\lean{CNF.width_split_le, CNF.encLength_split_le}} \mbox{\lean{CNF.split_satisfiable_iff, PTK.Refutation.of_split}}}
\end{lemma}

\begin{proof}
(i) The split of a clause with $v$ literals has $\max(1,v-2)\le v+1$ clauses and at most
$3v$ literal occurrences. Every variable of $F^{\spl}$ occurs, so there are at most as many
variables as literal occurrences. The encoding length is at most
$3m+(\cl F+m)+3m\le7\,\size F$.

(ii) Let $\tau$ satisfy the splits of all clauses, and let $C=(a_1,\dots,a_v)$ be a clause
of $F$ with $v\ge4$. If $a_1$ and $a_2$ are false under $\tau$, then $y_{S_2}$ is true by the
first clause of the split; if $y_{S_j}$ is true and $a_{j+1}$ is false, then $y_{S_{j+1}}$ is
true; and if $y_{S_{v-2}}$ is true, then $a_{v-1}$ or $a_v$ is true by the last clause. So
some literal of $C$ is true, and the restriction of $\tau$ to the original variables
satisfies $F$. Conversely, an assignment $\sigma$ that satisfies $F$ is extended to the suffix
variables by giving $y_S$ the truth value of the disjunction of $S$ under $\sigma$. Then every
clause of a split is satisfied: the first because $a_1\vee a_2\vee\bigvee S_2$ is the clause
$C$, the middle ones because $\bigvee S_j$ implies $a_{j+1}\vee\bigvee S_{j+1}$, and the last
because $\bigvee S_{v-2}$ is $a_{v-1}\vee a_v$. Only the direction from $F^{\spl}$ to $F$ is
used below.

(iii) Let $\theta$ be the substitution that fixes the original variables and maps every
suffix variable $y_S$ that occurs to the clause formula $\bigvee S$. The list $S$ has at
most $w$ literals, so $\theta(y_S)$ has size at most $2w+1$ and depth at most $2$ (a negative
literal has depth $1$). By Lemma~\ref{sec03:subst}, applied after undoing the numbering of
the variables, a refutation of $F^{\spl}$ of depth $d$ and size $s$ gives a derivation of
the empty sequent of depth at most $d+2$ and size at most $s\,(2w+1)$ from the hypotheses
$C'\theta$, where $C'$ runs over the clause sequents of $F^{\spl}$. We derive each of these
hypotheses from $\Hyp_F$, in depth $3$ and size at most $10(w+1)^2+12(w+2)$; placing these
derivations in front, one for each clause of $F^{\spl}$, gives the claim. Let $C'$ belong to
the split of $C=(a_1,\dots,a_v)$.

If $v\le3$, the substituted sequent is a hypothesis. For the first clause
of a longer split, begin with $\Rightarrow a_1,\ldots,a_v$. Put the tail
$S_2$ together by a structural inference, apply disjunction right, and
arrange the succedent as $a_1,a_2,\bigvee S_2$. Including the input line,
the sizes are bounded by $4(4w+4)$, within the stated budget.

For a middle or last clause let $S$ be its suffix, put $r=|S|$, and let
$u$ be the sum of its literal sizes. Thus $u\le2r$ and $r+1\le w$.
We first derive $\Rightarrow\neg\bigvee S,S$ independently of earlier
suffixes. For each occurrence $a$ in $S$, use identity and weakening to
derive $a\Rightarrow S$, ordering the succedent by the structural rule.
These two lines together cost at most $4u+2$ per occurrence.
Disjunction left gives $\bigvee S\Rightarrow S$ and negation right gives
the desired sequent. The two lines cost at most $2u+2$ and $2u+3$,
respectively. Hence this part costs at most
\[
 r(4u+2)+(2u+2)+(2u+3)
 \le 8r^2+10r+5\le 10(w+1)^2 .
\]
For the last clause the two literals of $S$ are already the required
succedent alongside $\neg\bigvee S$. For a middle clause write $S=(a,T)$.
Arrange the literals of $T$ together, apply disjunction right, and reorder
to obtain $\Rightarrow\neg\bigvee S,a,\bigvee T$. The three added lines
cost at most $3(4w+4)\le12(w+2)$. Throughout, the deepest formula is a
negated disjunction of literals, of depth at most $3$.
\end{proof}

\begin{theorem}[Theorem~\ref{thm:size}, with constants]\label{sec12:size}
Let $c:=c_3$. Every unsatisfiable CNF $F$ has a $\PTK$ refutation of depth at most $\Dsp+2$
and size at most
\[
 2^{3c\,\spe(\lits(F))}\,(\size F+2)^{16c+19}.
\]
For the arithmetic package of Theorem~\ref{thm:arithpackage} we have $\Dsp=4544$ and
$\Dsp+2=\Dabs$; so Theorem~\ref{thm:size} holds with $C_0=16c+19$.
\leans{\mbox{\lean{exists_refutation_of_sparse_split, mainTheorem_size_depth}}}
\end{theorem}

\begin{proof}
Let $m=\lits(F)$ and $w=\width(F)$. By Lemma~\ref{lem:split}, $F^{\spl}$ is unsatisfiable,
has width at most $3$, at most $3m$ literal occurrences and encoding length at most
$7\size F$. By Corollary~\ref{sec12:lits} with $k=3$ and Lemma~\ref{sec12:spe} it has a
refutation of depth at most $\Dsp$ and size $s\le A\,y^{4c+4}$, where $A:=2^{3c\,\spe(m)}$
and $y:=7\size F+2$. Lemma~\ref{lem:split}\,(iii) gives a refutation of $F$ of depth at most
$\max(\Dsp+2,3)=\Dsp+2$ and size at most $s\,(2w+1)+\cl{F^{\spl}}(10(w+1)^2+12(w+2))$. Put
$x:=\size F+2\ge2$. Then $y\le7x\le x^4$, $2w+1\le2x$, $\cl{F^{\spl}}\le x$ and
$10(w+1)^2+12(w+2)\le16x^2$, so the size is at most
$A\,x^{16c+16}\cdot2x+16x^3\le A\,x^{16c+19}$.
\end{proof}

\subsection{Sparsification}\label{sec12:sub-spars}

For the bound in the number of variables we use the branching of Impagliazzo, Paturi and
Zane~\cite{ipz} on weak sunflowers, with explicit parameters. Let $U$ be a finite set of $u$
\emph{literals}. A \emph{formula} is a finite set of subsets of $U$, its \emph{clauses}; an
assignment is a set $\sigma\subseteq U$ of true literals, and $\sigma$ satisfies a formula if
it meets every clause. (For a CNF on $n$ variables, $U$ is the set of the $2n$ literals and a
clause is the set of its literals; assignments of the variables are particular sets
$\sigma$.) Let $\min(\mathcal G)$ be the set of the inclusion-minimal clauses of
$\mathcal G$, and for a set $H$ of literals let
$\mathcal G^{(j)}_H:=\{C\in\mathcal G:|C|=j,\ H\subseteq C\}$. Fix $k\ge2$ and an integer
$\alpha\ge2$, and put
\[
 \beta_1:=1,\quad\beta_{i+1}:=4\alpha\beta_i^2,\qquad\theta_0:=2,\quad
 \theta_i:=\alpha\beta_i\ (i\ge1);
\]
so $\beta_i=(4\alpha)^{2^{i-1}-1}$. A \emph{flower of type $(j,i)$} of $\mathcal G$, where
$1\le i<j\le k$, is a set $H$ of $j-i$ literals, its \emph{heart}, such that
$|\mathcal G^{(j)}_H|\ge\theta_i$ and $\bigcap\mathcal G^{(j)}_H=H$; its \emph{petals} are
the sets $C\setminus H$, $C\in\mathcal G^{(j)}_H$, which have size $i$. The \emph{first
flower} of $\mathcal G$ is the one with the least $j$, then the least $i$, then the least
heart in a fixed order. The \emph{branching tree} $\mathcal T(F,\alpha)$ has the root
$\min(F)$; a node $\mathcal G$ without flower is a leaf; a node with first flower $H$ has
the \emph{heart child} $\min(\mathcal G\cup\{H\})$ and the \emph{petal child}
$\min(\mathcal G\cup\{C\setminus H:C\in\mathcal G^{(j)}_H\})$.

\begin{lemma}[Quantitative sparsification]\label{lem:quantipz}
Let $k\ge2$, $\alpha\ge2$, $p:=2^{k-2}$, and let $F$ be a formula over $u$ literals.
\begin{enumerate}[label=\textup{(\roman*)}]
\item The tree $\mathcal T(F,\alpha)$ is finite, every clause of every node is a subset of
 a clause of $F$, and an assignment satisfies $F$ if and only if it satisfies some leaf.
\item If $\emptyset\notin F$ and all clauses of $F$ have size at most $k$, then in every
 leaf every literal lies in fewer than $\theta_{j-1}$ clauses of size $j$ $(1\le j\le k)$,
 and the leaf has at most $u\,(2+(k-1)4^{p-1}\alpha^{p})$ clauses.
\item Every path from the root to a leaf has at most $D_0:=u\,(4\alpha)^{p-1}$ steps, of
 which at most $P_0:=\lfloor(k-1)u/\alpha\rfloor$ lead to a petal child.
\item The number of leaves is at most
 $\sum_{j=0}^{P_0}\binom{D_0}{j}\le2^{\,3(k-1)p\,u\log_2(\alpha+1)/\alpha}$.
\end{enumerate}
\leans{\mbox{\lean{Sparsification.sat_iff_exists_leaf, Sparsification.leaf_sparse}} \mbox{\lean{Sparsification.path_bounds}} \mbox{\lean{Sparsification.card_leafWords_le_two_rpow}}}
\end{lemma}

\begin{proof}
All nodes are antichains. We first record three facts about a node $\mathcal G$.

\emph{Key fact.} If $1\le t<j\le k$ and $K$ is a set of at least $j-t$ literals with
$|\mathcal G^{(j)}_K|\ge\theta_t$, then $\mathcal G$ has a flower of type $(j,i)$ with
$i\le t$. Indeed let $H:=\bigcap\mathcal G^{(j)}_K\supseteq K$. Then
$\mathcal G^{(j)}_H=\mathcal G^{(j)}_K$, and $i:=j-|H|$ satisfies $1\le i\le t$, because
$\theta_t\ge2$ distinct sets of size $j$ have an intersection of size less than $j$; and
$\theta_i\le\theta_t$.

\emph{Added sets.} Let $H$ be the first flower of $\mathcal G$, of type $(j,i)$. The sets
added in a child (the heart, or the petals) have one common size $e<j$, namely $j-i$ or $i$,
they are nonempty, and they are proper subsets of clauses of the antichain $\mathcal G$, so
none of them contains a clause of $\mathcal G$. Hence they all belong to the child, the child
deletes only clauses of $\mathcal G$ that properly contain an added set (in particular no
clause of size at most $e$), and every clause of $\mathcal G$ contains a clause of the child.

\emph{Degrees.} In the child, every literal $x$ lies in at most $2\theta_{e-1}$ clauses of
size $e$. Before the step it lies in fewer than $\theta_{e-1}$: for $e=1$ because
$\theta_0=2$, and for $e\ge2$ because otherwise the key fact with $K=\{x\}$ and $t=e-1$
gives a flower of clause size $e<j$, against the choice of the first flower. The heart child
adds one set. In the petal child, the added petals that contain $x$ come from clauses of
$\mathcal G^{(j)}_{H\cup\{x\}}$ with $x\notin H$; for $i\ge2$ there are fewer than
$\theta_{i-1}$ of them, since otherwise the key fact with $K=H\cup\{x\}$ and $t=i-1$ gives a
flower of type $(j,i')$ with $i'<i$; for $i=1$ there is at most one.

(i) The family of the subsets of $U$ that contain a clause of the node grows strictly along
every edge, by the facts on added sets; so the tree is finite. Clauses of the root are
clauses of $F$, and added sets are subsets of clauses of the parent. An assignment satisfies
$\min(\mathcal G)$ if and only if it satisfies $\mathcal G$. If $\sigma$ satisfies
$\mathcal G$ and misses the heart $H$, then it meets every petal; conversely both children
contain, for every clause of $\mathcal G$, a subset of it. So $\sigma$ satisfies a node if and
only if it satisfies one of its children, and (i) follows by induction along the tree.

(ii) In a leaf of the tree of any formula, every literal lies in fewer than
$\theta_{j-1}$ clauses of size $j$, for $1\le j\le k$: for $j=1$ because $\theta_0=2$, and
for $j\ge2$ by the key fact with $K=\{x\}$ and $t=j-1$. Counting pairs of a clause and one
of its literals, a leaf has at most $u\,\theta_{j-1}$ clauses of size $j\ge1$. Under the
hypotheses of (ii) no node contains the empty clause, because added sets are nonempty, and
all clauses have size at most $k$; so a leaf has at most
$u\,(\theta_0+\sum_{i=1}^{k-1}\alpha\beta_i)\le u\,(2+(k-1)\alpha(4\alpha)^{p-1})$ clauses.

(iii) Fix a path from the root to a leaf $\mathcal G'$ and let $a_e$ be the number of sets
of size $e$ added along it. We claim
\begin{equation}\label{sec12:eq-adds}
 a_e\le|\mathcal G'^{(e)}_{\emptyset}|+2\theta_{e-1}\sum_{e'<e}a_{e'} .
\end{equation}
From the first step that adds sets of size $e$ on, every literal lies in at most
$2\theta_{e-1}$ clauses of size $e$ of the current node: this holds after such a step by the
fact on degrees, and steps that add sets of another size do not increase these numbers. An
added set of size $e$ either survives to the leaf or is deleted at a later step by an added
set of smaller size contained in it; and one added set, being nonempty, is contained in at
most $2\theta_{e-1}$ clauses of size $e$ of the node at which it is added. This
proves~\eqref{sec12:eq-adds}. By the proof of (ii),
$|\mathcal G'^{(e)}_{\emptyset}|\le u\,\theta_{e-1}$,
and induction on $i$ gives $\sum_{e\le i}a_e\le\beta_iu$: for $i=1$ the added singletons are
distinct clauses of the leaf, and for the step
$\beta_iu+u\,\alpha\beta_i+2\alpha\beta_i\cdot\beta_iu\le4\alpha\beta_i^2u=\beta_{i+1}u$.
Every step adds at least one set, of size at most $k-1$, so the path has at most
$\beta_{k-1}u=D_0$ steps. A step to a petal child with petals of size $e$ adds at least
$\theta_e=\alpha\beta_e$ sets of size $e$, and $a_e\le\beta_eu$; so there are at most
$u/\alpha$ such steps for each $e\le k-1$.

(iv) Encode a leaf by the word in $\{\text{heart},\text{petal}\}^{*}$ of its path. No such
word is a proper prefix of another, so a word is determined by its set of petal positions,
a subset of $\{0,\dots,D_0-1\}$ with at most $P_0$ elements. For the closed form we use that
$\bigl(\sum_{j\le P}\binom Dj\bigr)t^{P}\le(1+t)^{D}\le e^{tD}$ for $0\le t\le1$. With
$\vartheta:=\alpha(4\alpha)^{p-1}$, $t=1/\vartheta$ and $x:=(k-1)u/\alpha\ge P_0$ this gives
at most $\vartheta^{x}e^{D_0/\vartheta}=\vartheta^{x}e^{u/\alpha}$ leaves. Since
$\vartheta\le(\alpha+1)^{3p-2}$ and $e\le\alpha+1$, the binary logarithm is at most
$((3p-2)(k-1)+1)(u/\alpha)\log_2(\alpha+1)\le3(k-1)p\,(u/\alpha)\log_2(\alpha+1)$.
\end{proof}

\begin{lemma}[Refuting the tree]\label{lem:tree}
Let $F$ be a CNF of width at most $k$ on $n$ variables, $\alpha\ge2$, and $M\ge2^{k}\cl F$.
Suppose that every leaf of the branching tree $\mathcal T(F,\alpha)$ of the set of clauses of
$F$ over the $2n$ literals, regarded as a CNF on the same variables, has a $\PTK$ refutation of depth at most $d$ and size at most $S$. Then the tree
has finitely many leaves, say $N$, and $F$ has a $\PTK$ refutation of depth at most
$\max(d,2)$ and size at most
\[
 N\cdot\bigl(S\cdot6\,((2k+1)M+1)^2+8\,((2k+1)(2M+1)+2)^3+M\,(2k+1+6((2k+1)M+1))\bigr).
\]
\leans{\mbox{\lean{Sparsification.exists_refutation_of_leaves_cnf}}}
\end{lemma}

\begin{proof}
Every clause of a node is a subset of a clause of $F$ (Lemma~\ref{lem:quantipz}\,(i)), so a
node has at most $M$ clauses of at most $k$ literals, and the list $\Gamma_{\mathcal G}$ of
its clause formulas $\bigvee C$ has size at most $(2k+1)M$ and depth at most $2$. Put
$d':=\max(d,2)$.

\emph{Leaves.} By Lemma~\ref{sec03:convert}\,(ii), the refutation of a leaf $\mathcal G$
gives $\PTK[d',\,S\cdot6((2k+1)M+1)^2]\vdash\Gamma_{\mathcal G}\Rightarrow$.

\emph{Inner nodes.} Let $\mathcal G$ be a node with first flower $H$ and petals
$P_1,\dots,P_t$, $t\le M$, and suppose $\Gamma_{\mathcal G_0}\Rightarrow$ and
$\Gamma_{\mathcal G_1}\Rightarrow$ are derived for the heart child $\mathcal G_0$ and the
petal child $\mathcal G_1$, with sizes $s_0,s_1$. Every clause of $\mathcal G_0$ is a clause
of $\mathcal G$ or the heart, every clause of $\mathcal G_1$ is a clause of $\mathcal G$ or a
petal, and every petal $P_i$ comes from a clause $C_i\in\mathcal G$ with
$C_i\subseteq H\cup P_i$. So the second form of Lemma~\ref{lem:branch} applies and gives
$\PTK[d',\,s_0+s_1+8((2k+1)(2M+1)+2)^3]\vdash\Gamma_{\mathcal G}\Rightarrow$. No depth is
added: the cut formulas are clause formulas.

\emph{Root.} By induction over the finite tree, $\Gamma_{\min(F)}\Rightarrow$ is derived
with a size that is the sum of the sizes at the $N$ leaves and of the overheads at the $N-1$
inner nodes. Every clause of $\min(F)$ is a clause of $F$, so
Lemma~\ref{sec03:convert}\,(i) turns this into a refutation of $F$ at the additional cost
$M\,(2k+1+6((2k+1)M+1))$.
\end{proof}

The overhead of a branching step is additive, each derivation of a child is used once, and
the depth does not grow with the height of the tree. Recall
$p_k=2^{k-2}$ for $k\ge2$ and $p_k=1$ for $k\le2$, $\ell_n=\lceil\loglog(n+16)\rceil\ge2$, and
\[
 g_k(n)=n\cdot h_k(\ell_n),\qquad
 h_k(\ell):=\frac{(\log_2(\ell+1))^{p_k/(p_k+1)}}{\ell^{1/(p_k+1)}} .
\]

\begin{lemma}[Monotonicity in the width]\label{sec12:g-mono}
For all $k\le k'$ and all $n$: $g_k(n)\le g_{k'}(n)$.
\leans{\mbox{\lean{g_mono_width}}}
\end{lemma}

\begin{proof}
Write $x:=\log_2(\ell_n+1)$ and $\ell:=\ell_n$. Then
$h_k(\ell)=x\cdot(x\ell)^{-1/(p_k+1)}$. Since $\ell\ge2$ we have $x>1$ and $x\ell\ge1$, so
$h_k(\ell)$ is nondecreasing in $p_k$, and $p_k$ is nondecreasing in $k$.
\end{proof}

\begin{lemma}[Balanced transfer]\label{lem:uniformtransfer}
Let $k\ge2$ and let $c$ and $D$ be numbers such that every unsatisfiable CNF $H$ of width at
most $k$ in which every variable occurs in at most five clauses, on $n'$ declared variables,
has a $\PTK$ refutation of depth at most $D$ and size at most
$2^{c\,\spe(n')}(\size H+2)^{c}$. Then every unsatisfiable CNF $F$ of width at most $k$ on $n$
declared variables has a $\PTK$ refutation of depth at most $\max(D,2)$ and size at most
\[
 2^{\,(6(k-1)p_k+3k^2\,8^{p_k}c)\,g_k(n)}\,(\size F+2)^{(2k+1)(4c+4)+6k+14}.
\]
\leans{\mbox{\lean{exists_refutation_dense}}}
\end{lemma}

\begin{proof}
If $F$ contains the empty clause, its clause sequent is a refutation of size $1$. Assume it
does not; write $p=p_k$, $\ell=\ell_n$, $h=h_k(\ell)$, $x:=\size F+2$, and choose
\[
 \mu:=\lceil\log_2(\ell+1)\rceil,\qquad
 \alpha:=\max\bigl\{2,\ \lceil(\ell\mu)^{1/(p+1)}\rceil\bigr\}.
\]

\emph{The balance.} We have
\begin{equation}\label{sec12:eq-balance}
 \frac{\log_2(\alpha+1)}{\alpha}\le h,\qquad\frac{\alpha^{p}}{\ell}\le2^{p+1}h .
\end{equation}
For the first, $\mu\le\ell$ gives $\alpha\le\ell$, and
$\alpha\ge(\ell\log_2(\ell+1))^{1/(p+1)}$. For the second,
$\alpha\le2(\ell\mu)^{1/(p+1)}$ and $\mu\le2\log_2(\ell+1)$.

\emph{The leaves.} Consider the tree $\mathcal T(F,\alpha)$ over the $u=2n$ literals. By
Lemma~\ref{lem:quantipz}\,(iv) and~\eqref{sec12:eq-balance} it has at most
$2^{6(k-1)p\,g_k(n)}$ leaves. A leaf $\mathcal G$ is an unsatisfiable CNF of width at most
$k$ with at most $B:=2n(2+(k-1)4^{p-1}\alpha^{p})$ clauses, hence at most $kB$ literal
occurrences, and $B/\ell\le k\,8^{p}g_k(n)$ by~\eqref{sec12:eq-balance}. The hypothesis and
the proof of Corollary~\ref{sec12:lits} give a refutation of $\mathcal G$ of depth at most
$D$ and size at most $2^{c\,\spe(\lits(\mathcal G))}(\size{\mathcal G}+2)^{4c+4}$. For the
exponent, $\spe(\lits(\mathcal G))\le\spe(kB)$ by Lemma~\ref{sec12:spe}. Since $kB\ge n$
and $\ell_n\le\loglog(n+16)+1\le\loglog(n+4)+2\le3\loglog(n+4)$, we get
$\spe(kB)\le3kB/\ell\le3k^2\,8^{p}g_k(n)$. For the
polynomial factor we use a bound that does not depend on $\alpha$: the leaf has at most
$2^{k}\cl F$ clauses, so $\size{\mathcal G}+2\le2^{2k}x$.

\emph{The tree.} Lemma~\ref{lem:tree} with $M:=2^{k}\cl F$ gives a refutation of $F$ of
depth at most $\max(D,2)$. Put $P=(2k+1)M$ and
$Y=(2k+1)(2M+1)+2\le2^{2k+2}x$. We have $M\le Y$ and $P+1\le Y$.
The root costs at most $P+6M(P+1)\le7Y^2\le8Y^3$, and the coefficient
of the leaf bound $S$ is at most $6(P+1)^2\le8Y^3$. The internal-node
term is at most $8Y^3$ as well. The bracket in Lemma~\ref{lem:tree} is
therefore at most $(S+2)\cdot8Y^3$. Using $2^{j}x\le x^{j+1}$
we get $S+2\le3\cdot2^{3k^2 8^{p}c\,g_k(n)}x^{(2k+1)(4c+4)}$ and $8Y^3\le8x^{6k+9}$, and
$24\le x^5$. Multiplying by the number of leaves gives the bound.
\end{proof}

\subsection{Proofs of the main theorems}\label{sec12:sub-main}

\begin{proof}[Proof of Theorem~\ref{thm:width}]
For $k\ge2$,
Lemma~\ref{lem:uniformtransfer} with $c=c_k$ and $D=\Dsp\ge2$ gives a refutation of depth at
most $\Dsp=4544\le\Dabs$ and of the required size with
$C_k:=\max\bigl(6(k-1)p_k+3k^2\,8^{p_k}c_k,\ (2k+1)(4c_k+4)+6k+14\bigr)$, since
$g_k(n)\ge0$ and $\size F+2\ge1$. For $k\le1$, a CNF of width at most $k$ has width at most
$2$, and $g_k=g_2$ because $p_k=p_2=1$; take $C_k:=C_2$. The statement $g_k(n)=o(n)$ is
Theorem~\ref{thm:glittleo}.
\end{proof}

\begin{theorem}[$g_k(n)=o(n)$]\label{thm:glittleo}
For every $k$, $g_k(n)/n\to0$ as $n\to\infty$.
\leans{\mbox{\lean{g_isLittleO}}}
\end{theorem}

\begin{proof}
$g_k(n)/n=h_k(\ell_n)=\bigl((\log_2(\ell_n+1))^{p_k}/\ell_n\bigr)^{1/(p_k+1)}$,
$\ell_n\to\infty$, and $(\log_2(\ell+1))^{p}/\ell\to0$ as $\ell\to\infty$ for fixed $p$.
\end{proof}

\begin{proof}[Proof of Theorem~\ref{thm:main}]
Let $F$ be an unsatisfiable CNF. By Theorem~\ref{sec12:size} the set of the refutations of
$F$ of depth at most $\Dabs$ is not empty; let $\pi$ be one of minimal size. Then $\pi$
satisfies every size bound that some refutation of depth at most $\Dabs$ satisfies: the
bound of Theorem~\ref{thm:size}, and for every $k\ge\width(F)$ the bound of
Theorem~\ref{thm:width}.
\end{proof}

The minimum size at depth $\Dabs$ is at most the size achieved by each
construction. This existence argument selects a refutation by its size.
Theorem~\ref{thm:uniform} gives a machine that
writes, for every unsatisfiable CNF, a refutation of depth at most $\Dabs$ within a number of
steps bounded by the expressions of the two forms, with other constants. The depth bound of
Theorem~\ref{thm:main} is $\Dsp+2=18(d_0+2)+10$, where the
two additional levels come from clause splitting; for the arithmetic package of
Section~\ref{sec:arith}, where $d_0=250$, this is $\Dabs$
\lean{mainTheorem_strong_depth}. The width form alone holds with the depth $\Dsp=4544$
\lean{mainTheorem_width_depth}.

\subsection{Corollaries}\label{sec12:sub-cor}

\begin{corollary}[Bounded occurrence]\label{cor:occ}
Let $F$ be an unsatisfiable CNF of width at most $k$ on $n$ declared variables in which
every variable occurs in at most $\Delta$ clauses. The refutation of Theorem~\ref{thm:main}
has size at most $2^{C_0k\Delta\,\spe(n)}(\size F+2)^{C_0}$.
\leans{\mbox{\lean{mainTheorem_explicit_of_strong}}}
\end{corollary}

\begin{proof}
A variable occurs in at most $\Delta$ clauses and at most $k$ times in each of them, so
$\lits(F)\le k\Delta n$, and $\spe(\lits(F))\le k\Delta\,\spe(n)$ by Lemma~\ref{sec12:spe}.
\end{proof}

The formal statement has the constant $C_0k\Delta+C_0$ in the exponent and in the degree; it
follows from the corollary because the bounds are nondecreasing in the constants.

\begin{corollary}[Linear size]\label{cor:linear}
Let $a\in\N$ and let $F$ be an unsatisfiable CNF on $n$ declared variables with
$\lits(F)\le a\,n$, of any width. The refutation of Theorem~\ref{thm:main} has size at most
$2^{C_0a\,\spe(n)}(\size F+2)^{C_0}$.
\leans{\mbox{\lean{mainTheorem_linear}}}
\end{corollary}

\begin{proof}
$\spe(\lits(F))\le a\,\spe(n)$ by Lemma~\ref{sec12:spe}.
\end{proof}

In the width form the number of declared variables can be replaced by the number of
variables that occur.

\begin{corollary}[Occurring variables]\label{sec12:occurring}
There are constants $C_0$ and $C_k$, $k\ge0$, such that every unsatisfiable CNF $F$ on $n$
declared variables, of which $n_{\rm occ}\le n$ occur in $F$, has a $\PTK$ refutation $\pi$ of depth at
most $\Dabs$ with $\size\pi\le2^{C_0\spe(\lits(F))}(\size F+2)^{C_0}$ and, for every
$k\ge\width(F)$,
\[
 \size\pi\le2^{C_k\,g_k(n)}(\size F+2)^{C_k}\qquad\text{and}\qquad
 \size\pi\le2^{C_k\,g_k(n_{\rm occ})}(\size F+2)^{C_k}.
\]
\leans{\mbox{\lean{mainTheorem_width_occurring, mainTheorem_strong_occurring}}}
\end{corollary}

\begin{proof}
Let $F'$ be the CNF on $n_{\rm occ}$ declared variables obtained from $F$ by numbering the occurring
variables consecutively. It has the clauses of $F$ up to the names of the variables, so it is
unsatisfiable, $\width(F')=\width(F)$ and $\size{F'}\le\size F$. By
Theorem~\ref{thm:width} it has a refutation of depth at most $\Dsp$ and size at most
$2^{C_k g_k(n_{\rm occ})}(\size F+2)^{C_k}$ for every $k\ge\width(F)$. Renaming the variables back is
an injective renaming, which by Lemma~\ref{sec03:subst} gives a refutation of $F$ of the same
depth and size. A refutation of $F$ of minimal size among those of depth at most $\Dabs$
therefore satisfies this bound too, in addition to the bounds of Theorem~\ref{thm:main}; the
constants $C_k$ of the statement are the sums of the constants of the two width bounds.
\end{proof}

A \emph{Boolean constraint} on the variables $x_0,\dots,x_{n-1}$ consists of a list
$(v_1,\dots,v_q)$ of variables, its \emph{scope}, in which a variable may be repeated, and of
an arbitrary set $R\subseteq\bits^q$ of allowed tuples; its \emph{arity} is $q$, and an
assignment $\sigma$ satisfies it if $(\sigma(v_1),\dots,\sigma(v_q))\in R$. A \emph{constraint
system} $P$ is a list of $t$ constraints; it is satisfiable if some assignment satisfies all
of them. Its \emph{arity} is the largest arity of a constraint, its number of
\emph{incidences} is the sum $M$ of the arities, and its encoding length is
$\size P:=n+t+M$. The \emph{canonical CNF} of $P$ has, for every constraint and every
forbidden tuple $b\in\bits^q\setminus R$, the clause of the $q$ literals that say
$x_{v_i}\ne b_i$. Here $\size P$ counts unit-cost entries. For fixed $k$,
listing the truth tables of relations of arities $q_i\le k$ adds at most
$\sum_i2^{q_i}\le2^kt$ bits. If variable names are written in binary, the
scope lists take $O(M\log(n+2))$ bits.

\begin{corollary}[Constraint systems]\label{cor:csp}
For every $k\ge0$ there is a constant $C$ such that for every unsatisfiable constraint system
$P$ of arity at most $k$ on $n$ declared variables, with $M$ incidences, the canonical CNF of
$P$ has a $\PTK$ refutation $\pi$ of depth at most $\Dabs$ with
\[
 \size\pi\le2^{C\,\spe(M)}\,(\size P+2)^{C}\qquad\text{and}\qquad
 \size\pi\le2^{C\,g_k(n)}\,(\size P+2)^{C}.
\]
No bound on the number of constraints in which a variable occurs is assumed. One may take
$C=2^kC_0+(k+2)\max(C_0,C_k)$ with the constants of Theorem~\ref{thm:main}.
\leans{\mbox{\lean{mainTheorem_csp, CSP.eval_toCNF, CSP.size_toCNF_le, CSP.width_toCNF_le}}}
\end{corollary}

\begin{proof}
Let $F$ be the canonical CNF. An assignment falsifies the clause of a forbidden tuple $b$ if
and only if it agrees with $b$ on the scope; so it satisfies all clauses of a constraint if
and only if it satisfies the constraint, and $F$ is unsatisfiable. A constraint of arity
$q\le k$ has at most $2^q$ forbidden tuples, each giving one clause with $q$ literals. Hence
$F$ has width at most $k$, at most $2^kt$ clauses and at most $2^kM$ literal occurrences, and
$\size F+2\le2^k(\size P+2)\le(\size P+2)^{k+1}$. By Lemma~\ref{sec12:spe},
$\spe(\lits(F))\le2^k\spe(M)$. Insert these bounds into Theorem~\ref{thm:main} for $F$ and
$k$.
\end{proof}

If the constraints are given by formulas $\varphi_i$ on the variables of their scopes, every
clause sequent of $F$ follows from $\Rightarrow\varphi_i$ by a cut with the valid sequent
$\varphi_i\Rightarrow C$ on at most $k$ variables, which has a derivation of size
$2^{k}$ times a polynomial in its size and of its own depth (Lemma~\ref{lem:smalltaut}). So
the refutation can be based on the sequents $\Rightarrow\varphi_i$ at this additional cost
per clause. This remark is not part of the formal development.

\begin{corollary}[Derivations]\label{cor:derive}
Let $F$ be a CNF and $C=(a_1,\dots,a_j)$ a clause such that every assignment that satisfies
$F$ satisfies $C$. Let $F_C$ be $F$ together with the unit clauses
$(\bar a_1),\dots,(\bar a_j)$ of the complementary literals. Then $F_C$ is unsatisfiable,
and for all $d\ge1$ and $s$:
\[
 \PTK[d,s]\vdash_{\Hyp_{F_C}}\ \Rightarrow\qquad\text{implies}\qquad
 \PTK\bigl[d,\ (4j+16)\,s\bigr]\vdash_{\Hyp_F}\ \Rightarrow a_1,\dots,a_j .
\]
Consequently there are constants $C_0'$ and $C_k'$, $k\ge0$, such that for all such $F$ and
$C$, with $n$ the number of declared variables, the clause sequent of $C$ has a derivation
from the clause sequents of $F$ of depth at most $\Dabs$ and of a size that is at most
$2^{C_0'\spe(\lits(F_C))}(\size{F_C}+2)^{C_0'}$ and, for every $k\ge\width(F_C)$, at most
$2^{C_k'g_k(n)}(\size{F_C}+2)^{C_k'}$. Here $\lits(F_C)=\lits(F)+j$ and
$\size{F_C}=\size F+2j$, and one may take $C_0'=C_0+4$ and $C_k'=C_k+4$.
\leans{\mbox{\lean{CNF.not_satisfiable_of_entails, PTK.Derives.of_negUnits, mainTheorem_derivation}}}
\end{corollary}

\begin{proof}
An assignment that satisfies $F_C$ satisfies $F$ and falsifies every literal of $C$. For the
derivation, let $\pi$ be a derivation of the empty sequent from $\Hyp_{F_C}$ of depth at most
$d$ and size at most $s$, and append the list $a_1,\dots,a_j$, of size at most $2j$ and depth
at most $1\le d$, to the succedent of every line of $\pi$. Every rule of $\PTK$ with premises
carries an arbitrary list of side formulas in the succedent of its premises and its
conclusion, so every inference of $\pi$ remains an inference; an initial sequent, or a
hypothesis that is a clause sequent of $F$, is followed by one structural inference. A unit
hypothesis $\Rightarrow\bar a_i$ becomes $\Rightarrow\bar a_i,a_1,\dots,a_j$, which is derived
without hypotheses: if $x$ is the variable of $a_i$, the lines $x\Rightarrow x$ and
$\Rightarrow\neg x,x$ and at most two structural inferences suffice, of total size
$t\le2j+14$ and depth $1$. The last line becomes $\Rightarrow a_1,\dots,a_j$. The size of the
new derivation is at most $s\,(t+2+2j)\le s\,(4j+16)$ \lean{PTK.Derives.addCtx}.

For the second statement apply the first to the refutation of $F_C$ of
Theorem~\ref{thm:main}, with $d=\Dabs$. Since $j\le\size{F_C}$, the factor $4j+16$ is at most
$8(\size{F_C}+2)\le(\size{F_C}+2)^4$, which is absorbed by increasing the constants by $4$.
\end{proof}

%% file: sec12b-uniform.tex
\section{Uniformity}\label{sec:uniform}

The theorems of the preceding sections assert that refutations exist. This section states the
theorem that one machine writes them, within bounds of the same form as their sizes
(Theorem~\ref{thm:uniform}), and explains how its formal proof is organised. The statements of
this section are declarations of the library (directories \texttt{Uniform}, \texttt{ToTuring}
and \texttt{ToCslib}); the pointers give their names. Nothing in Sections~\ref{sec:ptk}
to~\ref{sec:transfer} depends on this section.

\subsection{Machines, encodings and the theorem}\label{sec12b:sub-statement}

\emph{Machines.} The machine model is that of Mathlib~\cite{mathlib}. A multi-stack machine
(\texttt{Turing.FinTM2}) has finitely many stacks, each with its own alphabet, a finite set of
labels and a local variable with finitely many values. Its program assigns to every label a
statement built from the instructions: push a symbol onto a stack, pop the top symbol of a
stack, peek at it, load a value into the local variable, branch on a condition, go to a label,
halt. The symbols pushed, the values loaded and the conditions are functions of the local
variable and of the symbols read. One \emph{step} executes the statement of the current label
up to its \texttt{goto} or \texttt{halt}. Two stacks are the input stack and the output stack;
their alphabets are in bijection with $\{0,1\}$. For words $x,y$ of bits and $t\in\N$,
\emph{$\mach$ outputs $y$ on $x$ within $t$ steps} if $\mach$, started with $x$ on its input
stack (first bit on top) and all other stacks empty, halts after at most $t$ steps with $y$ on
its output stack (first bit on top) and all other stacks empty; this is Mathlib's
\texttt{TM2OutputsInTime} \lean{Uniform.OutputsWithin}. The theorems below ask that every
alphabet of $\mach$ be finite. A stack is simulated by a tape, and a tape by two stacks, with a
bounded number of steps per step, so multi-stack machines and multi-tape Turing machines
simulate each other with a constant factor in the time. This standard fact is not part of the
formal development; the theorems are stated and proved for multi-stack machines.

\emph{Words.} Inputs and outputs are written with ten \emph{tokens}: the digits \tok{zero}
and \tok{one}, \tok{stop} (end of a number), \tok{var}, \tok{neg}, \tok{thr}, \tok{open},
\tok{close}, \tok{arrow} and \tok{line}. Each token is written as four bits, the binary digits
of its position $0,\dots,9$ in this list, lowest first \lean{Uniform.Tok.bits}. A natural
number is written as its binary digits, lowest first and without leading zero (so $0$ has no
digit), followed by \tok{stop}. The \emph{word} $\word F$ of a CNF $F$ on $n$ declared
variables consists of $n$ tokens \tok{one}, the token \tok{stop}, and the words of its clauses;
a clause is written as its literals followed by \tok{line}, and the literal $x_i$ (resp.\
$\neg x_i$) as the number $i$ followed by \tok{one} (resp.\ \tok{zero})
\lean{Uniform.encCNF}. For instance, $x_0\vee\neg x_1$ on two declared variables is written
\tok{one\,one\,stop\,stop\,one\,one\,stop\,zero\,line}. The word $\word\pi$ of a list $\pi$ of
sequents consists of the words of its sequents; the sequent $\Gamma\Rightarrow\Delta$ is
written as the words of the formulas of $\Gamma$, \tok{arrow}, the words of the formulas of
$\Delta$, \tok{line}; formulas are written in prefix form: $x_i$ as \tok{var} and the number
$i$, $\neg A$ as \tok{neg} and the word of $A$, and $\Thr_j(A_1,\dots,A_m)$ as \tok{thr}, the
number $j$, \tok{open}, the words of $A_1,\dots,A_m$, \tok{close} \lean{Uniform.encProof}. Both
encodings are injective \lean{Uniform.encCNF_injective, Uniform.encProof_injective}. The word of
$F$ has more than $\size F$ and at most $(\size F+2)^2$ tokens, and the word of a list of
sequents has at least as many tokens as the list has symbols. The number of declared variables
is written in unary, so that the length of the input is at least $n$.

\begin{theorem}[Uniformity]\label{thm:uniform}
There are a multi-stack machine $\mach$ with finite alphabets, a constant $C_0$ and constants
$C_k$, $k\ge0$, with the following property. For every $n$ and every unsatisfiable CNF $F$ on
$n$ declared variables there are a $\PTK$ refutation $\pi$ of $F$ and a number $t$ such that
$\depth(\pi)\le\Dabs$, the machine $\mach$ outputs $\word\pi$ on $\word F$ within $t$ steps,
and both $t$ and $\size\pi$ are at most
\[
 2^{\,C_0\,\lits(F)/\loglog(\lits(F)+4)}\,(\size F+2)^{C_0}
\]
and at most
\[
 2^{\,C_k\,g_k(n)}\,(\size F+2)^{C_k}\qquad\text{for every }k\ge\width(F).
\]
\leans{\mbox{\lean{Uniform.uniformMainTheorem_sized, Uniform.uniformMainTheorem}}}
\end{theorem}

The second pointer is the same statement without the bound on $\size\pi$. Its statement
(\texttt{UniformMainTheorem}) is written in a module that imports only Mathlib and the
definition modules of the library.

\begin{remark}[What the theorem says]\label{sec12b:rem-scope}
\textup{(a)} At the first successful pad length examined by the doubling
search, $\mach$ prints the first of three candidates accepted by the
verifier (Subsection~\ref{sec12b:sub-arch}). Its output need not have minimum size.

\textup{(b)} The number $t$ bounds all the steps of $\mach$ from the input word to the halt:
the parsing of the input, the attempts at all shorter pads, the verification and the writing
of the output word.

\textup{(c)} The constants are larger than those of Theorem~\ref{thm:main}: the search over the
pad, the verifier, the encodings, the simulation of the procedures by a machine and the gate of
Subsection~\ref{sec12b:sub-gate} enlarge them. They are asserted to exist; the machine does not
compute them.

\textup{(d)} The size $\size\pi$ counts symbols, as in Section~\ref{sec:ptk}; a threshold
connective is one symbol whatever its index. The bound on $\size\pi$ follows from the bound on
$t$. A statement of $\mach$ pushes at most $K$ symbols, for a number $K$ determined by $\mach$
\lean{Uniform.tmPushBound}, so the output word is at most $Kt$ symbols longer than the input
word \lean{Uniform.length_le_of_outputsWithin}. The output word has at least four bits per
symbol of $\pi$ \lean{Uniform.size_le_length_encProof}, and the input word has at most
$4(\size F+2)^2$ bits. Hence $4\size\pi\le4(\size F+2)^2+Kt$, which gives both bounds for
$\size\pi$ once the constants are increased by $K+4$.
\end{remark}

\emph{Theorems~\ref{thm:A} and~\ref{thm:B}, and the existence theorems.}
Theorem~\ref{thm:A} is the first bound of Theorem~\ref{thm:uniform}
\lean{Uniform.uniformTheorem_arbitrary}. Theorem~\ref{thm:B} is the second, with $f_k=C_kg_k$;
that $f_k(n)=o(n)$ is Theorem~\ref{thm:glittleo}
\leans{\mbox{\lean{Uniform.uniformTheorem_fixedWidth, g_isLittleO}}}
The machine of both theorems is the machine of Theorem~\ref{thm:uniform}. The refutation that
the machine writes has depth at most $\Dabs$ and satisfies both size bounds, so
Theorem~\ref{thm:uniform} implies Theorem~\ref{thm:main}, and with it Theorems~\ref{thm:size}
and~\ref{thm:width}, with other constants \lean{Uniform.mainTheorem_of_uniform}. The formal proof of
Theorem~\ref{thm:uniform} reuses the definitions and the proofs of the existence theorems, as
described below.

\begin{remark}[Satisfiable inputs]\label{sec12b:rem-total}
Refutations exist for unsatisfiable formulas, and Theorems~\ref{thm:A}, \ref{thm:B}
and~\ref{thm:uniform} are stated for them. The machine $\mach$ searches for a refutation; on
a satisfiable input it does not halt. A procedure that halts on every input, with a
refutation or with a satisfying assignment, is obtained from $\mach$ in either of two
standard ways.

\emph{Decide first.} The deterministic model counters of
\cite{openai,anthropic} decide SAT by testing whether the count is zero.
For each query $G$, run the counter of \cite[Theorem~1, Corollary~11, and Appendix~E]{anthropic}
on $G$ and on its width-three split $G^{\spl}$ in parallel and use the first answer.
Splitting preserves satisfiability by Lemma~\ref{lem:split}\,(ii).
Prepare each input by removing tautological clauses, repeated literals and
duplicate clauses, then give consecutive indices to the variables that still occur.
An empty clause gives UNSAT, and an empty conjunction or a single nonempty
clause gives SAT. With fewer than four occurring variables a truth table
suffices. This preparation takes polynomial time.

For bounded width the direct call gives the variable-count rate of
Section~\ref{partone:context}. For arbitrary width put $m=\lits(G)$.
The split has at most $3m$ literal occurrences by Lemma~\ref{lem:split}\,(i).
Each clause passed to the counter is nonempty, so there are at most $3m$
such clauses and the split call has exponent $O(m/\sqrt{\log(m+2)})$.
Both rates fit within the corresponding bounds of Theorem~\ref{thm:uniform}.
If $F$ is unsatisfiable, run $\mach$ on the original $F$ to print its
refutation. Otherwise fix the original variables one at a time, using at
most $n$ further decision queries and assigning any unused variable arbitrarily.
Each restricted formula has at most the original width and number of
occurrences, so the same total procedure retains both bounds.

\emph{Stop the search.} The time bound also gives a clock. For each fixed
$k$, choose an integer above the constant in both occurrences of $C_k$ in
the width bound of Theorem~\ref{thm:uniform} and put it in the program.
Integer logarithms and upper roundings give a computable clock of the same
asymptotic form. Run $\mach$ up to this limit on inputs of width at most
$k$. A refutation settles the unsatisfiable case. At timeout the input
must be satisfiable, and self-reduction with this decider returns an
assignment. The absolute constant in the literal-count bound similarly
gives one clock valid for all widths. To select a width-specific clock
from the input width and retain both rates on a single run by this argument,
one needs a computable choice of majorants for the width constants.
The quantifiers $\forall k\,\exists C_k$ alone supply a clock for each
fixed $k$. Both total procedures in this remark are paper arguments.
\end{remark}

\subsection{Architecture of the formal proof}\label{sec12b:sub-arch}

\emph{Polynomial time on machines.} The development \cite{anthropic} contains a layer that
turns functions computed in polynomial time into machines of Mathlib. We port it (29 files of
the directory \texttt{ToTuring}, adapted to our version of Lean; Section~\ref{sec13:port}). In this layer a value is a
tree, written as a word of symbols on the main stack of a machine with four work stacks. A
function $f$ satisfies \texttt{PolyT} if one fragment of a machine turns the word of $x$, on top
of the main stack, into the word of $f(x)$ within $c\,(\lvert x\rvert+1)^{c}$ steps and leaves
everything below it and on the other stacks unchanged, and the word of $f(x)$ has at most
$c\,(\lvert x\rvert+1)^{c}$ symbols \lean{Groundwork.PolyT}. Because of this frame, fragments can
be glued, and the predicate is closed under composition, pairing, projections, case
distinctions, the operations on lists and folds with bounded states. A computation cut into
steps whose initial, step and output functions satisfy \texttt{PolyT} runs on one machine of
Mathlib with finite alphabets, within a time polynomial in the number of steps and in the size
of the states \lean{CountKSat.exists_tmW}. New in this project are the machines that output a
word \lean{Groundwork.exists_tm_of_polyT_wd}, the search over the pad below, and the parsing of
the input word \lean{Uniform.parseN_pad_polyTime}.

\emph{The abstract model.} The certificates of polynomial time are proved against classes that
list the closure properties they use (\texttt{PolyTimeModel} and its extensions); the predicate
of the model is \texttt{PolyTime} \lean{PolyTime}. In the model a natural number is written in
unary: lengths, indices, numbers of variables and the pad are words of that length. The
integers of the linear algebra and the numbers whose values are exponential (the products of
the moduli of Section~\ref{sec04:construction}, for instance) are passed by their binary
digits. Every class has an instance in which \texttt{PolyTime} is \texttt{PolyT}, for an
encoding of formulas and sequents as lists of tokens
\lean{Bridge.certFOModel, Bridge.modPrims, Bridge.crtData, Bridge.intDiv, Bridge.boundedFold}.
The final theorem uses these instances and takes no class as a hypothesis.

\emph{Generators.} A \emph{generator} is a function of a parsed input and a pad. The parsed input
is a pair $(n,R)$ of a number of variables and a list $R$ of clauses whose variables are
numbers; the pad is a list of units, of length $P$; the value is a list of sequents whose
variables are numbers. A CNF $F$ on $n$ variables gives the parsed input $(n,F^{\natural})$,
where $F^{\natural}$ replaces each variable by its index, and a list of sequents is
\emph{erased} in the same way. Two statements are proved about a generator $G$: a
\emph{specification}, which says that for unsatisfiable $F$ and every pad longer than a
threshold the value $G((n,F^{\natural}),\pad)$ is the erasure of the lines of a refutation of
$F$ of depth at most $D$; and a \emph{certificate} $\mathtt{PolyTime}(G)$. Since the pad is in
unary, the certificate gives a time polynomial in the length of the input plus $P$. Every
quantity that may be exponential (the assignments of a truth table, the permutations of a
Leibniz expansion, the records of an orbit) is computed only as far as the pad allows, for
instance as $\min(P,2^{q})$ items, so the certificate holds on every input; the specification
says that above the threshold none of these caps is effective.

\emph{The verifier.} For numbers $D$, $n$, a list $R$ of clauses and a list $\pi$ of sequents,
$\accept(D,n,R,\pi)$ holds if $\pi$ is a derivation from the clause sequents of $R$, its last
line is the empty sequent, every formula of $\pi$ has depth at most $D$ and every variable of
$\pi$ is below $n$ \lean{Verifier.accept}. A line $S$ after the lines $\pi'$ is accepted if it
is a clause sequent, an initial sequent, the conclusion of the structural rule from a line of
$\pi'$, the conclusion of a cut whose left premise is a line of $\pi'$ (the right premise is
determined by $S$ and the cut formula), or the conclusion of one of the instances of the
logical rules whose principal formula is the first formula of the antecedent or of the
succedent of $S$ and whose premises are lines of $\pi'$. For a CNF $F$ on $n$ variables,
$\accept(D,n,F^{\natural},\pi)$ holds if and only if $\pi$ is the erasure of the lines of a
$\PTK$ refutation of $F$ of depth at most $D$ \lean{Verifier.accept_iff}, and $\accept$ is
polynomial-time \lean{Verifier.accept_polyTime}.

\emph{The search.} Let \textsf{ok} and $A$ be functions of a word $x$ and a pad that satisfy
\texttt{PolyT}, and write $\padw e$ for the pad of length $2^{e}$. There are one machine
$\mathfrak N$ with finite alphabets and a constant $q$ such that for every $x$: if
$\textsf{ok}(x,\padw e)$ holds for some $e$, then $\mathfrak N$, started on $x$, tries the pads
$\padw0,\padw1,\padw2,\dots$ in turn, stops at the least $e_1$ with $\textsf{ok}(x,\padw{e_1})$,
and outputs $A(x,\padw{e_1})$ within $q\,(\lvert x\rvert+2^{e_1}+1)^{q}$ steps
\lean{Groundwork.exists_tm_padded_search}. The steps of the failed attempts are counted: there
are $e_1+1$ attempts, each polynomial in $\lvert x\rvert+2^{e_1}$, and $e_1+1\le2^{e_1}$. For
Theorem~\ref{thm:uniform}, $\textsf{ok}$ parses $x$ into $(n,R)$ and tests
$\accept(\Dabs,n,R,G((n,R),\pad))$ for the top-level generator $G$ below, and $A$ writes the
output word of $G((n,R),\pad)$ \lean{Uniform.uniformMainTheorem_of_verified}. The search ends
at the first accepted pad.

\emph{Why a search.} A machine could instead compute an integer exponent $e$ from the
parameters of the input and run the constructions for a pad of length $2^{e}$. Such a machine
needs the constants of the bounds as numbers it can compute: the constant $c_k$
of the width form as a function of $k$, and the constants of Theorem~\ref{thm:network}. In the
library these constants are given by existence statements, some of them chosen by tactics in
the proofs, not as values of a function of $k$. The search removes this need: the constants
occur only in the proof of the time bound. That proof shows that for every unsatisfiable $F$
some pad of length at most the first bound of Theorem~\ref{thm:uniform} is accepted, and that
for every $k\ge\width(F)$ some pad of length at most the second bound is accepted. The least
accepted pad is no longer than either, so one run satisfies all the bounds. The machine
computes no real number and no logarithm; the integers $\ell_n$ and $\alpha$ of
Section~\ref{sec:transfer} are computed as least integers with a property of natural numbers
\lean{ell_eq_ellN, denseAlpha_eq_alphaN}.

\emph{The three candidates.} The top-level generator $G$ returns, among three candidates, the
first that the verifier accepts (with the bound $\Dabs$) \lean{Uniform.topGen}:
\begin{enumerate}[label=\textup{(\roman*)}]
\item the list consisting of the empty sequent, which is accepted exactly when $F$ contains
 the empty clause (this covers $n=0$: an unsatisfiable CNF on no variable contains the empty
 clause);
\item the \emph{size construction} of Theorem~\ref{sec12:size}: clause splitting, occurrence
 copies, the bounded-occurrence case (Subsection~\ref{sec12b:sub-proof});
\item the \emph{width construction} of Lemma~\ref{lem:uniformtransfer} at
 $k_0:=\max(\width(F),2)$.
\end{enumerate}
The size candidate is accepted at every pad longer than a threshold
$2^{c\,\lits(F)/\loglog(\lits(F)+4)}(\size F+2)^{c}$, and the width candidate at every pad longer
than $2^{c\,g_{k_0}(n)}(\size F+2)^{c}$ for a constant $c$ that depends on $k_0$
\lean{Uniform.topGen_complete}. A pad of length $2^{e}$ between such a threshold and twice it
lies below the bound with the constant $c+1$ \lean{Uniform.pad_le_sizeBound,
Uniform.pad_le_widthBound}. Let $k\ge\width(F)$. If $k\ge2$, then $k\ge k_0$ and
$g_{k_0}(n)\le g_k(n)$ by Lemma~\ref{sec12:g-mono}; if $k\le1$, then $k_0=2$ and $g_k=g_2$.
So the bound for $k_0$ implies the bound for every $k\ge\width(F)$, with $C_k$ the largest of
the constants for $\max(j,2)$, $j\le k+2$ \lean{Uniform.widthBound_hull}.

\emph{Layers.} Table~\ref{sec12b:table-layers} lists the parts of the formal proof. The
specification and the certificate of the generator of the bounded-occurrence case
(Proposition~\ref{sec12b:prop-bo}) give, through the reductions, the search and the verifier,
the frozen statement \lean{Uniform.uniformMainTheorem_of_boGen}; the bounds on the size of the
output are then added as in Remark~\ref{sec12b:rem-scope}\,(d).

\begin{table}[t]
\centering\small
\renewcommand{\arraystretch}{1.2}
\begin{tabular}{@{}>{\raggedright\arraybackslash}p{0.27\textwidth}%
>{\raggedright\arraybackslash}p{0.48\textwidth}>{\raggedright\arraybackslash}p{0.17\textwidth}@{}}
\toprule
Directory & Content & Paper\\
\midrule
\texttt{ToTuring}, \texttt{Uniform/Pilot} & machines, \texttt{PolyT}, the abstract model and its
 instances, derived rules as generators & Sections~\ref{sec:ptk}, \ref{sec:tools}\\
\texttt{Uniform/Arith} & templates and laws of the arithmetic package as generators &
 Section~\ref{sec:arith}\\
\texttt{Uniform/CertFO}, \texttt{Uniform/Compile} & certified derivations as lists of steps,
 their compilation & Section~\ref{sec:cert}\\
\texttt{Uniform/Cert} & the certificates of Table~\ref{sec11:table} as generators &
 Sections~\ref{sec:kernel} to~\ref{sec:network}\\
\texttt{Uniform/Side}, \texttt{ToCslib} & the objects of a network: atlas, prefix bases,
 tables, enumerations & Sections~\ref{sec:kernel} to~\ref{sec:network}\\
\texttt{Uniform/Reduce}, \texttt{Uniform/Top} & the gate, the reductions, the verifier, the
 search, the theorems & Sections~\ref{sec:network}, \ref{sec:transfer}\\
\bottomrule
\end{tabular}
\caption{The parts of the formal proof of Theorem~\ref{thm:uniform}.}\label{sec12b:table-layers}
\end{table}

\subsection{Derivations as values of functions}\label{sec12b:sub-derivations}

The library states derivability as an existence statement, and its proofs build derivations
inside proofs. For every statement of the library that produces a derivation, the uniform
layer has a \emph{twin}: a named generator, a \emph{realized statement} which says that the
value of the generator is a derivation of the conclusion from the hypotheses within the depth
and size bounds of the library statement \lean{PTK.RealizesAll}, and a certificate. The proof
of a realized statement is in most cases the proof of the library statement with the
derivation named.

\emph{Derived rules.} The derivations of Section~\ref{sec:tools} are obtained from given
derivations by concatenation, by appending lines, by a substitution applied to all lines and
by adding side formulas to all lines. Where a proof is by recursion on a formula or a list,
the generator is written as one pass over the list of subformulas or entries, so that its
certificate follows from the closure of the model under the operations on lists; a generator
that only appends lines needs no bound on intermediate sizes. Two recursions of the library
are not of this form: the evaluation of Lemma~\ref{sec03:eval} and the congruence under a
substitution of Lemma~\ref{sec03:congr} use the derivation of an argument inside the step of
its node. Their generators are \emph{node-local}: every node writes its own lines after those
of its arguments, and the derivation of an argument is replaced by its conclusion, which
repeats an earlier line \lean{PTK.evalGenFlat}. For the congruence this triples the size
bound. The small-tautology lemma (Lemma~\ref{lem:smalltaut}) evaluates the sequent under each
of the $2^{q}$ assignments of its $q$ listed variables and combines the $2^{q}$ evaluation
derivations by case splits (Lemma~\ref{sec03:casesplit}), in time polynomial in $2^{q}$ times
the size of the sequent.

\emph{The arithmetic package.} Every derivation-producing statement of the package of
Theorem~\ref{thm:arithpackage}, templates and laws, has a generator and a certificate. The
hardwired data of the iterated product (the primes, their primitive roots and the tables of
Section~\ref{sec04:construction}) are found by searches below explicit bounds
\lean{ArithImpl.CRT.crtPrimes, ArithImpl.CRT.primRoot}. The product of the primes, its
multiples and the values of the reconstruction are exponential in the width and are passed by
their binary digits. All moduli of Section~\ref{sec:arith} are positive, and the formal
primitives say so. In Lean $2^{k}\bmod0=2^{k}$, so the statement ``$(q,k)\mapsto2^{k}\bmod q$
is polynomial-time with $q$ and $k$ in unary'' is false at $q=0$, and so is the same statement
for $g^{k}\bmod q$; they are stated for the modulus $q+1$ \lean{PolyTimeModPrims}, and the
lemmas for a general modulus $q$ assume $1\le q$.

\emph{Erased laws.} A law of the package is a statement about the variables of a type that
depends on the widths and the lengths of its interfaces (Definition~\ref{sec04:laws}), and a
generator with values in derivations over such a type has no certificate in the model. The
compilation uses a law only through a substitution of interfaces for its variables
(Lemma~\ref{sec04:instance}), so each law is used in an \emph{erased} form over the variables
$\N$ \lean{Law.erase}: the formal input bits are numbered, and the substitution back
\lean{ArithImpl.decodeN} sends every number that codes no input bit to a \emph{default
formula} $z$. The default is an argument, with size and depth bounded like those of the
interfaces. A fixed default would not do: with $\bot$, of depth~$1$, the depth bound $d+e$ of
a substituted derivation fails when the interfaces have depth $e=0$.

\emph{Certified derivations as lists of steps.} A certified derivation
(Definition~\ref{sec05:derives}) is a tree whose table terms are functions. For a machine it
is a list of \emph{steps} \lean{CertFO.FStep}: a hypothesis $J$; an axiom, given as data (one
of $24$ kinds); a structural step from an earlier conclusion $J_0$ to $J$; a cut on an atom
$P$ with conclusion $J$, whose premises are earlier conclusions determined by $P$ and $J$.
Every step carries its conclusion; the chain rule and the monotonicity rule leave no step, and
a table term is the list of its $2^{q}$ values. A list is \emph{accepted} if every step is
admissible for the hypotheses and the earlier conclusions and every table is full
\lean{CertFO.FCert.check}; for a truth-table axiom, admissibility includes the evaluation of
the judgement under all $2^{q}$ assignments. The cost of a step includes the weights of the
earlier conclusions that it uses, so a conclusion used $k$ times is charged $k$ times; the
list obtained from a tree in post-order is accepted, has at most its depth and at most twice
its cost \lean{CertFO.FCert.check_ofProof}. The cost bounds of Sections~\ref{sec:cert}
to~\ref{sec:network} therefore hold for the lists with a factor $2$.

\emph{Compilation.} The compilation is one pass over the list \lean{Cert.compileGen}: a
hypothesis, a structural step and a cut write one line, the encoding $\enc J$ of the
conclusion (Definition~\ref{sec05:enc}), and an axiom writes the derivation of the generator
of its group (truth tables, equality, congruence, order, ring identities, recurrences)
\lean{Cert.axGen}; the length $P$ of the pad caps the case split of a truth-table axiom. For
an accepted list of operation depth at most $c$ and cost at most $P$, the result is a
derivation of all the encoded conclusions from the encoded hypotheses, of depth at most
$(c+2)(d_0+2)+8$ and size at most $K\,s^{K}$ for the cost $s$ \lean{Cert.compileGen_realizesAll};
the proof is an induction over the steps. With the certificate this gives the effective form
of Theorem~\ref{lem:arith}: for every $c$ there are one machine and constants $q$, $K$ such
that on every list $t$ and pad the machine outputs the compiled list within
$q\,(\lvert(t,\pad)\rvert+1)^{q}$ steps, and on an accepted list within the bounds the output
is a derivation as above \lean{Cert.compile_machine}.

\subsection{The objects of a network}\label{sec12b:sub-objects}

The certificates of Table~\ref{sec11:table} become generators whose data are lists: the
semantic objects of the library (block products, atlases, networks, tuples) are functions, and
the generators read them through first-order \emph{views}, lists of numbers with equations
that identify them with the library's objects. The certificates are proved for every object
with the stated properties (every atlas bounded with the constant $c$, every family of prefix
bases, every choice of adapted permutations, every good direction), so they apply to the
objects that are computed. Table~\ref{sec12b:table} lists where the library obtains an object
by a principle that gives no algorithm, and what the construction computes instead.

\emph{The rounding walk and the colourings.} The induction of Lemma~\ref{sec07:lem-two} is a
loop on a point $x$ and a set $S$ of retained rows. A round either drops a retained row of
small weight on the fractional coordinates, found by computing the weights, or moves $x$
along a nonzero vector $v$ of the kernel of the retained rows restricted to the fractional
coordinates, until a coordinate reaches $0$ or $1$; there are at most $\lvert R\rvert+\lvert
C\rvert$ rounds. The library takes $v$ from a dimension count \lean{Atlas.exists_kernel_vector}.
The construction computes it by fraction-free (Bareiss) elimination over $\mathbb Z$, ported
from \cite{cslibfrontier}: from the first column without pivot, the vector with the pivot
determinant at that column and minus the final entries of the table at the pivot columns is a
nonzero integer kernel vector, with entries at most $(r+1)!\,(B+1)^{r+1}$ for $r$ rows with
entries at most $B$ \lean{Uniform.Side.kerVecZ_spec}. The points are written with a common
denominator, $x_j=X_j/\delta$. The move to the first wall is $\delta'=\delta\,\lvert
v_{j_0}\rvert$, $X'_j=X_j\lvert v_{j_0}\rvert+Nv_j$ for an integer $N$, and the denominators
stay of polynomial bit length \lean{Uniform.Side.roundMove_spec, Uniform.Side.roundWalk_spec}.
The colourings of Corollary~\ref{sec07:cor-colours} run $Q$ rounds, each over the $2^{Q}$ classes
of the previous rounds \lean{Uniform.Side.coloring_spec}; in the network $Q=\kappa d$ and
$2^{Q}=K$, which the gate bounds by the pad. The labelling of Theorem~\ref{sec07:thm-discrepancy}
follows \lean{Uniform.Side.labelling_atlas_spec}. The copy of a wire is its rank among the
earlier wires with the same pair of words, in the order of the input
\lean{Uniform.Side.rankSlot_spec}, the number of copies of a signature is the largest load of a
pair of words with that signature \lean{Uniform.Side.copiesOf}, and the atlas of
Lemma~\ref{sec07:lem-completion} is assembled from these \lean{Uniform.Side.minimalAtlas_spec}.

\emph{Prefix bases.} The library takes the prefix bases of Lemma~\ref{lem:basis}\,(i) from an
existence theorem of linear algebra and a choice \lean{BlockProduct.exists_prefixBasis}. The
construction extends them block by block \lean{Uniform.Side.prefixBasisOf}: at level $0$ the
basis is the vector $\one$; at level $j+1$ the candidates are the $r_j\,2^{\lvert
X_{j+1}\rvert}$ reachable vectors obtained from the prefixes of level $j$ by the assignments of
the block $X_{j+1}$, and a maximal independent subfamily and independent rows are selected by
one run of the elimination \lean{Uniform.Side.basisSel}. Determinants are the pivot determinant
times the signs of the pivot rows and columns \lean{Uniform.Side.detZ}, and adjugates are
computed entry by entry. Lines~4 to~6 of Table~\ref{sec11:table} are proved for arbitrary
prefix bases, and the bounds of Lemma~\ref{lem:basis}\,(v) hold for every prefix basis.

\emph{Tagged coefficients.} The library defines the tagged coefficients of
Definition~\ref{sec06:def-tagged} as coefficients in a ring of polynomials
\lean{Kernel.tagCoeff}. By Lemma~\ref{sec06:lem-reads}\,(i) every entry of the tagged matrix
of an orbit is a monomial in the tags times a polynomial in $t$ with explicit integer
coefficients. A term of the Leibniz expansion is therefore a sign, a monomial in the tags and
a product of these polynomials, and the coefficient of $t^{k}z^{\alpha}$ is the sum, over the
permutations whose monomial is $z^{\alpha}$, of the coefficient of $t^{k}$ of the product,
computed on lists of integers truncated at degree $k$ \lean{Uniform.Side.tagCoeffC_eq}. The
permutations are produced one after the other by a counter in the mixed radix
$(q,q-1,\dots,1)$ \lean{Uniform.Side.PermList.codeList}, and the table of an orbit is computed
in one pass over them \lean{Uniform.Side.detTableL}. The block factors of
Definition~\ref{sec06:def-split} are determinants with $q/2$ rows and are computed in the same
way.

\emph{Records, directions and tuple tables.} The records of Definition~\ref{sec08:def-records}
are listed from the lists of balanced sets, pins and allocations
\lean{Uniform.Side.tupleRecordsEnumL}. The adapted permutation of a balanced set sends the
$k$-th position in the order of the blocks to the $k$-th position in the order of the
destinations \lean{Uniform.Side.adaptedPerm}; Proposition~\ref{sec06:prop-rowsplit} holds for
every adapted family, where the library takes one by choice
\lean{Kernel.exists_isAdaptedFamily}. The direction of a tuple is the first direction with
the least read budget; by Lemma~\ref{lem:tuple} it is good \lean{Uniform.Side.dirOf_spec}, and
since the budget of a tuple is the sum of the budgets of its halves, the halves satisfy the
bound in the same direction. An entry of a table of a tuple representation is computed by its
defining sum (Proposition~\ref{sec10:tuplerep}\,(iii)), a sum over the summed assignments of a
product of entries of the terminal tables \lean{Uniform.Side.Network.tupleRepC_eq}. The descent
block of an endpoint bit is the residue modulo $r$ of its number, where $x_e$ has the number
$e$ and $y_e$ the number $M+e$ \lean{Uniform.Side.blkOf, Uniform.Side.bitNum}. The
enumerations of the index sets are those of Section~\ref{sec11:sub-expr} (paragraph
``Enumerations''), the same lists in every certificate.

\emph{Where the exhaustive computations fit.} Two computations above are exhaustive: the
Leibniz expansion of an orbit, with $(2^{D})!$ terms, and the defining sum of a tuple table,
with $2^{n_g}$ terms. Neither is within the cost bound of the certificates that print the
tables (lines~7 to~10 of Table~\ref{sec11:table}): the base $2^{2^{d+1}}$ of line~7 is already
smaller than $16!$ at $D=d=4$. Both are within the bound $2^{O(b)}$ of
Theorem~\ref{thm:network}, where $b$ is the size of a descent block: $(8d+1)2^{d}\le b$
\lean{Uniform.Side.orbitWork_le_block}, the work of the Leibniz expansion of an orbit of
dimension $D\le d$ is at most $2^{b}$ \lean{Uniform.Side.orbitBound_le_two_pow_block}, and the
exponent of the defining sums is at most $2(c+1)b$ \lean{Uniform.Side.tupleWork_exp_le}. The
construction therefore computes these tables once, at the level of the network, and passes
them to the generators of the certificates as data. The records of a single orbit are
enumerated by the generator of the terminal identity; their number is at most $2^{b}$ by
Lemma~\ref{sec08:lem-records}\,(iv) and the remark after Theorem~\ref{thm:network}. The bound
on the records of a tuple does not give this, because another orbit of the tuple may have no
record.

\begin{table}[t]
\centering\small
\renewcommand{\arraystretch}{1.2}
\begin{tabular}{@{}>{\raggedright\arraybackslash}p{0.2\textwidth}%
>{\raggedright\arraybackslash}p{0.36\textwidth}>{\raggedright\arraybackslash}p{0.37\textwidth}@{}}
\toprule
Object & In the existence proofs & In the uniform construction\\
\midrule
the refutation of Theorem~\ref{thm:main} & one of minimal size
 \leanname{PTK.exists_min_refutation} & the first accepted of three candidates at the least
 accepted pad \leanname{Uniform.topGen}\\
labelling of the atlas & kernel vector from a dimension count
 \leanname{Atlas.exists_kernel_vector} & rounding walk with integer kernel vectors by
 fraction-free elimination \leanname{Uniform.Side.roundWalk}\\
copies of the wires & enumeration of a finite type \leanname{Atlas.exists_slots} & rank in
 the list of the wires \leanname{Uniform.Side.rankSlot}\\
prefix bases & existence theorem and choice \leanname{BlockProduct.exists_prefixBasis} &
 extension block by block with elimination \leanname{Uniform.Side.prefixBasisOf}\\
tagged coefficients & coefficients in a ring of polynomials \leanname{Kernel.tagCoeff} &
 Leibniz expansion \leanname{Uniform.Side.tagCoeffC}\\
tuple tables & sums over finite sets \leanname{Network.tupleRep} & defining sums over lists
 \leanname{Uniform.Side.Network.tupleRepC}\\
adapted permutations & choice \leanname{Kernel.exists_isAdaptedFamily} & order-preserving
 bijection \leanname{Uniform.Side.adaptedPerm}\\
direction of a tuple & choice of a good direction & first direction with least read budget
 \leanname{Uniform.Side.dirOf}\\
orders of sums and products & enumerations as data \leanname{Certified.enum} & fixed lists
 (Section~\ref{sec11:sub-expr})\\
clauses of a node of $\mathcal T(F,\alpha)$ & a list of a finite set
 \leanname{Sparsification.nodeCNF} & lists in the order of production
 \leanname{Uniform.RawTree.treeGenL}\\
$\ell_n$, $\mu$, $\alpha$ & ceilings of real logarithms and roots
 \leanname{Sparsification.denseAlpha} & least integers with a property of natural numbers
 \leanname{alphaN}\\
\bottomrule
\end{tabular}
\caption{Objects that the existence proofs do not construct, and what the uniform construction
computes. In each case the statements that use the object are proved for every object with
the stated property. The constants of the theorems are not computed (Subsection
\ref{sec12b:sub-arch}).}\label{sec12b:table}
\end{table}

\subsection{The gate and the bounded-occurrence case}\label{sec12b:sub-gate}

The certificates of the network are proved under hypotheses on their data: a degree bound,
an atlas bounded with the constant $c$, caps on the numbers of records and on the sizes of
representations, and pads that bound the exhaustive computations. The generator of the
bounded-occurrence case is a function of every input and every pad. It first submits the
input to a numeric test, the \emph{gate}.

Let $x=((m,R),\pad)$ with $P=\lvert\pad\rvert$, let $H$ be the CNF on $m$ variables read from
$R$, and let $M=\lits(H)$, $W=\width(H)$, $\Delta=5W$ and $c=4\Delta$; let $\kappa$, $d$, $b$ be
the parameters~\eqref{sec11:eq-params} of $M$. The input passes the gate
\lean{Uniform.Gate.gateOk} if
\begin{enumerate}[label=\textup{(G\arabic*)}]
\item every variable $i<m$ occurs in at most five clauses of $H$;
\item $2^{5W}\le P$;
\item if $M\ge M_0$: $2^{5(c+1)b}\le P$ and $2^{\kappa d}\le P$;
\item if $M<M_0$: $2^{2M}\le P$.
\end{enumerate}
The powers are computed with a cap, as $\min(P+1,2^{k})\le P$; no tuple and no record is
enumerated. The gated input is $x$ if $x$ passes and the empty CNF on no variable with a pad
of length $1$ otherwise; the latter passes the gate \lean{Uniform.Gate.gate,
Uniform.Gate.gateOk_gate}. The generator does not know a bound $w$ on the width: it computes
$\Delta$ and $c$ from the actual width $W$ of its input.

\emph{The gate implies the hypotheses.} If $x$ passes, $H$ has maximum degree at most $\Delta$
and the computed atlas is bounded with the constant $c$. For $M\ge M_0$ the charge $S$ of the
computed atlas satisfies $S\le2^{9(c+1)M/r}\le2^{5(c+1)b}\le P$
\lean{Atlas.Atlas.liftCharge_le, Uniform.Gate.liftCharge_le_blockPad}, so every cap of lines~8
to~10 of Table~\ref{sec11:table} holds with $S:=P$, and so does the cap on the records of one
orbit, since $2^{2(c+1)b}\le P$. One pad thus bounds all record counts and representation
sizes; no list of tuples is needed to test them.

\emph{The threshold implies the gate.} Let $H$ be a CNF on $m$ variables of width at most $w$
in which every variable occurs in at most five clauses, and put
\[
 c_1(w):=2550\,w\,(20w+1)+5w+6 .
\]
If $c\ge c_1(w)$ and $2^{c\,\spe(m)}(\size H+2)^{c}\le2^{e}$, then $((m,H^{\natural}),\padw e)$
passes the gate.
\leans{\mbox{\lean{Uniform.Gate.gateOk_of_threshold_le, Uniform.Gate.gateConst}}}
Indeed
$\spe(M)\le5w\,\spe(m)$ \lean{Uniform.Threshold.sparseExponent_numLits_le} and $b\le102\,\spe(M)$
for every $M$ \lean{Uniform.Threshold.netBlock_le_sparseExponent}, so the exponent of (G3) is
at most $5(20w+1)\cdot102\cdot5w\,\spe(m)=2550\,w(20w+1)\,\spe(m)$; for $M<M_0$,
$2M\le30\,\spe(M)\le150\,w\,\spe(m)$; and $2^{5W}\le(\size H+2)^{5w}$.

\emph{The generator.} On $x=((m,R),\pad)$ the certificate of the gated input is computed
\lean{Uniform.Final.certN}: the network of the CNF, with its wires numbered; for $M<M_0$ one
truth-table axiom on the $2M$ endpoint bits; for $M\ge M_0$ the certificates of
lines~10, 8, 9 and~11 assembled as in Proposition~\ref{sec11:liftcert}, at the computed atlas
and descent blocks; then lines~12 and~13, renamed to the variables of the CNF. The terminal
identity and the descent are generated on the numbered endpoint bits, where their
certificates are, and renamed back by a left inverse of the numbering; the lists in between
are cut at the operation depth $\cstar$, which changes nothing on a list that realizes its
judgement, because the certificates of the renamings take a depth bound
\lean{Certified.L.networkLift.gen}. The lifting step reindexes the block products along the
layout of the direction of each tuple \lean{Uniform.Side.physLView}; this is where the fact
that the layouts differ from tuple to tuple becomes visible to the machine. The generator
\lean{Uniform.Final.boGenT} returns the one-line candidate if $m=0$, and otherwise the
compilation of this list with the operation depth $\cstar$ and the pad, cut after its first
empty sequent, with every variable $v\ge m$ replaced by $x_{m-1}$. In the certificate of
polynomial time both branches $M<M_0$ and $M\ge M_0$ have to be polynomial-time functions on
all inputs; the branch that is not taken is evaluated at a fixed large input that passes the
gate \lean{Uniform.Gate.xBig}.

\begin{proposition}[The bounded-occurrence case, uniformly]\label{sec12b:prop-bo}
The generator $\gen{boGen}$ of the bounded-occurrence case has the following two properties.
\begin{enumerate}[label=\textup{(\roman*)}]
\item It is polynomial-time.
\item For every $w$ there is a constant $c$ such that for every unsatisfiable CNF $H$ on $m$
 declared variables, of width at most $w$, in which every variable occurs in at most five
 clauses, and for every $e$ with $2^{c\,\spe(m)}(\size H+2)^{c}\le2^{e}$, the value
 $\gen{boGen}((m,H^{\natural}),\padw e)$ is the erasure of the lines of a $\PTK$ refutation of
 $H$ of depth at most $\Dsp=4544$.
\end{enumerate}
\leans{\mbox{\lean{Uniform.Final.boGenT_polyTime, Uniform.Final.boGenT_spec, Uniform.BOGenSpec}}}
\end{proposition}

\begin{proof}[Sketch]
(i) The certificate of the list of steps at the gated input follows from the hypotheses that
the gate guarantees, and the compilation is polynomial-time in the list and the pad
(Subsection~\ref{sec12b:sub-derivations}). (ii) Take for $c$ the larger of $c_1(w)$ and a
constant for which the threshold bounds twice the cost bound $s$ of the certificate of $H$
(Theorem~\ref{thm:network} with lines~12 and~13) \lean{Uniform.Threshold.cost_le_of_threshold}.
Above the threshold the input passes the gate, the list of steps is the erased certificate of
$H$, and its cost is at most $2s\le P$. The compilation theorem with $c=\cstar$ gives a
refutation of depth $(\cstar+2)(d_0+2)+8=\Dsp$.
\end{proof}

\subsection{The reductions and the proof of Theorem~\ref{thm:uniform}}\label{sec12b:sub-proof}

The reductions of Section~\ref{sec:transfer} are generators on erased data.

\emph{Occurrence copies and clause splitting.} The occurrence copy of
Lemma~\ref{lem:copy} has an erased twin \lean{CNF.copy_erase}, and the refutation of
Lemma~\ref{lem:copy}\,(iv) is a substitution. In clause splitting
(Lemma~\ref{lem:split}) the variables of the split CNF are never encoded as a type: a split
variable is represented by the formula that the transfer substitutes for it, $x_i$ for an
original variable and the disjunction of a suffix for a suffix variable, so the two
substitutions of the library proof become one pass. The generator writes the derivations of
the split clauses and then the lines of the given refutation under this substitution
\lean{PTK.ofSplitN}.

\emph{The size construction.} On $((n,R),\pad)$ the size construction applies
$\gen{boGen}$ to the copy of the split of $R$, transforms the result back through the copy and
the splitting, and replaces every variable $v\ge n$ by $x_{n-1}$ \lean{Uniform.sizeGen}. The
copy of the split of $F$ has at most $3\lits(F)$ variables and size at most $56\,\size F$, so
the threshold of Proposition~\ref{sec12b:prop-bo} for it, with the constant of width $3$, is
below the threshold of $F$ with seven times that constant \lean{Uniform.sizeThreshold_le}. Above
it the size construction is the erasure of a refutation of $F$ of depth at most
$\max(\Dsp+2,3)=\Dabs$ \lean{Uniform.sizeGen_spec}.

\emph{The width construction.} The branching tree of the library lives on finite sets of
clauses, and the CNF of a node lists its clauses in the order of a choice. The construction
uses list twins: a clause is the list of its literals in a fixed order, a node is a list of
such clauses without repetition, and every operation of the tree (the families
$\mathcal G^{(j)}_H$, the first flower, the children, the minimal clauses) has a twin with an
equation to the library up to the order of the list \lean{Uniform.RawTree.treeGenL}. The first
flower is the library's: the heart is the least candidate in the colexicographic order. A
walk with as many steps as the pad is long traverses the tree, each step recomputing its
node from the root \lean{Uniform.RawTree.walkL}; when the pad is at least the number of events
of the traversal (at most four per leaf), the walk gives the recursive generator. A leaf is
refuted by $\gen{boGen}$ on its copy, transformed back and converted by
Lemma~\ref{sec03:convert}\,(ii), and the root as in Lemma~\ref{lem:tree}. The parameter is
$\alpha=\alpha(p_{k_0},\ell_n)$, computed as the least $a\ge2$ with $a^{p_{k_0}+1}\ge\ell_n\mu$
\lean{alphaN}. For $2^{k_0}$ above the length of the pad the generator returns the empty list,
since the candidate hearts of a node are subsets of its clauses \lean{Uniform.widthGen}. Above
a threshold $2^{c\,g_{k_0}(n)}(\size F+2)^{c}$ the width construction is the erasure of a
refutation of $F$ of depth at most $\Dabs$ \lean{Uniform.widthGen_spec}.

\begin{proof}[Proof of Theorem~\ref{thm:uniform}]
By Proposition~\ref{sec12b:prop-bo}, the size and the width constructions with
$\gen{boGen}$, and hence the top-level generator $G$, are polynomial-time, and there are
constants $C_0'$ and $C'(k)$ such that for every unsatisfiable $F$ on $n$ variables some pad
$\padw e$ with $2^{e}\le2^{C_0'\spe(\lits(F))}(\size F+2)^{C_0'}$, and for every
$k\ge\width(F)$ some pad $\padw{e'}$ with $2^{e'}\le2^{C'(k)g_k(n)}(\size F+2)^{C'(k)}$, make
$G$ write the erasure of a refutation of depth at most $\Dabs$
(Subsection~\ref{sec12b:sub-arch}) \lean{Uniform.topGen_complete}. The verifier accepts these
pads (\lean{Verifier.accept_iff}). The search machine, with the test of the verifier and the
printing of the output word, stops at the least accepted pad $e_1$, which is at most $e$ and
at most $e'$, and its output is the word of a list that the verifier accepts, that is, of a
refutation of $F$ of depth at most $\Dabs$. Its time is at most
$q\,(\lvert\word F\rvert+2^{e_1}+1)^{q}$ with $\lvert\word F\rvert\le4(\size F+2)^{2}$, which
is at most both bounds of the theorem with the constants $q(C_0'+6)$ and $q(C'(k)+6)$
\lean{Uniform.uniformMainTheorem_of_search}. This is the statement for $t$
\lean{Uniform.uniformMainTheorem}; the bounds for $\size\pi$ follow by
Remark~\ref{sec12b:rem-scope}\,(d).
\end{proof}

%% file: sec13-formal.tex
\section{The formalization}\label{sec:formal}

We formalize the main refutation theorems in Lean~4 \cite{lean4} with
Mathlib \cite{mathlib}. The development covers the existence proofs of
Sections~\ref{sec:ptk}--\ref{sec:transfer} and the uniform theorem of
Section~\ref{sec:uniform}, including Theorems~\ref{thm:A} and~\ref{thm:B}.

\subsection{The library}

The project pins Lean and Mathlib to \texttt{v4.35.0}. The
\href{https://github.com/shosonoda/lean-cs/tree/40e8c4becdf3f33f369b4ac155746a8272be2759/tc0-subexp}{public
source at commit \texttt{40e8c4b}} contains $518$ Lean files with about
$295{,}600$ lines, including about $11{,}800$ theorems and lemmas and $4{,}200$
definitions. The \emph{existence part} ($185$ files, about $117{,}600$
lines) proves the theorems of Sections~\ref{sec:ptk} to~\ref{sec:transfer}.
The \emph{uniform part} ($332$ files, about $177{,}800$ lines) proves the
theorems of Section~\ref{sec:uniform}. One root module imports both parts.
Table~\ref{sec13:sizes} shows how the files are distributed
over the parts of the proof. Apart from Mathlib the library depends only on a tool for the
annotations described below \cite{leanarchitect}, which contributes no mathematics. A few
general lemmas that are not in Mathlib, on the degree of a determinant of polynomial matrices
and on fraction-free elimination, are proved in a separate directory.

\begin{table}[ht]
\centering
\small
\renewcommand{\arraystretch}{1.1}
\begin{tabular}{@{}llrr@{}}
\toprule
part (sections) & directories & files & lines\\
\midrule
\multicolumn{4}{@{}l}{\emph{existence part}}\\
definitions for the statements (\ref{sec:ptk}, \ref{sec:arith}, \ref{sec:transfer}) &
 \texttt{Defs} & 10 & 3,400\\
derived rules of $\PTK$ (\ref{sec:tools}) & \texttt{Proof} & 10 & 6,400\\
arithmetic package (\ref{sec:arith}); final theorems (\ref{sec:intro}, \ref{sec:transfer}) &
 \texttt{Arith}, \texttt{ArithImpl} & 58 & 50,000\\
certified calculus and compilation (\ref{sec:cert}) & \texttt{Cert} & 19 & 17,000\\
determinant, global decomposition, counting (\ref{sec:kernel}, \ref{sec:global}) &
 \texttt{Kernel} & 18 & 7,100\\
atlases (\ref{sec:atlas}) & \texttt{Atlas} & 5 & 2,400\\
block-product representations (\ref{sec:blockproduct}) & \texttt{BlockProduct} & 5 & 2,100\\
square lifting, tuple functions (\ref{sec:lift}) & \texttt{Lift}, \texttt{Tuple} & 14 & 4,600\\
certificates, networks (\ref{sec:network}) & \texttt{Certified} & 23 & 14,400\\
sparsification and reductions (\ref{sec:transfer}) &
 \texttt{Sparsification}, \texttt{Main} & 19 & 9,200\\
general lemmas & \texttt{ToMathlib} & 4 & 900\\
\midrule
\multicolumn{4}{@{}l}{\emph{uniform part} (\ref{sec:uniform}); \texttt{U} stands for
\texttt{Uniform}}\\
statement of the uniform theorems; index modules & \texttt{U/Defs} & 4 & 600\\
polynomial time, verifier, derived rules as functions &
 \texttt{U/Pilot}, \texttt{U/Tactic} & 66 & 23,600\\
arithmetic package as functions & \texttt{U/Arith} & 49 & 44,800\\
compilation of certified derivations & \texttt{U/Compile} & 32 & 20,200\\
certificates as functions & \texttt{U/Cert}, \texttt{U/CertFO} & 79 & 49,100\\
side computations (atlas, bases, determinants, tables) &
 \texttt{U/Side}, \texttt{ToCslib} & 45 & 23,100\\
reductions, gate, search, final theorems & \texttt{U/Reduce}, \texttt{U/Top} & 21 & 10,000\\
from polynomial time to Turing machines & \texttt{ToTuring} & 36 & 6,300\\
\bottomrule
\end{tabular}
\caption{The parts of the library (line counts rounded to hundreds, comments and annotations
included; the root module, $180$ lines, is not listed). The three modules with the existence
theorems of the introduction and the corollaries of Section~\ref{sec12:sub-cor} are in the
directory \texttt{ArithImpl}, because they use the constructed arithmetic package; they have
about $1{,}000$ lines. The theorems of Section~\ref{sec:uniform} are in \texttt{Uniform/Top}.}
\label{sec13:sizes}
\end{table}

Two conventions of the development are relevant for the reader. First, the definitions that
are needed to \emph{state} the theorems are in modules of their own, which contain no proofs
beyond unfolding equations: CNFs, formulas, the calculus $\PTK$ with depth and size, the
functions $g_k(n)$ and $n/\loglog(n+4)$, and the constraint systems of
Corollary~\ref{cor:csp}, in the directory \texttt{Defs}; the words, the machines and the
bounds of the uniform theorems in the module \texttt{Uniform/Defs}. They are short, and they
are what Sections~\ref{sec:ptk} and~\ref{sec12b:sub-statement} transcribe. Second, every
declaration carries its statement in mathematical notation as an annotation, from which a
dependency graph of the whole proof is generated; the statements of this paper were written
starting from these annotations.

The existence part has two halves that meet in one definition. Relative to an arbitrary
arithmetic package in the sense of Definition~\ref{def:arithpackage}, the library proves the
theorem for networks and its consequences for CNFs; and it constructs one arithmetic package
(Theorem~\ref{thm:arithpackage}). The construction of the package accounts for two fifths of
the lines of the existence part. It is also the part with the simplest mathematics: its length
reflects the number of auxiliary laws and the fact that every derivation in $\PTK$ carries
explicit bounds on depth and size. It is the one part of the proof for which this paper gives
a description and not a proof (Section~\ref{sec04:derivations}).

The uniform part uses the semantic theorems of the existence part as they are. It defines
the derivations of the existence part, from the laws of the arithmetic package to the
certificates and the reductions, as values of functions on first-order data, proves that the
values have the properties that the existence proofs use, and proves for each function a
certificate of polynomial running time on an abstract model of computation; a bridge turns
such certificates into machines of Mathlib. Section~\ref{sec12b:sub-arch} describes this
architecture.

\paragraph{Material from other libraries.}\label{sec13:port}
Two directories contain code that we ported from other Lean libraries released under the
Apache License~2.0, adapted to our versions of Lean and Mathlib and extended; the header of
every ported file names its source file, the commit and the licence. The directory
\texttt{ToTuring}, the passage from functions with certificates of polynomial running time to
multi-stack Turing machines of Mathlib, is taken from the Lean library that accompanies
\cite{anthropic} (directory \texttt{eth}, commit \texttt{16a5ce4}): $29$ of the $36$ files of the
directory are ported, and the other $7$ (the parser of the input word, machines that write a word, and the
search over the pad) are new. The directory \texttt{ToCslib} contains fraction-free elimination
over the integers and tables of rows, ported from \cite{cslibfrontier} (commit
\texttt{572f0a2}; $3$ of the $4$ files of the directory). The ported files are general infrastructure for
machines, running times and linear algebra; no statement about algorithms for satisfiability
is taken from these libraries.

\subsection{What has to be trusted}\label{sec13:trust}

The library contains no unproved statement (no \leanname{sorry}), declares no axiom and does
not use compiled evaluation (\leanname{native_decide}) in a proof; we checked this on the
source text. Its theorems therefore depend on no axioms other than \leanname{propext},
\leanname{Classical.choice} and \leanname{Quot.sound}, the three axioms on which Mathlib is
built. As for every formal proof, a reader who wants to rely on Theorems~\ref{thm:A},
\ref{thm:B} and~\ref{thm:main} has to trust the kernel of Lean and has to read the statements,
including the definitions that occur in them.

\paragraph{The vocabulary of the uniform statements.}
The uniform theorems are stated in the module \texttt{Uniform/Defs} on top of the definitions
of the existence part and of Mathlib's model of computation. A reader of these statements has
to read the following.
\begin{itemize}[leftmargin=*]
\item \emph{Words.} Input and output are words of bits. They are written with ten tokens
(\leanname{Uniform.Tok}: two binary digits, an end mark for numbers, marks for a variable, a
negation, a threshold, two brackets, the arrow of a sequent and the end of a line), four bits
per token. Numbers are written in binary, lowest digit first, followed by the end mark.
\item \emph{The input} (\leanname{Uniform.encCNF}): the number $n$ of declared variables in
unary, then the clauses, each as the list of its literals (index and sign) followed by an end
of line. \emph{The output} (\leanname{Uniform.encProof}): the lines of the refutation, each
sequent as its antecedent, the arrow, its succedent and an end of line, every formula in prefix
form. No justification of the lines is written. Both encodings are injective
(\leanname{Uniform.encCNF_injective}, \leanname{Uniform.encProof_injective}), but this is not
needed to read the statements.
\item \emph{Machines.} A machine is a value of Mathlib's \texttt{Turing.FinTM2}: a
deterministic machine with finitely many stacks, finitely many labels and a finite set of
internal states. A step executes the statement attached to the current label, which may push,
read and pop a bounded number of symbols on the stacks, update the internal state and branch,
and ends with a jump to a label or with halting. The time is the number of steps. Input and
output are on two designated stacks whose alphabets are in bijection with the bits
(\texttt{Turing.TM2ComputableAux}). Mathlib demands finiteness only of the alphabet of the
input stack; the uniform statements demand it explicitly of every stack.
\item \emph{Running time} (\leanname{Uniform.OutputsWithin}, which is Mathlib's
\texttt{Turing.TM2OutputsInTime}): started with the input word on its input stack and all
other stacks empty, the machine halts after at most $t$ steps with the output word on its
output stack and all other stacks empty.
\item \emph{The bounds} (\leanname{Uniform.sizeBound}, \leanname{Uniform.widthBound}): the two
bounds of Theorem~\ref{thm:main}, with $\size F$ the encoding length of
Definition~\ref{sec02:cnf} and not the length of the input word; the word has between
$\size F+1$ and $(\size F+2)^2$ tokens.
\end{itemize}
The model is a multi-stack machine and not a machine with tapes and moving heads. A machine
with $s$ stacks is simulated by a Turing machine with $s$ tapes, one step by a number of tape
steps that depends on the machine only; the bounds of Theorems~\ref{thm:A} and~\ref{thm:B}
therefore keep their form for multi-tape Turing machines, with other constants. This
simulation is standard and is not part of the formal development.

\paragraph{What Comparator checked.}
The public \href{https://shosonoda.github.io/lean-cs/tc0-subexp/comparator.html}{Comparator
record} reports that on 3 December 2026 the standalone checker accepted all
21 challenge declarations \cite{comparator}. The challenge imports only
\texttt{TC0SubExp.Defs} and \texttt{TC0SubExp.Uniform.Defs}.
Comparator compares the solution declarations with those statements and
their definitions. Lean's default kernel replayed the solution with
\leanname{propext}, \leanname{Quot.sound} and \leanname{Classical.choice}
as the permitted axioms. The run used Lean and Mathlib \texttt{v4.35.0}
on macOS with \texttt{fake-landrun}, without sandbox isolation.

The checks include Theorems~\ref{thm:size} and~\ref{thm:width} individually
(the width form at depth \(4544\)), the joint size bound of
Theorem~\ref{thm:main}, and the two announcements, Theorems~\ref{thm:A}
and~\ref{thm:B}. Each announcement separately quantifies a machine.
The additional joint declaration \leanname{Uniform.uniformMainTheorem_sized}
is Theorem~\ref{thm:uniform}. It quantifies one machine whose run on each
unsatisfiable input meets both rates, for both elapsed time and the size
of the refutation it writes. The record lists all 21 declarations and
their corresponding library theorems.

\paragraph{The value of the depth.}
The number $\Dabs$ is the numeral of the formal statement
\leanname{mainTheorem_strong_depth}. It arises as follows. The certificates of
Section~\ref{sec:network} are derivations of operation depth at most $\cstar=16$
(\leanname{Certified.certDepth}). The arithmetic package of Theorem~\ref{thm:arithpackage}
has $d_0=250$, the largest of the bounds $80$, $100$, $120$ and $250$ within which the laws
about $\Add$, $\Sum$, $\Mul$ and $\Prod$ are derived. The compilation theorem
(Theorem~\ref{lem:arith}) turns a certified derivation of operation depth $c$ into a $\PTK$
derivation of depth $(c+2)(d_0+2)+8$: the bits of an expression with $c$ nested operations
have depth at most $3+c\,d_0$, an equality formula adds $4$, an instance of a law adds at
most $d_0$ to the depth of its operands, and the stated formula bounds all depths that occur
in the proof of the theorem, with a margin. With $c=16$ and $d_0=250$ this is
\[
 \Dsp=(16+2)(250+2)+8=4544
\]
(\leanname{compileDepth_arithPackage}), the depth of the bounded-occurrence refutations of
Theorem~\ref{thm:sparse}, for every width. The reductions of Section~\ref{sec:transfer}
change it as follows. Occurrence copies add nothing (Lemma~\ref{lem:copy}). The
sparsification tree gives $\max(4544,2)=4544$ (Lemma~\ref{lem:uniformtransfer}); this is the
depth of the width form (\leanname{mainTheorem_width_depth}). Clause splitting substitutes
disjunctions of literals, of depth at most $2$, for the auxiliary variables and gives
$\max(4544+2,3)=4546$ (Lemma~\ref{lem:split}); this is the depth of the size form
(\leanname{mainTheorem_size_depth}) and hence of Theorem~\ref{thm:main}, and the corollaries
of Section~\ref{sec12:sub-cor} keep it. The uniform construction writes refutations within
the same depth, and Theorems~\ref{thm:A}, \ref{thm:B} and~\ref{thm:uniform} state $\Dabs$.

\subsection{Correspondence between the paper and the library}\label{sec13:correspondence}

A pointer such as \lean{mainTheorem_strong} after a statement gives the names of the
corresponding declarations, relative to the namespace \leanname{TC0SubExp} of the library;
the declarations of the uniform part are in the namespace \texttt{TC0SubExp.Uniform}.
Appendix~\ref{app:names} lists every numbered statement of the paper with its declarations;
it also marks the results proved only in the text. Theorem~\ref{thm:A} is
\leanname{Uniform.uniformTheorem_arbitrary}, Theorem~\ref{thm:B} is
\leanname{Uniform.uniformTheorem_fixedWidth} together with \leanname{g_isLittleO},
Theorem~\ref{thm:uniform} is \leanname{Uniform.uniformMainTheorem} (the bounds on the time) and
\leanname{Uniform.uniformMainTheorem_sized} (the same machine, with the bounds on the size of
the written refutation), and Theorem~\ref{thm:main} is \leanname{mainTheorem_strong_depth};
\leanname{Uniform.mainTheorem_of_uniform} derives the existence theorem from the uniform one.
The formal statements are the statements of this paper with the following understandings.
\begin{itemize}[leftmargin=*]
\item \emph{Quantifiers.} The existence theorems have the form ``there are constants such that
for every unsatisfiable $F$ there is a refutation $\pi$ with \dots''. The constants are natural
numbers that are chosen before $n$ and $F$; in Theorem~\ref{thm:main} the refutation is chosen
before $k$, and it is a refutation of minimal size. The uniform theorems have the form ``there
are a machine and constants such that for every unsatisfiable $F$ there are a refutation $\pi$
and a number $t$ such that the machine, started on the word of $F$, halts after at most $t$
steps with the word of $\pi$, and $t$ and $\size\pi$ satisfy \dots''. The machine and the
constants are chosen before $n$, $F$ and $k$.
\item \emph{CNFs.} A CNF on $n$ declared variables is a list of lists of pairs of an index
below $n$ and a Boolean. The width is the largest length of a clause as a list, so repeated
literals count, and $n$ is the number of declared variables, whether they occur or not. The
theorems hold for $n=0$ and for formulas with empty clauses, where the refutation is trivial.
\item \emph{Bounds.} The size of a refutation and the number of steps are natural numbers; the
bounds are real numbers, with real powers of $2$ and natural powers of $\size F+2$. The
function $g_k$ is defined for all $k\ge0$, with $p_k=1$ for $k\le2$.
\item \emph{Depth and size} are those of Section~\ref{sec:ptk}: every formula of every line
is bounded in depth, negations count, and every symbol occurrence is counted in the size.
\end{itemize}

The following statements of the paper are not literally declarations of the library.
\begin{itemize}[leftmargin=*]
\item \emph{Stated here in a different form.} Theorem~\ref{thm:B} speaks of the machine of
Theorem~\ref{thm:A}; in the library the two theorems are separate statements, each with a
machine, and both are derived from \leanname{Uniform.uniformMainTheorem_sized}, whose one
machine serves for both. In Theorem~\ref{thm:B} the library takes $f_k=C_k\,g_k$.
Theorem~\ref{thm:width} is stated with the depth
$\Dabs$; the library proves $4544$. Theorem~\ref{thm:sparse} states the bound of the $\PTK$
refutation in the number of literal occurrences; the library states this bound for the
certified refutation and the bound in the number of declared variables for the $\PTK$
refutation, for an arbitrary arithmetic package. Lemma~\ref{lem:uniformtransfer} is the case
of the library's statement in which the bounded-occurrence hypothesis is used at the width
$k$ and with five occurrences, and Lemma~\ref{lem:tree} is stated for $\alpha\ge2$ where the
library has $\alpha\ge1$. Corollary~\ref{cor:occ} has the constant $C_0k\Delta$ in the
exponent and $C_0$ in the degree, where the library has $C_0k\Delta+C_0$ in both. In
Section~\ref{sec:global} a record has entries only for the orbits in which the direction is
active, where the library gives a trivial entry to the other orbits; the inequalities of
Definition~\ref{sec07:def-bounded}\,(iii) are divided by $L$; and Lemma~\ref{lem:basis} and
Theorem~\ref{thm:two} speak of lengths $j\le L$, where the library has a prefix basis for
every natural number $j$. In the library the blocks of a layout and the letters of a word are
numbered from $0$.
\item \emph{Constants named in the text.} Where the text says ``one may take'' a value for a
constant (Theorems~\ref{thm:network} and~\ref{sec12:size}, the proof of
Theorem~\ref{thm:width}, Corollaries~\ref{cor:csp} and~\ref{cor:derive}), the formal statement
asserts the existence of the constant, and the value is the one that the formal proof uses.
The constants of the uniform theorems are asserted to exist and are not written out.
\item \emph{Proved in the text only.} Corollary~\ref{cor:standard-systems} and
Theorems~\ref{thm:app-hitting}--\ref{thm:app-threshold} have paper proofs.
The same applies to the comparison with standard threshold Frege in
Remark~\ref{sec02:standard}, the extension to constraint formulas following
Corollary~\ref{cor:csp}, and the total procedures in Remark~\ref{sec12b:rem-total}.
The sample numerical evaluations after Theorem~\ref{thm:integerinput}, the
illustrative thresholds in Sections~\ref{sec:intro} and~\ref{sec:open},
and the discussion in Section~\ref{sec:open} are also outside the formalization.
\item \emph{Summarized in the text.} The derivations of the laws of the arithmetic package
(Section~\ref{sec04:derivations}), the certificates of Table~\ref{sec11:table} other than the
descent, and the elementary estimates behind Proposition~\ref{sec11:params} are described,
with their statements and constants, and are complete in the library.
\end{itemize}
The annotations of the library label the certified forms of the level identities, of the
lifting for a network and of the terminal expansion as \texttt{lem:lift},
\texttt{prop:abstractlift} and \texttt{lem:terminal}; in this paper these labels belong to
the semantic statements of Section~\ref{sec:lift}, and the certified forms are lines~9 and~8
of Table~\ref{sec11:table} and Proposition~\ref{sec11:liftcert}.

\subsection{Availability of the Lean formalization}\label{sec13:availability}

The Lean sources, build instructions and license are in the \texttt{tc0-subexp}
directory of the public repository \url{https://github.com/shosonoda/lean-cs}.
The project pins the Lean and Mathlib versions. From that directory,
\texttt{lake exe cache get} downloads the Mathlib cache and \texttt{lake build}
checks the project. The \href{https://shosonoda.github.io/lean-cs/tc0-subexp/}{project
page} links the annotated dependency graph and the
\href{https://shosonoda.github.io/lean-cs/tc0-subexp/comparator.html}{verification
record}. The challenge, solution and permitted-axiom configuration are in
the project's \texttt{comparator} directory.

%% file: sec14-open.tex
\section{Discussion and open problems}\label{sec:open}

\subsection{Uniformity}

Theorems~\ref{thm:A}, \ref{thm:B} and~\ref{thm:uniform} are machine-checked: the machine, its
number of steps and the size of the refutation that it writes are bounded by formal theorems
over Mathlib's model of computation. The algorithm behind them is efficient only in the sense
of these bounds. Two of its steps are exhaustive: the coefficients of the determinants of the
orbits are computed from the Leibniz expansion, and the tables of the block-product
representations from their defining sums; both fit within the bounds only because the budget
of the theorem for networks leaves room for them. The length of the pad on which the
refutation is built is found by doubling and verification, not computed from the input, and
the constants of the running time are asserted to exist and are not written out. The running
time may therefore be much larger than the size of the refutation that is written.

\begin{problem}\label{sec14:prob-polyout}
Give an algorithm that writes, for every unsatisfiable CNF $F$, a refutation with the
properties of Theorem~\ref{thm:main} in time polynomial in $\size F$ and in the size of the
refutation, with explicit constants.
\end{problem}

\subsection{Other proof systems}\label{sec:other-systems}

Corollary~\ref{cor:standard-systems} gives unconditional Frege and Extended Frege
refutations in the two time bounds of Theorem~\ref{thm:uniform}. We give the algebraic
translation here to specify the fields, the axioms and the time to produce the circuit.
The simulation of propositional reasoning by IPS is due to Grochow and Pitassi
\cite[Sections 1.2 and 3.4]{gp}.

Write a Frege refutation from the input clauses in a fixed finite axiom basis with
modus ponens. Substitute $\bot$ for any auxiliary propositional letters throughout
the proof. For each formula $A$ let $v_A$ denote its truth polynomial, using
$v_\bot=0$, $v_\top=1$, $1-a$ for negation and $ab$ for conjunction. In particular,
$v_{A\vee B}=1-(1-v_A)(1-v_B)$ and $v_{A\to B}=1-v_A(1-v_B)$.
Put $h_A=1-v_A$. The polynomial $h_C$ of an input clause is the product of the
indicators that its literals are false. The IPS inputs are the clause polynomials
$h_C$ and the Boolean polynomials $x_i^2-x_i$. Introduce corresponding placeholders
$y_C,z_i$. For each Frege line $A$ construct a circuit $P_A$ that vanishes when the
placeholders are zero and evaluates to $h_A$ when they are replaced by their inputs.

For a clause line take $P_C=y_C$. For each fixed Frege axiom schema, multilinearize
its falsity polynomial in the schema variables over the integers. The remainder is zero
because it vanishes on the Boolean cube. Recording the reductions expresses the
polynomial as a sum of multiples of $u_i^2-u_i$ for the schema variables $u_i$.
After substituting formulas for the $u_i$, obtain certificates for the Boolean
identities of their truth polynomials recursively. With $b(a)=a^2-a$, the variable
case uses $z_i$, negation uses $b(1-a)=b(a)$, and conjunction uses
\[
                b(ad)=d^2 b(a)+a\,b(d).
\]
At a modus ponens step from $A$ and $A\to B$, take
$P_B=P_{A\to B}+P_A h_B$, since $h_{A\to B}=v_A h_B$.
The last line gives $P_\bot(x,0,0)=0$ and
$P_\bot(x,(h_C)_C,(x_i^2-x_i)_i)=1$, the two IPS identities.
Each fixed schema has a constant-size template. Sharing previously constructed
gates gives a polynomial-time writer in the Frege proof length. The only scalar
constants needed are $0,1,-1$, so the same circuit works in characteristic two
as well as in every other characteristic. Szeider's direct construction outside
characteristic two also controls formal degree and dispenses with Boolean axioms
\cite[Proposition 2]{szeider}.

\subsection{The size of the constants}

The bounds are asymptotic. The saving of the sparse case comes from a degree bound of the form
$2\cdot2^D\sqrt D$ against a trivial bound of the form $D\,2^D$, where $D$ is a parameter that
grows very slowly with the number $M$ of wires. In the proof of Theorem~\ref{thm:network} a
network with fewer than $2^{2^{14}}$ wires is treated by one truth table, and for larger
networks the constant $K_e(\Delta)$ that our proof gives for the exponent
$K_e(\Delta)\,M/\loglog(M+4)$ is at least $2244$ for $\Delta\ge1$, so that this exponent is
smaller than the number $2M$ of endpoint bits only if $\loglog(M+4)>1122$. In Theorem~\ref{thm:width} one has $g_3(n)<n$ only for
$n>2^{2^{18}}-16$, because $(\log_2(\ell+1))^2<\ell$ holds exactly for $\ell\ge19$. The
polynomial factors have large exponents as well: the bound for the size of the formulas for
iterated multiplication alone is of the order of the $36$th power of their parameters. None
of this is optimized. The depth $\Dabs$ in particular is a product of two margins, the bound
$16$ for the number of nested arithmetic operations of the certificates and the bound $250$
for the depth of the laws of the arithmetic package (Section~\ref{sec13:trust}).
The inequality $g_3(n)<n$ concerns the exponent function alone. The full time bound
also contains a multiplicative constant in the exponent and a polynomial factor.
Dias and Lima analyze finite-size bounds for the OpenAI counting algorithm
\cite{DiasLima}. Majdoddin lowers crossover estimates for the main term of
the Anthropic counting recursion \cite{majdoddin}. Estimating the cost of our
writer would additionally require bounding the costs of compiling and printing
the proofs.

\begin{problem}\label{sec14:prob-depth}
Decrease the depth and the constants. In particular: is there a version of
Theorem~\ref{thm:main} with depth below $100$? Does a bound of the form $2^{o(n)}\poly(\size
F)$ hold with an exponent that is smaller than $n$ for values of $n$ that can be written down?
\end{problem}

The rate in the sparse case raises a further question. For every fixed $D>0$, can a
deterministic algorithm write a constant-depth $\PTK$ refutation of every unsatisfiable
$n$-variable $3$-CNF with at most $Dn$ clauses in
$2^{O_D(n/\sqrt{\log n})}\poly(\size F+2)$ time? This is the exponent already obtained
for counting satisfying assignments at the same density \cite{openai,anthropic}.

\subsection{Parity gates}

The descent of Section~\ref{sec:lift} uses the order of the integers: a sum of squares is
zero only if each square is zero. Over a finite field this implication fails, and with it the
step from the vanishing of an aggregate to the vanishing of its terms. The determinantal
decomposition and the block-product representations are exact identities; the order of the
integers enters through the descent. A refutation in a bounded-depth
Frege system with gates that count modulo a prime $p$, in place of threshold gates, would
need a replacement for the descent that works in characteristic $p$.

\begin{problem}\label{sec14:prob-parity}
Let $p$ be a prime. Does every unsatisfiable $3$-CNF on $n$ variables have a refutation of
size $2^{o(n)}$ and constant depth in Frege systems over the connectives $\wedge$, $\vee$,
$\neg$ and unbounded fan-in counting gates modulo $p$?
\end{problem}

For $p=2$ this asks for subexponential refutations in bounded-depth Frege with parity gates.
Theorem~\ref{thm:main} has no consequence for this problem.

%% file: appA-laws.tex
\section{The laws of the arithmetic package}\label{app:laws}

Table~\ref{appA:table} lists the $22$ laws of Definition~\ref{def:arithpackage}. The notation
is that of Section~\ref{sec:arith}: $x,y,z$ and $x_1,\dots,x_{m+1}$ are formal inputs of width
$B\ge1$, and $\vec x$ stands for $x_1,\dots,x_m$; $\underline0$ and $\underline1$ are the
constants of width $B$; operations on operands of different widths are applied after padding
to the larger width; in the padding laws $B\le B'$, and $\pad_{B'}$ is applied to every input.
Every law has, in addition to the hypotheses shown, the canonicality sequents $\Can(\cdot)$ of
all its formal inputs as hypotheses. A hypothesis or a conclusion of the form $u\deq v$ stands
for the list of its sequents, and $u\ge0$, $u\ne0$ are the sequents of
Definition~\ref{sec04:laws}. The last column gives the size within which each conclusion must
be derivable, with $s_B=c_0B^{c_0}$ and $s_{m,B}=c_0(m+B)^{c_0}$; the depth is $d_0$ in all
cases.

\begin{table}[ht]
\centering
\renewcommand{\arraystretch}{1.2}
\small
\begin{tabular}{@{}rlll@{}}
\toprule
 & hypotheses & conclusion & size\\
\midrule
\multicolumn{4}{@{}l}{\emph{\textup{(I2)} canonical outputs and padding}}\\
1 & & $\Can(\Add(x,y))$ & $s_B$\\
2 & & $\Can(\Mul(x,y))$ & $s_B$\\
3 & & $\Can(\Sum_m(\vec x))$ & $s_{m,B}$\\
4 & & $\Can(\Prod_m(\vec x))$ & $s_{m,B}$\\
5 & & $\Add_{B'}(\pad_{B'}x,\pad_{B'}y)\deq\Add_B(x,y)$ & $s_{B'}$\\
6 & & $\Mul_{B'}(\pad_{B'}x,\pad_{B'}y)\deq\Mul_B(x,y)$ & $s_{B'}$\\
7 & & $\Sum_{m,B'}(\pad_{B'}\vec x)\deq\Sum_{m,B}(\vec x)$ & $s_{m,B'}$\\
8 & & $\Prod_{m,B'}(\pad_{B'}\vec x)\deq\Prod_{m,B}(\vec x)$ & $s_{m,B'}$\\
\midrule
\multicolumn{4}{@{}l}{\emph{\textup{(I3)} commutative ring, order and integrality}}\\
9 & & $\Add(x,y)\deq\Add(y,x)$ & $s_B$\\
10 & & $\Add(\Add(x,y),z)\deq\Add(x,\Add(y,z))$ & $s_B$\\
11 & & $\Add(x,\underline0)\deq x$ & $s_B$\\
12 & & $\Add(x,\Neg(x))\deq\underline0$ & $s_B$\\
13 & & $\Mul(x,y)\deq\Mul(y,x)$ & $s_B$\\
14 & & $\Mul(\Mul(x,y),z)\deq\Mul(x,\Mul(y,z))$ & $s_B$\\
15 & & $\Mul(x,\underline1)\deq x$ & $s_B$\\
16 & & $\Mul(x,\Add(y,z))\deq\Add(\Mul(x,y),\Mul(x,z))$ & $s_B$\\
17 & & $\Mul(x,x)\ge0$ & $s_B$\\
18 & $x\ge0$,\ $y\ge0$ & $\Add(x,y)\ge0$ & $s_B$\\
19 & $x\ge0$,\ $y\ge0$,\ $\Add(x,y)\deq\underline0$ & $x\deq\underline0$ & $s_B$\\
20 & $x\ne0$,\ $\Mul(x,y)\deq\underline0$ & $y\deq\underline0$ & $s_B$\\
\midrule
\multicolumn{4}{@{}l}{\emph{\textup{(I4)} recurrences}}\\
21 & & $\Sum_{m+1}(\vec x,x_{m+1})\deq\Add(\Sum_m(\vec x),x_{m+1})$ & $s_{m+1,B}$\\
22 & & $\Prod_{m+1}(\vec x,x_{m+1})\deq\Mul(\Prod_m(\vec x),x_{m+1})$ & $s_{m+1,B}$\\
\bottomrule
\end{tabular}
\caption{The laws of an arithmetic package. The canonicality sequents of all formal inputs
are hypotheses of every law.}
\label{appA:table}
\end{table}

{\sloppy In the formal development the laws are the following definitions of the namespace
\texttt{ArithTemplates}:
\leanin{ArithTemplates}{addCanLaw}, \leanin{ArithTemplates}{mulCanLaw}, \leanin{ArithTemplates}{sumCanLaw},
\leanin{ArithTemplates}{prodCanLaw}, \leanin{ArithTemplates}{addPaddingLaw}, \leanin{ArithTemplates}{mulPaddingLaw}, \leanin{ArithTemplates}{sumPaddingLaw},
\leanin{ArithTemplates}{prodPaddingLaw}, \leanin{ArithTemplates}{addCommLaw}, \leanin{ArithTemplates}{addAssocLaw}, \leanin{ArithTemplates}{addZeroLaw},
\leanin{ArithTemplates}{addNegLaw}, \leanin{ArithTemplates}{mulCommLaw}, \leanin{ArithTemplates}{mulAssocLaw}, \leanin{ArithTemplates}{mulOneLaw},
\leanin{ArithTemplates}{mulAddLaw}, \leanin{ArithTemplates}{sqNonnegLaw}, \leanin{ArithTemplates}{addNonnegLaw}, \leanin{ArithTemplates}{addEqZeroLaw},
\leanin{ArithTemplates}{mulEqZeroLaw}, \leanin{ArithTemplates}{sumSuccLaw} and \leanin{ArithTemplates}{prodSuccLaw}, in the order of the table.\par}
\noindent Each of them is semantically valid for templates that satisfy \textup{(I1)}.
\leans{\mbox{\lean{ArithTemplates.Correct.addCommLaw_valid, Law.Derivable.valid}}}

The list is not minimal as a description of the ordered ring of integers, and it is not meant
to be: it is the list of the facts that the compilation theorem of Section~\ref{sec:cert}
uses. Three points are specific to the representation by tuples of formulas. The laws of
canonical outputs are needed because the equality $\deq$ compares bits, so that it expresses
equality of values only for canonical operands. The padding laws are needed because every
template is a family indexed by the width, and an expression determines the widths of its
subexpressions; they say that the choice of a larger width is harmless. Law 20 is stated with
the hypothesis $x\ne0$ as a sequent, since ``$x=0$ or $y=0$'' is not a sequent of bit
equivalences; the disjunctive form is recovered in Section~\ref{sec:cert}.

%% file: appB-names.tex
\section{Numbered statements and declarations of the library}\label{app:names}

The table lists every numbered definition, lemma, proposition, theorem, corollary and
remark of Sections~\ref{sec:intro} to~\ref{sec:uniform} with the declarations of the library
that its pointers name. All names are relative to the namespace \leanname{TC0SubExp}.
Entries marked \emph{proved in the text only} identify the paper-only results.
The last rows collect pointers from the running text.

{\footnotesize\renewcommand{\arraystretch}{1.12}
\begin{longtable}{@{}>{\raggedright\arraybackslash}p{.23\linewidth}>{\raggedright\arraybackslash}p{.74\linewidth}@{}}
\toprule
statement & declarations\\
\midrule
\endhead
\bottomrule
\endfoot
Theorem~\ref{thm:A} & \leanname{Uniform.uniformTheorem_arbitrary}\\
Theorem~\ref{thm:B} & \leanname{Uniform.uniformTheorem_fixedWidth}, \leanname{g_isLittleO}\\
Theorem~\ref{thm:size} & \leanname{mainTheorem_size_depth}, \leanname{mainTheorem_size}\\
Theorem~\ref{thm:width} & \leanname{mainTheorem_width_depth}, \leanname{mainTheorem_width}, \leanname{g_isLittleO}\\
Theorem~\ref{thm:main} & \leanname{mainTheorem_strong_depth}, \leanname{mainTheorem_strong}\\
Corollary~\ref{cor:standard-systems} & (proved in the text only)\\
Theorem~\ref{thm:app-hitting} & (proved in the text only)\\
Theorem~\ref{thm:app-maxsat} & (proved in the text only)\\
Theorem~\ref{thm:app-threshold} & (proved in the text only)\\
Definition~\ref{sec02:cnf} & \leanname{CNF}, \leanname{CNF.Satisfiable}, \leanname{CNF.width}, \leanname{CNF.numLits}, \leanname{CNF.encLength}, \leanname{CNF.maxOcc}\\
Definition~\ref{sec02:formula} & \leanname{Formula}, \leanname{Formula.eval}, \leanname{Formula.depth}, \leanname{Formula.size}, \leanname{Formula.subst}\\
Definition~\ref{sec02:ptk} & \leanname{PTK.Rule}, \leanname{PTK.IsDerivation}, \leanname{PTK.Derivation.size}, \leanname{PTK.Derivation.depth}, \leanname{PTK.Derives}\\
Definition~\ref{sec02:refutation} & \leanname{PTK.Refutation}, \leanname{PTK.Refutation.size}, \leanname{PTK.Refutation.depth}\\
Remark~\ref{sec02:standard} & (proved in the text only)\\
Theorem~\ref{thm:ptk-sound} & \leanname{PTK.IsDerivation.sound}, \leanname{PTK.Refutation.not_satisfiable}\\
Lemma~\ref{sec03:compose} & \leanname{PTK.Derives.of_rule}, \leanname{PTK.Derives.chain}, \leanname{PTK.Derives.weaken}, \leanname{PTK.Derives.cut}, \leanname{PTK.Derives.cut_of_subset}, \leanname{PTK.Derives.by_cases}\\
Lemma~\ref{sec03:subst} & \leanname{PTK.Derives.subst}, \leanname{PTK.Derives.rename}\\
Lemma~\ref{sec03:casesplit} & \leanname{PTK.Derives.caseSplit_le}\\
Lemma~\ref{sec03:threshold} & \leanname{PTK.Derives.thr_mono}, \leanname{PTK.Derives.thr_congr}, \leanname{PTK.Derives.thr_perm}, \leanname{PTK.Derives.thr_append}, \leanname{PTK.Derives.thr_append_split}\\
Lemma~\ref{sec03:congr} & \leanname{PTK.Derives.subst_congr}\\
Lemma~\ref{sec03:eval} & \leanname{PTK.Derives.eval_true}, \leanname{PTK.Derives.eval_false}\\
Lemma~\ref{lem:smalltaut} & \leanname{PTK.Derives.of_valid}\\
Lemma~\ref{sec03:convert} & \leanname{PTK.exists_refutation_of_clauses}, \leanname{PTK.Refutation.derives_formulas}\\
Lemma~\ref{lem:branch} & \leanname{PTK.Derives.branch}, \leanname{PTK.Derives.branch_node}\\
Definition~\ref{sec04:interface} & \leanname{Interface}, \leanname{Interface.val}, \leanname{Interface.IsCan}, \leanname{Interface.pad}, \leanname{Interface.const}, \leanname{Interface.neg}\\
Definition~\ref{sec04:laws} & \leanname{Interface.canSeq}, \leanname{Interface.eqSeqs}, \leanname{Interface.nnSeq}, \leanname{Interface.nzSeq}, \leanname{Law}, \leanname{Law.Derivable}\\
Definition~\ref{sec04:templates} & \leanname{ArithTemplates}, \leanname{ArithTemplates.addOf}, \leanname{ArithTemplates.mulOf}, \leanname{ArithTemplates.sumOf}, \leanname{ArithTemplates.prodOf}\\
Definition~\ref{def:arithpackage} & \leanname{ArithPackage}\\
Lemma~\ref{sec04:instance} & \leanname{Law.Derivable.subst}\\
Theorem~\ref{thm:arithpackage} & \leanname{ArithImpl.arithPackage}, \leanname{ArithImpl.arithPackage_templates}, \leanname{ArithImpl.depth_addTemplate_le}, \leanname{ArithImpl.depth_mulTemplate_le}, \leanname{ArithImpl.depth_sumTemplate_le}, \leanname{ArithImpl.depth_prodTemplate_le}, \leanname{ArithImpl.size_prodTemplate_le_pow}\\
Definition~\ref{sec05:expr} & \leanname{Cert.Expr}, \leanname{Cert.Expr.eval}, \leanname{Cert.Expr.width}, \leanname{Cert.Expr.size}, \leanname{Cert.Expr.opDepth}\\
Lemma~\ref{sec05:width} & \leanname{Cert.Expr.natAbs_eval_lt}, \leanname{Cert.Expr.width_le_size_pow}\\
Definition~\ref{sec05:judgement} & \leanname{Cert.Atom}, \leanname{Cert.Judgement}, \leanname{Cert.Judgement.Valid}, \leanname{Cert.Judgement.weight}\\
Definition~\ref{sec05:derives} & \leanname{Cert.Axiom}, \leanname{Cert.Axiom.cost}, \leanname{Cert.Derives}\\
Theorem~\ref{sec05:sound} & \leanname{Cert.Derives.sound}\\
Proposition~\ref{sec05:derived} & \leanname{Cert.Derives.tt_eq}, \leanname{Cert.Derives.cases_lit}, \leanname{Cert.Example.sum_mul_sum}, \leanname{Cert.Derives.eq_zero_of_const_mul}, \leanname{Cert.Example.eq_zero_of_sum_sq}, \leanname{Cert.Derives.rename}\\
Definition~\ref{sec05:enc} & \leanname{Cert.enc}, \leanname{Cert.eqFormula}, \leanname{Cert.encAtom}, \leanname{Cert.encJ}\\
Theorem~\ref{lem:arith} & \leanname{Cert.compile}, \leanname{Cert.compile_eqSeqs}\\
Lemma~\ref{sec06:lem-windows} & \leanname{Kernel.window_subset_succ}, \leanname{Kernel.window_top}, \leanname{Kernel.mem_window_iff_leastWindow_le}, \leanname{Kernel.winPoly_eq_of_mem}, \leanname{Kernel.winPoly_eq_sum_winCoeff}\\
Lemma~\ref{sec06:lem-char} & \leanname{Kernel.tau_mulVec_chi}, \leanname{Kernel.swapESymm_mulVec_chi}, \leanname{Kernel.two_pow_mul_apply}, \leanname{Kernel.eq_of_mulVec_chi_eq}\\
Definition~\ref{sec06:def-layers} & \leanname{Kernel.opA}, \leanname{Kernel.layer}\\
Lemma~\ref{sec06:lem-layers} & \leanname{Kernel.opA_mulVec_chi}, \leanname{Kernel.opA_top}, \leanname{Kernel.sum_layer_top}, \leanname{Kernel.layer_mulVec_chi_eq_zero}, \leanname{Kernel.layer_eq_sum_tau}, \leanname{Kernel.layer_apply}\\
Definition~\ref{sec06:def-pencil} & \leanname{Kernel.pencil}, \leanname{Kernel.degBudget}\\
Theorem~\ref{thm:integerinput} & \leanname{Kernel.det_pencil_eval_one}, \leanname{Atlas.sign_swapPerm_univ_eq_ite}, \leanname{Kernel.natDegree_det_pencil_le}, \leanname{Kernel.degBudget_le_sqrt}\\
Lemma~\ref{sec06:lem-pencil} & \leanname{ToMathlib.natDegree_det_sum_X_pow_smul_le_int}\\
Definition~\ref{sec06:def-tagged} & \leanname{Kernel.taggedLayer}, \leanname{Kernel.taggedPencil}, \leanname{Kernel.tagCoeff}\\
Lemma~\ref{sec06:lem-reads} & \leanname{Kernel.taggedPencil_apply_eq}, \leanname{Kernel.det_taggedPencil_map}, \leanname{Kernel.sum_le_of_coeff_det_taggedPencil_ne_zero}, \leanname{Kernel.le_of_coeff_det_taggedPencil_ne_zero}\\
Lemma~\ref{lem:orbit} & \leanname{Kernel.orbit_decomposition}\\
Remark~\ref{sec06:rem-trunc} & \leanname{Kernel.tagTrunc_spec}\\
Definition~\ref{sec06:def-split} & \leanname{Kernel.balancedSets}, \leanname{Kernel.RowAdapted}, \leanname{Kernel.pinLabel}, \leanname{Kernel.blockFactor}\\
Proposition~\ref{sec06:prop-rowsplit} & \leanname{Kernel.det_taggedPencil_rowSplit}, \leanname{Kernel.exists_rowAdapted}, \leanname{Kernel.readBounded_blockFactor}, \leanname{Kernel.blockFactor_congr}\\
Corollary~\ref{sec06:cor-coeff} & \leanname{Kernel.tagCoeff_eq_sum_orbitRecs}, \leanname{Kernel.tagCoeff_eq_zero_of_odd}\\
Lemma~\ref{sec07:lem-two} & \leanname{Atlas.exists_two_coloring}\\
Corollary~\ref{sec07:cor-colours} & \leanname{Atlas.exists_coloring}\\
Theorem~\ref{sec07:thm-discrepancy} & \leanname{Atlas.constant_discrepancy_atlas}\\
Definition~\ref{sec07:def-atlas} & \leanname{Atlas.Bigraph}, \leanname{Atlas.Sig}, \leanname{Atlas.Atlas}, \leanname{Atlas.Atlas.Orbit}\\
Lemma~\ref{sec07:lem-completion} & \leanname{Atlas.card_sig}, \leanname{Atlas.card_sig_fiber}, \leanname{Atlas.sum_orbitSize}, \leanname{Atlas.Atlas.card_orbit_cells}, \leanname{Atlas.Atlas.numCells_eq_sum_sig}, \leanname{Atlas.exact_completion}\\
Definition~\ref{sec07:def-bounded} & \leanname{Atlas.Atlas.Bounded}\\
Lemma~\ref{sec07:lem-balance} & \leanname{Atlas.Atlas.fiber_balance}, \leanname{Atlas.Atlas.block_balance}, \leanname{Atlas.Atlas.Bounded.of_copies_le}, \leanname{Atlas.Atlas.Bounded.numOrbits_le}\\
Theorem~\ref{thm:atlas} & \leanname{Atlas.exists_atlas}\\
Definition~\ref{sec08:def-network} & \leanname{Network}, \leanname{Network.Phi}, \leanname{wireEq}, \leanname{Network.numSolutions}, \leanname{CNF.toNetwork}\\
Lemma~\ref{sec08:lem-cnf} & \leanname{CNF.toNetwork_maxDegLE}, \leanname{CNF.card_sat_eq}\\
Definition~\ref{sec08:def-labels} & \leanname{Atlas.Atlas.rowLabel}, \leanname{Atlas.Atlas.colLabel}, \leanname{Atlas.Atlas.orbitWire}\\
Lemma~\ref{lem:orb} & \leanname{Atlas.Atlas.orb_decomposition}, \leanname{Atlas.Atlas.sum_readVec_le}, \leanname{Atlas.Atlas.sum_readVec_le_sqrt}, \leanname{Atlas.Atlas.exists_dir_readVec_le}, \leanname{Atlas.Atlas.exists_dir_readVec_le_sqrt}, \leanname{Atlas.Atlas.card_globalIndex_sharp_le}, \leanname{Atlas.Atlas.logb_card_globalIndex_le}\\
Definition~\ref{sec08:def-records} & \leanname{Atlas.Atlas.records}, \leanname{Atlas.Atlas.recordSign}, \leanname{Atlas.Atlas.blockWeight}\\
Lemma~\ref{sec08:lem-blockform} & \leanname{Atlas.Atlas.globalCoeff_eq_sum_records}, \leanname{Atlas.Atlas.blockWeight_congr}\\
Lemma~\ref{sec08:lem-records} & \leanname{Atlas.Atlas.card_records_le}, \leanname{Atlas.Atlas.sum_card_records_le}, \leanname{Kernel.sum_choose_mul_two_pow_le}, \leanname{Atlas.Atlas.card_orbitRecs_dirIndex_le}\\
Theorem~\ref{thm:counting} & \leanname{Network.numSolutions_eq_sum_blockSum}, \leanname{Atlas.Atlas.blockBits_le}\\
Corollary~\ref{sec08:cor-fixed} & \leanname{Network.counting_fixed_parameter}\\
Corollary~\ref{sec08:cor-subexp} & \leanname{counting_subexponential}\\
Remark~\ref{sec08:rem-scope} & (proved in the text only)\\
Definition~\ref{sec09:def-rep} & \leanname{BlockProduct}, \leanname{BlockProduct.eval}, \leanname{BlockProduct.width}, \leanname{BlockProduct.size}\\
Lemma~\ref{sec09:lem-ops} & \leanname{BlockProduct.eval_restrict}, \leanname{BlockProduct.width_restrict_le}, \leanname{BlockProduct.eval_add}, \leanname{BlockProduct.eval_sub}, \leanname{BlockProduct.eval_mul}, \leanname{BlockProduct.width_add_le}, \leanname{BlockProduct.width_mul_le}, \leanname{BlockProduct.eval_sumRestrict}\\
Definition~\ref{sec09:def-basis} & \leanname{BlockProduct.PrefixBasis}\\
Lemma~\ref{lem:basis} & \leanname{BlockProduct.prefix_bases}, \leanname{BlockProduct.PrefixBasis.smul_vec_of_mul_mat}, \leanname{BlockProduct.PrefixBasis.trans_mulVec_coord}, \leanname{BlockProduct.PrefixBasis.abs_coord_le}, \leanname{BlockProduct.PrefixBasis.natAbs_den_le}\\
Theorem~\ref{thm:common} & \leanname{BlockProduct.common_layout}, \leanname{BlockProduct.eval_eq_iff}\\
Definition~\ref{sec09:def-transition} & \leanname{BlockProduct.TransitionTest}\\
Theorem~\ref{thm:two} & \leanname{BlockProduct.two_layout}\\
Corollary~\ref{sec09:cor-tworep} & \leanname{BlockProduct.two_layout_rep}, \leanname{BlockProduct.transDiff_coeffBound}\\
Definition~\ref{sec10:def-lift} & \leanname{Lift.sqLift}, \leanname{Lift.liftLevel}\\
Lemma~\ref{sec10:values} & \leanname{Lift.liftLevel_values}, \leanname{Lift.abs_sqLift_le}, \leanname{Lift.sqLift_ne_zero_iff}\\
Definition~\ref{sec10:def-tuple} & \leanname{Lift.Tuple}, \leanname{Lift.tupleFn}, \leanname{Lift.flatSum}\\
Lemma~\ref{lem:lift} & \leanname{Lift.lift_sem}, \leanname{Lift.flatSum_drop}\\
Proposition~\ref{prop:abstractlift} & \leanname{Lift.abstractLift_sem}, \leanname{Lift.flatSum_eq_zero_iff_of_cover}\\
Definition~\ref{sec10:def-contraction} & \leanname{Lift.contraction}, \leanname{Lift.HasOrigin}\\
Lemma~\ref{sec10:contraction} & \leanname{Lift.tupleFn_eq_contraction}, \leanname{Lift.card_treeVar}, \leanname{Lift.card_treeVar_orig_le}\\
Lemma~\ref{sec10:blockfactor} & \leanname{Lift.contraction_blockProduct}, \leanname{Lift.tupleFn_blockProduct}\\
Lemma~\ref{lem:tuple} & \leanname{Lift.tuple_heredity}, \leanname{Atlas.Atlas.exists_dir_tuple_readBudget_le_sqrt}\\
Lemma~\ref{lem:terminal} & \leanname{Network.terminal_sem}\\
Proposition~\ref{sec10:tuplerep} & \leanname{Network.tuple_sem}\\
Proposition~\ref{sec10:cost} & \leanname{Network.tuple_cost}, \leanname{Atlas.Atlas.tupleSizeBound}\\
Proposition~\ref{sec10:direction} & \leanname{Network.tuple_direction}, \leanname{Network.eval_parent_rep}\\
Proposition~\ref{sec10:level} & \leanname{Network.lift_level_sem}\\
Proposition~\ref{sec11:params} & \leanname{network_sem}, \leanname{Atlas.Atlas.liftCharge_pow_mul_le}\\
Lemma~\ref{sec11:translate} & \leanname{BlockProduct.eval_toExpr}, \leanname{Network.eval_targetExpr}, \leanname{Network.eval_flatExpr_eq_sqLift}, \leanname{Certified.eval_sqSumExpr}\\
Lemma~\ref{sec11:descent} & \leanname{Certified.descent_cert}\\
Proposition~\ref{sec11:liftcert} & \leanname{Certified.network_lift_cert}\\
Theorem~\ref{thm:network} & \leanname{Certified.network_target_cert}\\
Theorem~\ref{thm:sparse} & \leanname{Certified.cnf_cert}, \leanname{boundedOccRefutable_of_arithPackage}, \leanname{compileDepth_arithPackage}\\
Lemma~\ref{sec12:spe} & \leanname{sparseExponent_mono}, \leanname{sparseExponent_le_mul}\\
Lemma~\ref{lem:copy} & \leanname{CNF.copy_satisfiable_iff}, \leanname{CNF.maxOcc_copy_le}, \leanname{CNF.width_copy_le}, \leanname{CNF.size_copy_le}, \leanname{PTK.Refutation.of_copy}\\
Corollary~\ref{sec12:lits} & \leanname{exists_refutation_of_sparse}\\
Lemma~\ref{lem:split} & \leanname{CNF.width_split_le}, \leanname{CNF.encLength_split_le}, \leanname{CNF.split_satisfiable_iff}, \leanname{PTK.Refutation.of_split}\\
Theorem~\ref{sec12:size} & \leanname{exists_refutation_of_sparse_split}, \leanname{mainTheorem_size_depth}\\
Lemma~\ref{lem:quantipz} & \leanname{Sparsification.sat_iff_exists_leaf}, \leanname{Sparsification.leaf_sparse}, \leanname{Sparsification.path_bounds}, \leanname{Sparsification.card_leafWords_le_two_rpow}\\
Lemma~\ref{lem:tree} & \leanname{Sparsification.exists_refutation_of_leaves_cnf}\\
Lemma~\ref{sec12:g-mono} & \leanname{g_mono_width}\\
Lemma~\ref{lem:uniformtransfer} & \leanname{exists_refutation_dense}\\
Theorem~\ref{thm:glittleo} & \leanname{g_isLittleO}\\
Corollary~\ref{cor:occ} & \leanname{mainTheorem_explicit_of_strong}\\
Corollary~\ref{cor:linear} & \leanname{mainTheorem_linear}\\
Corollary~\ref{sec12:occurring} & \leanname{mainTheorem_width_occurring}, \leanname{mainTheorem_strong_occurring}\\
Corollary~\ref{cor:csp} & \leanname{mainTheorem_csp}, \leanname{CSP.eval_toCNF}, \leanname{CSP.size_toCNF_le}, \leanname{CSP.width_toCNF_le}\\
Corollary~\ref{cor:derive} & \leanname{CNF.not_satisfiable_of_entails}, \leanname{PTK.Derives.of_negUnits}, \leanname{mainTheorem_derivation}\\
Theorem~\ref{thm:uniform} & \leanname{Uniform.uniformMainTheorem_sized}, \leanname{Uniform.uniformMainTheorem}\\
Remark~\ref{sec12b:rem-scope} & \leanname{Uniform.tmPushBound}, \leanname{Uniform.length_le_of_outputsWithin}, \leanname{Uniform.size_le_length_encProof}\\
Remark~\ref{sec12b:rem-total} & (proved in the text only)\\
Proposition~\ref{sec12b:prop-bo} & \leanname{Uniform.Final.boGenT_polyTime}, \leanname{Uniform.Final.boGenT_spec}, \leanname{Uniform.BOGenSpec}\\
\midrule
Section~\ref{sec:intro}, text & \leanname{Uniform.mainTheorem_of_uniform}, \leanname{mainTheorem_strong}\\
Section~\ref{sec:arith}, text & \leanname{ArithImpl.modList}\\
Section~\ref{sec:atlas}, text & \leanname{Uniform.Side.atlasOf_spec}, \leanname{atlasPadL_polyTime}\\
Section~\ref{sec:global}, text & \leanname{Network.numSolutions_eq_card}, \leanname{Atlas.Atlas.existsUnique_cell}, \leanname{Atlas.Atlas.sum_two_pow_orbitDim}, \leanname{Atlas.Atlas.wireEq_eq_prod_orbitWire}, \leanname{Kernel.exists_isAdaptedFamily}\\
Section~\ref{sec:blockproduct}, text & \leanname{BlockProduct.PrefixBasis.den_mul_eval}, \leanname{BlockProduct.tests_of_isEmpty}\\
Section~\ref{sec:lift}, text & \leanname{Lift.abs_tupleFn_le}, \leanname{Network.Phi_mul_globalCoeff}, \leanname{Atlas.Atlas.card_records_le_choose}, \leanname{Atlas.Atlas.abs_blockWeight_le_two_pow}, \leanname{Atlas.Atlas.goodSizeBound_le_real}\\
Section~\ref{sec:network}, text & \leanname{netAdmissible_of_threshold_le}, \leanname{Atlas.Atlas.liftCharge_le}, \leanname{Certified.enum}, \leanname{CertFO.enum_pi_bool}, \leanname{Uniform.Side.orbEnumL}, \leanname{Uniform.Side.Enum.globalIndexEnum}, \leanname{Uniform.Side.Enum.tupleEnum}, \leanname{Uniform.Side.recordsEnumL}, \leanname{Uniform.Side.tupleRecordsEnumL}, \leanname{Certified.enum_occ}, \leanname{Cert.Derives.restrict_eq}, \leanname{Cert.Derives.cases_list}, \leanname{Certified.descent_level}, \leanname{Cert.Derives.rename}, \leanname{Uniform.Threshold.orbitExp_le_block}, \leanname{Uniform.Threshold.card_orbitRecs_le_pad_of_block}, \leanname{Certified.cnfCertGen}, \leanname{Certified.cnfCertGen_polyTime_gated}, \leanname{Certified.cnf_cert}, \leanname{boundedOccRefutable_of_arithPackage}\\
Section~\ref{sec:transfer}, text & \leanname{mainTheorem_strong_depth}, \leanname{mainTheorem_width_depth}, \leanname{PTK.Derives.addCtx}\\
Section~\ref{sec:uniform}, text & \leanname{Uniform.OutputsWithin}, \leanname{Uniform.Tok.bits}, \leanname{Uniform.encCNF}, \leanname{Uniform.encProof}, \leanname{Uniform.encCNF_injective}, \leanname{Uniform.encProof_injective}, \leanname{Uniform.uniformTheorem_arbitrary}, \leanname{Uniform.uniformTheorem_fixedWidth}, \leanname{g_isLittleO}, \leanname{Uniform.mainTheorem_of_uniform}, \leanname{Groundwork.PolyT}, \leanname{CountKSat.exists_tmW}, \leanname{Groundwork.exists_tm_of_polyT_wd}, \leanname{Uniform.parseN_pad_polyTime}, \leanname{PolyTime}, \leanname{Bridge.certFOModel}, \leanname{Bridge.modPrims}, \leanname{Bridge.crtData}, \leanname{Bridge.intDiv}, \leanname{Bridge.boundedFold}, \leanname{Verifier.accept}, \leanname{Verifier.accept_iff}, \leanname{Verifier.accept_polyTime}, \leanname{Groundwork.exists_tm_padded_search}, \leanname{Uniform.uniformMainTheorem_of_verified}, \leanname{ell_eq_ellN}, \leanname{denseAlpha_eq_alphaN}, \leanname{Uniform.topGen}, \leanname{Uniform.topGen_complete}, \leanname{Uniform.pad_le_sizeBound}, \leanname{Uniform.pad_le_widthBound}, \leanname{Uniform.widthBound_hull}, \leanname{Uniform.uniformMainTheorem_of_boGen}, \leanname{PTK.RealizesAll}, \leanname{PTK.evalGenFlat}, \leanname{ArithImpl.CRT.crtPrimes}, \leanname{ArithImpl.CRT.primRoot}, \leanname{PolyTimeModPrims}, \leanname{Law.erase}, \leanname{ArithImpl.decodeN}, \leanname{CertFO.FStep}, \leanname{CertFO.FCert.check}, \leanname{CertFO.FCert.check_ofProof}, \leanname{Cert.compileGen}, \leanname{Cert.axGen}, \leanname{Cert.compileGen_realizesAll}, \leanname{Cert.compile_machine}, \leanname{Atlas.exists_kernel_vector}, \leanname{Uniform.Side.kerVecZ_spec}, \leanname{Uniform.Side.roundMove_spec}, \leanname{Uniform.Side.roundWalk_spec}, \leanname{Uniform.Side.coloring_spec}, \leanname{Uniform.Side.labelling_atlas_spec}, \leanname{Uniform.Side.rankSlot_spec}, \leanname{Uniform.Side.copiesOf}, \leanname{Uniform.Side.minimalAtlas_spec}, \leanname{BlockProduct.exists_prefixBasis}, \leanname{Uniform.Side.prefixBasisOf}, \leanname{Uniform.Side.basisSel}, \leanname{Uniform.Side.detZ}, \leanname{Kernel.tagCoeff}, \leanname{Uniform.Side.tagCoeffC_eq}, \leanname{Uniform.Side.PermList.codeList}, \leanname{Uniform.Side.detTableL}, \leanname{Uniform.Side.tupleRecordsEnumL}, \leanname{Uniform.Side.adaptedPerm}, \leanname{Kernel.exists_isAdaptedFamily}, \leanname{Uniform.Side.dirOf_spec}, \leanname{Uniform.Side.Network.tupleRepC_eq}, \leanname{Uniform.Side.blkOf}, \leanname{Uniform.Side.bitNum}, \leanname{Uniform.Side.orbitWork_le_block}, \leanname{Uniform.Side.orbitBound_le_two_pow_block}, \leanname{Uniform.Side.tupleWork_exp_le}, \leanname{Uniform.Gate.gateOk}, \leanname{Uniform.Gate.gate}, \leanname{Uniform.Gate.gateOk_gate}, \leanname{Atlas.Atlas.liftCharge_le}, \leanname{Uniform.Gate.liftCharge_le_blockPad}, \leanname{Uniform.Gate.gateOk_of_threshold_le}, \leanname{Uniform.Gate.gateConst}, \leanname{Uniform.Threshold.sparseExponent_numLits_le}, \leanname{Uniform.Threshold.netBlock_le_sparseExponent}, \leanname{Uniform.Final.certN}, \leanname{Certified.L.networkLift.gen}, \leanname{Uniform.Side.physLView}, \leanname{Uniform.Final.boGenT}, \leanname{Uniform.Gate.xBig}, \leanname{Uniform.Threshold.cost_le_of_threshold}, \leanname{CNF.copy_erase}, \leanname{PTK.ofSplitN}, \leanname{Uniform.sizeGen}, \leanname{Uniform.sizeThreshold_le}, \leanname{Uniform.sizeGen_spec}, \leanname{Uniform.RawTree.treeGenL}, \leanname{Uniform.RawTree.walkL}, \leanname{alphaN}, \leanname{Uniform.widthGen}, \leanname{Uniform.widthGen_spec}, \leanname{Uniform.uniformMainTheorem_of_search}, \leanname{Uniform.uniformMainTheorem}\\
Section~\ref{sec:formal}, text & \leanname{mainTheorem_strong}\\
Section~\ref{app:laws}, text & \leanname{ArithTemplates.Correct.addCommLaw_valid}, \leanname{Law.Derivable.valid}\\
\end{longtable}}